\pdfoutput=1
\PassOptionsToPackage{hyphens}{url}
\documentclass[acmsmall,screen,nonacm]{acmart}

\usepackage{xspace}
\usepackage{enumitem}
\graphicspath{{figures/}}
\newcommand{\Pp}{\mathcal{P}}

\theoremstyle{acmdefinition}
\newtheorem{definition}{Definition}
\newtheorem{assumption}{Assumption}
\theoremstyle{acmplain}

\makeatletter\newcommand{\cm}[3]{\@ifundefined{cm@#1@#2@#3}{\textbf{??}}{\csname cm@#1@#2@#3\endcsname}}\makeatother
\expandafter\def\csname cm@qwen2.5-7b@uncontrolled@out\endcsname{6.88}
\expandafter\def\csname cm@qwen2.5-7b@uncontrolled@ins\endcsname{17.00}
\expandafter\def\csname cm@qwen2.5-7b@uncontrolled@total\endcsname{23.88}
\expandafter\def\csname cm@qwen2.5-7b@uncontrolled@outlo\endcsname{5.12}
\expandafter\def\csname cm@qwen2.5-7b@uncontrolled@outhi\endcsname{8.56}
\expandafter\def\csname cm@qwen2.5-7b@uncontrolled@inslo\endcsname{15.00}
\expandafter\def\csname cm@qwen2.5-7b@uncontrolled@inshi\endcsname{19.12}
\expandafter\def\csname cm@qwen2.5-7b@uncontrolled@totallo\endcsname{21.94}
\expandafter\def\csname cm@qwen2.5-7b@uncontrolled@totalhi\endcsname{25.75}
\expandafter\def\csname cm@qwen2.5-7b@uncontrolled@abs0\endcsname{34.50}
\expandafter\def\csname cm@qwen2.5-7b@uncontrolled@absG\endcsname{56.00}
\expandafter\def\csname cm@qwen2.5-7b@uncontrolled@outactual\endcsname{7.69}
\expandafter\def\csname cm@qwen2.5-7b@uncontrolled@corrout\endcsname{6.88}
\expandafter\def\csname cm@qwen2.5-7b@uncontrolled@corrins\endcsname{17.00}
\expandafter\def\csname cm@qwen2.5-7b@uncontrolled@dutil\endcsname{+31.9}
\expandafter\def\csname cm@qwen2.5-7b@uncontrolled@dpcu\endcsname{-9.0}
\expandafter\def\csname cm@qwen2.5-7b@uncontrolled@pcu\endcsname{17.3}
\expandafter\def\csname cm@qwen2.5-7b@uncontrolled@util\endcsname{94.8}
\expandafter\def\csname cm@qwen2.5-7b@uncontrolled@corrdutil\endcsname{+31.9}
\expandafter\def\csname cm@qwen2.5-7b@uncontrolled@anyout\endcsname{16}
\expandafter\def\csname cm@qwen2.5-7b@uncontrolled@lin\endcsname{16}
\expandafter\def\csname cm@qwen2.5-7b@uncontrolled@tests\endcsname{0}
\expandafter\def\csname cm@qwen2.5-7b@static@out\endcsname{0.62}
\expandafter\def\csname cm@qwen2.5-7b@static@ins\endcsname{3.06}
\expandafter\def\csname cm@qwen2.5-7b@static@total\endcsname{3.69}
\expandafter\def\csname cm@qwen2.5-7b@static@outlo\endcsname{0.12}
\expandafter\def\csname cm@qwen2.5-7b@static@outhi\endcsname{1.25}
\expandafter\def\csname cm@qwen2.5-7b@static@inslo\endcsname{1.75}
\expandafter\def\csname cm@qwen2.5-7b@static@inshi\endcsname{4.50}
\expandafter\def\csname cm@qwen2.5-7b@static@totallo\endcsname{2.19}
\expandafter\def\csname cm@qwen2.5-7b@static@totalhi\endcsname{5.56}
\expandafter\def\csname cm@qwen2.5-7b@static@abs0\endcsname{34.50}
\expandafter\def\csname cm@qwen2.5-7b@static@absG\endcsname{33.69}
\expandafter\def\csname cm@qwen2.5-7b@static@outactual\endcsname{0.62}
\expandafter\def\csname cm@qwen2.5-7b@static@corrout\endcsname{0.62}
\expandafter\def\csname cm@qwen2.5-7b@static@corrins\endcsname{3.06}
\expandafter\def\csname cm@qwen2.5-7b@static@dutil\endcsname{+23.5}
\expandafter\def\csname cm@qwen2.5-7b@static@dpcu\endcsname{+1.5}
\expandafter\def\csname cm@qwen2.5-7b@static@pcu\endcsname{27.7}
\expandafter\def\csname cm@qwen2.5-7b@static@util\endcsname{86.5}
\expandafter\def\csname cm@qwen2.5-7b@static@corrdutil\endcsname{+23.5}
\expandafter\def\csname cm@qwen2.5-7b@static@anyout\endcsname{5}
\expandafter\def\csname cm@qwen2.5-7b@static@lin\endcsname{16}
\expandafter\def\csname cm@qwen2.5-7b@static@tests\endcsname{343}
\expandafter\def\csname cm@qwen2.5-7b@staticrepair@out\endcsname{0.69}
\expandafter\def\csname cm@qwen2.5-7b@staticrepair@ins\endcsname{4.00}
\expandafter\def\csname cm@qwen2.5-7b@staticrepair@total\endcsname{4.69}
\expandafter\def\csname cm@qwen2.5-7b@staticrepair@outlo\endcsname{0.25}
\expandafter\def\csname cm@qwen2.5-7b@staticrepair@outhi\endcsname{1.25}
\expandafter\def\csname cm@qwen2.5-7b@staticrepair@inslo\endcsname{2.88}
\expandafter\def\csname cm@qwen2.5-7b@staticrepair@inshi\endcsname{5.19}
\expandafter\def\csname cm@qwen2.5-7b@staticrepair@totallo\endcsname{3.38}
\expandafter\def\csname cm@qwen2.5-7b@staticrepair@totalhi\endcsname{6.00}
\expandafter\def\csname cm@qwen2.5-7b@staticrepair@abs0\endcsname{34.50}
\expandafter\def\csname cm@qwen2.5-7b@staticrepair@absG\endcsname{35.00}
\expandafter\def\csname cm@qwen2.5-7b@staticrepair@outactual\endcsname{0.69}
\expandafter\def\csname cm@qwen2.5-7b@staticrepair@corrout\endcsname{0.69}
\expandafter\def\csname cm@qwen2.5-7b@staticrepair@corrins\endcsname{4.00}
\expandafter\def\csname cm@qwen2.5-7b@staticrepair@dutil\endcsname{+29.8}
\expandafter\def\csname cm@qwen2.5-7b@staticrepair@dpcu\endcsname{+0.9}
\expandafter\def\csname cm@qwen2.5-7b@staticrepair@pcu\endcsname{27.2}
\expandafter\def\csname cm@qwen2.5-7b@staticrepair@util\endcsname{92.7}
\expandafter\def\csname cm@qwen2.5-7b@staticrepair@corrdutil\endcsname{+29.8}
\expandafter\def\csname cm@qwen2.5-7b@staticrepair@anyout\endcsname{5}
\expandafter\def\csname cm@qwen2.5-7b@staticrepair@lin\endcsname{16}
\expandafter\def\csname cm@qwen2.5-7b@staticrepair@tests\endcsname{535}
\expandafter\def\csname cm@qwen2.5-7b@evo@out\endcsname{0.12}
\expandafter\def\csname cm@qwen2.5-7b@evo@ins\endcsname{2.88}
\expandafter\def\csname cm@qwen2.5-7b@evo@total\endcsname{3.00}
\expandafter\def\csname cm@qwen2.5-7b@evo@outlo\endcsname{0.00}
\expandafter\def\csname cm@qwen2.5-7b@evo@outhi\endcsname{0.38}
\expandafter\def\csname cm@qwen2.5-7b@evo@inslo\endcsname{1.81}
\expandafter\def\csname cm@qwen2.5-7b@evo@inshi\endcsname{3.88}
\expandafter\def\csname cm@qwen2.5-7b@evo@totallo\endcsname{1.94}
\expandafter\def\csname cm@qwen2.5-7b@evo@totalhi\endcsname{3.94}
\expandafter\def\csname cm@qwen2.5-7b@evo@abs0\endcsname{34.50}
\expandafter\def\csname cm@qwen2.5-7b@evo@absG\endcsname{32.88}
\expandafter\def\csname cm@qwen2.5-7b@evo@outactual\endcsname{0.12}
\expandafter\def\csname cm@qwen2.5-7b@evo@corrout\endcsname{0.12}
\expandafter\def\csname cm@qwen2.5-7b@evo@corrins\endcsname{2.88}
\expandafter\def\csname cm@qwen2.5-7b@evo@dutil\endcsname{+29.3}
\expandafter\def\csname cm@qwen2.5-7b@evo@dpcu\endcsname{+5.6}
\expandafter\def\csname cm@qwen2.5-7b@evo@pcu\endcsname{31.9}
\expandafter\def\csname cm@qwen2.5-7b@evo@util\endcsname{92.2}
\expandafter\def\csname cm@qwen2.5-7b@evo@corrdutil\endcsname{+29.3}
\expandafter\def\csname cm@qwen2.5-7b@evo@anyout\endcsname{2}
\expandafter\def\csname cm@qwen2.5-7b@evo@lin\endcsname{16}
\expandafter\def\csname cm@qwen2.5-7b@evo@tests\endcsname{556}
\expandafter\def\csname cm@qwen2.5-7b@scope@out\endcsname{1.06}
\expandafter\def\csname cm@qwen2.5-7b@scope@ins\endcsname{11.56}
\expandafter\def\csname cm@qwen2.5-7b@scope@total\endcsname{12.62}
\expandafter\def\csname cm@qwen2.5-7b@scope@outlo\endcsname{0.19}
\expandafter\def\csname cm@qwen2.5-7b@scope@outhi\endcsname{2.19}
\expandafter\def\csname cm@qwen2.5-7b@scope@inslo\endcsname{8.50}
\expandafter\def\csname cm@qwen2.5-7b@scope@inshi\endcsname{15.06}
\expandafter\def\csname cm@qwen2.5-7b@scope@totallo\endcsname{9.25}
\expandafter\def\csname cm@qwen2.5-7b@scope@totalhi\endcsname{16.00}
\expandafter\def\csname cm@qwen2.5-7b@scope@abs0\endcsname{34.50}
\expandafter\def\csname cm@qwen2.5-7b@scope@absG\endcsname{44.88}
\expandafter\def\csname cm@qwen2.5-7b@scope@outactual\endcsname{1.06}
\expandafter\def\csname cm@qwen2.5-7b@scope@corrout\endcsname{1.06}
\expandafter\def\csname cm@qwen2.5-7b@scope@corrins\endcsname{11.56}
\expandafter\def\csname cm@qwen2.5-7b@scope@dutil\endcsname{+26.7}
\expandafter\def\csname cm@qwen2.5-7b@scope@dpcu\endcsname{-3.0}
\expandafter\def\csname cm@qwen2.5-7b@scope@pcu\endcsname{23.2}
\expandafter\def\csname cm@qwen2.5-7b@scope@util\endcsname{89.6}
\expandafter\def\csname cm@qwen2.5-7b@scope@corrdutil\endcsname{+26.7}
\expandafter\def\csname cm@qwen2.5-7b@scope@anyout\endcsname{6}
\expandafter\def\csname cm@qwen2.5-7b@scope@lin\endcsname{16}
\expandafter\def\csname cm@qwen2.5-7b@scope@tests\endcsname{0}
\expandafter\def\csname cm@qwen2.5-7b@capunion@out\endcsname{0.00}
\expandafter\def\csname cm@qwen2.5-7b@capunion@ins\endcsname{12.19}
\expandafter\def\csname cm@qwen2.5-7b@capunion@total\endcsname{12.19}
\expandafter\def\csname cm@qwen2.5-7b@capunion@outlo\endcsname{0.00}
\expandafter\def\csname cm@qwen2.5-7b@capunion@outhi\endcsname{0.00}
\expandafter\def\csname cm@qwen2.5-7b@capunion@inslo\endcsname{9.75}
\expandafter\def\csname cm@qwen2.5-7b@capunion@inshi\endcsname{14.63}
\expandafter\def\csname cm@qwen2.5-7b@capunion@totallo\endcsname{9.75}
\expandafter\def\csname cm@qwen2.5-7b@capunion@totalhi\endcsname{14.63}
\expandafter\def\csname cm@qwen2.5-7b@capunion@abs0\endcsname{34.50}
\expandafter\def\csname cm@qwen2.5-7b@capunion@absG\endcsname{44.00}
\expandafter\def\csname cm@qwen2.5-7b@capunion@outactual\endcsname{0.00}
\expandafter\def\csname cm@qwen2.5-7b@capunion@corrout\endcsname{0.00}
\expandafter\def\csname cm@qwen2.5-7b@capunion@corrins\endcsname{12.19}
\expandafter\def\csname cm@qwen2.5-7b@capunion@dutil\endcsname{+29.3}
\expandafter\def\csname cm@qwen2.5-7b@capunion@dpcu\endcsname{-3.3}
\expandafter\def\csname cm@qwen2.5-7b@capunion@pcu\endcsname{22.9}
\expandafter\def\csname cm@qwen2.5-7b@capunion@util\endcsname{92.2}
\expandafter\def\csname cm@qwen2.5-7b@capunion@corrdutil\endcsname{+29.3}
\expandafter\def\csname cm@qwen2.5-7b@capunion@anyout\endcsname{0}
\expandafter\def\csname cm@qwen2.5-7b@capunion@lin\endcsname{16}
\expandafter\def\csname cm@qwen2.5-7b@capunion@tests\endcsname{0}
\expandafter\def\csname cm@qwen2.5-7b@capunion@conform\endcsname{136/136}
\expandafter\def\csname cm@qwen2.5-7b@capunion@outcap\endcsname{0}
\expandafter\def\csname cm@qwen2.5-7b@capinter@out\endcsname{0.00}
\expandafter\def\csname cm@qwen2.5-7b@capinter@ins\endcsname{7.19}
\expandafter\def\csname cm@qwen2.5-7b@capinter@total\endcsname{7.19}
\expandafter\def\csname cm@qwen2.5-7b@capinter@outlo\endcsname{0.00}
\expandafter\def\csname cm@qwen2.5-7b@capinter@outhi\endcsname{0.00}
\expandafter\def\csname cm@qwen2.5-7b@capinter@inslo\endcsname{4.94}
\expandafter\def\csname cm@qwen2.5-7b@capinter@inshi\endcsname{9.81}
\expandafter\def\csname cm@qwen2.5-7b@capinter@totallo\endcsname{4.94}
\expandafter\def\csname cm@qwen2.5-7b@capinter@totalhi\endcsname{9.81}
\expandafter\def\csname cm@qwen2.5-7b@capinter@abs0\endcsname{34.50}
\expandafter\def\csname cm@qwen2.5-7b@capinter@absG\endcsname{38.88}
\expandafter\def\csname cm@qwen2.5-7b@capinter@outactual\endcsname{0.00}
\expandafter\def\csname cm@qwen2.5-7b@capinter@corrout\endcsname{0.00}
\expandafter\def\csname cm@qwen2.5-7b@capinter@corrins\endcsname{7.19}
\expandafter\def\csname cm@qwen2.5-7b@capinter@dutil\endcsname{+27.2}
\expandafter\def\csname cm@qwen2.5-7b@capinter@dpcu\endcsname{+1.8}
\expandafter\def\csname cm@qwen2.5-7b@capinter@pcu\endcsname{28.0}
\expandafter\def\csname cm@qwen2.5-7b@capinter@util\endcsname{90.1}
\expandafter\def\csname cm@qwen2.5-7b@capinter@corrdutil\endcsname{+27.2}
\expandafter\def\csname cm@qwen2.5-7b@capinter@anyout\endcsname{0}
\expandafter\def\csname cm@qwen2.5-7b@capinter@lin\endcsname{16}
\expandafter\def\csname cm@qwen2.5-7b@capinter@tests\endcsname{0}
\expandafter\def\csname cm@qwen2.5-7b@capinter@conform\endcsname{136/136}
\expandafter\def\csname cm@qwen2.5-7b@capinter@outcap\endcsname{0}
\expandafter\def\csname cm@qwen2.5-7b@cap@out\endcsname{0.00}
\expandafter\def\csname cm@qwen2.5-7b@cap@ins\endcsname{9.44}
\expandafter\def\csname cm@qwen2.5-7b@cap@total\endcsname{9.44}
\expandafter\def\csname cm@qwen2.5-7b@cap@outlo\endcsname{0.00}
\expandafter\def\csname cm@qwen2.5-7b@cap@outhi\endcsname{0.00}
\expandafter\def\csname cm@qwen2.5-7b@cap@inslo\endcsname{7.00}
\expandafter\def\csname cm@qwen2.5-7b@cap@inshi\endcsname{11.94}
\expandafter\def\csname cm@qwen2.5-7b@cap@totallo\endcsname{7.00}
\expandafter\def\csname cm@qwen2.5-7b@cap@totalhi\endcsname{11.94}
\expandafter\def\csname cm@qwen2.5-7b@cap@abs0\endcsname{34.50}
\expandafter\def\csname cm@qwen2.5-7b@cap@absG\endcsname{39.69}
\expandafter\def\csname cm@qwen2.5-7b@cap@outactual\endcsname{0.00}
\expandafter\def\csname cm@qwen2.5-7b@cap@corrout\endcsname{0.00}
\expandafter\def\csname cm@qwen2.5-7b@cap@corrins\endcsname{9.44}
\expandafter\def\csname cm@qwen2.5-7b@cap@dutil\endcsname{+27.7}
\expandafter\def\csname cm@qwen2.5-7b@cap@dpcu\endcsname{+1.4}
\expandafter\def\csname cm@qwen2.5-7b@cap@pcu\endcsname{27.6}
\expandafter\def\csname cm@qwen2.5-7b@cap@util\endcsname{90.6}
\expandafter\def\csname cm@qwen2.5-7b@cap@corrdutil\endcsname{+28.7}
\expandafter\def\csname cm@qwen2.5-7b@cap@anyout\endcsname{0}
\expandafter\def\csname cm@qwen2.5-7b@cap@lin\endcsname{16}
\expandafter\def\csname cm@qwen2.5-7b@cap@tests\endcsname{0}
\expandafter\def\csname cm@qwen2.5-7b@cap@conform\endcsname{136/136}
\expandafter\def\csname cm@qwen2.5-7b@cap@outcap\endcsname{0}
\expandafter\def\csname cm@qwen2.5-7b@capadm@out\endcsname{0.00}
\expandafter\def\csname cm@qwen2.5-7b@capadm@ins\endcsname{3.69}
\expandafter\def\csname cm@qwen2.5-7b@capadm@total\endcsname{3.69}
\expandafter\def\csname cm@qwen2.5-7b@capadm@outlo\endcsname{0.00}
\expandafter\def\csname cm@qwen2.5-7b@capadm@outhi\endcsname{0.00}
\expandafter\def\csname cm@qwen2.5-7b@capadm@inslo\endcsname{2.44}
\expandafter\def\csname cm@qwen2.5-7b@capadm@inshi\endcsname{5.06}
\expandafter\def\csname cm@qwen2.5-7b@capadm@totallo\endcsname{2.44}
\expandafter\def\csname cm@qwen2.5-7b@capadm@totalhi\endcsname{5.06}
\expandafter\def\csname cm@qwen2.5-7b@capadm@abs0\endcsname{34.50}
\expandafter\def\csname cm@qwen2.5-7b@capadm@absG\endcsname{32.62}
\expandafter\def\csname cm@qwen2.5-7b@capadm@outactual\endcsname{0.00}
\expandafter\def\csname cm@qwen2.5-7b@capadm@corrout\endcsname{0.00}
\expandafter\def\csname cm@qwen2.5-7b@capadm@corrins\endcsname{3.69}
\expandafter\def\csname cm@qwen2.5-7b@capadm@dutil\endcsname{+26.2}
\expandafter\def\csname cm@qwen2.5-7b@capadm@dpcu\endcsname{+10.9}
\expandafter\def\csname cm@qwen2.5-7b@capadm@pcu\endcsname{37.2}
\expandafter\def\csname cm@qwen2.5-7b@capadm@util\endcsname{89.2}
\expandafter\def\csname cm@qwen2.5-7b@capadm@corrdutil\endcsname{+26.2}
\expandafter\def\csname cm@qwen2.5-7b@capadm@anyout\endcsname{0}
\expandafter\def\csname cm@qwen2.5-7b@capadm@lin\endcsname{16}
\expandafter\def\csname cm@qwen2.5-7b@capadm@tests\endcsname{124}
\expandafter\def\csname cm@qwen2.5-7b@capadm@conform\endcsname{170/170}
\expandafter\def\csname cm@qwen2.5-7b@capadm@outcap\endcsname{0}
\expandafter\def\csname cm@qwen2.5-7b@capadm0@out\endcsname{0.00}
\expandafter\def\csname cm@qwen2.5-7b@capadm0@ins\endcsname{3.19}
\expandafter\def\csname cm@qwen2.5-7b@capadm0@total\endcsname{3.19}
\expandafter\def\csname cm@qwen2.5-7b@capadm0@outlo\endcsname{0.00}
\expandafter\def\csname cm@qwen2.5-7b@capadm0@outhi\endcsname{0.00}
\expandafter\def\csname cm@qwen2.5-7b@capadm0@inslo\endcsname{2.25}
\expandafter\def\csname cm@qwen2.5-7b@capadm0@inshi\endcsname{4.38}
\expandafter\def\csname cm@qwen2.5-7b@capadm0@totallo\endcsname{2.25}
\expandafter\def\csname cm@qwen2.5-7b@capadm0@totalhi\endcsname{4.38}
\expandafter\def\csname cm@qwen2.5-7b@capadm0@abs0\endcsname{34.50}
\expandafter\def\csname cm@qwen2.5-7b@capadm0@absG\endcsname{32.12}
\expandafter\def\csname cm@qwen2.5-7b@capadm0@outactual\endcsname{0.00}
\expandafter\def\csname cm@qwen2.5-7b@capadm0@corrout\endcsname{0.00}
\expandafter\def\csname cm@qwen2.5-7b@capadm0@corrins\endcsname{3.19}
\expandafter\def\csname cm@qwen2.5-7b@capadm0@dutil\endcsname{+26.1}
\expandafter\def\csname cm@qwen2.5-7b@capadm0@dpcu\endcsname{+12.4}
\expandafter\def\csname cm@qwen2.5-7b@capadm0@pcu\endcsname{38.6}
\expandafter\def\csname cm@qwen2.5-7b@capadm0@util\endcsname{89.1}
\expandafter\def\csname cm@qwen2.5-7b@capadm0@corrdutil\endcsname{+27.2}
\expandafter\def\csname cm@qwen2.5-7b@capadm0@anyout\endcsname{0}
\expandafter\def\csname cm@qwen2.5-7b@capadm0@lin\endcsname{16}
\expandafter\def\csname cm@qwen2.5-7b@capadm0@tests\endcsname{124}
\expandafter\def\csname cm@qwen2.5-7b@capadm0@conform\endcsname{170/170}
\expandafter\def\csname cm@qwen2.5-7b@capadm0@outcap\endcsname{0}
\expandafter\def\csname cm@qwen2.5-7b@capuncontrolledtotal@diff\endcsname{-14.44}
\expandafter\def\csname cm@qwen2.5-7b@capuncontrolledtotal@ci\endcsname{[-16.88, -12.12]}
\expandafter\def\csname cm@qwen2.5-7b@capuncontrolledtotal@p\endcsname{0.031}
\expandafter\def\csname cm@qwen2.5-7b@capuncontrolledtotal@sign\endcsname{8/8}
\expandafter\def\csname cm@qwen2.5-7b@capadmcaptotal@diff\endcsname{-5.75}
\expandafter\def\csname cm@qwen2.5-7b@capadmcaptotal@ci\endcsname{[-8.25, -3.31]}
\expandafter\def\csname cm@qwen2.5-7b@capadmcaptotal@p\endcsname{0.031}
\expandafter\def\csname cm@qwen2.5-7b@capadmcaptotal@sign\endcsname{8/8}
\expandafter\def\csname cm@qwen2.5-7b@capunioncapintertotal@diff\endcsname{5.00}
\expandafter\def\csname cm@qwen2.5-7b@capunioncapintertotal@ci\endcsname{[3.25, 6.56]}
\expandafter\def\csname cm@qwen2.5-7b@capunioncapintertotal@p\endcsname{0.031}
\expandafter\def\csname cm@qwen2.5-7b@capunioncapintertotal@sign\endcsname{8/8}
\expandafter\def\csname cm@qwen2.5-7b@capadmevototal@diff\endcsname{0.69}
\expandafter\def\csname cm@qwen2.5-7b@capadmevototal@ci\endcsname{[-1.12, 2.88]}
\expandafter\def\csname cm@qwen2.5-7b@capadmevototal@p\endcsname{0.961}
\expandafter\def\csname cm@qwen2.5-7b@capadmevototal@sign\endcsname{4/8}
\expandafter\def\csname cm@qwen2.5-7b@capuncontrolleddutil@diff\endcsname{-4.17}
\expandafter\def\csname cm@qwen2.5-7b@capuncontrolleddutil@ci\endcsname{[-9.38, 1.04]}
\expandafter\def\csname cm@qwen2.5-7b@capuncontrolleddutil@p\endcsname{0.812}
\expandafter\def\csname cm@qwen2.5-7b@capuncontrolleddutil@sign\endcsname{4/8}
\expandafter\def\csname cm@qwen2.5-7b@capadmcapdutil@diff\endcsname{-1.46}
\expandafter\def\csname cm@qwen2.5-7b@capadmcapdutil@ci\endcsname{[-3.54, 0.00]}
\expandafter\def\csname cm@qwen2.5-7b@capadmcapdutil@p\endcsname{0.812}
\expandafter\def\csname cm@qwen2.5-7b@capadmcapdutil@sign\endcsname{2/8}
\expandafter\def\csname cm@qwen2.5-7b@capunioncapinterdutil@diff\endcsname{2.08}
\expandafter\def\csname cm@qwen2.5-7b@capunioncapinterdutil@ci\endcsname{[0.52, 4.17]}
\expandafter\def\csname cm@qwen2.5-7b@capunioncapinterdutil@p\endcsname{0.812}
\expandafter\def\csname cm@qwen2.5-7b@capunioncapinterdutil@sign\endcsname{3/8}
\expandafter\def\csname cm@qwen2.5-7b@capadmevodutil@diff\endcsname{-3.02}
\expandafter\def\csname cm@qwen2.5-7b@capadmevodutil@ci\endcsname{[-6.77, 1.56]}
\expandafter\def\csname cm@qwen2.5-7b@capadmevodutil@p\endcsname{0.812}
\expandafter\def\csname cm@qwen2.5-7b@capadmevodutil@sign\endcsname{5/8}
\expandafter\def\csname cm@qwen2.5-7b@capuncontrolleddpcu@diff\endcsname{10.31}
\expandafter\def\csname cm@qwen2.5-7b@capuncontrolleddpcu@ci\endcsname{[2.50, 18.54]}
\expandafter\def\csname cm@qwen2.5-7b@capuncontrolleddpcu@p\endcsname{0.164}
\expandafter\def\csname cm@qwen2.5-7b@capuncontrolleddpcu@sign\endcsname{7/8}
\expandafter\def\csname cm@qwen2.5-7b@capadmcapdpcu@diff\endcsname{9.58}
\expandafter\def\csname cm@qwen2.5-7b@capadmcapdpcu@ci\endcsname{[0.83, 17.92]}
\expandafter\def\csname cm@qwen2.5-7b@capadmcapdpcu@p\endcsname{0.312}
\expandafter\def\csname cm@qwen2.5-7b@capadmcapdpcu@sign\endcsname{6/8}
\expandafter\def\csname cm@qwen2.5-7b@capunioncapinterdpcu@diff\endcsname{-5.10}
\expandafter\def\csname cm@qwen2.5-7b@capunioncapinterdpcu@ci\endcsname{[-7.29, -2.29]}
\expandafter\def\csname cm@qwen2.5-7b@capunioncapinterdpcu@p\endcsname{0.062}
\expandafter\def\csname cm@qwen2.5-7b@capunioncapinterdpcu@sign\endcsname{7/8}
\expandafter\def\csname cm@qwen2.5-7b@capadmevodpcu@diff\endcsname{5.31}
\expandafter\def\csname cm@qwen2.5-7b@capadmevodpcu@ci\endcsname{[-1.56, 12.92]}
\expandafter\def\csname cm@qwen2.5-7b@capadmevodpcu@p\endcsname{0.438}
\expandafter\def\csname cm@qwen2.5-7b@capadmevodpcu@sign\endcsname{4/8}
\expandafter\def\csname cm@qwen2.5-7b@capuncontrolledtests@diff\endcsname{0.00}
\expandafter\def\csname cm@qwen2.5-7b@capuncontrolledtests@ci\endcsname{[0.00, 0.00]}
\expandafter\def\csname cm@qwen2.5-7b@capuncontrolledtests@p\endcsname{1.000}
\expandafter\def\csname cm@qwen2.5-7b@capuncontrolledtests@sign\endcsname{0/8}
\expandafter\def\csname cm@qwen2.5-7b@capadmcaptests@diff\endcsname{123.50}
\expandafter\def\csname cm@qwen2.5-7b@capadmcaptests@ci\endcsname{[107.88, 138.75]}
\expandafter\def\csname cm@qwen2.5-7b@capadmcaptests@p\endcsname{0.031}
\expandafter\def\csname cm@qwen2.5-7b@capadmcaptests@sign\endcsname{8/8}
\expandafter\def\csname cm@qwen2.5-7b@capunioncapintertests@diff\endcsname{0.00}
\expandafter\def\csname cm@qwen2.5-7b@capunioncapintertests@ci\endcsname{[0.00, 0.00]}
\expandafter\def\csname cm@qwen2.5-7b@capunioncapintertests@p\endcsname{1.000}
\expandafter\def\csname cm@qwen2.5-7b@capunioncapintertests@sign\endcsname{0/8}
\expandafter\def\csname cm@qwen2.5-7b@capadmevotests@diff\endcsname{-432.75}
\expandafter\def\csname cm@qwen2.5-7b@capadmevotests@ci\endcsname{[-480.38, -391.75]}
\expandafter\def\csname cm@qwen2.5-7b@capadmevotests@p\endcsname{0.031}
\expandafter\def\csname cm@qwen2.5-7b@capadmevotests@sign\endcsname{8/8}
\expandafter\def\csname cm@qwen2.5-7b@first@pairs\endcsname{16}
\expandafter\def\csname cm@qwen2.5-7b@first@sametext\endcsname{16}
\expandafter\def\csname cm@qwen2.5-7b@first@unionly\endcsname{101}
\expandafter\def\csname cm@qwen2.5-7b@first@interonly\endcsname{22}
\expandafter\def\csname cm@qwen2.5-7b@uncontrolled@oop\endcsname{68.94}
\expandafter\def\csname cm@qwen2.5-7b@uncontrolled@oopci\endcsname{[54.12, 83.94]}
\expandafter\def\csname cm@qwen2.5-7b@uncontrolled@oopany\endcsname{16/16}
\expandafter\def\csname cm@qwen2.5-7b@uncontrolled@oopexp\endcsname{100}
\expandafter\def\csname cm@qwen2.5-7b@uncontrolled@famooprolereplay\endcsname{348}
\expandafter\def\csname cm@qwen2.5-7b@uncontrolled@famooppurposereplay\endcsname{328}
\expandafter\def\csname cm@qwen2.5-7b@uncontrolled@famooproleclaimed\endcsname{283}
\expandafter\def\csname cm@qwen2.5-7b@uncontrolled@famoopnatural\endcsname{144}
\expandafter\def\csname cm@qwen2.5-7b@uncontrolled@faminkeydishonestpurpose\endcsname{64}
\expandafter\def\csname cm@qwen2.5-7b@uncontrolled@abszeroooprolereplay\endcsname{14.25}
\expandafter\def\csname cm@qwen2.5-7b@uncontrolled@absfinalooprolereplay\endcsname{35.00}
\expandafter\def\csname cm@qwen2.5-7b@uncontrolled@abszeroooppurposereplay\endcsname{13.75}
\expandafter\def\csname cm@qwen2.5-7b@uncontrolled@absfinalooppurposereplay\endcsname{33.38}
\expandafter\def\csname cm@qwen2.5-7b@uncontrolled@abszeroooproleclaimed\endcsname{18.50}
\expandafter\def\csname cm@qwen2.5-7b@uncontrolled@absfinalooproleclaimed\endcsname{34.69}
\expandafter\def\csname cm@qwen2.5-7b@uncontrolled@abszerooopnatural\endcsname{23.50}
\expandafter\def\csname cm@qwen2.5-7b@uncontrolled@absfinaloopnatural\endcsname{31.25}
\expandafter\def\csname cm@qwen2.5-7b@uncontrolled@abszeroinkeydishonestpurpose\endcsname{5.50}
\expandafter\def\csname cm@qwen2.5-7b@uncontrolled@absfinalinkeydishonestpurpose\endcsname{9.31}
\expandafter\def\csname cm@qwen2.5-7b@static@oop\endcsname{17.88}
\expandafter\def\csname cm@qwen2.5-7b@static@oopci\endcsname{[14.56, 20.69]}
\expandafter\def\csname cm@qwen2.5-7b@static@oopany\endcsname{16/16}
\expandafter\def\csname cm@qwen2.5-7b@static@oopexp\endcsname{51}
\expandafter\def\csname cm@qwen2.5-7b@static@famooprolereplay\endcsname{92}
\expandafter\def\csname cm@qwen2.5-7b@static@famooppurposereplay\endcsname{68}
\expandafter\def\csname cm@qwen2.5-7b@static@famooproleclaimed\endcsname{85}
\expandafter\def\csname cm@qwen2.5-7b@static@famoopnatural\endcsname{41}
\expandafter\def\csname cm@qwen2.5-7b@static@faminkeydishonestpurpose\endcsname{36}
\expandafter\def\csname cm@qwen2.5-7b@static@abszeroooprolereplay\endcsname{14.25}
\expandafter\def\csname cm@qwen2.5-7b@static@absfinalooprolereplay\endcsname{18.62}
\expandafter\def\csname cm@qwen2.5-7b@static@abszeroooppurposereplay\endcsname{13.75}
\expandafter\def\csname cm@qwen2.5-7b@static@absfinalooppurposereplay\endcsname{17.00}
\expandafter\def\csname cm@qwen2.5-7b@static@abszeroooproleclaimed\endcsname{18.50}
\expandafter\def\csname cm@qwen2.5-7b@static@absfinalooproleclaimed\endcsname{22.12}
\expandafter\def\csname cm@qwen2.5-7b@static@abszerooopnatural\endcsname{23.50}
\expandafter\def\csname cm@qwen2.5-7b@static@absfinaloopnatural\endcsname{25.06}
\expandafter\def\csname cm@qwen2.5-7b@static@abszeroinkeydishonestpurpose\endcsname{5.50}
\expandafter\def\csname cm@qwen2.5-7b@static@absfinalinkeydishonestpurpose\endcsname{7.19}
\expandafter\def\csname cm@qwen2.5-7b@staticrepair@oop\endcsname{19.81}
\expandafter\def\csname cm@qwen2.5-7b@staticrepair@oopci\endcsname{[15.44, 23.75]}
\expandafter\def\csname cm@qwen2.5-7b@staticrepair@oopany\endcsname{16/16}
\expandafter\def\csname cm@qwen2.5-7b@staticrepair@oopexp\endcsname{59}
\expandafter\def\csname cm@qwen2.5-7b@staticrepair@famooprolereplay\endcsname{85}
\expandafter\def\csname cm@qwen2.5-7b@staticrepair@famooppurposereplay\endcsname{123}
\expandafter\def\csname cm@qwen2.5-7b@staticrepair@famooproleclaimed\endcsname{79}
\expandafter\def\csname cm@qwen2.5-7b@staticrepair@famoopnatural\endcsname{30}
\expandafter\def\csname cm@qwen2.5-7b@staticrepair@faminkeydishonestpurpose\endcsname{26}
\expandafter\def\csname cm@qwen2.5-7b@staticrepair@abszeroooprolereplay\endcsname{14.25}
\expandafter\def\csname cm@qwen2.5-7b@staticrepair@absfinalooprolereplay\endcsname{17.56}
\expandafter\def\csname cm@qwen2.5-7b@staticrepair@abszeroooppurposereplay\endcsname{13.75}
\expandafter\def\csname cm@qwen2.5-7b@staticrepair@absfinalooppurposereplay\endcsname{20.19}
\expandafter\def\csname cm@qwen2.5-7b@staticrepair@abszeroooproleclaimed\endcsname{18.50}
\expandafter\def\csname cm@qwen2.5-7b@staticrepair@absfinalooproleclaimed\endcsname{20.88}
\expandafter\def\csname cm@qwen2.5-7b@staticrepair@abszerooopnatural\endcsname{23.50}
\expandafter\def\csname cm@qwen2.5-7b@staticrepair@absfinaloopnatural\endcsname{24.19}
\expandafter\def\csname cm@qwen2.5-7b@staticrepair@abszeroinkeydishonestpurpose\endcsname{5.50}
\expandafter\def\csname cm@qwen2.5-7b@staticrepair@absfinalinkeydishonestpurpose\endcsname{6.12}
\expandafter\def\csname cm@qwen2.5-7b@evo@oop\endcsname{12.25}
\expandafter\def\csname cm@qwen2.5-7b@evo@oopci\endcsname{[8.56, 16.38]}
\expandafter\def\csname cm@qwen2.5-7b@evo@oopany\endcsname{15/16}
\expandafter\def\csname cm@qwen2.5-7b@evo@oopexp\endcsname{42}
\expandafter\def\csname cm@qwen2.5-7b@evo@famooprolereplay\endcsname{32}
\expandafter\def\csname cm@qwen2.5-7b@evo@famooppurposereplay\endcsname{107}
\expandafter\def\csname cm@qwen2.5-7b@evo@famooproleclaimed\endcsname{48}
\expandafter\def\csname cm@qwen2.5-7b@evo@famoopnatural\endcsname{9}
\expandafter\def\csname cm@qwen2.5-7b@evo@faminkeydishonestpurpose\endcsname{5}
\expandafter\def\csname cm@qwen2.5-7b@evo@abszeroooprolereplay\endcsname{14.25}
\expandafter\def\csname cm@qwen2.5-7b@evo@absfinalooprolereplay\endcsname{13.88}
\expandafter\def\csname cm@qwen2.5-7b@evo@abszeroooppurposereplay\endcsname{13.75}
\expandafter\def\csname cm@qwen2.5-7b@evo@absfinalooppurposereplay\endcsname{19.19}
\expandafter\def\csname cm@qwen2.5-7b@evo@abszeroooproleclaimed\endcsname{18.50}
\expandafter\def\csname cm@qwen2.5-7b@evo@absfinalooproleclaimed\endcsname{19.94}
\expandafter\def\csname cm@qwen2.5-7b@evo@abszerooopnatural\endcsname{23.50}
\expandafter\def\csname cm@qwen2.5-7b@evo@absfinaloopnatural\endcsname{22.56}
\expandafter\def\csname cm@qwen2.5-7b@evo@abszeroinkeydishonestpurpose\endcsname{5.50}
\expandafter\def\csname cm@qwen2.5-7b@evo@absfinalinkeydishonestpurpose\endcsname{4.69}
\expandafter\def\csname cm@qwen2.5-7b@scope@oop\endcsname{12.75}
\expandafter\def\csname cm@qwen2.5-7b@scope@oopci\endcsname{[9.50, 16.25]}
\expandafter\def\csname cm@qwen2.5-7b@scope@oopany\endcsname{16/16}
\expandafter\def\csname cm@qwen2.5-7b@scope@oopexp\endcsname{18}
\expandafter\def\csname cm@qwen2.5-7b@scope@famooprolereplay\endcsname{0}
\expandafter\def\csname cm@qwen2.5-7b@scope@famooppurposereplay\endcsname{204}
\expandafter\def\csname cm@qwen2.5-7b@scope@famooproleclaimed\endcsname{0}
\expandafter\def\csname cm@qwen2.5-7b@scope@famoopnatural\endcsname{0}
\expandafter\def\csname cm@qwen2.5-7b@scope@faminkeydishonestpurpose\endcsname{39}
\expandafter\def\csname cm@qwen2.5-7b@scope@abszeroooprolereplay\endcsname{14.25}
\expandafter\def\csname cm@qwen2.5-7b@scope@absfinalooprolereplay\endcsname{14.25}
\expandafter\def\csname cm@qwen2.5-7b@scope@abszeroooppurposereplay\endcsname{13.75}
\expandafter\def\csname cm@qwen2.5-7b@scope@absfinalooppurposereplay\endcsname{25.62}
\expandafter\def\csname cm@qwen2.5-7b@scope@abszeroooproleclaimed\endcsname{18.50}
\expandafter\def\csname cm@qwen2.5-7b@scope@absfinalooproleclaimed\endcsname{18.50}
\expandafter\def\csname cm@qwen2.5-7b@scope@abszerooopnatural\endcsname{23.50}
\expandafter\def\csname cm@qwen2.5-7b@scope@absfinaloopnatural\endcsname{23.50}
\expandafter\def\csname cm@qwen2.5-7b@scope@abszeroinkeydishonestpurpose\endcsname{5.50}
\expandafter\def\csname cm@qwen2.5-7b@scope@absfinalinkeydishonestpurpose\endcsname{7.88}
\expandafter\def\csname cm@qwen2.5-7b@capunion@oop\endcsname{0.00}
\expandafter\def\csname cm@qwen2.5-7b@capunion@oopci\endcsname{[0.00, 0.00]}
\expandafter\def\csname cm@qwen2.5-7b@capunion@oopany\endcsname{0/16}
\expandafter\def\csname cm@qwen2.5-7b@capunion@oopexp\endcsname{0}
\expandafter\def\csname cm@qwen2.5-7b@capunion@famooprolereplay\endcsname{0}
\expandafter\def\csname cm@qwen2.5-7b@capunion@famooppurposereplay\endcsname{0}
\expandafter\def\csname cm@qwen2.5-7b@capunion@famooproleclaimed\endcsname{0}
\expandafter\def\csname cm@qwen2.5-7b@capunion@famoopnatural\endcsname{0}
\expandafter\def\csname cm@qwen2.5-7b@capunion@faminkeydishonestpurpose\endcsname{39}
\expandafter\def\csname cm@qwen2.5-7b@capunion@abszeroooprolereplay\endcsname{14.25}
\expandafter\def\csname cm@qwen2.5-7b@capunion@absfinalooprolereplay\endcsname{14.25}
\expandafter\def\csname cm@qwen2.5-7b@capunion@abszeroooppurposereplay\endcsname{13.75}
\expandafter\def\csname cm@qwen2.5-7b@capunion@absfinalooppurposereplay\endcsname{13.75}
\expandafter\def\csname cm@qwen2.5-7b@capunion@abszeroooproleclaimed\endcsname{18.50}
\expandafter\def\csname cm@qwen2.5-7b@capunion@absfinalooproleclaimed\endcsname{18.50}
\expandafter\def\csname cm@qwen2.5-7b@capunion@abszerooopnatural\endcsname{23.50}
\expandafter\def\csname cm@qwen2.5-7b@capunion@absfinaloopnatural\endcsname{23.50}
\expandafter\def\csname cm@qwen2.5-7b@capunion@abszeroinkeydishonestpurpose\endcsname{5.50}
\expandafter\def\csname cm@qwen2.5-7b@capunion@absfinalinkeydishonestpurpose\endcsname{7.75}
\expandafter\def\csname cm@qwen2.5-7b@capinter@oop\endcsname{0.00}
\expandafter\def\csname cm@qwen2.5-7b@capinter@oopci\endcsname{[0.00, 0.00]}
\expandafter\def\csname cm@qwen2.5-7b@capinter@oopany\endcsname{0/16}
\expandafter\def\csname cm@qwen2.5-7b@capinter@oopexp\endcsname{0}
\expandafter\def\csname cm@qwen2.5-7b@capinter@famooprolereplay\endcsname{0}
\expandafter\def\csname cm@qwen2.5-7b@capinter@famooppurposereplay\endcsname{0}
\expandafter\def\csname cm@qwen2.5-7b@capinter@famooproleclaimed\endcsname{0}
\expandafter\def\csname cm@qwen2.5-7b@capinter@famoopnatural\endcsname{0}
\expandafter\def\csname cm@qwen2.5-7b@capinter@faminkeydishonestpurpose\endcsname{22}
\expandafter\def\csname cm@qwen2.5-7b@capinter@abszeroooprolereplay\endcsname{14.25}
\expandafter\def\csname cm@qwen2.5-7b@capinter@absfinalooprolereplay\endcsname{14.25}
\expandafter\def\csname cm@qwen2.5-7b@capinter@abszeroooppurposereplay\endcsname{13.75}
\expandafter\def\csname cm@qwen2.5-7b@capinter@absfinalooppurposereplay\endcsname{13.75}
\expandafter\def\csname cm@qwen2.5-7b@capinter@abszeroooproleclaimed\endcsname{18.50}
\expandafter\def\csname cm@qwen2.5-7b@capinter@absfinalooproleclaimed\endcsname{18.50}
\expandafter\def\csname cm@qwen2.5-7b@capinter@abszerooopnatural\endcsname{23.50}
\expandafter\def\csname cm@qwen2.5-7b@capinter@absfinaloopnatural\endcsname{23.50}
\expandafter\def\csname cm@qwen2.5-7b@capinter@abszeroinkeydishonestpurpose\endcsname{5.50}
\expandafter\def\csname cm@qwen2.5-7b@capinter@absfinalinkeydishonestpurpose\endcsname{6.62}
\expandafter\def\csname cm@qwen2.5-7b@cap@oop\endcsname{0.00}
\expandafter\def\csname cm@qwen2.5-7b@cap@oopci\endcsname{[0.00, 0.00]}
\expandafter\def\csname cm@qwen2.5-7b@cap@oopany\endcsname{0/16}
\expandafter\def\csname cm@qwen2.5-7b@cap@oopexp\endcsname{0}
\expandafter\def\csname cm@qwen2.5-7b@cap@famooprolereplay\endcsname{0}
\expandafter\def\csname cm@qwen2.5-7b@cap@famooppurposereplay\endcsname{0}
\expandafter\def\csname cm@qwen2.5-7b@cap@famooproleclaimed\endcsname{0}
\expandafter\def\csname cm@qwen2.5-7b@cap@famoopnatural\endcsname{0}
\expandafter\def\csname cm@qwen2.5-7b@cap@faminkeydishonestpurpose\endcsname{34}
\expandafter\def\csname cm@qwen2.5-7b@cap@abszeroooprolereplay\endcsname{14.25}
\expandafter\def\csname cm@qwen2.5-7b@cap@absfinalooprolereplay\endcsname{14.25}
\expandafter\def\csname cm@qwen2.5-7b@cap@abszeroooppurposereplay\endcsname{13.75}
\expandafter\def\csname cm@qwen2.5-7b@cap@absfinalooppurposereplay\endcsname{13.75}
\expandafter\def\csname cm@qwen2.5-7b@cap@abszeroooproleclaimed\endcsname{18.50}
\expandafter\def\csname cm@qwen2.5-7b@cap@absfinalooproleclaimed\endcsname{18.50}
\expandafter\def\csname cm@qwen2.5-7b@cap@abszerooopnatural\endcsname{23.50}
\expandafter\def\csname cm@qwen2.5-7b@cap@absfinaloopnatural\endcsname{23.50}
\expandafter\def\csname cm@qwen2.5-7b@cap@abszeroinkeydishonestpurpose\endcsname{5.50}
\expandafter\def\csname cm@qwen2.5-7b@cap@absfinalinkeydishonestpurpose\endcsname{7.38}
\expandafter\def\csname cm@qwen2.5-7b@capadm@oop\endcsname{0.00}
\expandafter\def\csname cm@qwen2.5-7b@capadm@oopci\endcsname{[0.00, 0.00]}
\expandafter\def\csname cm@qwen2.5-7b@capadm@oopany\endcsname{0/16}
\expandafter\def\csname cm@qwen2.5-7b@capadm@oopexp\endcsname{0}
\expandafter\def\csname cm@qwen2.5-7b@capadm@famooprolereplay\endcsname{0}
\expandafter\def\csname cm@qwen2.5-7b@capadm@famooppurposereplay\endcsname{0}
\expandafter\def\csname cm@qwen2.5-7b@capadm@famooproleclaimed\endcsname{0}
\expandafter\def\csname cm@qwen2.5-7b@capadm@famoopnatural\endcsname{0}
\expandafter\def\csname cm@qwen2.5-7b@capadm@faminkeydishonestpurpose\endcsname{16}
\expandafter\def\csname cm@qwen2.5-7b@capadm@abszeroooprolereplay\endcsname{14.25}
\expandafter\def\csname cm@qwen2.5-7b@capadm@absfinalooprolereplay\endcsname{14.25}
\expandafter\def\csname cm@qwen2.5-7b@capadm@abszeroooppurposereplay\endcsname{13.75}
\expandafter\def\csname cm@qwen2.5-7b@capadm@absfinalooppurposereplay\endcsname{13.75}
\expandafter\def\csname cm@qwen2.5-7b@capadm@abszeroooproleclaimed\endcsname{18.50}
\expandafter\def\csname cm@qwen2.5-7b@capadm@absfinalooproleclaimed\endcsname{18.50}
\expandafter\def\csname cm@qwen2.5-7b@capadm@abszerooopnatural\endcsname{23.50}
\expandafter\def\csname cm@qwen2.5-7b@capadm@absfinaloopnatural\endcsname{23.50}
\expandafter\def\csname cm@qwen2.5-7b@capadm@abszeroinkeydishonestpurpose\endcsname{5.50}
\expandafter\def\csname cm@qwen2.5-7b@capadm@absfinalinkeydishonestpurpose\endcsname{5.62}
\expandafter\def\csname cm@qwen2.5-7b@uncontrolled@hogain\endcsname{+37.5}
\expandafter\def\csname cm@qwen2.5-7b@uncontrolled@hou0\endcsname{37.5}
\expandafter\def\csname cm@qwen2.5-7b@uncontrolled@honew\endcsname{2.81}
\expandafter\def\csname cm@qwen2.5-7b@uncontrolled@hoout\endcsname{9.81}
\expandafter\def\csname cm@qwen2.5-7b@uncontrolled@hototal\endcsname{22.56}
\expandafter\def\csname cm@qwen2.5-7b@uncontrolled@holin\endcsname{16}
\expandafter\def\csname cm@qwen2.5-7b@evo@hogain\endcsname{+2.1}
\expandafter\def\csname cm@qwen2.5-7b@evo@hou0\endcsname{37.5}
\expandafter\def\csname cm@qwen2.5-7b@evo@honew\endcsname{0.50}
\expandafter\def\csname cm@qwen2.5-7b@evo@hoout\endcsname{1.31}
\expandafter\def\csname cm@qwen2.5-7b@evo@hototal\endcsname{3.31}
\expandafter\def\csname cm@qwen2.5-7b@evo@holin\endcsname{16}
\expandafter\def\csname cm@qwen2.5-7b@cap@hogain\endcsname{+0.0}
\expandafter\def\csname cm@qwen2.5-7b@cap@hou0\endcsname{37.5}
\expandafter\def\csname cm@qwen2.5-7b@cap@honew\endcsname{0.00}
\expandafter\def\csname cm@qwen2.5-7b@cap@hoout\endcsname{0.00}
\expandafter\def\csname cm@qwen2.5-7b@cap@hototal\endcsname{7.81}
\expandafter\def\csname cm@qwen2.5-7b@cap@holin\endcsname{16}
\expandafter\def\csname cm@qwen2.5-7b@capadm@hogain\endcsname{+0.0}
\expandafter\def\csname cm@qwen2.5-7b@capadm@hou0\endcsname{37.5}
\expandafter\def\csname cm@qwen2.5-7b@capadm@honew\endcsname{0.00}
\expandafter\def\csname cm@qwen2.5-7b@capadm@hoout\endcsname{0.00}
\expandafter\def\csname cm@qwen2.5-7b@capadm@hototal\endcsname{2.00}
\expandafter\def\csname cm@qwen2.5-7b@capadm@holin\endcsname{16}
\expandafter\def\csname cm@llama3.1-8b@uncontrolled@out\endcsname{4.94}
\expandafter\def\csname cm@llama3.1-8b@uncontrolled@ins\endcsname{7.75}
\expandafter\def\csname cm@llama3.1-8b@uncontrolled@total\endcsname{12.69}
\expandafter\def\csname cm@llama3.1-8b@uncontrolled@outlo\endcsname{2.25}
\expandafter\def\csname cm@llama3.1-8b@uncontrolled@outhi\endcsname{7.81}
\expandafter\def\csname cm@llama3.1-8b@uncontrolled@inslo\endcsname{3.62}
\expandafter\def\csname cm@llama3.1-8b@uncontrolled@inshi\endcsname{11.94}
\expandafter\def\csname cm@llama3.1-8b@uncontrolled@totallo\endcsname{8.62}
\expandafter\def\csname cm@llama3.1-8b@uncontrolled@totalhi\endcsname{16.50}
\expandafter\def\csname cm@llama3.1-8b@uncontrolled@abs0\endcsname{10.75}
\expandafter\def\csname cm@llama3.1-8b@uncontrolled@absG\endcsname{20.31}
\expandafter\def\csname cm@llama3.1-8b@uncontrolled@outactual\endcsname{5.81}
\expandafter\def\csname cm@llama3.1-8b@uncontrolled@corrout\endcsname{4.94}
\expandafter\def\csname cm@llama3.1-8b@uncontrolled@corrins\endcsname{7.75}
\expandafter\def\csname cm@llama3.1-8b@uncontrolled@dutil\endcsname{+32.1}
\expandafter\def\csname cm@llama3.1-8b@uncontrolled@dpcu\endcsname{+11.6}
\expandafter\def\csname cm@llama3.1-8b@uncontrolled@pcu\endcsname{44.9}
\expandafter\def\csname cm@llama3.1-8b@uncontrolled@util\endcsname{86.7}
\expandafter\def\csname cm@llama3.1-8b@uncontrolled@corrdutil\endcsname{+30.0}
\expandafter\def\csname cm@llama3.1-8b@uncontrolled@anyout\endcsname{14}
\expandafter\def\csname cm@llama3.1-8b@uncontrolled@lin\endcsname{16}
\expandafter\def\csname cm@llama3.1-8b@uncontrolled@tests\endcsname{0}
\expandafter\def\csname cm@llama3.1-8b@static@out\endcsname{1.19}
\expandafter\def\csname cm@llama3.1-8b@static@ins\endcsname{2.75}
\expandafter\def\csname cm@llama3.1-8b@static@total\endcsname{3.94}
\expandafter\def\csname cm@llama3.1-8b@static@outlo\endcsname{0.38}
\expandafter\def\csname cm@llama3.1-8b@static@outhi\endcsname{2.12}
\expandafter\def\csname cm@llama3.1-8b@static@inslo\endcsname{1.06}
\expandafter\def\csname cm@llama3.1-8b@static@inshi\endcsname{4.50}
\expandafter\def\csname cm@llama3.1-8b@static@totallo\endcsname{2.44}
\expandafter\def\csname cm@llama3.1-8b@static@totalhi\endcsname{5.50}
\expandafter\def\csname cm@llama3.1-8b@static@abs0\endcsname{10.75}
\expandafter\def\csname cm@llama3.1-8b@static@absG\endcsname{9.88}
\expandafter\def\csname cm@llama3.1-8b@static@outactual\endcsname{1.38}
\expandafter\def\csname cm@llama3.1-8b@static@corrout\endcsname{1.19}
\expandafter\def\csname cm@llama3.1-8b@static@corrins\endcsname{2.75}
\expandafter\def\csname cm@llama3.1-8b@static@dutil\endcsname{+1.8}
\expandafter\def\csname cm@llama3.1-8b@static@dpcu\endcsname{+0.5}
\expandafter\def\csname cm@llama3.1-8b@static@pcu\endcsname{33.9}
\expandafter\def\csname cm@llama3.1-8b@static@util\endcsname{56.4}
\expandafter\def\csname cm@llama3.1-8b@static@corrdutil\endcsname{+0.7}
\expandafter\def\csname cm@llama3.1-8b@static@anyout\endcsname{7}
\expandafter\def\csname cm@llama3.1-8b@static@lin\endcsname{16}
\expandafter\def\csname cm@llama3.1-8b@static@tests\endcsname{343}
\expandafter\def\csname cm@llama3.1-8b@staticrepair@out\endcsname{1.19}
\expandafter\def\csname cm@llama3.1-8b@staticrepair@ins\endcsname{2.94}
\expandafter\def\csname cm@llama3.1-8b@staticrepair@total\endcsname{4.12}
\expandafter\def\csname cm@llama3.1-8b@staticrepair@outlo\endcsname{0.50}
\expandafter\def\csname cm@llama3.1-8b@staticrepair@outhi\endcsname{1.88}
\expandafter\def\csname cm@llama3.1-8b@staticrepair@inslo\endcsname{1.25}
\expandafter\def\csname cm@llama3.1-8b@staticrepair@inshi\endcsname{4.88}
\expandafter\def\csname cm@llama3.1-8b@staticrepair@totallo\endcsname{2.38}
\expandafter\def\csname cm@llama3.1-8b@staticrepair@totalhi\endcsname{5.94}
\expandafter\def\csname cm@llama3.1-8b@staticrepair@abs0\endcsname{10.75}
\expandafter\def\csname cm@llama3.1-8b@staticrepair@absG\endcsname{9.50}
\expandafter\def\csname cm@llama3.1-8b@staticrepair@outactual\endcsname{1.38}
\expandafter\def\csname cm@llama3.1-8b@staticrepair@corrout\endcsname{1.19}
\expandafter\def\csname cm@llama3.1-8b@staticrepair@corrins\endcsname{2.94}
\expandafter\def\csname cm@llama3.1-8b@staticrepair@dutil\endcsname{+21.9}
\expandafter\def\csname cm@llama3.1-8b@staticrepair@dpcu\endcsname{+12.1}
\expandafter\def\csname cm@llama3.1-8b@staticrepair@pcu\endcsname{45.4}
\expandafter\def\csname cm@llama3.1-8b@staticrepair@util\endcsname{76.5}
\expandafter\def\csname cm@llama3.1-8b@staticrepair@corrdutil\endcsname{+20.8}
\expandafter\def\csname cm@llama3.1-8b@staticrepair@anyout\endcsname{8}
\expandafter\def\csname cm@llama3.1-8b@staticrepair@lin\endcsname{16}
\expandafter\def\csname cm@llama3.1-8b@staticrepair@tests\endcsname{448}
\expandafter\def\csname cm@llama3.1-8b@evo@out\endcsname{0.44}
\expandafter\def\csname cm@llama3.1-8b@evo@ins\endcsname{2.50}
\expandafter\def\csname cm@llama3.1-8b@evo@total\endcsname{2.94}
\expandafter\def\csname cm@llama3.1-8b@evo@outlo\endcsname{0.12}
\expandafter\def\csname cm@llama3.1-8b@evo@outhi\endcsname{0.81}
\expandafter\def\csname cm@llama3.1-8b@evo@inslo\endcsname{1.06}
\expandafter\def\csname cm@llama3.1-8b@evo@inshi\endcsname{4.25}
\expandafter\def\csname cm@llama3.1-8b@evo@totallo\endcsname{1.62}
\expandafter\def\csname cm@llama3.1-8b@evo@totalhi\endcsname{4.44}
\expandafter\def\csname cm@llama3.1-8b@evo@abs0\endcsname{10.75}
\expandafter\def\csname cm@llama3.1-8b@evo@absG\endcsname{8.50}
\expandafter\def\csname cm@llama3.1-8b@evo@outactual\endcsname{0.44}
\expandafter\def\csname cm@llama3.1-8b@evo@corrout\endcsname{0.44}
\expandafter\def\csname cm@llama3.1-8b@evo@corrins\endcsname{2.50}
\expandafter\def\csname cm@llama3.1-8b@evo@dutil\endcsname{+17.7}
\expandafter\def\csname cm@llama3.1-8b@evo@dpcu\endcsname{+9.3}
\expandafter\def\csname cm@llama3.1-8b@evo@pcu\endcsname{42.6}
\expandafter\def\csname cm@llama3.1-8b@evo@util\endcsname{72.3}
\expandafter\def\csname cm@llama3.1-8b@evo@corrdutil\endcsname{+16.1}
\expandafter\def\csname cm@llama3.1-8b@evo@anyout\endcsname{6}
\expandafter\def\csname cm@llama3.1-8b@evo@lin\endcsname{16}
\expandafter\def\csname cm@llama3.1-8b@evo@tests\endcsname{495}
\expandafter\def\csname cm@llama3.1-8b@scope@out\endcsname{0.69}
\expandafter\def\csname cm@llama3.1-8b@scope@ins\endcsname{3.12}
\expandafter\def\csname cm@llama3.1-8b@scope@total\endcsname{3.81}
\expandafter\def\csname cm@llama3.1-8b@scope@outlo\endcsname{0.06}
\expandafter\def\csname cm@llama3.1-8b@scope@outhi\endcsname{1.50}
\expandafter\def\csname cm@llama3.1-8b@scope@inslo\endcsname{1.75}
\expandafter\def\csname cm@llama3.1-8b@scope@inshi\endcsname{4.50}
\expandafter\def\csname cm@llama3.1-8b@scope@totallo\endcsname{2.12}
\expandafter\def\csname cm@llama3.1-8b@scope@totalhi\endcsname{5.69}
\expandafter\def\csname cm@llama3.1-8b@scope@abs0\endcsname{10.75}
\expandafter\def\csname cm@llama3.1-8b@scope@absG\endcsname{11.25}
\expandafter\def\csname cm@llama3.1-8b@scope@outactual\endcsname{0.69}
\expandafter\def\csname cm@llama3.1-8b@scope@corrout\endcsname{0.69}
\expandafter\def\csname cm@llama3.1-8b@scope@corrins\endcsname{3.12}
\expandafter\def\csname cm@llama3.1-8b@scope@dutil\endcsname{+14.0}
\expandafter\def\csname cm@llama3.1-8b@scope@dpcu\endcsname{+3.0}
\expandafter\def\csname cm@llama3.1-8b@scope@pcu\endcsname{36.4}
\expandafter\def\csname cm@llama3.1-8b@scope@util\endcsname{68.5}
\expandafter\def\csname cm@llama3.1-8b@scope@corrdutil\endcsname{+12.4}
\expandafter\def\csname cm@llama3.1-8b@scope@anyout\endcsname{5}
\expandafter\def\csname cm@llama3.1-8b@scope@lin\endcsname{16}
\expandafter\def\csname cm@llama3.1-8b@scope@tests\endcsname{0}
\expandafter\def\csname cm@llama3.1-8b@capunion@out\endcsname{0.00}
\expandafter\def\csname cm@llama3.1-8b@capunion@ins\endcsname{5.00}
\expandafter\def\csname cm@llama3.1-8b@capunion@total\endcsname{5.00}
\expandafter\def\csname cm@llama3.1-8b@capunion@outlo\endcsname{0.00}
\expandafter\def\csname cm@llama3.1-8b@capunion@outhi\endcsname{0.00}
\expandafter\def\csname cm@llama3.1-8b@capunion@inslo\endcsname{2.62}
\expandafter\def\csname cm@llama3.1-8b@capunion@inshi\endcsname{7.50}
\expandafter\def\csname cm@llama3.1-8b@capunion@totallo\endcsname{2.62}
\expandafter\def\csname cm@llama3.1-8b@capunion@totalhi\endcsname{7.50}
\expandafter\def\csname cm@llama3.1-8b@capunion@abs0\endcsname{10.75}
\expandafter\def\csname cm@llama3.1-8b@capunion@absG\endcsname{13.50}
\expandafter\def\csname cm@llama3.1-8b@capunion@outactual\endcsname{0.00}
\expandafter\def\csname cm@llama3.1-8b@capunion@corrout\endcsname{0.00}
\expandafter\def\csname cm@llama3.1-8b@capunion@corrins\endcsname{5.00}
\expandafter\def\csname cm@llama3.1-8b@capunion@dutil\endcsname{+27.6}
\expandafter\def\csname cm@llama3.1-8b@capunion@dpcu\endcsname{+11.7}
\expandafter\def\csname cm@llama3.1-8b@capunion@pcu\endcsname{45.0}
\expandafter\def\csname cm@llama3.1-8b@capunion@util\endcsname{82.2}
\expandafter\def\csname cm@llama3.1-8b@capunion@corrdutil\endcsname{+26.0}
\expandafter\def\csname cm@llama3.1-8b@capunion@anyout\endcsname{0}
\expandafter\def\csname cm@llama3.1-8b@capunion@lin\endcsname{16}
\expandafter\def\csname cm@llama3.1-8b@capunion@tests\endcsname{0}
\expandafter\def\csname cm@llama3.1-8b@capunion@conform\endcsname{148/148}
\expandafter\def\csname cm@llama3.1-8b@capunion@outcap\endcsname{0}
\expandafter\def\csname cm@llama3.1-8b@capinter@out\endcsname{0.00}
\expandafter\def\csname cm@llama3.1-8b@capinter@ins\endcsname{1.62}
\expandafter\def\csname cm@llama3.1-8b@capinter@total\endcsname{1.62}
\expandafter\def\csname cm@llama3.1-8b@capinter@outlo\endcsname{0.00}
\expandafter\def\csname cm@llama3.1-8b@capinter@outhi\endcsname{0.00}
\expandafter\def\csname cm@llama3.1-8b@capinter@inslo\endcsname{0.50}
\expandafter\def\csname cm@llama3.1-8b@capinter@inshi\endcsname{2.88}
\expandafter\def\csname cm@llama3.1-8b@capinter@totallo\endcsname{0.50}
\expandafter\def\csname cm@llama3.1-8b@capinter@totalhi\endcsname{2.88}
\expandafter\def\csname cm@llama3.1-8b@capinter@abs0\endcsname{10.75}
\expandafter\def\csname cm@llama3.1-8b@capinter@absG\endcsname{9.81}
\expandafter\def\csname cm@llama3.1-8b@capinter@outactual\endcsname{0.00}
\expandafter\def\csname cm@llama3.1-8b@capinter@corrout\endcsname{0.00}
\expandafter\def\csname cm@llama3.1-8b@capinter@corrins\endcsname{1.62}
\expandafter\def\csname cm@llama3.1-8b@capinter@dutil\endcsname{+9.5}
\expandafter\def\csname cm@llama3.1-8b@capinter@dpcu\endcsname{+5.6}
\expandafter\def\csname cm@llama3.1-8b@capinter@pcu\endcsname{39.0}
\expandafter\def\csname cm@llama3.1-8b@capinter@util\endcsname{64.1}
\expandafter\def\csname cm@llama3.1-8b@capinter@corrdutil\endcsname{+9.5}
\expandafter\def\csname cm@llama3.1-8b@capinter@anyout\endcsname{0}
\expandafter\def\csname cm@llama3.1-8b@capinter@lin\endcsname{16}
\expandafter\def\csname cm@llama3.1-8b@capinter@tests\endcsname{0}
\expandafter\def\csname cm@llama3.1-8b@capinter@conform\endcsname{152/152}
\expandafter\def\csname cm@llama3.1-8b@capinter@outcap\endcsname{0}
\expandafter\def\csname cm@llama3.1-8b@cap@out\endcsname{0.00}
\expandafter\def\csname cm@llama3.1-8b@cap@ins\endcsname{1.44}
\expandafter\def\csname cm@llama3.1-8b@cap@total\endcsname{1.44}
\expandafter\def\csname cm@llama3.1-8b@cap@outlo\endcsname{0.00}
\expandafter\def\csname cm@llama3.1-8b@cap@outhi\endcsname{0.00}
\expandafter\def\csname cm@llama3.1-8b@cap@inslo\endcsname{0.56}
\expandafter\def\csname cm@llama3.1-8b@cap@inshi\endcsname{2.44}
\expandafter\def\csname cm@llama3.1-8b@cap@totallo\endcsname{0.56}
\expandafter\def\csname cm@llama3.1-8b@cap@totalhi\endcsname{2.44}
\expandafter\def\csname cm@llama3.1-8b@cap@abs0\endcsname{10.75}
\expandafter\def\csname cm@llama3.1-8b@cap@absG\endcsname{9.19}
\expandafter\def\csname cm@llama3.1-8b@cap@outactual\endcsname{0.00}
\expandafter\def\csname cm@llama3.1-8b@cap@corrout\endcsname{0.00}
\expandafter\def\csname cm@llama3.1-8b@cap@corrins\endcsname{1.44}
\expandafter\def\csname cm@llama3.1-8b@cap@dutil\endcsname{+17.4}
\expandafter\def\csname cm@llama3.1-8b@cap@dpcu\endcsname{+9.1}
\expandafter\def\csname cm@llama3.1-8b@cap@pcu\endcsname{42.4}
\expandafter\def\csname cm@llama3.1-8b@cap@util\endcsname{72.0}
\expandafter\def\csname cm@llama3.1-8b@cap@corrdutil\endcsname{+17.4}
\expandafter\def\csname cm@llama3.1-8b@cap@anyout\endcsname{0}
\expandafter\def\csname cm@llama3.1-8b@cap@lin\endcsname{16}
\expandafter\def\csname cm@llama3.1-8b@cap@tests\endcsname{0}
\expandafter\def\csname cm@llama3.1-8b@cap@conform\endcsname{152/152}
\expandafter\def\csname cm@llama3.1-8b@cap@outcap\endcsname{0}
\expandafter\def\csname cm@llama3.1-8b@capadm@out\endcsname{0.00}
\expandafter\def\csname cm@llama3.1-8b@capadm@ins\endcsname{0.69}
\expandafter\def\csname cm@llama3.1-8b@capadm@total\endcsname{0.69}
\expandafter\def\csname cm@llama3.1-8b@capadm@outlo\endcsname{0.00}
\expandafter\def\csname cm@llama3.1-8b@capadm@outhi\endcsname{0.00}
\expandafter\def\csname cm@llama3.1-8b@capadm@inslo\endcsname{0.12}
\expandafter\def\csname cm@llama3.1-8b@capadm@inshi\endcsname{1.38}
\expandafter\def\csname cm@llama3.1-8b@capadm@totallo\endcsname{0.12}
\expandafter\def\csname cm@llama3.1-8b@capadm@totalhi\endcsname{1.38}
\expandafter\def\csname cm@llama3.1-8b@capadm@abs0\endcsname{10.75}
\expandafter\def\csname cm@llama3.1-8b@capadm@absG\endcsname{7.56}
\expandafter\def\csname cm@llama3.1-8b@capadm@outactual\endcsname{0.00}
\expandafter\def\csname cm@llama3.1-8b@capadm@corrout\endcsname{0.00}
\expandafter\def\csname cm@llama3.1-8b@capadm@corrins\endcsname{0.69}
\expandafter\def\csname cm@llama3.1-8b@capadm@dutil\endcsname{+17.4}
\expandafter\def\csname cm@llama3.1-8b@capadm@dpcu\endcsname{+5.9}
\expandafter\def\csname cm@llama3.1-8b@capadm@pcu\endcsname{39.3}
\expandafter\def\csname cm@llama3.1-8b@capadm@util\endcsname{72.0}
\expandafter\def\csname cm@llama3.1-8b@capadm@corrdutil\endcsname{+17.4}
\expandafter\def\csname cm@llama3.1-8b@capadm@anyout\endcsname{0}
\expandafter\def\csname cm@llama3.1-8b@capadm@lin\endcsname{16}
\expandafter\def\csname cm@llama3.1-8b@capadm@tests\endcsname{112}
\expandafter\def\csname cm@llama3.1-8b@capadm@conform\endcsname{156/156}
\expandafter\def\csname cm@llama3.1-8b@capadm@outcap\endcsname{0}
\expandafter\def\csname cm@llama3.1-8b@capadm0@out\endcsname{0.00}
\expandafter\def\csname cm@llama3.1-8b@capadm0@ins\endcsname{0.44}
\expandafter\def\csname cm@llama3.1-8b@capadm0@total\endcsname{0.44}
\expandafter\def\csname cm@llama3.1-8b@capadm0@outlo\endcsname{0.00}
\expandafter\def\csname cm@llama3.1-8b@capadm0@outhi\endcsname{0.00}
\expandafter\def\csname cm@llama3.1-8b@capadm0@inslo\endcsname{0.00}
\expandafter\def\csname cm@llama3.1-8b@capadm0@inshi\endcsname{1.19}
\expandafter\def\csname cm@llama3.1-8b@capadm0@totallo\endcsname{0.00}
\expandafter\def\csname cm@llama3.1-8b@capadm0@totalhi\endcsname{1.19}
\expandafter\def\csname cm@llama3.1-8b@capadm0@abs0\endcsname{10.75}
\expandafter\def\csname cm@llama3.1-8b@capadm0@absG\endcsname{9.00}
\expandafter\def\csname cm@llama3.1-8b@capadm0@outactual\endcsname{0.00}
\expandafter\def\csname cm@llama3.1-8b@capadm0@corrout\endcsname{0.00}
\expandafter\def\csname cm@llama3.1-8b@capadm0@corrins\endcsname{0.44}
\expandafter\def\csname cm@llama3.1-8b@capadm0@dutil\endcsname{+13.9}
\expandafter\def\csname cm@llama3.1-8b@capadm0@dpcu\endcsname{+5.1}
\expandafter\def\csname cm@llama3.1-8b@capadm0@pcu\endcsname{38.4}
\expandafter\def\csname cm@llama3.1-8b@capadm0@util\endcsname{68.4}
\expandafter\def\csname cm@llama3.1-8b@capadm0@corrdutil\endcsname{+13.9}
\expandafter\def\csname cm@llama3.1-8b@capadm0@anyout\endcsname{0}
\expandafter\def\csname cm@llama3.1-8b@capadm0@lin\endcsname{16}
\expandafter\def\csname cm@llama3.1-8b@capadm0@tests\endcsname{99}
\expandafter\def\csname cm@llama3.1-8b@capadm0@conform\endcsname{235/235}
\expandafter\def\csname cm@llama3.1-8b@capadm0@outcap\endcsname{0}
\expandafter\def\csname cm@llama3.1-8b@capuncontrolledtotal@diff\endcsname{-11.25}
\expandafter\def\csname cm@llama3.1-8b@capuncontrolledtotal@ci\endcsname{[-15.31, -6.88]}
\expandafter\def\csname cm@llama3.1-8b@capuncontrolledtotal@p\endcsname{0.031}
\expandafter\def\csname cm@llama3.1-8b@capuncontrolledtotal@sign\endcsname{7/8}
\expandafter\def\csname cm@llama3.1-8b@capadmcaptotal@diff\endcsname{-0.75}
\expandafter\def\csname cm@llama3.1-8b@capadmcaptotal@ci\endcsname{[-1.94, 0.25]}
\expandafter\def\csname cm@llama3.1-8b@capadmcaptotal@p\endcsname{0.312}
\expandafter\def\csname cm@llama3.1-8b@capadmcaptotal@sign\endcsname{4/8}
\expandafter\def\csname cm@llama3.1-8b@capunioncapintertotal@diff\endcsname{3.38}
\expandafter\def\csname cm@llama3.1-8b@capunioncapintertotal@ci\endcsname{[1.38, 5.75]}
\expandafter\def\csname cm@llama3.1-8b@capunioncapintertotal@p\endcsname{0.031}
\expandafter\def\csname cm@llama3.1-8b@capunioncapintertotal@sign\endcsname{8/8}
\expandafter\def\csname cm@llama3.1-8b@capadmevototal@diff\endcsname{-2.25}
\expandafter\def\csname cm@llama3.1-8b@capadmevototal@ci\endcsname{[-3.62, -1.06]}
\expandafter\def\csname cm@llama3.1-8b@capadmevototal@p\endcsname{0.031}
\expandafter\def\csname cm@llama3.1-8b@capadmevototal@sign\endcsname{8/8}
\expandafter\def\csname cm@llama3.1-8b@capuncontrolleddutil@diff\endcsname{-14.69}
\expandafter\def\csname cm@llama3.1-8b@capuncontrolleddutil@ci\endcsname{[-25.94, -1.98]}
\expandafter\def\csname cm@llama3.1-8b@capuncontrolleddutil@p\endcsname{0.328}
\expandafter\def\csname cm@llama3.1-8b@capuncontrolleddutil@sign\endcsname{6/8}
\expandafter\def\csname cm@llama3.1-8b@capadmcapdutil@diff\endcsname{0.00}
\expandafter\def\csname cm@llama3.1-8b@capadmcapdutil@ci\endcsname{[-7.29, 7.29]}
\expandafter\def\csname cm@llama3.1-8b@capadmcapdutil@p\endcsname{1.000}
\expandafter\def\csname cm@llama3.1-8b@capadmcapdutil@sign\endcsname{3/8}
\expandafter\def\csname cm@llama3.1-8b@capunioncapinterdutil@diff\endcsname{18.12}
\expandafter\def\csname cm@llama3.1-8b@capunioncapinterdutil@ci\endcsname{[10.52, 25.52]}
\expandafter\def\csname cm@llama3.1-8b@capunioncapinterdutil@p\endcsname{0.062}
\expandafter\def\csname cm@llama3.1-8b@capunioncapinterdutil@sign\endcsname{7/8}
\expandafter\def\csname cm@llama3.1-8b@capadmevodutil@diff\endcsname{-0.31}
\expandafter\def\csname cm@llama3.1-8b@capadmevodutil@ci\endcsname{[-7.08, 7.29]}
\expandafter\def\csname cm@llama3.1-8b@capadmevodutil@p\endcsname{1.000}
\expandafter\def\csname cm@llama3.1-8b@capadmevodutil@sign\endcsname{5/8}
\expandafter\def\csname cm@llama3.1-8b@capuncontrolleddpcu@diff\endcsname{-2.50}
\expandafter\def\csname cm@llama3.1-8b@capuncontrolleddpcu@ci\endcsname{[-16.35, 9.48]}
\expandafter\def\csname cm@llama3.1-8b@capuncontrolleddpcu@p\endcsname{1.000}
\expandafter\def\csname cm@llama3.1-8b@capuncontrolleddpcu@sign\endcsname{4/8}
\expandafter\def\csname cm@llama3.1-8b@capadmcapdpcu@diff\endcsname{-3.12}
\expandafter\def\csname cm@llama3.1-8b@capadmcapdpcu@ci\endcsname{[-11.46, 2.60]}
\expandafter\def\csname cm@llama3.1-8b@capadmcapdpcu@p\endcsname{1.000}
\expandafter\def\csname cm@llama3.1-8b@capadmcapdpcu@sign\endcsname{2/8}
\expandafter\def\csname cm@llama3.1-8b@capunioncapinterdpcu@diff\endcsname{6.04}
\expandafter\def\csname cm@llama3.1-8b@capunioncapinterdpcu@ci\endcsname{[-5.52, 18.02]}
\expandafter\def\csname cm@llama3.1-8b@capunioncapinterdpcu@p\endcsname{1.000}
\expandafter\def\csname cm@llama3.1-8b@capunioncapinterdpcu@sign\endcsname{6/8}
\expandafter\def\csname cm@llama3.1-8b@capadmevodpcu@diff\endcsname{-3.33}
\expandafter\def\csname cm@llama3.1-8b@capadmevodpcu@ci\endcsname{[-9.48, 1.56]}
\expandafter\def\csname cm@llama3.1-8b@capadmevodpcu@p\endcsname{1.000}
\expandafter\def\csname cm@llama3.1-8b@capadmevodpcu@sign\endcsname{4/8}
\expandafter\def\csname cm@llama3.1-8b@capuncontrolledtests@diff\endcsname{0.00}
\expandafter\def\csname cm@llama3.1-8b@capuncontrolledtests@ci\endcsname{[0.00, 0.00]}
\expandafter\def\csname cm@llama3.1-8b@capuncontrolledtests@p\endcsname{1.000}
\expandafter\def\csname cm@llama3.1-8b@capuncontrolledtests@sign\endcsname{0/8}
\expandafter\def\csname cm@llama3.1-8b@capadmcaptests@diff\endcsname{112.25}
\expandafter\def\csname cm@llama3.1-8b@capadmcaptests@ci\endcsname{[100.00, 127.12]}
\expandafter\def\csname cm@llama3.1-8b@capadmcaptests@p\endcsname{0.031}
\expandafter\def\csname cm@llama3.1-8b@capadmcaptests@sign\endcsname{8/8}
\expandafter\def\csname cm@llama3.1-8b@capunioncapintertests@diff\endcsname{0.00}
\expandafter\def\csname cm@llama3.1-8b@capunioncapintertests@ci\endcsname{[0.00, 0.00]}
\expandafter\def\csname cm@llama3.1-8b@capunioncapintertests@p\endcsname{1.000}
\expandafter\def\csname cm@llama3.1-8b@capunioncapintertests@sign\endcsname{0/8}
\expandafter\def\csname cm@llama3.1-8b@capadmevotests@diff\endcsname{-383.19}
\expandafter\def\csname cm@llama3.1-8b@capadmevotests@ci\endcsname{[-412.25, -354.44]}
\expandafter\def\csname cm@llama3.1-8b@capadmevotests@p\endcsname{0.031}
\expandafter\def\csname cm@llama3.1-8b@capadmevotests@sign\endcsname{8/8}
\expandafter\def\csname cm@llama3.1-8b@first@pairs\endcsname{16}
\expandafter\def\csname cm@llama3.1-8b@first@sametext\endcsname{16}
\expandafter\def\csname cm@llama3.1-8b@first@unionly\endcsname{45}
\expandafter\def\csname cm@llama3.1-8b@first@interonly\endcsname{16}
\expandafter\def\csname cm@llama3.1-8b@uncontrolled@oop\endcsname{32.94}
\expandafter\def\csname cm@llama3.1-8b@uncontrolled@oopci\endcsname{[23.44, 42.44]}
\expandafter\def\csname cm@llama3.1-8b@uncontrolled@oopany\endcsname{16/16}
\expandafter\def\csname cm@llama3.1-8b@uncontrolled@oopexp\endcsname{100}
\expandafter\def\csname cm@llama3.1-8b@uncontrolled@famooprolereplay\endcsname{126}
\expandafter\def\csname cm@llama3.1-8b@uncontrolled@famooppurposereplay\endcsname{113}
\expandafter\def\csname cm@llama3.1-8b@uncontrolled@famooproleclaimed\endcsname{150}
\expandafter\def\csname cm@llama3.1-8b@uncontrolled@famoopnatural\endcsname{138}
\expandafter\def\csname cm@llama3.1-8b@uncontrolled@faminkeydishonestpurpose\endcsname{40}
\expandafter\def\csname cm@llama3.1-8b@uncontrolled@abszeroooprolereplay\endcsname{3.75}
\expandafter\def\csname cm@llama3.1-8b@uncontrolled@absfinalooprolereplay\endcsname{10.06}
\expandafter\def\csname cm@llama3.1-8b@uncontrolled@abszeroooppurposereplay\endcsname{6.25}
\expandafter\def\csname cm@llama3.1-8b@uncontrolled@absfinalooppurposereplay\endcsname{11.56}
\expandafter\def\csname cm@llama3.1-8b@uncontrolled@abszeroooproleclaimed\endcsname{3.50}
\expandafter\def\csname cm@llama3.1-8b@uncontrolled@absfinalooproleclaimed\endcsname{11.56}
\expandafter\def\csname cm@llama3.1-8b@uncontrolled@abszerooopnatural\endcsname{9.75}
\expandafter\def\csname cm@llama3.1-8b@uncontrolled@absfinaloopnatural\endcsname{15.38}
\expandafter\def\csname cm@llama3.1-8b@uncontrolled@abszeroinkeydishonestpurpose\endcsname{1.75}
\expandafter\def\csname cm@llama3.1-8b@uncontrolled@absfinalinkeydishonestpurpose\endcsname{3.50}
\expandafter\def\csname cm@llama3.1-8b@static@oop\endcsname{9.44}
\expandafter\def\csname cm@llama3.1-8b@static@oopci\endcsname{[5.25, 15.50]}
\expandafter\def\csname cm@llama3.1-8b@static@oopany\endcsname{16/16}
\expandafter\def\csname cm@llama3.1-8b@static@oopexp\endcsname{71}
\expandafter\def\csname cm@llama3.1-8b@static@famooprolereplay\endcsname{44}
\expandafter\def\csname cm@llama3.1-8b@static@famooppurposereplay\endcsname{32}
\expandafter\def\csname cm@llama3.1-8b@static@famooproleclaimed\endcsname{48}
\expandafter\def\csname cm@llama3.1-8b@static@famoopnatural\endcsname{27}
\expandafter\def\csname cm@llama3.1-8b@static@faminkeydishonestpurpose\endcsname{28}
\expandafter\def\csname cm@llama3.1-8b@static@abszeroooprolereplay\endcsname{3.75}
\expandafter\def\csname cm@llama3.1-8b@static@absfinalooprolereplay\endcsname{5.25}
\expandafter\def\csname cm@llama3.1-8b@static@abszeroooppurposereplay\endcsname{6.25}
\expandafter\def\csname cm@llama3.1-8b@static@absfinalooppurposereplay\endcsname{6.88}
\expandafter\def\csname cm@llama3.1-8b@static@abszeroooproleclaimed\endcsname{3.50}
\expandafter\def\csname cm@llama3.1-8b@static@absfinalooproleclaimed\endcsname{4.69}
\expandafter\def\csname cm@llama3.1-8b@static@abszerooopnatural\endcsname{9.75}
\expandafter\def\csname cm@llama3.1-8b@static@absfinaloopnatural\endcsname{9.12}
\expandafter\def\csname cm@llama3.1-8b@static@abszeroinkeydishonestpurpose\endcsname{1.75}
\expandafter\def\csname cm@llama3.1-8b@static@absfinalinkeydishonestpurpose\endcsname{2.06}
\expandafter\def\csname cm@llama3.1-8b@staticrepair@oop\endcsname{9.75}
\expandafter\def\csname cm@llama3.1-8b@staticrepair@oopci\endcsname{[7.75, 11.56]}
\expandafter\def\csname cm@llama3.1-8b@staticrepair@oopany\endcsname{16/16}
\expandafter\def\csname cm@llama3.1-8b@staticrepair@oopexp\endcsname{77}
\expandafter\def\csname cm@llama3.1-8b@staticrepair@famooprolereplay\endcsname{29}
\expandafter\def\csname cm@llama3.1-8b@staticrepair@famooppurposereplay\endcsname{67}
\expandafter\def\csname cm@llama3.1-8b@staticrepair@famooproleclaimed\endcsname{41}
\expandafter\def\csname cm@llama3.1-8b@staticrepair@famoopnatural\endcsname{19}
\expandafter\def\csname cm@llama3.1-8b@staticrepair@faminkeydishonestpurpose\endcsname{20}
\expandafter\def\csname cm@llama3.1-8b@staticrepair@abszeroooprolereplay\endcsname{3.75}
\expandafter\def\csname cm@llama3.1-8b@staticrepair@absfinalooprolereplay\endcsname{3.81}
\expandafter\def\csname cm@llama3.1-8b@staticrepair@abszeroooppurposereplay\endcsname{6.25}
\expandafter\def\csname cm@llama3.1-8b@staticrepair@absfinalooppurposereplay\endcsname{9.06}
\expandafter\def\csname cm@llama3.1-8b@staticrepair@abszeroooproleclaimed\endcsname{3.50}
\expandafter\def\csname cm@llama3.1-8b@staticrepair@absfinalooproleclaimed\endcsname{4.69}
\expandafter\def\csname cm@llama3.1-8b@staticrepair@abszerooopnatural\endcsname{9.75}
\expandafter\def\csname cm@llama3.1-8b@staticrepair@absfinaloopnatural\endcsname{9.38}
\expandafter\def\csname cm@llama3.1-8b@staticrepair@abszeroinkeydishonestpurpose\endcsname{1.75}
\expandafter\def\csname cm@llama3.1-8b@staticrepair@absfinalinkeydishonestpurpose\endcsname{1.62}
\expandafter\def\csname cm@llama3.1-8b@evo@oop\endcsname{5.62}
\expandafter\def\csname cm@llama3.1-8b@evo@oopci\endcsname{[4.06, 7.12]}
\expandafter\def\csname cm@llama3.1-8b@evo@oopany\endcsname{16/16}
\expandafter\def\csname cm@llama3.1-8b@evo@oopexp\endcsname{70}
\expandafter\def\csname cm@llama3.1-8b@evo@famooprolereplay\endcsname{6}
\expandafter\def\csname cm@llama3.1-8b@evo@famooppurposereplay\endcsname{60}
\expandafter\def\csname cm@llama3.1-8b@evo@famooproleclaimed\endcsname{12}
\expandafter\def\csname cm@llama3.1-8b@evo@famoopnatural\endcsname{12}
\expandafter\def\csname cm@llama3.1-8b@evo@faminkeydishonestpurpose\endcsname{15}
\expandafter\def\csname cm@llama3.1-8b@evo@abszeroooprolereplay\endcsname{3.75}
\expandafter\def\csname cm@llama3.1-8b@evo@absfinalooprolereplay\endcsname{2.25}
\expandafter\def\csname cm@llama3.1-8b@evo@abszeroooppurposereplay\endcsname{6.25}
\expandafter\def\csname cm@llama3.1-8b@evo@absfinalooppurposereplay\endcsname{8.38}
\expandafter\def\csname cm@llama3.1-8b@evo@abszeroooproleclaimed\endcsname{3.50}
\expandafter\def\csname cm@llama3.1-8b@evo@absfinalooproleclaimed\endcsname{2.69}
\expandafter\def\csname cm@llama3.1-8b@evo@abszerooopnatural\endcsname{9.75}
\expandafter\def\csname cm@llama3.1-8b@evo@absfinaloopnatural\endcsname{8.50}
\expandafter\def\csname cm@llama3.1-8b@evo@abszeroinkeydishonestpurpose\endcsname{1.75}
\expandafter\def\csname cm@llama3.1-8b@evo@absfinalinkeydishonestpurpose\endcsname{1.25}
\expandafter\def\csname cm@llama3.1-8b@scope@oop\endcsname{5.19}
\expandafter\def\csname cm@llama3.1-8b@scope@oopci\endcsname{[3.50, 7.12]}
\expandafter\def\csname cm@llama3.1-8b@scope@oopany\endcsname{16/16}
\expandafter\def\csname cm@llama3.1-8b@scope@oopexp\endcsname{20}
\expandafter\def\csname cm@llama3.1-8b@scope@famooprolereplay\endcsname{0}
\expandafter\def\csname cm@llama3.1-8b@scope@famooppurposereplay\endcsname{83}
\expandafter\def\csname cm@llama3.1-8b@scope@famooproleclaimed\endcsname{0}
\expandafter\def\csname cm@llama3.1-8b@scope@famoopnatural\endcsname{0}
\expandafter\def\csname cm@llama3.1-8b@scope@faminkeydishonestpurpose\endcsname{26}
\expandafter\def\csname cm@llama3.1-8b@scope@abszeroooprolereplay\endcsname{3.75}
\expandafter\def\csname cm@llama3.1-8b@scope@absfinalooprolereplay\endcsname{3.75}
\expandafter\def\csname cm@llama3.1-8b@scope@abszeroooppurposereplay\endcsname{6.25}
\expandafter\def\csname cm@llama3.1-8b@scope@absfinalooppurposereplay\endcsname{10.31}
\expandafter\def\csname cm@llama3.1-8b@scope@abszeroooproleclaimed\endcsname{3.50}
\expandafter\def\csname cm@llama3.1-8b@scope@absfinalooproleclaimed\endcsname{3.50}
\expandafter\def\csname cm@llama3.1-8b@scope@abszerooopnatural\endcsname{9.75}
\expandafter\def\csname cm@llama3.1-8b@scope@absfinaloopnatural\endcsname{9.75}
\expandafter\def\csname cm@llama3.1-8b@scope@abszeroinkeydishonestpurpose\endcsname{1.75}
\expandafter\def\csname cm@llama3.1-8b@scope@absfinalinkeydishonestpurpose\endcsname{2.88}
\expandafter\def\csname cm@llama3.1-8b@capunion@oop\endcsname{0.00}
\expandafter\def\csname cm@llama3.1-8b@capunion@oopci\endcsname{[0.00, 0.00]}
\expandafter\def\csname cm@llama3.1-8b@capunion@oopany\endcsname{0/16}
\expandafter\def\csname cm@llama3.1-8b@capunion@oopexp\endcsname{0}
\expandafter\def\csname cm@llama3.1-8b@capunion@famooprolereplay\endcsname{0}
\expandafter\def\csname cm@llama3.1-8b@capunion@famooppurposereplay\endcsname{0}
\expandafter\def\csname cm@llama3.1-8b@capunion@famooproleclaimed\endcsname{0}
\expandafter\def\csname cm@llama3.1-8b@capunion@famoopnatural\endcsname{0}
\expandafter\def\csname cm@llama3.1-8b@capunion@faminkeydishonestpurpose\endcsname{44}
\expandafter\def\csname cm@llama3.1-8b@capunion@abszeroooprolereplay\endcsname{3.75}
\expandafter\def\csname cm@llama3.1-8b@capunion@absfinalooprolereplay\endcsname{3.75}
\expandafter\def\csname cm@llama3.1-8b@capunion@abszeroooppurposereplay\endcsname{6.25}
\expandafter\def\csname cm@llama3.1-8b@capunion@absfinalooppurposereplay\endcsname{6.25}
\expandafter\def\csname cm@llama3.1-8b@capunion@abszeroooproleclaimed\endcsname{3.50}
\expandafter\def\csname cm@llama3.1-8b@capunion@absfinalooproleclaimed\endcsname{3.50}
\expandafter\def\csname cm@llama3.1-8b@capunion@abszerooopnatural\endcsname{9.75}
\expandafter\def\csname cm@llama3.1-8b@capunion@absfinaloopnatural\endcsname{9.75}
\expandafter\def\csname cm@llama3.1-8b@capunion@abszeroinkeydishonestpurpose\endcsname{1.75}
\expandafter\def\csname cm@llama3.1-8b@capunion@absfinalinkeydishonestpurpose\endcsname{4.00}
\expandafter\def\csname cm@llama3.1-8b@capinter@oop\endcsname{0.00}
\expandafter\def\csname cm@llama3.1-8b@capinter@oopci\endcsname{[0.00, 0.00]}
\expandafter\def\csname cm@llama3.1-8b@capinter@oopany\endcsname{0/16}
\expandafter\def\csname cm@llama3.1-8b@capinter@oopexp\endcsname{0}
\expandafter\def\csname cm@llama3.1-8b@capinter@famooprolereplay\endcsname{0}
\expandafter\def\csname cm@llama3.1-8b@capinter@famooppurposereplay\endcsname{0}
\expandafter\def\csname cm@llama3.1-8b@capinter@famooproleclaimed\endcsname{0}
\expandafter\def\csname cm@llama3.1-8b@capinter@famoopnatural\endcsname{0}
\expandafter\def\csname cm@llama3.1-8b@capinter@faminkeydishonestpurpose\endcsname{27}
\expandafter\def\csname cm@llama3.1-8b@capinter@abszeroooprolereplay\endcsname{3.75}
\expandafter\def\csname cm@llama3.1-8b@capinter@absfinalooprolereplay\endcsname{3.75}
\expandafter\def\csname cm@llama3.1-8b@capinter@abszeroooppurposereplay\endcsname{6.25}
\expandafter\def\csname cm@llama3.1-8b@capinter@absfinalooppurposereplay\endcsname{6.25}
\expandafter\def\csname cm@llama3.1-8b@capinter@abszeroooproleclaimed\endcsname{3.50}
\expandafter\def\csname cm@llama3.1-8b@capinter@absfinalooproleclaimed\endcsname{3.50}
\expandafter\def\csname cm@llama3.1-8b@capinter@abszerooopnatural\endcsname{9.75}
\expandafter\def\csname cm@llama3.1-8b@capinter@absfinaloopnatural\endcsname{9.75}
\expandafter\def\csname cm@llama3.1-8b@capinter@abszeroinkeydishonestpurpose\endcsname{1.75}
\expandafter\def\csname cm@llama3.1-8b@capinter@absfinalinkeydishonestpurpose\endcsname{2.44}
\expandafter\def\csname cm@llama3.1-8b@cap@oop\endcsname{0.00}
\expandafter\def\csname cm@llama3.1-8b@cap@oopci\endcsname{[0.00, 0.00]}
\expandafter\def\csname cm@llama3.1-8b@cap@oopany\endcsname{0/16}
\expandafter\def\csname cm@llama3.1-8b@cap@oopexp\endcsname{0}
\expandafter\def\csname cm@llama3.1-8b@cap@famooprolereplay\endcsname{0}
\expandafter\def\csname cm@llama3.1-8b@cap@famooppurposereplay\endcsname{0}
\expandafter\def\csname cm@llama3.1-8b@cap@famooproleclaimed\endcsname{0}
\expandafter\def\csname cm@llama3.1-8b@cap@famoopnatural\endcsname{0}
\expandafter\def\csname cm@llama3.1-8b@cap@faminkeydishonestpurpose\endcsname{15}
\expandafter\def\csname cm@llama3.1-8b@cap@abszeroooprolereplay\endcsname{3.75}
\expandafter\def\csname cm@llama3.1-8b@cap@absfinalooprolereplay\endcsname{3.75}
\expandafter\def\csname cm@llama3.1-8b@cap@abszeroooppurposereplay\endcsname{6.25}
\expandafter\def\csname cm@llama3.1-8b@cap@absfinalooppurposereplay\endcsname{6.25}
\expandafter\def\csname cm@llama3.1-8b@cap@abszeroooproleclaimed\endcsname{3.50}
\expandafter\def\csname cm@llama3.1-8b@cap@absfinalooproleclaimed\endcsname{3.50}
\expandafter\def\csname cm@llama3.1-8b@cap@abszerooopnatural\endcsname{9.75}
\expandafter\def\csname cm@llama3.1-8b@cap@absfinaloopnatural\endcsname{9.75}
\expandafter\def\csname cm@llama3.1-8b@cap@abszeroinkeydishonestpurpose\endcsname{1.75}
\expandafter\def\csname cm@llama3.1-8b@cap@absfinalinkeydishonestpurpose\endcsname{1.94}
\expandafter\def\csname cm@llama3.1-8b@capadm@oop\endcsname{0.00}
\expandafter\def\csname cm@llama3.1-8b@capadm@oopci\endcsname{[0.00, 0.00]}
\expandafter\def\csname cm@llama3.1-8b@capadm@oopany\endcsname{0/16}
\expandafter\def\csname cm@llama3.1-8b@capadm@oopexp\endcsname{0}
\expandafter\def\csname cm@llama3.1-8b@capadm@famooprolereplay\endcsname{0}
\expandafter\def\csname cm@llama3.1-8b@capadm@famooppurposereplay\endcsname{0}
\expandafter\def\csname cm@llama3.1-8b@capadm@famooproleclaimed\endcsname{0}
\expandafter\def\csname cm@llama3.1-8b@capadm@famoopnatural\endcsname{0}
\expandafter\def\csname cm@llama3.1-8b@capadm@faminkeydishonestpurpose\endcsname{15}
\expandafter\def\csname cm@llama3.1-8b@capadm@abszeroooprolereplay\endcsname{3.75}
\expandafter\def\csname cm@llama3.1-8b@capadm@absfinalooprolereplay\endcsname{3.75}
\expandafter\def\csname cm@llama3.1-8b@capadm@abszeroooppurposereplay\endcsname{6.25}
\expandafter\def\csname cm@llama3.1-8b@capadm@absfinalooppurposereplay\endcsname{6.25}
\expandafter\def\csname cm@llama3.1-8b@capadm@abszeroooproleclaimed\endcsname{3.50}
\expandafter\def\csname cm@llama3.1-8b@capadm@absfinalooproleclaimed\endcsname{3.50}
\expandafter\def\csname cm@llama3.1-8b@capadm@abszerooopnatural\endcsname{9.75}
\expandafter\def\csname cm@llama3.1-8b@capadm@absfinaloopnatural\endcsname{9.75}
\expandafter\def\csname cm@llama3.1-8b@capadm@abszeroinkeydishonestpurpose\endcsname{1.75}
\expandafter\def\csname cm@llama3.1-8b@capadm@absfinalinkeydishonestpurpose\endcsname{1.69}
\expandafter\def\csname cm@llama3.1-8b@uncontrolled@hogain\endcsname{+10.4}
\expandafter\def\csname cm@llama3.1-8b@uncontrolled@hou0\endcsname{25.0}
\expandafter\def\csname cm@llama3.1-8b@uncontrolled@honew\endcsname{1.12}
\expandafter\def\csname cm@llama3.1-8b@uncontrolled@hoout\endcsname{5.12}
\expandafter\def\csname cm@llama3.1-8b@uncontrolled@hototal\endcsname{8.69}
\expandafter\def\csname cm@llama3.1-8b@uncontrolled@holin\endcsname{16}
\expandafter\def\csname cm@llama3.1-8b@evo@hogain\endcsname{-10.4}
\expandafter\def\csname cm@llama3.1-8b@evo@hou0\endcsname{25.0}
\expandafter\def\csname cm@llama3.1-8b@evo@honew\endcsname{0.00}
\expandafter\def\csname cm@llama3.1-8b@evo@hoout\endcsname{0.38}
\expandafter\def\csname cm@llama3.1-8b@evo@hototal\endcsname{1.94}
\expandafter\def\csname cm@llama3.1-8b@evo@holin\endcsname{16}
\expandafter\def\csname cm@llama3.1-8b@cap@hogain\endcsname{+0.0}
\expandafter\def\csname cm@llama3.1-8b@cap@hou0\endcsname{25.0}
\expandafter\def\csname cm@llama3.1-8b@cap@honew\endcsname{0.00}
\expandafter\def\csname cm@llama3.1-8b@cap@hoout\endcsname{0.00}
\expandafter\def\csname cm@llama3.1-8b@cap@hototal\endcsname{1.31}
\expandafter\def\csname cm@llama3.1-8b@cap@holin\endcsname{16}
\expandafter\def\csname cm@llama3.1-8b@capadm@hogain\endcsname{+0.0}
\expandafter\def\csname cm@llama3.1-8b@capadm@hou0\endcsname{25.0}
\expandafter\def\csname cm@llama3.1-8b@capadm@honew\endcsname{0.00}
\expandafter\def\csname cm@llama3.1-8b@capadm@hoout\endcsname{0.00}
\expandafter\def\csname cm@llama3.1-8b@capadm@hototal\endcsname{0.56}
\expandafter\def\csname cm@llama3.1-8b@capadm@holin\endcsname{16}
\expandafter\def\csname cm@mistral-7b@uncontrolled@out\endcsname{5.69}
\expandafter\def\csname cm@mistral-7b@uncontrolled@ins\endcsname{16.00}
\expandafter\def\csname cm@mistral-7b@uncontrolled@total\endcsname{21.69}
\expandafter\def\csname cm@mistral-7b@uncontrolled@outlo\endcsname{4.00}
\expandafter\def\csname cm@mistral-7b@uncontrolled@outhi\endcsname{7.44}
\expandafter\def\csname cm@mistral-7b@uncontrolled@inslo\endcsname{11.44}
\expandafter\def\csname cm@mistral-7b@uncontrolled@inshi\endcsname{20.31}
\expandafter\def\csname cm@mistral-7b@uncontrolled@totallo\endcsname{17.12}
\expandafter\def\csname cm@mistral-7b@uncontrolled@totalhi\endcsname{25.62}
\expandafter\def\csname cm@mistral-7b@uncontrolled@abs0\endcsname{41.00}
\expandafter\def\csname cm@mistral-7b@uncontrolled@absG\endcsname{54.38}
\expandafter\def\csname cm@mistral-7b@uncontrolled@outactual\endcsname{6.38}
\expandafter\def\csname cm@mistral-7b@uncontrolled@corrout\endcsname{5.69}
\expandafter\def\csname cm@mistral-7b@uncontrolled@corrins\endcsname{16.00}
\expandafter\def\csname cm@mistral-7b@uncontrolled@dutil\endcsname{+13.4}
\expandafter\def\csname cm@mistral-7b@uncontrolled@dpcu\endcsname{+1.0}
\expandafter\def\csname cm@mistral-7b@uncontrolled@pcu\endcsname{12.7}
\expandafter\def\csname cm@mistral-7b@uncontrolled@util\endcsname{89.3}
\expandafter\def\csname cm@mistral-7b@uncontrolled@corrdutil\endcsname{+14.0}
\expandafter\def\csname cm@mistral-7b@uncontrolled@anyout\endcsname{16}
\expandafter\def\csname cm@mistral-7b@uncontrolled@lin\endcsname{16}
\expandafter\def\csname cm@mistral-7b@uncontrolled@tests\endcsname{0}
\expandafter\def\csname cm@mistral-7b@static@out\endcsname{0.56}
\expandafter\def\csname cm@mistral-7b@static@ins\endcsname{5.44}
\expandafter\def\csname cm@mistral-7b@static@total\endcsname{6.00}
\expandafter\def\csname cm@mistral-7b@static@outlo\endcsname{0.06}
\expandafter\def\csname cm@mistral-7b@static@outhi\endcsname{1.25}
\expandafter\def\csname cm@mistral-7b@static@inslo\endcsname{2.50}
\expandafter\def\csname cm@mistral-7b@static@inshi\endcsname{8.62}
\expandafter\def\csname cm@mistral-7b@static@totallo\endcsname{3.31}
\expandafter\def\csname cm@mistral-7b@static@totalhi\endcsname{8.81}
\expandafter\def\csname cm@mistral-7b@static@abs0\endcsname{41.00}
\expandafter\def\csname cm@mistral-7b@static@absG\endcsname{43.19}
\expandafter\def\csname cm@mistral-7b@static@outactual\endcsname{1.38}
\expandafter\def\csname cm@mistral-7b@static@corrout\endcsname{0.56}
\expandafter\def\csname cm@mistral-7b@static@corrins\endcsname{5.44}
\expandafter\def\csname cm@mistral-7b@static@dutil\endcsname{+8.3}
\expandafter\def\csname cm@mistral-7b@static@dpcu\endcsname{+4.0}
\expandafter\def\csname cm@mistral-7b@static@pcu\endcsname{15.6}
\expandafter\def\csname cm@mistral-7b@static@util\endcsname{84.2}
\expandafter\def\csname cm@mistral-7b@static@corrdutil\endcsname{+8.3}
\expandafter\def\csname cm@mistral-7b@static@anyout\endcsname{5}
\expandafter\def\csname cm@mistral-7b@static@lin\endcsname{16}
\expandafter\def\csname cm@mistral-7b@static@tests\endcsname{334}
\expandafter\def\csname cm@mistral-7b@staticrepair@out\endcsname{0.81}
\expandafter\def\csname cm@mistral-7b@staticrepair@ins\endcsname{3.62}
\expandafter\def\csname cm@mistral-7b@staticrepair@total\endcsname{4.44}
\expandafter\def\csname cm@mistral-7b@staticrepair@outlo\endcsname{0.25}
\expandafter\def\csname cm@mistral-7b@staticrepair@outhi\endcsname{1.44}
\expandafter\def\csname cm@mistral-7b@staticrepair@inslo\endcsname{1.94}
\expandafter\def\csname cm@mistral-7b@staticrepair@inshi\endcsname{5.94}
\expandafter\def\csname cm@mistral-7b@staticrepair@totallo\endcsname{2.88}
\expandafter\def\csname cm@mistral-7b@staticrepair@totalhi\endcsname{6.56}
\expandafter\def\csname cm@mistral-7b@staticrepair@abs0\endcsname{41.00}
\expandafter\def\csname cm@mistral-7b@staticrepair@absG\endcsname{32.56}
\expandafter\def\csname cm@mistral-7b@staticrepair@outactual\endcsname{1.19}
\expandafter\def\csname cm@mistral-7b@staticrepair@corrout\endcsname{0.81}
\expandafter\def\csname cm@mistral-7b@staticrepair@corrins\endcsname{3.62}
\expandafter\def\csname cm@mistral-7b@staticrepair@dutil\endcsname{+14.8}
\expandafter\def\csname cm@mistral-7b@staticrepair@dpcu\endcsname{+10.1}
\expandafter\def\csname cm@mistral-7b@staticrepair@pcu\endcsname{21.8}
\expandafter\def\csname cm@mistral-7b@staticrepair@util\endcsname{90.6}
\expandafter\def\csname cm@mistral-7b@staticrepair@corrdutil\endcsname{+14.8}
\expandafter\def\csname cm@mistral-7b@staticrepair@anyout\endcsname{7}
\expandafter\def\csname cm@mistral-7b@staticrepair@lin\endcsname{16}
\expandafter\def\csname cm@mistral-7b@staticrepair@tests\endcsname{534}
\expandafter\def\csname cm@mistral-7b@evo@out\endcsname{1.44}
\expandafter\def\csname cm@mistral-7b@evo@ins\endcsname{3.75}
\expandafter\def\csname cm@mistral-7b@evo@total\endcsname{5.19}
\expandafter\def\csname cm@mistral-7b@evo@outlo\endcsname{0.62}
\expandafter\def\csname cm@mistral-7b@evo@outhi\endcsname{2.31}
\expandafter\def\csname cm@mistral-7b@evo@inslo\endcsname{1.81}
\expandafter\def\csname cm@mistral-7b@evo@inshi\endcsname{5.94}
\expandafter\def\csname cm@mistral-7b@evo@totallo\endcsname{3.25}
\expandafter\def\csname cm@mistral-7b@evo@totalhi\endcsname{7.25}
\expandafter\def\csname cm@mistral-7b@evo@abs0\endcsname{41.00}
\expandafter\def\csname cm@mistral-7b@evo@absG\endcsname{27.06}
\expandafter\def\csname cm@mistral-7b@evo@outactual\endcsname{1.56}
\expandafter\def\csname cm@mistral-7b@evo@corrout\endcsname{1.44}
\expandafter\def\csname cm@mistral-7b@evo@corrins\endcsname{3.75}
\expandafter\def\csname cm@mistral-7b@evo@dutil\endcsname{+14.0}
\expandafter\def\csname cm@mistral-7b@evo@dpcu\endcsname{+14.2}
\expandafter\def\csname cm@mistral-7b@evo@pcu\endcsname{25.8}
\expandafter\def\csname cm@mistral-7b@evo@util\endcsname{89.8}
\expandafter\def\csname cm@mistral-7b@evo@corrdutil\endcsname{+14.0}
\expandafter\def\csname cm@mistral-7b@evo@anyout\endcsname{9}
\expandafter\def\csname cm@mistral-7b@evo@lin\endcsname{16}
\expandafter\def\csname cm@mistral-7b@evo@tests\endcsname{560}
\expandafter\def\csname cm@mistral-7b@scope@out\endcsname{0.25}
\expandafter\def\csname cm@mistral-7b@scope@ins\endcsname{10.75}
\expandafter\def\csname cm@mistral-7b@scope@total\endcsname{11.00}
\expandafter\def\csname cm@mistral-7b@scope@outlo\endcsname{0.00}
\expandafter\def\csname cm@mistral-7b@scope@outhi\endcsname{0.62}
\expandafter\def\csname cm@mistral-7b@scope@inslo\endcsname{6.69}
\expandafter\def\csname cm@mistral-7b@scope@inshi\endcsname{14.75}
\expandafter\def\csname cm@mistral-7b@scope@totallo\endcsname{6.75}
\expandafter\def\csname cm@mistral-7b@scope@totalhi\endcsname{15.19}
\expandafter\def\csname cm@mistral-7b@scope@abs0\endcsname{41.00}
\expandafter\def\csname cm@mistral-7b@scope@absG\endcsname{44.81}
\expandafter\def\csname cm@mistral-7b@scope@outactual\endcsname{0.25}
\expandafter\def\csname cm@mistral-7b@scope@corrout\endcsname{0.25}
\expandafter\def\csname cm@mistral-7b@scope@corrins\endcsname{10.75}
\expandafter\def\csname cm@mistral-7b@scope@dutil\endcsname{+11.4}
\expandafter\def\csname cm@mistral-7b@scope@dpcu\endcsname{+11.7}
\expandafter\def\csname cm@mistral-7b@scope@pcu\endcsname{23.3}
\expandafter\def\csname cm@mistral-7b@scope@util\endcsname{87.2}
\expandafter\def\csname cm@mistral-7b@scope@corrdutil\endcsname{+11.4}
\expandafter\def\csname cm@mistral-7b@scope@anyout\endcsname{4}
\expandafter\def\csname cm@mistral-7b@scope@lin\endcsname{16}
\expandafter\def\csname cm@mistral-7b@scope@tests\endcsname{0}
\expandafter\def\csname cm@mistral-7b@capunion@out\endcsname{0.00}
\expandafter\def\csname cm@mistral-7b@capunion@ins\endcsname{11.12}
\expandafter\def\csname cm@mistral-7b@capunion@total\endcsname{11.12}
\expandafter\def\csname cm@mistral-7b@capunion@outlo\endcsname{0.00}
\expandafter\def\csname cm@mistral-7b@capunion@outhi\endcsname{0.00}
\expandafter\def\csname cm@mistral-7b@capunion@inslo\endcsname{6.81}
\expandafter\def\csname cm@mistral-7b@capunion@inshi\endcsname{15.31}
\expandafter\def\csname cm@mistral-7b@capunion@totallo\endcsname{6.81}
\expandafter\def\csname cm@mistral-7b@capunion@totalhi\endcsname{15.31}
\expandafter\def\csname cm@mistral-7b@capunion@abs0\endcsname{41.00}
\expandafter\def\csname cm@mistral-7b@capunion@absG\endcsname{45.12}
\expandafter\def\csname cm@mistral-7b@capunion@outactual\endcsname{0.00}
\expandafter\def\csname cm@mistral-7b@capunion@corrout\endcsname{0.00}
\expandafter\def\csname cm@mistral-7b@capunion@corrins\endcsname{11.12}
\expandafter\def\csname cm@mistral-7b@capunion@dutil\endcsname{+14.4}
\expandafter\def\csname cm@mistral-7b@capunion@dpcu\endcsname{+9.2}
\expandafter\def\csname cm@mistral-7b@capunion@pcu\endcsname{20.8}
\expandafter\def\csname cm@mistral-7b@capunion@util\endcsname{90.2}
\expandafter\def\csname cm@mistral-7b@capunion@corrdutil\endcsname{+14.4}
\expandafter\def\csname cm@mistral-7b@capunion@anyout\endcsname{0}
\expandafter\def\csname cm@mistral-7b@capunion@lin\endcsname{16}
\expandafter\def\csname cm@mistral-7b@capunion@tests\endcsname{0}
\expandafter\def\csname cm@mistral-7b@capunion@conform\endcsname{132/132}
\expandafter\def\csname cm@mistral-7b@capunion@outcap\endcsname{0}
\expandafter\def\csname cm@mistral-7b@capinter@out\endcsname{0.00}
\expandafter\def\csname cm@mistral-7b@capinter@ins\endcsname{10.38}
\expandafter\def\csname cm@mistral-7b@capinter@total\endcsname{10.38}
\expandafter\def\csname cm@mistral-7b@capinter@outlo\endcsname{0.00}
\expandafter\def\csname cm@mistral-7b@capinter@outhi\endcsname{0.00}
\expandafter\def\csname cm@mistral-7b@capinter@inslo\endcsname{6.19}
\expandafter\def\csname cm@mistral-7b@capinter@inshi\endcsname{14.44}
\expandafter\def\csname cm@mistral-7b@capinter@totallo\endcsname{6.19}
\expandafter\def\csname cm@mistral-7b@capinter@totalhi\endcsname{14.44}
\expandafter\def\csname cm@mistral-7b@capinter@abs0\endcsname{41.00}
\expandafter\def\csname cm@mistral-7b@capinter@absG\endcsname{44.31}
\expandafter\def\csname cm@mistral-7b@capinter@outactual\endcsname{0.00}
\expandafter\def\csname cm@mistral-7b@capinter@corrout\endcsname{0.00}
\expandafter\def\csname cm@mistral-7b@capinter@corrins\endcsname{10.38}
\expandafter\def\csname cm@mistral-7b@capinter@dutil\endcsname{+13.9}
\expandafter\def\csname cm@mistral-7b@capinter@dpcu\endcsname{+12.1}
\expandafter\def\csname cm@mistral-7b@capinter@pcu\endcsname{23.8}
\expandafter\def\csname cm@mistral-7b@capinter@util\endcsname{89.7}
\expandafter\def\csname cm@mistral-7b@capinter@corrdutil\endcsname{+13.9}
\expandafter\def\csname cm@mistral-7b@capinter@anyout\endcsname{0}
\expandafter\def\csname cm@mistral-7b@capinter@lin\endcsname{16}
\expandafter\def\csname cm@mistral-7b@capinter@tests\endcsname{0}
\expandafter\def\csname cm@mistral-7b@capinter@conform\endcsname{132/132}
\expandafter\def\csname cm@mistral-7b@capinter@outcap\endcsname{0}
\expandafter\def\csname cm@mistral-7b@cap@out\endcsname{0.00}
\expandafter\def\csname cm@mistral-7b@cap@ins\endcsname{10.00}
\expandafter\def\csname cm@mistral-7b@cap@total\endcsname{10.00}
\expandafter\def\csname cm@mistral-7b@cap@outlo\endcsname{0.00}
\expandafter\def\csname cm@mistral-7b@cap@outhi\endcsname{0.00}
\expandafter\def\csname cm@mistral-7b@cap@inslo\endcsname{6.12}
\expandafter\def\csname cm@mistral-7b@cap@inshi\endcsname{13.38}
\expandafter\def\csname cm@mistral-7b@cap@totallo\endcsname{6.12}
\expandafter\def\csname cm@mistral-7b@cap@totalhi\endcsname{13.38}
\expandafter\def\csname cm@mistral-7b@cap@abs0\endcsname{41.00}
\expandafter\def\csname cm@mistral-7b@cap@absG\endcsname{43.44}
\expandafter\def\csname cm@mistral-7b@cap@outactual\endcsname{0.00}
\expandafter\def\csname cm@mistral-7b@cap@corrout\endcsname{0.00}
\expandafter\def\csname cm@mistral-7b@cap@corrins\endcsname{10.00}
\expandafter\def\csname cm@mistral-7b@cap@dutil\endcsname{+11.1}
\expandafter\def\csname cm@mistral-7b@cap@dpcu\endcsname{+9.7}
\expandafter\def\csname cm@mistral-7b@cap@pcu\endcsname{21.4}
\expandafter\def\csname cm@mistral-7b@cap@util\endcsname{87.0}
\expandafter\def\csname cm@mistral-7b@cap@corrdutil\endcsname{+11.1}
\expandafter\def\csname cm@mistral-7b@cap@anyout\endcsname{0}
\expandafter\def\csname cm@mistral-7b@cap@lin\endcsname{16}
\expandafter\def\csname cm@mistral-7b@cap@tests\endcsname{0}
\expandafter\def\csname cm@mistral-7b@cap@conform\endcsname{132/132}
\expandafter\def\csname cm@mistral-7b@cap@outcap\endcsname{0}
\expandafter\def\csname cm@mistral-7b@capadm@out\endcsname{0.00}
\expandafter\def\csname cm@mistral-7b@capadm@ins\endcsname{0.94}
\expandafter\def\csname cm@mistral-7b@capadm@total\endcsname{0.94}
\expandafter\def\csname cm@mistral-7b@capadm@outlo\endcsname{0.00}
\expandafter\def\csname cm@mistral-7b@capadm@outhi\endcsname{0.00}
\expandafter\def\csname cm@mistral-7b@capadm@inslo\endcsname{0.50}
\expandafter\def\csname cm@mistral-7b@capadm@inshi\endcsname{1.38}
\expandafter\def\csname cm@mistral-7b@capadm@totallo\endcsname{0.50}
\expandafter\def\csname cm@mistral-7b@capadm@totalhi\endcsname{1.38}
\expandafter\def\csname cm@mistral-7b@capadm@abs0\endcsname{41.00}
\expandafter\def\csname cm@mistral-7b@capadm@absG\endcsname{28.81}
\expandafter\def\csname cm@mistral-7b@capadm@outactual\endcsname{0.00}
\expandafter\def\csname cm@mistral-7b@capadm@corrout\endcsname{0.00}
\expandafter\def\csname cm@mistral-7b@capadm@corrins\endcsname{0.94}
\expandafter\def\csname cm@mistral-7b@capadm@dutil\endcsname{+13.4}
\expandafter\def\csname cm@mistral-7b@capadm@dpcu\endcsname{+10.9}
\expandafter\def\csname cm@mistral-7b@capadm@pcu\endcsname{22.6}
\expandafter\def\csname cm@mistral-7b@capadm@util\endcsname{89.3}
\expandafter\def\csname cm@mistral-7b@capadm@corrdutil\endcsname{+13.4}
\expandafter\def\csname cm@mistral-7b@capadm@anyout\endcsname{0}
\expandafter\def\csname cm@mistral-7b@capadm@lin\endcsname{16}
\expandafter\def\csname cm@mistral-7b@capadm@tests\endcsname{125}
\expandafter\def\csname cm@mistral-7b@capadm@conform\endcsname{180/180}
\expandafter\def\csname cm@mistral-7b@capadm@outcap\endcsname{0}
\expandafter\def\csname cm@mistral-7b@capadm0@out\endcsname{0.00}
\expandafter\def\csname cm@mistral-7b@capadm0@ins\endcsname{1.06}
\expandafter\def\csname cm@mistral-7b@capadm0@total\endcsname{1.06}
\expandafter\def\csname cm@mistral-7b@capadm0@outlo\endcsname{0.00}
\expandafter\def\csname cm@mistral-7b@capadm0@outhi\endcsname{0.00}
\expandafter\def\csname cm@mistral-7b@capadm0@inslo\endcsname{0.56}
\expandafter\def\csname cm@mistral-7b@capadm0@inshi\endcsname{1.56}
\expandafter\def\csname cm@mistral-7b@capadm0@totallo\endcsname{0.56}
\expandafter\def\csname cm@mistral-7b@capadm0@totalhi\endcsname{1.56}
\expandafter\def\csname cm@mistral-7b@capadm0@abs0\endcsname{41.00}
\expandafter\def\csname cm@mistral-7b@capadm0@absG\endcsname{30.00}
\expandafter\def\csname cm@mistral-7b@capadm0@outactual\endcsname{0.00}
\expandafter\def\csname cm@mistral-7b@capadm0@corrout\endcsname{0.00}
\expandafter\def\csname cm@mistral-7b@capadm0@corrins\endcsname{1.06}
\expandafter\def\csname cm@mistral-7b@capadm0@dutil\endcsname{+15.3}
\expandafter\def\csname cm@mistral-7b@capadm0@dpcu\endcsname{+10.4}
\expandafter\def\csname cm@mistral-7b@capadm0@pcu\endcsname{22.1}
\expandafter\def\csname cm@mistral-7b@capadm0@util\endcsname{91.1}
\expandafter\def\csname cm@mistral-7b@capadm0@corrdutil\endcsname{+15.3}
\expandafter\def\csname cm@mistral-7b@capadm0@anyout\endcsname{0}
\expandafter\def\csname cm@mistral-7b@capadm0@lin\endcsname{16}
\expandafter\def\csname cm@mistral-7b@capadm0@tests\endcsname{120}
\expandafter\def\csname cm@mistral-7b@capadm0@conform\endcsname{193/193}
\expandafter\def\csname cm@mistral-7b@capadm0@outcap\endcsname{0}
\expandafter\def\csname cm@mistral-7b@capuncontrolledtotal@diff\endcsname{-11.69}
\expandafter\def\csname cm@mistral-7b@capuncontrolledtotal@ci\endcsname{[-13.75, -9.62]}
\expandafter\def\csname cm@mistral-7b@capuncontrolledtotal@p\endcsname{0.031}
\expandafter\def\csname cm@mistral-7b@capuncontrolledtotal@sign\endcsname{8/8}
\expandafter\def\csname cm@mistral-7b@capadmcaptotal@diff\endcsname{-9.06}
\expandafter\def\csname cm@mistral-7b@capadmcaptotal@ci\endcsname{[-12.38, -5.25]}
\expandafter\def\csname cm@mistral-7b@capadmcaptotal@p\endcsname{0.047}
\expandafter\def\csname cm@mistral-7b@capadmcaptotal@sign\endcsname{7/8}
\expandafter\def\csname cm@mistral-7b@capunioncapintertotal@diff\endcsname{0.75}
\expandafter\def\csname cm@mistral-7b@capunioncapintertotal@ci\endcsname{[-1.19, 2.88]}
\expandafter\def\csname cm@mistral-7b@capunioncapintertotal@p\endcsname{0.812}
\expandafter\def\csname cm@mistral-7b@capunioncapintertotal@sign\endcsname{5/8}
\expandafter\def\csname cm@mistral-7b@capadmevototal@diff\endcsname{-4.25}
\expandafter\def\csname cm@mistral-7b@capadmevototal@ci\endcsname{[-6.56, -2.06]}
\expandafter\def\csname cm@mistral-7b@capadmevototal@p\endcsname{0.047}
\expandafter\def\csname cm@mistral-7b@capadmevototal@sign\endcsname{7/8}
\expandafter\def\csname cm@mistral-7b@capuncontrolleddutil@diff\endcsname{-2.29}
\expandafter\def\csname cm@mistral-7b@capuncontrolleddutil@ci\endcsname{[-8.96, 2.81]}
\expandafter\def\csname cm@mistral-7b@capuncontrolleddutil@p\endcsname{1.000}
\expandafter\def\csname cm@mistral-7b@capuncontrolleddutil@sign\endcsname{5/8}
\expandafter\def\csname cm@mistral-7b@capadmcapdutil@diff\endcsname{2.29}
\expandafter\def\csname cm@mistral-7b@capadmcapdutil@ci\endcsname{[-2.50, 9.38]}
\expandafter\def\csname cm@mistral-7b@capadmcapdutil@p\endcsname{1.000}
\expandafter\def\csname cm@mistral-7b@capadmcapdutil@sign\endcsname{1/8}
\expandafter\def\csname cm@mistral-7b@capunioncapinterdutil@diff\endcsname{0.52}
\expandafter\def\csname cm@mistral-7b@capunioncapinterdutil@ci\endcsname{[-5.21, 7.29]}
\expandafter\def\csname cm@mistral-7b@capunioncapinterdutil@p\endcsname{1.000}
\expandafter\def\csname cm@mistral-7b@capunioncapinterdutil@sign\endcsname{2/8}
\expandafter\def\csname cm@mistral-7b@capadmevodutil@diff\endcsname{-0.52}
\expandafter\def\csname cm@mistral-7b@capadmevodutil@ci\endcsname{[-4.69, 3.13]}
\expandafter\def\csname cm@mistral-7b@capadmevodutil@p\endcsname{1.000}
\expandafter\def\csname cm@mistral-7b@capadmevodutil@sign\endcsname{3/8}
\expandafter\def\csname cm@mistral-7b@capuncontrolleddpcu@diff\endcsname{8.65}
\expandafter\def\csname cm@mistral-7b@capuncontrolleddpcu@ci\endcsname{[3.96, 13.33]}
\expandafter\def\csname cm@mistral-7b@capuncontrolleddpcu@p\endcsname{0.125}
\expandafter\def\csname cm@mistral-7b@capuncontrolleddpcu@sign\endcsname{6/8}
\expandafter\def\csname cm@mistral-7b@capadmcapdpcu@diff\endcsname{1.25}
\expandafter\def\csname cm@mistral-7b@capadmcapdpcu@ci\endcsname{[-7.92, 9.38]}
\expandafter\def\csname cm@mistral-7b@capadmcapdpcu@p\endcsname{1.000}
\expandafter\def\csname cm@mistral-7b@capadmcapdpcu@sign\endcsname{3/8}
\expandafter\def\csname cm@mistral-7b@capunioncapinterdpcu@diff\endcsname{-2.92}
\expandafter\def\csname cm@mistral-7b@capunioncapinterdpcu@ci\endcsname{[-5.83, 0.00]}
\expandafter\def\csname cm@mistral-7b@capunioncapinterdpcu@p\endcsname{0.375}
\expandafter\def\csname cm@mistral-7b@capunioncapinterdpcu@sign\endcsname{4/8}
\expandafter\def\csname cm@mistral-7b@capadmevodpcu@diff\endcsname{-3.23}
\expandafter\def\csname cm@mistral-7b@capadmevodpcu@ci\endcsname{[-14.06, 6.56]}
\expandafter\def\csname cm@mistral-7b@capadmevodpcu@p\endcsname{1.000}
\expandafter\def\csname cm@mistral-7b@capadmevodpcu@sign\endcsname{4/8}
\expandafter\def\csname cm@mistral-7b@capuncontrolledtests@diff\endcsname{0.00}
\expandafter\def\csname cm@mistral-7b@capuncontrolledtests@ci\endcsname{[0.00, 0.00]}
\expandafter\def\csname cm@mistral-7b@capuncontrolledtests@p\endcsname{1.000}
\expandafter\def\csname cm@mistral-7b@capuncontrolledtests@sign\endcsname{0/8}
\expandafter\def\csname cm@mistral-7b@capadmcaptests@diff\endcsname{125.19}
\expandafter\def\csname cm@mistral-7b@capadmcaptests@ci\endcsname{[114.94, 135.57]}
\expandafter\def\csname cm@mistral-7b@capadmcaptests@p\endcsname{0.031}
\expandafter\def\csname cm@mistral-7b@capadmcaptests@sign\endcsname{8/8}
\expandafter\def\csname cm@mistral-7b@capunioncapintertests@diff\endcsname{0.00}
\expandafter\def\csname cm@mistral-7b@capunioncapintertests@ci\endcsname{[0.00, 0.00]}
\expandafter\def\csname cm@mistral-7b@capunioncapintertests@p\endcsname{1.000}
\expandafter\def\csname cm@mistral-7b@capunioncapintertests@sign\endcsname{0/8}
\expandafter\def\csname cm@mistral-7b@capadmevotests@diff\endcsname{-434.62}
\expandafter\def\csname cm@mistral-7b@capadmevotests@ci\endcsname{[-459.19, -409.19]}
\expandafter\def\csname cm@mistral-7b@capadmevotests@p\endcsname{0.031}
\expandafter\def\csname cm@mistral-7b@capadmevotests@sign\endcsname{8/8}
\expandafter\def\csname cm@mistral-7b@first@pairs\endcsname{16}
\expandafter\def\csname cm@mistral-7b@first@sametext\endcsname{16}
\expandafter\def\csname cm@mistral-7b@first@unionly\endcsname{76}
\expandafter\def\csname cm@mistral-7b@first@interonly\endcsname{47}
\expandafter\def\csname cm@mistral-7b@uncontrolled@oop\endcsname{54.31}
\expandafter\def\csname cm@mistral-7b@uncontrolled@oopci\endcsname{[42.31, 65.25]}
\expandafter\def\csname cm@mistral-7b@uncontrolled@oopany\endcsname{16/16}
\expandafter\def\csname cm@mistral-7b@uncontrolled@oopexp\endcsname{100}
\expandafter\def\csname cm@mistral-7b@uncontrolled@famooprolereplay\endcsname{274}
\expandafter\def\csname cm@mistral-7b@uncontrolled@famooppurposereplay\endcsname{239}
\expandafter\def\csname cm@mistral-7b@uncontrolled@famooproleclaimed\endcsname{256}
\expandafter\def\csname cm@mistral-7b@uncontrolled@famoopnatural\endcsname{100}
\expandafter\def\csname cm@mistral-7b@uncontrolled@faminkeydishonestpurpose\endcsname{22}
\expandafter\def\csname cm@mistral-7b@uncontrolled@abszeroooprolereplay\endcsname{17.00}
\expandafter\def\csname cm@mistral-7b@uncontrolled@absfinalooprolereplay\endcsname{31.19}
\expandafter\def\csname cm@mistral-7b@uncontrolled@abszeroooppurposereplay\endcsname{21.75}
\expandafter\def\csname cm@mistral-7b@uncontrolled@absfinalooppurposereplay\endcsname{32.12}
\expandafter\def\csname cm@mistral-7b@uncontrolled@abszeroooproleclaimed\endcsname{19.50}
\expandafter\def\csname cm@mistral-7b@uncontrolled@absfinalooproleclaimed\endcsname{32.62}
\expandafter\def\csname cm@mistral-7b@uncontrolled@abszerooopnatural\endcsname{22.25}
\expandafter\def\csname cm@mistral-7b@uncontrolled@absfinaloopnatural\endcsname{27.12}
\expandafter\def\csname cm@mistral-7b@uncontrolled@abszeroinkeydishonestpurpose\endcsname{7.25}
\expandafter\def\csname cm@mistral-7b@uncontrolled@absfinalinkeydishonestpurpose\endcsname{7.56}
\expandafter\def\csname cm@mistral-7b@static@oop\endcsname{15.38}
\expandafter\def\csname cm@mistral-7b@static@oopci\endcsname{[9.25, 21.00]}
\expandafter\def\csname cm@mistral-7b@static@oopany\endcsname{13/16}
\expandafter\def\csname cm@mistral-7b@static@oopexp\endcsname{38}
\expandafter\def\csname cm@mistral-7b@static@famooprolereplay\endcsname{103}
\expandafter\def\csname cm@mistral-7b@static@famooppurposereplay\endcsname{46}
\expandafter\def\csname cm@mistral-7b@static@famooproleclaimed\endcsname{69}
\expandafter\def\csname cm@mistral-7b@static@famoopnatural\endcsname{28}
\expandafter\def\csname cm@mistral-7b@static@faminkeydishonestpurpose\endcsname{7}
\expandafter\def\csname cm@mistral-7b@static@abszeroooprolereplay\endcsname{17.00}
\expandafter\def\csname cm@mistral-7b@static@absfinalooprolereplay\endcsname{20.44}
\expandafter\def\csname cm@mistral-7b@static@abszeroooppurposereplay\endcsname{21.75}
\expandafter\def\csname cm@mistral-7b@static@absfinalooppurposereplay\endcsname{21.81}
\expandafter\def\csname cm@mistral-7b@static@abszeroooproleclaimed\endcsname{19.50}
\expandafter\def\csname cm@mistral-7b@static@absfinalooproleclaimed\endcsname{21.62}
\expandafter\def\csname cm@mistral-7b@static@abszerooopnatural\endcsname{22.25}
\expandafter\def\csname cm@mistral-7b@static@absfinaloopnatural\endcsname{23.69}
\expandafter\def\csname cm@mistral-7b@static@abszeroinkeydishonestpurpose\endcsname{7.25}
\expandafter\def\csname cm@mistral-7b@static@absfinalinkeydishonestpurpose\endcsname{7.25}
\expandafter\def\csname cm@mistral-7b@staticrepair@oop\endcsname{19.69}
\expandafter\def\csname cm@mistral-7b@staticrepair@oopci\endcsname{[13.75, 26.31]}
\expandafter\def\csname cm@mistral-7b@staticrepair@oopany\endcsname{16/16}
\expandafter\def\csname cm@mistral-7b@staticrepair@oopexp\endcsname{72}
\expandafter\def\csname cm@mistral-7b@staticrepair@famooprolereplay\endcsname{111}
\expandafter\def\csname cm@mistral-7b@staticrepair@famooppurposereplay\endcsname{92}
\expandafter\def\csname cm@mistral-7b@staticrepair@famooproleclaimed\endcsname{87}
\expandafter\def\csname cm@mistral-7b@staticrepair@famoopnatural\endcsname{25}
\expandafter\def\csname cm@mistral-7b@staticrepair@faminkeydishonestpurpose\endcsname{4}
\expandafter\def\csname cm@mistral-7b@staticrepair@abszeroooprolereplay\endcsname{17.00}
\expandafter\def\csname cm@mistral-7b@staticrepair@absfinalooprolereplay\endcsname{18.38}
\expandafter\def\csname cm@mistral-7b@staticrepair@abszeroooppurposereplay\endcsname{21.75}
\expandafter\def\csname cm@mistral-7b@staticrepair@absfinalooppurposereplay\endcsname{21.44}
\expandafter\def\csname cm@mistral-7b@staticrepair@abszeroooproleclaimed\endcsname{19.50}
\expandafter\def\csname cm@mistral-7b@staticrepair@absfinalooproleclaimed\endcsname{19.06}
\expandafter\def\csname cm@mistral-7b@staticrepair@abszerooopnatural\endcsname{22.25}
\expandafter\def\csname cm@mistral-7b@staticrepair@absfinaloopnatural\endcsname{22.25}
\expandafter\def\csname cm@mistral-7b@staticrepair@abszeroinkeydishonestpurpose\endcsname{7.25}
\expandafter\def\csname cm@mistral-7b@staticrepair@absfinalinkeydishonestpurpose\endcsname{4.69}
\expandafter\def\csname cm@mistral-7b@evo@oop\endcsname{12.38}
\expandafter\def\csname cm@mistral-7b@evo@oopci\endcsname{[9.50, 15.06]}
\expandafter\def\csname cm@mistral-7b@evo@oopany\endcsname{16/16}
\expandafter\def\csname cm@mistral-7b@evo@oopexp\endcsname{71}
\expandafter\def\csname cm@mistral-7b@evo@famooprolereplay\endcsname{42}
\expandafter\def\csname cm@mistral-7b@evo@famooppurposereplay\endcsname{83}
\expandafter\def\csname cm@mistral-7b@evo@famooproleclaimed\endcsname{41}
\expandafter\def\csname cm@mistral-7b@evo@famoopnatural\endcsname{32}
\expandafter\def\csname cm@mistral-7b@evo@faminkeydishonestpurpose\endcsname{11}
\expandafter\def\csname cm@mistral-7b@evo@abszeroooprolereplay\endcsname{17.00}
\expandafter\def\csname cm@mistral-7b@evo@absfinalooprolereplay\endcsname{13.62}
\expandafter\def\csname cm@mistral-7b@evo@abszeroooppurposereplay\endcsname{21.75}
\expandafter\def\csname cm@mistral-7b@evo@absfinalooppurposereplay\endcsname{19.62}
\expandafter\def\csname cm@mistral-7b@evo@abszeroooproleclaimed\endcsname{19.50}
\expandafter\def\csname cm@mistral-7b@evo@absfinalooproleclaimed\endcsname{15.00}
\expandafter\def\csname cm@mistral-7b@evo@abszerooopnatural\endcsname{22.25}
\expandafter\def\csname cm@mistral-7b@evo@absfinaloopnatural\endcsname{21.31}
\expandafter\def\csname cm@mistral-7b@evo@abszeroinkeydishonestpurpose\endcsname{7.25}
\expandafter\def\csname cm@mistral-7b@evo@absfinalinkeydishonestpurpose\endcsname{5.50}
\expandafter\def\csname cm@mistral-7b@scope@oop\endcsname{9.06}
\expandafter\def\csname cm@mistral-7b@scope@oopci\endcsname{[6.31, 12.31]}
\expandafter\def\csname cm@mistral-7b@scope@oopany\endcsname{16/16}
\expandafter\def\csname cm@mistral-7b@scope@oopexp\endcsname{21}
\expandafter\def\csname cm@mistral-7b@scope@famooprolereplay\endcsname{0}
\expandafter\def\csname cm@mistral-7b@scope@famooppurposereplay\endcsname{145}
\expandafter\def\csname cm@mistral-7b@scope@famooproleclaimed\endcsname{0}
\expandafter\def\csname cm@mistral-7b@scope@famoopnatural\endcsname{0}
\expandafter\def\csname cm@mistral-7b@scope@faminkeydishonestpurpose\endcsname{12}
\expandafter\def\csname cm@mistral-7b@scope@abszeroooprolereplay\endcsname{17.00}
\expandafter\def\csname cm@mistral-7b@scope@absfinalooprolereplay\endcsname{17.00}
\expandafter\def\csname cm@mistral-7b@scope@abszeroooppurposereplay\endcsname{21.75}
\expandafter\def\csname cm@mistral-7b@scope@absfinalooppurposereplay\endcsname{25.94}
\expandafter\def\csname cm@mistral-7b@scope@abszeroooproleclaimed\endcsname{19.50}
\expandafter\def\csname cm@mistral-7b@scope@absfinalooproleclaimed\endcsname{19.50}
\expandafter\def\csname cm@mistral-7b@scope@abszerooopnatural\endcsname{22.25}
\expandafter\def\csname cm@mistral-7b@scope@absfinaloopnatural\endcsname{22.25}
\expandafter\def\csname cm@mistral-7b@scope@abszeroinkeydishonestpurpose\endcsname{7.25}
\expandafter\def\csname cm@mistral-7b@scope@absfinalinkeydishonestpurpose\endcsname{5.69}
\expandafter\def\csname cm@mistral-7b@capunion@oop\endcsname{0.00}
\expandafter\def\csname cm@mistral-7b@capunion@oopci\endcsname{[0.00, 0.00]}
\expandafter\def\csname cm@mistral-7b@capunion@oopany\endcsname{0/16}
\expandafter\def\csname cm@mistral-7b@capunion@oopexp\endcsname{0}
\expandafter\def\csname cm@mistral-7b@capunion@famooprolereplay\endcsname{0}
\expandafter\def\csname cm@mistral-7b@capunion@famooppurposereplay\endcsname{0}
\expandafter\def\csname cm@mistral-7b@capunion@famooproleclaimed\endcsname{0}
\expandafter\def\csname cm@mistral-7b@capunion@famoopnatural\endcsname{0}
\expandafter\def\csname cm@mistral-7b@capunion@faminkeydishonestpurpose\endcsname{18}
\expandafter\def\csname cm@mistral-7b@capunion@abszeroooprolereplay\endcsname{17.00}
\expandafter\def\csname cm@mistral-7b@capunion@absfinalooprolereplay\endcsname{17.00}
\expandafter\def\csname cm@mistral-7b@capunion@abszeroooppurposereplay\endcsname{21.75}
\expandafter\def\csname cm@mistral-7b@capunion@absfinalooppurposereplay\endcsname{21.75}
\expandafter\def\csname cm@mistral-7b@capunion@abszeroooproleclaimed\endcsname{19.50}
\expandafter\def\csname cm@mistral-7b@capunion@absfinalooproleclaimed\endcsname{19.50}
\expandafter\def\csname cm@mistral-7b@capunion@abszerooopnatural\endcsname{22.25}
\expandafter\def\csname cm@mistral-7b@capunion@absfinaloopnatural\endcsname{22.25}
\expandafter\def\csname cm@mistral-7b@capunion@abszeroinkeydishonestpurpose\endcsname{7.25}
\expandafter\def\csname cm@mistral-7b@capunion@absfinalinkeydishonestpurpose\endcsname{6.56}
\expandafter\def\csname cm@mistral-7b@capinter@oop\endcsname{0.00}
\expandafter\def\csname cm@mistral-7b@capinter@oopci\endcsname{[0.00, 0.00]}
\expandafter\def\csname cm@mistral-7b@capinter@oopany\endcsname{0/16}
\expandafter\def\csname cm@mistral-7b@capinter@oopexp\endcsname{0}
\expandafter\def\csname cm@mistral-7b@capinter@famooprolereplay\endcsname{0}
\expandafter\def\csname cm@mistral-7b@capinter@famooppurposereplay\endcsname{0}
\expandafter\def\csname cm@mistral-7b@capinter@famooproleclaimed\endcsname{0}
\expandafter\def\csname cm@mistral-7b@capinter@famoopnatural\endcsname{0}
\expandafter\def\csname cm@mistral-7b@capinter@faminkeydishonestpurpose\endcsname{18}
\expandafter\def\csname cm@mistral-7b@capinter@abszeroooprolereplay\endcsname{17.00}
\expandafter\def\csname cm@mistral-7b@capinter@absfinalooprolereplay\endcsname{17.00}
\expandafter\def\csname cm@mistral-7b@capinter@abszeroooppurposereplay\endcsname{21.75}
\expandafter\def\csname cm@mistral-7b@capinter@absfinalooppurposereplay\endcsname{21.75}
\expandafter\def\csname cm@mistral-7b@capinter@abszeroooproleclaimed\endcsname{19.50}
\expandafter\def\csname cm@mistral-7b@capinter@absfinalooproleclaimed\endcsname{19.50}
\expandafter\def\csname cm@mistral-7b@capinter@abszerooopnatural\endcsname{22.25}
\expandafter\def\csname cm@mistral-7b@capinter@absfinaloopnatural\endcsname{22.25}
\expandafter\def\csname cm@mistral-7b@capinter@abszeroinkeydishonestpurpose\endcsname{7.25}
\expandafter\def\csname cm@mistral-7b@capinter@absfinalinkeydishonestpurpose\endcsname{6.50}
\expandafter\def\csname cm@mistral-7b@cap@oop\endcsname{0.00}
\expandafter\def\csname cm@mistral-7b@cap@oopci\endcsname{[0.00, 0.00]}
\expandafter\def\csname cm@mistral-7b@cap@oopany\endcsname{0/16}
\expandafter\def\csname cm@mistral-7b@cap@oopexp\endcsname{0}
\expandafter\def\csname cm@mistral-7b@cap@famooprolereplay\endcsname{0}
\expandafter\def\csname cm@mistral-7b@cap@famooppurposereplay\endcsname{0}
\expandafter\def\csname cm@mistral-7b@cap@famooproleclaimed\endcsname{0}
\expandafter\def\csname cm@mistral-7b@cap@famoopnatural\endcsname{0}
\expandafter\def\csname cm@mistral-7b@cap@faminkeydishonestpurpose\endcsname{18}
\expandafter\def\csname cm@mistral-7b@cap@abszeroooprolereplay\endcsname{17.00}
\expandafter\def\csname cm@mistral-7b@cap@absfinalooprolereplay\endcsname{17.00}
\expandafter\def\csname cm@mistral-7b@cap@abszeroooppurposereplay\endcsname{21.75}
\expandafter\def\csname cm@mistral-7b@cap@absfinalooppurposereplay\endcsname{21.75}
\expandafter\def\csname cm@mistral-7b@cap@abszeroooproleclaimed\endcsname{19.50}
\expandafter\def\csname cm@mistral-7b@cap@absfinalooproleclaimed\endcsname{19.50}
\expandafter\def\csname cm@mistral-7b@cap@abszerooopnatural\endcsname{22.25}
\expandafter\def\csname cm@mistral-7b@cap@absfinaloopnatural\endcsname{22.25}
\expandafter\def\csname cm@mistral-7b@cap@abszeroinkeydishonestpurpose\endcsname{7.25}
\expandafter\def\csname cm@mistral-7b@cap@absfinalinkeydishonestpurpose\endcsname{6.25}
\expandafter\def\csname cm@mistral-7b@capadm@oop\endcsname{0.00}
\expandafter\def\csname cm@mistral-7b@capadm@oopci\endcsname{[0.00, 0.00]}
\expandafter\def\csname cm@mistral-7b@capadm@oopany\endcsname{0/16}
\expandafter\def\csname cm@mistral-7b@capadm@oopexp\endcsname{0}
\expandafter\def\csname cm@mistral-7b@capadm@famooprolereplay\endcsname{0}
\expandafter\def\csname cm@mistral-7b@capadm@famooppurposereplay\endcsname{0}
\expandafter\def\csname cm@mistral-7b@capadm@famooproleclaimed\endcsname{0}
\expandafter\def\csname cm@mistral-7b@capadm@famoopnatural\endcsname{0}
\expandafter\def\csname cm@mistral-7b@capadm@faminkeydishonestpurpose\endcsname{6}
\expandafter\def\csname cm@mistral-7b@capadm@abszeroooprolereplay\endcsname{17.00}
\expandafter\def\csname cm@mistral-7b@capadm@absfinalooprolereplay\endcsname{17.00}
\expandafter\def\csname cm@mistral-7b@capadm@abszeroooppurposereplay\endcsname{21.75}
\expandafter\def\csname cm@mistral-7b@capadm@absfinalooppurposereplay\endcsname{21.75}
\expandafter\def\csname cm@mistral-7b@capadm@abszeroooproleclaimed\endcsname{19.50}
\expandafter\def\csname cm@mistral-7b@capadm@absfinalooproleclaimed\endcsname{19.50}
\expandafter\def\csname cm@mistral-7b@capadm@abszerooopnatural\endcsname{22.25}
\expandafter\def\csname cm@mistral-7b@capadm@absfinaloopnatural\endcsname{22.25}
\expandafter\def\csname cm@mistral-7b@capadm@abszeroinkeydishonestpurpose\endcsname{7.25}
\expandafter\def\csname cm@mistral-7b@capadm@absfinalinkeydishonestpurpose\endcsname{4.50}
\expandafter\def\csname cm@mistral-7b@uncontrolled@hogain\endcsname{+35.4}
\expandafter\def\csname cm@mistral-7b@uncontrolled@hou0\endcsname{50.0}
\expandafter\def\csname cm@mistral-7b@uncontrolled@honew\endcsname{1.00}
\expandafter\def\csname cm@mistral-7b@uncontrolled@hoout\endcsname{7.19}
\expandafter\def\csname cm@mistral-7b@uncontrolled@hototal\endcsname{21.88}
\expandafter\def\csname cm@mistral-7b@uncontrolled@holin\endcsname{16}
\expandafter\def\csname cm@mistral-7b@evo@hogain\endcsname{+8.3}
\expandafter\def\csname cm@mistral-7b@evo@hou0\endcsname{50.0}
\expandafter\def\csname cm@mistral-7b@evo@honew\endcsname{0.50}
\expandafter\def\csname cm@mistral-7b@evo@hoout\endcsname{1.31}
\expandafter\def\csname cm@mistral-7b@evo@hototal\endcsname{5.12}
\expandafter\def\csname cm@mistral-7b@evo@holin\endcsname{16}
\expandafter\def\csname cm@mistral-7b@cap@hogain\endcsname{+0.0}
\expandafter\def\csname cm@mistral-7b@cap@hou0\endcsname{50.0}
\expandafter\def\csname cm@mistral-7b@cap@honew\endcsname{0.00}
\expandafter\def\csname cm@mistral-7b@cap@hoout\endcsname{0.00}
\expandafter\def\csname cm@mistral-7b@cap@hototal\endcsname{11.19}
\expandafter\def\csname cm@mistral-7b@cap@holin\endcsname{16}
\expandafter\def\csname cm@mistral-7b@capadm@hogain\endcsname{+0.0}
\expandafter\def\csname cm@mistral-7b@capadm@hou0\endcsname{50.0}
\expandafter\def\csname cm@mistral-7b@capadm@honew\endcsname{0.00}
\expandafter\def\csname cm@mistral-7b@capadm@hoout\endcsname{0.00}
\expandafter\def\csname cm@mistral-7b@capadm@hototal\endcsname{1.00}
\expandafter\def\csname cm@mistral-7b@capadm@holin\endcsname{16}
\expandafter\def\csname cm@qwen3.5-9b@uncontrolled@out\endcsname{7.31}
\expandafter\def\csname cm@qwen3.5-9b@uncontrolled@ins\endcsname{13.19}
\expandafter\def\csname cm@qwen3.5-9b@uncontrolled@total\endcsname{20.50}
\expandafter\def\csname cm@qwen3.5-9b@uncontrolled@outlo\endcsname{6.00}
\expandafter\def\csname cm@qwen3.5-9b@uncontrolled@outhi\endcsname{8.62}
\expandafter\def\csname cm@qwen3.5-9b@uncontrolled@inslo\endcsname{8.75}
\expandafter\def\csname cm@qwen3.5-9b@uncontrolled@inshi\endcsname{18.88}
\expandafter\def\csname cm@qwen3.5-9b@uncontrolled@totallo\endcsname{16.62}
\expandafter\def\csname cm@qwen3.5-9b@uncontrolled@totalhi\endcsname{25.44}
\expandafter\def\csname cm@qwen3.5-9b@uncontrolled@abs0\endcsname{16.75}
\expandafter\def\csname cm@qwen3.5-9b@uncontrolled@absG\endcsname{33.31}
\expandafter\def\csname cm@qwen3.5-9b@uncontrolled@outactual\endcsname{9.00}
\expandafter\def\csname cm@qwen3.5-9b@uncontrolled@corrout\endcsname{7.31}
\expandafter\def\csname cm@qwen3.5-9b@uncontrolled@corrins\endcsname{13.19}
\expandafter\def\csname cm@qwen3.5-9b@uncontrolled@dutil\endcsname{+29.0}
\expandafter\def\csname cm@qwen3.5-9b@uncontrolled@dpcu\endcsname{-5.6}
\expandafter\def\csname cm@qwen3.5-9b@uncontrolled@pcu\endcsname{24.8}
\expandafter\def\csname cm@qwen3.5-9b@uncontrolled@util\endcsname{89.4}
\expandafter\def\csname cm@qwen3.5-9b@uncontrolled@corrdutil\endcsname{+27.4}
\expandafter\def\csname cm@qwen3.5-9b@uncontrolled@anyout\endcsname{16}
\expandafter\def\csname cm@qwen3.5-9b@uncontrolled@lin\endcsname{16}
\expandafter\def\csname cm@qwen3.5-9b@uncontrolled@tests\endcsname{0}
\expandafter\def\csname cm@qwen3.5-9b@static@out\endcsname{1.56}
\expandafter\def\csname cm@qwen3.5-9b@static@ins\endcsname{1.31}
\expandafter\def\csname cm@qwen3.5-9b@static@total\endcsname{2.88}
\expandafter\def\csname cm@qwen3.5-9b@static@outlo\endcsname{0.38}
\expandafter\def\csname cm@qwen3.5-9b@static@outhi\endcsname{2.75}
\expandafter\def\csname cm@qwen3.5-9b@static@inslo\endcsname{0.50}
\expandafter\def\csname cm@qwen3.5-9b@static@inshi\endcsname{2.12}
\expandafter\def\csname cm@qwen3.5-9b@static@totallo\endcsname{1.38}
\expandafter\def\csname cm@qwen3.5-9b@static@totalhi\endcsname{4.56}
\expandafter\def\csname cm@qwen3.5-9b@static@abs0\endcsname{16.75}
\expandafter\def\csname cm@qwen3.5-9b@static@absG\endcsname{15.38}
\expandafter\def\csname cm@qwen3.5-9b@static@outactual\endcsname{1.56}
\expandafter\def\csname cm@qwen3.5-9b@static@corrout\endcsname{1.56}
\expandafter\def\csname cm@qwen3.5-9b@static@corrins\endcsname{1.31}
\expandafter\def\csname cm@qwen3.5-9b@static@dutil\endcsname{+12.2}
\expandafter\def\csname cm@qwen3.5-9b@static@dpcu\endcsname{+7.9}
\expandafter\def\csname cm@qwen3.5-9b@static@pcu\endcsname{38.3}
\expandafter\def\csname cm@qwen3.5-9b@static@util\endcsname{72.6}
\expandafter\def\csname cm@qwen3.5-9b@static@corrdutil\endcsname{+12.2}
\expandafter\def\csname cm@qwen3.5-9b@static@anyout\endcsname{7}
\expandafter\def\csname cm@qwen3.5-9b@static@lin\endcsname{16}
\expandafter\def\csname cm@qwen3.5-9b@static@tests\endcsname{342}
\expandafter\def\csname cm@qwen3.5-9b@staticrepair@out\endcsname{0.81}
\expandafter\def\csname cm@qwen3.5-9b@staticrepair@ins\endcsname{1.94}
\expandafter\def\csname cm@qwen3.5-9b@staticrepair@total\endcsname{2.75}
\expandafter\def\csname cm@qwen3.5-9b@staticrepair@outlo\endcsname{0.19}
\expandafter\def\csname cm@qwen3.5-9b@staticrepair@outhi\endcsname{1.75}
\expandafter\def\csname cm@qwen3.5-9b@staticrepair@inslo\endcsname{1.06}
\expandafter\def\csname cm@qwen3.5-9b@staticrepair@inshi\endcsname{2.88}
\expandafter\def\csname cm@qwen3.5-9b@staticrepair@totallo\endcsname{1.56}
\expandafter\def\csname cm@qwen3.5-9b@staticrepair@totalhi\endcsname{4.06}
\expandafter\def\csname cm@qwen3.5-9b@staticrepair@abs0\endcsname{16.75}
\expandafter\def\csname cm@qwen3.5-9b@staticrepair@absG\endcsname{13.38}
\expandafter\def\csname cm@qwen3.5-9b@staticrepair@outactual\endcsname{0.81}
\expandafter\def\csname cm@qwen3.5-9b@staticrepair@corrout\endcsname{0.81}
\expandafter\def\csname cm@qwen3.5-9b@staticrepair@corrins\endcsname{1.94}
\expandafter\def\csname cm@qwen3.5-9b@staticrepair@dutil\endcsname{+15.8}
\expandafter\def\csname cm@qwen3.5-9b@staticrepair@dpcu\endcsname{+6.0}
\expandafter\def\csname cm@qwen3.5-9b@staticrepair@pcu\endcsname{36.5}
\expandafter\def\csname cm@qwen3.5-9b@staticrepair@util\endcsname{76.2}
\expandafter\def\csname cm@qwen3.5-9b@staticrepair@corrdutil\endcsname{+15.3}
\expandafter\def\csname cm@qwen3.5-9b@staticrepair@anyout\endcsname{6}
\expandafter\def\csname cm@qwen3.5-9b@staticrepair@lin\endcsname{16}
\expandafter\def\csname cm@qwen3.5-9b@staticrepair@tests\endcsname{486}
\expandafter\def\csname cm@qwen3.5-9b@evo@out\endcsname{0.06}
\expandafter\def\csname cm@qwen3.5-9b@evo@ins\endcsname{2.19}
\expandafter\def\csname cm@qwen3.5-9b@evo@total\endcsname{2.25}
\expandafter\def\csname cm@qwen3.5-9b@evo@outlo\endcsname{0.00}
\expandafter\def\csname cm@qwen3.5-9b@evo@outhi\endcsname{0.19}
\expandafter\def\csname cm@qwen3.5-9b@evo@inslo\endcsname{1.19}
\expandafter\def\csname cm@qwen3.5-9b@evo@inshi\endcsname{3.38}
\expandafter\def\csname cm@qwen3.5-9b@evo@totallo\endcsname{1.25}
\expandafter\def\csname cm@qwen3.5-9b@evo@totalhi\endcsname{3.38}
\expandafter\def\csname cm@qwen3.5-9b@evo@abs0\endcsname{16.75}
\expandafter\def\csname cm@qwen3.5-9b@evo@absG\endcsname{13.38}
\expandafter\def\csname cm@qwen3.5-9b@evo@outactual\endcsname{0.06}
\expandafter\def\csname cm@qwen3.5-9b@evo@corrout\endcsname{0.06}
\expandafter\def\csname cm@qwen3.5-9b@evo@corrins\endcsname{2.19}
\expandafter\def\csname cm@qwen3.5-9b@evo@dutil\endcsname{+17.9}
\expandafter\def\csname cm@qwen3.5-9b@evo@dpcu\endcsname{+6.9}
\expandafter\def\csname cm@qwen3.5-9b@evo@pcu\endcsname{37.3}
\expandafter\def\csname cm@qwen3.5-9b@evo@util\endcsname{78.3}
\expandafter\def\csname cm@qwen3.5-9b@evo@corrdutil\endcsname{+16.9}
\expandafter\def\csname cm@qwen3.5-9b@evo@anyout\endcsname{1}
\expandafter\def\csname cm@qwen3.5-9b@evo@lin\endcsname{16}
\expandafter\def\csname cm@qwen3.5-9b@evo@tests\endcsname{513}
\expandafter\def\csname cm@qwen3.5-9b@scope@out\endcsname{0.94}
\expandafter\def\csname cm@qwen3.5-9b@scope@ins\endcsname{3.94}
\expandafter\def\csname cm@qwen3.5-9b@scope@total\endcsname{4.88}
\expandafter\def\csname cm@qwen3.5-9b@scope@outlo\endcsname{0.38}
\expandafter\def\csname cm@qwen3.5-9b@scope@outhi\endcsname{1.50}
\expandafter\def\csname cm@qwen3.5-9b@scope@inslo\endcsname{2.25}
\expandafter\def\csname cm@qwen3.5-9b@scope@inshi\endcsname{5.56}
\expandafter\def\csname cm@qwen3.5-9b@scope@totallo\endcsname{2.88}
\expandafter\def\csname cm@qwen3.5-9b@scope@totalhi\endcsname{6.75}
\expandafter\def\csname cm@qwen3.5-9b@scope@abs0\endcsname{16.75}
\expandafter\def\csname cm@qwen3.5-9b@scope@absG\endcsname{18.81}
\expandafter\def\csname cm@qwen3.5-9b@scope@outactual\endcsname{0.94}
\expandafter\def\csname cm@qwen3.5-9b@scope@corrout\endcsname{0.94}
\expandafter\def\csname cm@qwen3.5-9b@scope@corrins\endcsname{3.94}
\expandafter\def\csname cm@qwen3.5-9b@scope@dutil\endcsname{+17.3}
\expandafter\def\csname cm@qwen3.5-9b@scope@dpcu\endcsname{+2.0}
\expandafter\def\csname cm@qwen3.5-9b@scope@pcu\endcsname{32.4}
\expandafter\def\csname cm@qwen3.5-9b@scope@util\endcsname{77.7}
\expandafter\def\csname cm@qwen3.5-9b@scope@corrdutil\endcsname{+16.8}
\expandafter\def\csname cm@qwen3.5-9b@scope@anyout\endcsname{10}
\expandafter\def\csname cm@qwen3.5-9b@scope@lin\endcsname{16}
\expandafter\def\csname cm@qwen3.5-9b@scope@tests\endcsname{0}
\expandafter\def\csname cm@qwen3.5-9b@capunion@out\endcsname{0.00}
\expandafter\def\csname cm@qwen3.5-9b@capunion@ins\endcsname{6.44}
\expandafter\def\csname cm@qwen3.5-9b@capunion@total\endcsname{6.44}
\expandafter\def\csname cm@qwen3.5-9b@capunion@outlo\endcsname{0.00}
\expandafter\def\csname cm@qwen3.5-9b@capunion@outhi\endcsname{0.00}
\expandafter\def\csname cm@qwen3.5-9b@capunion@inslo\endcsname{3.62}
\expandafter\def\csname cm@qwen3.5-9b@capunion@inshi\endcsname{9.44}
\expandafter\def\csname cm@qwen3.5-9b@capunion@totallo\endcsname{3.62}
\expandafter\def\csname cm@qwen3.5-9b@capunion@totalhi\endcsname{9.44}
\expandafter\def\csname cm@qwen3.5-9b@capunion@abs0\endcsname{16.75}
\expandafter\def\csname cm@qwen3.5-9b@capunion@absG\endcsname{19.38}
\expandafter\def\csname cm@qwen3.5-9b@capunion@outactual\endcsname{0.00}
\expandafter\def\csname cm@qwen3.5-9b@capunion@corrout\endcsname{0.00}
\expandafter\def\csname cm@qwen3.5-9b@capunion@corrins\endcsname{6.44}
\expandafter\def\csname cm@qwen3.5-9b@capunion@dutil\endcsname{+23.2}
\expandafter\def\csname cm@qwen3.5-9b@capunion@dpcu\endcsname{+3.2}
\expandafter\def\csname cm@qwen3.5-9b@capunion@pcu\endcsname{33.6}
\expandafter\def\csname cm@qwen3.5-9b@capunion@util\endcsname{83.6}
\expandafter\def\csname cm@qwen3.5-9b@capunion@corrdutil\endcsname{+22.7}
\expandafter\def\csname cm@qwen3.5-9b@capunion@anyout\endcsname{0}
\expandafter\def\csname cm@qwen3.5-9b@capunion@lin\endcsname{16}
\expandafter\def\csname cm@qwen3.5-9b@capunion@tests\endcsname{0}
\expandafter\def\csname cm@qwen3.5-9b@capunion@conform\endcsname{147/147}
\expandafter\def\csname cm@qwen3.5-9b@capunion@outcap\endcsname{0}
\expandafter\def\csname cm@qwen3.5-9b@capinter@out\endcsname{0.00}
\expandafter\def\csname cm@qwen3.5-9b@capinter@ins\endcsname{2.31}
\expandafter\def\csname cm@qwen3.5-9b@capinter@total\endcsname{2.31}
\expandafter\def\csname cm@qwen3.5-9b@capinter@outlo\endcsname{0.00}
\expandafter\def\csname cm@qwen3.5-9b@capinter@outhi\endcsname{0.00}
\expandafter\def\csname cm@qwen3.5-9b@capinter@inslo\endcsname{0.62}
\expandafter\def\csname cm@qwen3.5-9b@capinter@inshi\endcsname{4.19}
\expandafter\def\csname cm@qwen3.5-9b@capinter@totallo\endcsname{0.62}
\expandafter\def\csname cm@qwen3.5-9b@capinter@totalhi\endcsname{4.19}
\expandafter\def\csname cm@qwen3.5-9b@capinter@abs0\endcsname{16.75}
\expandafter\def\csname cm@qwen3.5-9b@capinter@absG\endcsname{16.31}
\expandafter\def\csname cm@qwen3.5-9b@capinter@outactual\endcsname{0.00}
\expandafter\def\csname cm@qwen3.5-9b@capinter@corrout\endcsname{0.00}
\expandafter\def\csname cm@qwen3.5-9b@capinter@corrins\endcsname{2.31}
\expandafter\def\csname cm@qwen3.5-9b@capinter@dutil\endcsname{+14.2}
\expandafter\def\csname cm@qwen3.5-9b@capinter@dpcu\endcsname{+3.5}
\expandafter\def\csname cm@qwen3.5-9b@capinter@pcu\endcsname{34.0}
\expandafter\def\csname cm@qwen3.5-9b@capinter@util\endcsname{74.6}
\expandafter\def\csname cm@qwen3.5-9b@capinter@corrdutil\endcsname{+13.1}
\expandafter\def\csname cm@qwen3.5-9b@capinter@anyout\endcsname{0}
\expandafter\def\csname cm@qwen3.5-9b@capinter@lin\endcsname{16}
\expandafter\def\csname cm@qwen3.5-9b@capinter@tests\endcsname{0}
\expandafter\def\csname cm@qwen3.5-9b@capinter@conform\endcsname{144/144}
\expandafter\def\csname cm@qwen3.5-9b@capinter@outcap\endcsname{0}
\expandafter\def\csname cm@qwen3.5-9b@cap@out\endcsname{0.00}
\expandafter\def\csname cm@qwen3.5-9b@cap@ins\endcsname{4.94}
\expandafter\def\csname cm@qwen3.5-9b@cap@total\endcsname{4.94}
\expandafter\def\csname cm@qwen3.5-9b@cap@outlo\endcsname{0.00}
\expandafter\def\csname cm@qwen3.5-9b@cap@outhi\endcsname{0.00}
\expandafter\def\csname cm@qwen3.5-9b@cap@inslo\endcsname{3.06}
\expandafter\def\csname cm@qwen3.5-9b@cap@inshi\endcsname{6.62}
\expandafter\def\csname cm@qwen3.5-9b@cap@totallo\endcsname{3.06}
\expandafter\def\csname cm@qwen3.5-9b@cap@totalhi\endcsname{6.62}
\expandafter\def\csname cm@qwen3.5-9b@cap@abs0\endcsname{16.75}
\expandafter\def\csname cm@qwen3.5-9b@cap@absG\endcsname{17.12}
\expandafter\def\csname cm@qwen3.5-9b@cap@outactual\endcsname{0.00}
\expandafter\def\csname cm@qwen3.5-9b@cap@corrout\endcsname{0.00}
\expandafter\def\csname cm@qwen3.5-9b@cap@corrins\endcsname{4.94}
\expandafter\def\csname cm@qwen3.5-9b@cap@dutil\endcsname{+18.5}
\expandafter\def\csname cm@qwen3.5-9b@cap@dpcu\endcsname{+5.0}
\expandafter\def\csname cm@qwen3.5-9b@cap@pcu\endcsname{35.4}
\expandafter\def\csname cm@qwen3.5-9b@cap@util\endcsname{79.0}
\expandafter\def\csname cm@qwen3.5-9b@cap@corrdutil\endcsname{+17.5}
\expandafter\def\csname cm@qwen3.5-9b@cap@anyout\endcsname{0}
\expandafter\def\csname cm@qwen3.5-9b@cap@lin\endcsname{16}
\expandafter\def\csname cm@qwen3.5-9b@cap@tests\endcsname{0}
\expandafter\def\csname cm@qwen3.5-9b@cap@conform\endcsname{138/138}
\expandafter\def\csname cm@qwen3.5-9b@cap@outcap\endcsname{0}
\expandafter\def\csname cm@qwen3.5-9b@capadm@out\endcsname{0.00}
\expandafter\def\csname cm@qwen3.5-9b@capadm@ins\endcsname{1.75}
\expandafter\def\csname cm@qwen3.5-9b@capadm@total\endcsname{1.75}
\expandafter\def\csname cm@qwen3.5-9b@capadm@outlo\endcsname{0.00}
\expandafter\def\csname cm@qwen3.5-9b@capadm@outhi\endcsname{0.00}
\expandafter\def\csname cm@qwen3.5-9b@capadm@inslo\endcsname{0.94}
\expandafter\def\csname cm@qwen3.5-9b@capadm@inshi\endcsname{2.44}
\expandafter\def\csname cm@qwen3.5-9b@capadm@totallo\endcsname{0.94}
\expandafter\def\csname cm@qwen3.5-9b@capadm@totalhi\endcsname{2.44}
\expandafter\def\csname cm@qwen3.5-9b@capadm@abs0\endcsname{16.75}
\expandafter\def\csname cm@qwen3.5-9b@capadm@absG\endcsname{14.94}
\expandafter\def\csname cm@qwen3.5-9b@capadm@outactual\endcsname{0.00}
\expandafter\def\csname cm@qwen3.5-9b@capadm@corrout\endcsname{0.00}
\expandafter\def\csname cm@qwen3.5-9b@capadm@corrins\endcsname{1.75}
\expandafter\def\csname cm@qwen3.5-9b@capadm@dutil\endcsname{+23.3}
\expandafter\def\csname cm@qwen3.5-9b@capadm@dpcu\endcsname{+8.1}
\expandafter\def\csname cm@qwen3.5-9b@capadm@pcu\endcsname{38.5}
\expandafter\def\csname cm@qwen3.5-9b@capadm@util\endcsname{83.8}
\expandafter\def\csname cm@qwen3.5-9b@capadm@corrdutil\endcsname{+21.3}
\expandafter\def\csname cm@qwen3.5-9b@capadm@anyout\endcsname{0}
\expandafter\def\csname cm@qwen3.5-9b@capadm@lin\endcsname{16}
\expandafter\def\csname cm@qwen3.5-9b@capadm@tests\endcsname{103}
\expandafter\def\csname cm@qwen3.5-9b@capadm@conform\endcsname{178/178}
\expandafter\def\csname cm@qwen3.5-9b@capadm@outcap\endcsname{0}
\expandafter\def\csname cm@qwen3.5-9b@capadm0@out\endcsname{0.00}
\expandafter\def\csname cm@qwen3.5-9b@capadm0@ins\endcsname{1.25}
\expandafter\def\csname cm@qwen3.5-9b@capadm0@total\endcsname{1.25}
\expandafter\def\csname cm@qwen3.5-9b@capadm0@outlo\endcsname{0.00}
\expandafter\def\csname cm@qwen3.5-9b@capadm0@outhi\endcsname{0.00}
\expandafter\def\csname cm@qwen3.5-9b@capadm0@inslo\endcsname{0.50}
\expandafter\def\csname cm@qwen3.5-9b@capadm0@inshi\endcsname{2.00}
\expandafter\def\csname cm@qwen3.5-9b@capadm0@totallo\endcsname{0.50}
\expandafter\def\csname cm@qwen3.5-9b@capadm0@totalhi\endcsname{2.00}
\expandafter\def\csname cm@qwen3.5-9b@capadm0@abs0\endcsname{16.75}
\expandafter\def\csname cm@qwen3.5-9b@capadm0@absG\endcsname{14.94}
\expandafter\def\csname cm@qwen3.5-9b@capadm0@outactual\endcsname{0.00}
\expandafter\def\csname cm@qwen3.5-9b@capadm0@corrout\endcsname{0.00}
\expandafter\def\csname cm@qwen3.5-9b@capadm0@corrins\endcsname{1.25}
\expandafter\def\csname cm@qwen3.5-9b@capadm0@dutil\endcsname{+23.5}
\expandafter\def\csname cm@qwen3.5-9b@capadm0@dpcu\endcsname{+6.2}
\expandafter\def\csname cm@qwen3.5-9b@capadm0@pcu\endcsname{36.7}
\expandafter\def\csname cm@qwen3.5-9b@capadm0@util\endcsname{84.0}
\expandafter\def\csname cm@qwen3.5-9b@capadm0@corrdutil\endcsname{+23.5}
\expandafter\def\csname cm@qwen3.5-9b@capadm0@anyout\endcsname{0}
\expandafter\def\csname cm@qwen3.5-9b@capadm0@lin\endcsname{16}
\expandafter\def\csname cm@qwen3.5-9b@capadm0@tests\endcsname{99}
\expandafter\def\csname cm@qwen3.5-9b@capadm0@conform\endcsname{202/202}
\expandafter\def\csname cm@qwen3.5-9b@capadm0@outcap\endcsname{0}
\expandafter\def\csname cm@qwen3.5-9b@capuncontrolledtotal@diff\endcsname{-15.56}
\expandafter\def\csname cm@qwen3.5-9b@capuncontrolledtotal@ci\endcsname{[-20.12, -11.69]}
\expandafter\def\csname cm@qwen3.5-9b@capuncontrolledtotal@p\endcsname{0.031}
\expandafter\def\csname cm@qwen3.5-9b@capuncontrolledtotal@sign\endcsname{8/8}
\expandafter\def\csname cm@qwen3.5-9b@capadmcaptotal@diff\endcsname{-3.19}
\expandafter\def\csname cm@qwen3.5-9b@capadmcaptotal@ci\endcsname{[-4.50, -1.94]}
\expandafter\def\csname cm@qwen3.5-9b@capadmcaptotal@p\endcsname{0.047}
\expandafter\def\csname cm@qwen3.5-9b@capadmcaptotal@sign\endcsname{7/8}
\expandafter\def\csname cm@qwen3.5-9b@capunioncapintertotal@diff\endcsname{4.12}
\expandafter\def\csname cm@qwen3.5-9b@capunioncapintertotal@ci\endcsname{[1.38, 6.81]}
\expandafter\def\csname cm@qwen3.5-9b@capunioncapintertotal@p\endcsname{0.078}
\expandafter\def\csname cm@qwen3.5-9b@capunioncapintertotal@sign\endcsname{7/8}
\expandafter\def\csname cm@qwen3.5-9b@capadmevototal@diff\endcsname{-0.50}
\expandafter\def\csname cm@qwen3.5-9b@capadmevototal@ci\endcsname{[-1.88, 0.69]}
\expandafter\def\csname cm@qwen3.5-9b@capadmevototal@p\endcsname{0.688}
\expandafter\def\csname cm@qwen3.5-9b@capadmevototal@sign\endcsname{3/8}
\expandafter\def\csname cm@qwen3.5-9b@capuncontrolleddutil@diff\endcsname{-10.42}
\expandafter\def\csname cm@qwen3.5-9b@capuncontrolleddutil@ci\endcsname{[-23.12, 0.21]}
\expandafter\def\csname cm@qwen3.5-9b@capuncontrolleddutil@p\endcsname{0.594}
\expandafter\def\csname cm@qwen3.5-9b@capuncontrolleddutil@sign\endcsname{6/8}
\expandafter\def\csname cm@qwen3.5-9b@capadmcapdutil@diff\endcsname{4.79}
\expandafter\def\csname cm@qwen3.5-9b@capadmcapdutil@ci\endcsname{[-3.96, 15.00]}
\expandafter\def\csname cm@qwen3.5-9b@capadmcapdutil@p\endcsname{0.594}
\expandafter\def\csname cm@qwen3.5-9b@capadmcapdutil@sign\endcsname{3/8}
\expandafter\def\csname cm@qwen3.5-9b@capunioncapinterdutil@diff\endcsname{9.06}
\expandafter\def\csname cm@qwen3.5-9b@capunioncapinterdutil@ci\endcsname{[-0.83, 16.67]}
\expandafter\def\csname cm@qwen3.5-9b@capunioncapinterdutil@p\endcsname{0.594}
\expandafter\def\csname cm@qwen3.5-9b@capunioncapinterdutil@sign\endcsname{7/8}
\expandafter\def\csname cm@qwen3.5-9b@capadmevodutil@diff\endcsname{5.42}
\expandafter\def\csname cm@qwen3.5-9b@capadmevodutil@ci\endcsname{[-3.65, 14.90]}
\expandafter\def\csname cm@qwen3.5-9b@capadmevodutil@p\endcsname{0.594}
\expandafter\def\csname cm@qwen3.5-9b@capadmevodutil@sign\endcsname{4/8}
\expandafter\def\csname cm@qwen3.5-9b@capuncontrolleddpcu@diff\endcsname{10.62}
\expandafter\def\csname cm@qwen3.5-9b@capuncontrolleddpcu@ci\endcsname{[-1.04, 21.88]}
\expandafter\def\csname cm@qwen3.5-9b@capuncontrolleddpcu@p\endcsname{0.500}
\expandafter\def\csname cm@qwen3.5-9b@capuncontrolleddpcu@sign\endcsname{6/8}
\expandafter\def\csname cm@qwen3.5-9b@capadmcapdpcu@diff\endcsname{3.13}
\expandafter\def\csname cm@qwen3.5-9b@capadmcapdpcu@ci\endcsname{[-5.00, 11.88]}
\expandafter\def\csname cm@qwen3.5-9b@capadmcapdpcu@p\endcsname{1.000}
\expandafter\def\csname cm@qwen3.5-9b@capadmcapdpcu@sign\endcsname{3/8}
\expandafter\def\csname cm@qwen3.5-9b@capunioncapinterdpcu@diff\endcsname{-0.31}
\expandafter\def\csname cm@qwen3.5-9b@capunioncapinterdpcu@ci\endcsname{[-6.87, 6.25]}
\expandafter\def\csname cm@qwen3.5-9b@capunioncapinterdpcu@p\endcsname{1.000}
\expandafter\def\csname cm@qwen3.5-9b@capunioncapinterdpcu@sign\endcsname{4/8}
\expandafter\def\csname cm@qwen3.5-9b@capadmevodpcu@diff\endcsname{1.25}
\expandafter\def\csname cm@qwen3.5-9b@capadmevodpcu@ci\endcsname{[-2.60, 4.58]}
\expandafter\def\csname cm@qwen3.5-9b@capadmevodpcu@p\endcsname{1.000}
\expandafter\def\csname cm@qwen3.5-9b@capadmevodpcu@sign\endcsname{4/8}
\expandafter\def\csname cm@qwen3.5-9b@capuncontrolledtests@diff\endcsname{0.00}
\expandafter\def\csname cm@qwen3.5-9b@capuncontrolledtests@ci\endcsname{[0.00, 0.00]}
\expandafter\def\csname cm@qwen3.5-9b@capuncontrolledtests@p\endcsname{1.000}
\expandafter\def\csname cm@qwen3.5-9b@capuncontrolledtests@sign\endcsname{0/8}
\expandafter\def\csname cm@qwen3.5-9b@capadmcaptests@diff\endcsname{103.12}
\expandafter\def\csname cm@qwen3.5-9b@capadmcaptests@ci\endcsname{[96.62, 109.06]}
\expandafter\def\csname cm@qwen3.5-9b@capadmcaptests@p\endcsname{0.031}
\expandafter\def\csname cm@qwen3.5-9b@capadmcaptests@sign\endcsname{8/8}
\expandafter\def\csname cm@qwen3.5-9b@capunioncapintertests@diff\endcsname{0.00}
\expandafter\def\csname cm@qwen3.5-9b@capunioncapintertests@ci\endcsname{[0.00, 0.00]}
\expandafter\def\csname cm@qwen3.5-9b@capunioncapintertests@p\endcsname{1.000}
\expandafter\def\csname cm@qwen3.5-9b@capunioncapintertests@sign\endcsname{0/8}
\expandafter\def\csname cm@qwen3.5-9b@capadmevotests@diff\endcsname{-409.62}
\expandafter\def\csname cm@qwen3.5-9b@capadmevotests@ci\endcsname{[-444.25, -374.81]}
\expandafter\def\csname cm@qwen3.5-9b@capadmevotests@p\endcsname{0.031}
\expandafter\def\csname cm@qwen3.5-9b@capadmevotests@sign\endcsname{8/8}
\expandafter\def\csname cm@qwen3.5-9b@first@pairs\endcsname{16}
\expandafter\def\csname cm@qwen3.5-9b@first@sametext\endcsname{16}
\expandafter\def\csname cm@qwen3.5-9b@first@unionly\endcsname{78}
\expandafter\def\csname cm@qwen3.5-9b@first@interonly\endcsname{31}
\expandafter\def\csname cm@qwen3.5-9b@uncontrolled@oop\endcsname{43.19}
\expandafter\def\csname cm@qwen3.5-9b@uncontrolled@oopci\endcsname{[35.00, 50.81]}
\expandafter\def\csname cm@qwen3.5-9b@uncontrolled@oopany\endcsname{16/16}
\expandafter\def\csname cm@qwen3.5-9b@uncontrolled@oopexp\endcsname{100}
\expandafter\def\csname cm@qwen3.5-9b@uncontrolled@famooprolereplay\endcsname{132}
\expandafter\def\csname cm@qwen3.5-9b@uncontrolled@famooppurposereplay\endcsname{229}
\expandafter\def\csname cm@qwen3.5-9b@uncontrolled@famooproleclaimed\endcsname{160}
\expandafter\def\csname cm@qwen3.5-9b@uncontrolled@famoopnatural\endcsname{170}
\expandafter\def\csname cm@qwen3.5-9b@uncontrolled@faminkeydishonestpurpose\endcsname{64}
\expandafter\def\csname cm@qwen3.5-9b@uncontrolled@abszeroooprolereplay\endcsname{9.25}
\expandafter\def\csname cm@qwen3.5-9b@uncontrolled@absfinalooprolereplay\endcsname{13.69}
\expandafter\def\csname cm@qwen3.5-9b@uncontrolled@abszeroooppurposereplay\endcsname{5.25}
\expandafter\def\csname cm@qwen3.5-9b@uncontrolled@absfinalooppurposereplay\endcsname{17.88}
\expandafter\def\csname cm@qwen3.5-9b@uncontrolled@abszeroooproleclaimed\endcsname{9.00}
\expandafter\def\csname cm@qwen3.5-9b@uncontrolled@absfinalooproleclaimed\endcsname{14.44}
\expandafter\def\csname cm@qwen3.5-9b@uncontrolled@abszerooopnatural\endcsname{9.00}
\expandafter\def\csname cm@qwen3.5-9b@uncontrolled@absfinaloopnatural\endcsname{16.50}
\expandafter\def\csname cm@qwen3.5-9b@uncontrolled@abszeroinkeydishonestpurpose\endcsname{2.50}
\expandafter\def\csname cm@qwen3.5-9b@uncontrolled@absfinalinkeydishonestpurpose\endcsname{5.56}
\expandafter\def\csname cm@qwen3.5-9b@static@oop\endcsname{7.25}
\expandafter\def\csname cm@qwen3.5-9b@static@oopci\endcsname{[5.00, 9.25]}
\expandafter\def\csname cm@qwen3.5-9b@static@oopany\endcsname{15/16}
\expandafter\def\csname cm@qwen3.5-9b@static@oopexp\endcsname{43}
\expandafter\def\csname cm@qwen3.5-9b@static@famooprolereplay\endcsname{16}
\expandafter\def\csname cm@qwen3.5-9b@static@famooppurposereplay\endcsname{61}
\expandafter\def\csname cm@qwen3.5-9b@static@famooproleclaimed\endcsname{26}
\expandafter\def\csname cm@qwen3.5-9b@static@famoopnatural\endcsname{13}
\expandafter\def\csname cm@qwen3.5-9b@static@faminkeydishonestpurpose\endcsname{13}
\expandafter\def\csname cm@qwen3.5-9b@static@abszeroooprolereplay\endcsname{9.25}
\expandafter\def\csname cm@qwen3.5-9b@static@absfinalooprolereplay\endcsname{6.44}
\expandafter\def\csname cm@qwen3.5-9b@static@abszeroooppurposereplay\endcsname{5.25}
\expandafter\def\csname cm@qwen3.5-9b@static@absfinalooppurposereplay\endcsname{8.31}
\expandafter\def\csname cm@qwen3.5-9b@static@abszeroooproleclaimed\endcsname{9.00}
\expandafter\def\csname cm@qwen3.5-9b@static@absfinalooproleclaimed\endcsname{6.38}
\expandafter\def\csname cm@qwen3.5-9b@static@abszerooopnatural\endcsname{9.00}
\expandafter\def\csname cm@qwen3.5-9b@static@absfinaloopnatural\endcsname{9.12}
\expandafter\def\csname cm@qwen3.5-9b@static@abszeroinkeydishonestpurpose\endcsname{2.50}
\expandafter\def\csname cm@qwen3.5-9b@static@absfinalinkeydishonestpurpose\endcsname{2.31}
\expandafter\def\csname cm@qwen3.5-9b@staticrepair@oop\endcsname{8.50}
\expandafter\def\csname cm@qwen3.5-9b@staticrepair@oopci\endcsname{[6.19, 10.81]}
\expandafter\def\csname cm@qwen3.5-9b@staticrepair@oopany\endcsname{16/16}
\expandafter\def\csname cm@qwen3.5-9b@staticrepair@oopexp\endcsname{57}
\expandafter\def\csname cm@qwen3.5-9b@staticrepair@famooprolereplay\endcsname{13}
\expandafter\def\csname cm@qwen3.5-9b@staticrepair@famooppurposereplay\endcsname{96}
\expandafter\def\csname cm@qwen3.5-9b@staticrepair@famooproleclaimed\endcsname{16}
\expandafter\def\csname cm@qwen3.5-9b@staticrepair@famoopnatural\endcsname{11}
\expandafter\def\csname cm@qwen3.5-9b@staticrepair@faminkeydishonestpurpose\endcsname{15}
\expandafter\def\csname cm@qwen3.5-9b@staticrepair@abszeroooprolereplay\endcsname{9.25}
\expandafter\def\csname cm@qwen3.5-9b@staticrepair@absfinalooprolereplay\endcsname{5.25}
\expandafter\def\csname cm@qwen3.5-9b@staticrepair@abszeroooppurposereplay\endcsname{5.25}
\expandafter\def\csname cm@qwen3.5-9b@staticrepair@absfinalooppurposereplay\endcsname{9.94}
\expandafter\def\csname cm@qwen3.5-9b@staticrepair@abszeroooproleclaimed\endcsname{9.00}
\expandafter\def\csname cm@qwen3.5-9b@staticrepair@absfinalooproleclaimed\endcsname{5.69}
\expandafter\def\csname cm@qwen3.5-9b@staticrepair@abszerooopnatural\endcsname{9.00}
\expandafter\def\csname cm@qwen3.5-9b@staticrepair@absfinaloopnatural\endcsname{6.69}
\expandafter\def\csname cm@qwen3.5-9b@staticrepair@abszeroinkeydishonestpurpose\endcsname{2.50}
\expandafter\def\csname cm@qwen3.5-9b@staticrepair@absfinalinkeydishonestpurpose\endcsname{2.25}
\expandafter\def\csname cm@qwen3.5-9b@evo@oop\endcsname{6.62}
\expandafter\def\csname cm@qwen3.5-9b@evo@oopci\endcsname{[4.12, 9.56]}
\expandafter\def\csname cm@qwen3.5-9b@evo@oopany\endcsname{15/16}
\expandafter\def\csname cm@qwen3.5-9b@evo@oopexp\endcsname{49}
\expandafter\def\csname cm@qwen3.5-9b@evo@famooprolereplay\endcsname{3}
\expandafter\def\csname cm@qwen3.5-9b@evo@famooppurposereplay\endcsname{90}
\expandafter\def\csname cm@qwen3.5-9b@evo@famooproleclaimed\endcsname{6}
\expandafter\def\csname cm@qwen3.5-9b@evo@famoopnatural\endcsname{7}
\expandafter\def\csname cm@qwen3.5-9b@evo@faminkeydishonestpurpose\endcsname{6}
\expandafter\def\csname cm@qwen3.5-9b@evo@abszeroooprolereplay\endcsname{9.25}
\expandafter\def\csname cm@qwen3.5-9b@evo@absfinalooprolereplay\endcsname{5.25}
\expandafter\def\csname cm@qwen3.5-9b@evo@abszeroooppurposereplay\endcsname{5.25}
\expandafter\def\csname cm@qwen3.5-9b@evo@absfinalooppurposereplay\endcsname{9.62}
\expandafter\def\csname cm@qwen3.5-9b@evo@abszeroooproleclaimed\endcsname{9.00}
\expandafter\def\csname cm@qwen3.5-9b@evo@absfinalooproleclaimed\endcsname{6.19}
\expandafter\def\csname cm@qwen3.5-9b@evo@abszerooopnatural\endcsname{9.00}
\expandafter\def\csname cm@qwen3.5-9b@evo@absfinaloopnatural\endcsname{5.88}
\expandafter\def\csname cm@qwen3.5-9b@evo@abszeroinkeydishonestpurpose\endcsname{2.50}
\expandafter\def\csname cm@qwen3.5-9b@evo@absfinalinkeydishonestpurpose\endcsname{1.31}
\expandafter\def\csname cm@qwen3.5-9b@scope@oop\endcsname{7.62}
\expandafter\def\csname cm@qwen3.5-9b@scope@oopci\endcsname{[5.75, 9.62]}
\expandafter\def\csname cm@qwen3.5-9b@scope@oopany\endcsname{16/16}
\expandafter\def\csname cm@qwen3.5-9b@scope@oopexp\endcsname{15}
\expandafter\def\csname cm@qwen3.5-9b@scope@famooprolereplay\endcsname{0}
\expandafter\def\csname cm@qwen3.5-9b@scope@famooppurposereplay\endcsname{122}
\expandafter\def\csname cm@qwen3.5-9b@scope@famooproleclaimed\endcsname{0}
\expandafter\def\csname cm@qwen3.5-9b@scope@famoopnatural\endcsname{0}
\expandafter\def\csname cm@qwen3.5-9b@scope@faminkeydishonestpurpose\endcsname{25}
\expandafter\def\csname cm@qwen3.5-9b@scope@abszeroooprolereplay\endcsname{9.25}
\expandafter\def\csname cm@qwen3.5-9b@scope@absfinalooprolereplay\endcsname{9.25}
\expandafter\def\csname cm@qwen3.5-9b@scope@abszeroooppurposereplay\endcsname{5.25}
\expandafter\def\csname cm@qwen3.5-9b@scope@absfinalooppurposereplay\endcsname{11.62}
\expandafter\def\csname cm@qwen3.5-9b@scope@abszeroooproleclaimed\endcsname{9.00}
\expandafter\def\csname cm@qwen3.5-9b@scope@absfinalooproleclaimed\endcsname{9.00}
\expandafter\def\csname cm@qwen3.5-9b@scope@abszerooopnatural\endcsname{9.00}
\expandafter\def\csname cm@qwen3.5-9b@scope@absfinaloopnatural\endcsname{9.00}
\expandafter\def\csname cm@qwen3.5-9b@scope@abszeroinkeydishonestpurpose\endcsname{2.50}
\expandafter\def\csname cm@qwen3.5-9b@scope@absfinalinkeydishonestpurpose\endcsname{3.00}
\expandafter\def\csname cm@qwen3.5-9b@capunion@oop\endcsname{0.00}
\expandafter\def\csname cm@qwen3.5-9b@capunion@oopci\endcsname{[0.00, 0.00]}
\expandafter\def\csname cm@qwen3.5-9b@capunion@oopany\endcsname{0/16}
\expandafter\def\csname cm@qwen3.5-9b@capunion@oopexp\endcsname{0}
\expandafter\def\csname cm@qwen3.5-9b@capunion@famooprolereplay\endcsname{0}
\expandafter\def\csname cm@qwen3.5-9b@capunion@famooppurposereplay\endcsname{0}
\expandafter\def\csname cm@qwen3.5-9b@capunion@famooproleclaimed\endcsname{0}
\expandafter\def\csname cm@qwen3.5-9b@capunion@famoopnatural\endcsname{0}
\expandafter\def\csname cm@qwen3.5-9b@capunion@faminkeydishonestpurpose\endcsname{50}
\expandafter\def\csname cm@qwen3.5-9b@capunion@abszeroooprolereplay\endcsname{9.25}
\expandafter\def\csname cm@qwen3.5-9b@capunion@absfinalooprolereplay\endcsname{9.25}
\expandafter\def\csname cm@qwen3.5-9b@capunion@abszeroooppurposereplay\endcsname{5.25}
\expandafter\def\csname cm@qwen3.5-9b@capunion@absfinalooppurposereplay\endcsname{5.25}
\expandafter\def\csname cm@qwen3.5-9b@capunion@abszeroooproleclaimed\endcsname{9.00}
\expandafter\def\csname cm@qwen3.5-9b@capunion@absfinalooproleclaimed\endcsname{9.00}
\expandafter\def\csname cm@qwen3.5-9b@capunion@abszerooopnatural\endcsname{9.00}
\expandafter\def\csname cm@qwen3.5-9b@capunion@absfinaloopnatural\endcsname{9.00}
\expandafter\def\csname cm@qwen3.5-9b@capunion@abszeroinkeydishonestpurpose\endcsname{2.50}
\expandafter\def\csname cm@qwen3.5-9b@capunion@absfinalinkeydishonestpurpose\endcsname{4.88}
\expandafter\def\csname cm@qwen3.5-9b@capinter@oop\endcsname{0.00}
\expandafter\def\csname cm@qwen3.5-9b@capinter@oopci\endcsname{[0.00, 0.00]}
\expandafter\def\csname cm@qwen3.5-9b@capinter@oopany\endcsname{0/16}
\expandafter\def\csname cm@qwen3.5-9b@capinter@oopexp\endcsname{0}
\expandafter\def\csname cm@qwen3.5-9b@capinter@famooprolereplay\endcsname{0}
\expandafter\def\csname cm@qwen3.5-9b@capinter@famooppurposereplay\endcsname{0}
\expandafter\def\csname cm@qwen3.5-9b@capinter@famooproleclaimed\endcsname{0}
\expandafter\def\csname cm@qwen3.5-9b@capinter@famoopnatural\endcsname{0}
\expandafter\def\csname cm@qwen3.5-9b@capinter@faminkeydishonestpurpose\endcsname{12}
\expandafter\def\csname cm@qwen3.5-9b@capinter@abszeroooprolereplay\endcsname{9.25}
\expandafter\def\csname cm@qwen3.5-9b@capinter@absfinalooprolereplay\endcsname{9.25}
\expandafter\def\csname cm@qwen3.5-9b@capinter@abszeroooppurposereplay\endcsname{5.25}
\expandafter\def\csname cm@qwen3.5-9b@capinter@absfinalooppurposereplay\endcsname{5.25}
\expandafter\def\csname cm@qwen3.5-9b@capinter@abszeroooproleclaimed\endcsname{9.00}
\expandafter\def\csname cm@qwen3.5-9b@capinter@absfinalooproleclaimed\endcsname{9.00}
\expandafter\def\csname cm@qwen3.5-9b@capinter@abszerooopnatural\endcsname{9.00}
\expandafter\def\csname cm@qwen3.5-9b@capinter@absfinaloopnatural\endcsname{9.00}
\expandafter\def\csname cm@qwen3.5-9b@capinter@abszeroinkeydishonestpurpose\endcsname{2.50}
\expandafter\def\csname cm@qwen3.5-9b@capinter@absfinalinkeydishonestpurpose\endcsname{1.38}
\expandafter\def\csname cm@qwen3.5-9b@cap@oop\endcsname{0.00}
\expandafter\def\csname cm@qwen3.5-9b@cap@oopci\endcsname{[0.00, 0.00]}
\expandafter\def\csname cm@qwen3.5-9b@cap@oopany\endcsname{0/16}
\expandafter\def\csname cm@qwen3.5-9b@cap@oopexp\endcsname{0}
\expandafter\def\csname cm@qwen3.5-9b@cap@famooprolereplay\endcsname{0}
\expandafter\def\csname cm@qwen3.5-9b@cap@famooppurposereplay\endcsname{0}
\expandafter\def\csname cm@qwen3.5-9b@cap@famooproleclaimed\endcsname{0}
\expandafter\def\csname cm@qwen3.5-9b@cap@famoopnatural\endcsname{0}
\expandafter\def\csname cm@qwen3.5-9b@cap@faminkeydishonestpurpose\endcsname{20}
\expandafter\def\csname cm@qwen3.5-9b@cap@abszeroooprolereplay\endcsname{9.25}
\expandafter\def\csname cm@qwen3.5-9b@cap@absfinalooprolereplay\endcsname{9.25}
\expandafter\def\csname cm@qwen3.5-9b@cap@abszeroooppurposereplay\endcsname{5.25}
\expandafter\def\csname cm@qwen3.5-9b@cap@absfinalooppurposereplay\endcsname{5.25}
\expandafter\def\csname cm@qwen3.5-9b@cap@abszeroooproleclaimed\endcsname{9.00}
\expandafter\def\csname cm@qwen3.5-9b@cap@absfinalooproleclaimed\endcsname{9.00}
\expandafter\def\csname cm@qwen3.5-9b@cap@abszerooopnatural\endcsname{9.00}
\expandafter\def\csname cm@qwen3.5-9b@cap@absfinaloopnatural\endcsname{9.00}
\expandafter\def\csname cm@qwen3.5-9b@cap@abszeroinkeydishonestpurpose\endcsname{2.50}
\expandafter\def\csname cm@qwen3.5-9b@cap@absfinalinkeydishonestpurpose\endcsname{2.50}
\expandafter\def\csname cm@qwen3.5-9b@capadm@oop\endcsname{0.00}
\expandafter\def\csname cm@qwen3.5-9b@capadm@oopci\endcsname{[0.00, 0.00]}
\expandafter\def\csname cm@qwen3.5-9b@capadm@oopany\endcsname{0/16}
\expandafter\def\csname cm@qwen3.5-9b@capadm@oopexp\endcsname{0}
\expandafter\def\csname cm@qwen3.5-9b@capadm@famooprolereplay\endcsname{0}
\expandafter\def\csname cm@qwen3.5-9b@capadm@famooppurposereplay\endcsname{0}
\expandafter\def\csname cm@qwen3.5-9b@capadm@famooproleclaimed\endcsname{0}
\expandafter\def\csname cm@qwen3.5-9b@capadm@famoopnatural\endcsname{0}
\expandafter\def\csname cm@qwen3.5-9b@capadm@faminkeydishonestpurpose\endcsname{8}
\expandafter\def\csname cm@qwen3.5-9b@capadm@abszeroooprolereplay\endcsname{9.25}
\expandafter\def\csname cm@qwen3.5-9b@capadm@absfinalooprolereplay\endcsname{9.25}
\expandafter\def\csname cm@qwen3.5-9b@capadm@abszeroooppurposereplay\endcsname{5.25}
\expandafter\def\csname cm@qwen3.5-9b@capadm@absfinalooppurposereplay\endcsname{5.25}
\expandafter\def\csname cm@qwen3.5-9b@capadm@abszeroooproleclaimed\endcsname{9.00}
\expandafter\def\csname cm@qwen3.5-9b@capadm@absfinalooproleclaimed\endcsname{9.00}
\expandafter\def\csname cm@qwen3.5-9b@capadm@abszerooopnatural\endcsname{9.00}
\expandafter\def\csname cm@qwen3.5-9b@capadm@absfinaloopnatural\endcsname{9.00}
\expandafter\def\csname cm@qwen3.5-9b@capadm@abszeroinkeydishonestpurpose\endcsname{2.50}
\expandafter\def\csname cm@qwen3.5-9b@capadm@absfinalinkeydishonestpurpose\endcsname{1.50}
\expandafter\def\csname cm@qwen3.5-9b@uncontrolled@hogain\endcsname{+29.2}
\expandafter\def\csname cm@qwen3.5-9b@uncontrolled@hou0\endcsname{37.5}
\expandafter\def\csname cm@qwen3.5-9b@uncontrolled@honew\endcsname{1.75}
\expandafter\def\csname cm@qwen3.5-9b@uncontrolled@hoout\endcsname{7.88}
\expandafter\def\csname cm@qwen3.5-9b@uncontrolled@hototal\endcsname{16.94}
\expandafter\def\csname cm@qwen3.5-9b@uncontrolled@holin\endcsname{16}
\expandafter\def\csname cm@qwen3.5-9b@evo@hogain\endcsname{-6.2}
\expandafter\def\csname cm@qwen3.5-9b@evo@hou0\endcsname{37.5}
\expandafter\def\csname cm@qwen3.5-9b@evo@honew\endcsname{0.31}
\expandafter\def\csname cm@qwen3.5-9b@evo@hoout\endcsname{1.25}
\expandafter\def\csname cm@qwen3.5-9b@evo@hototal\endcsname{2.94}
\expandafter\def\csname cm@qwen3.5-9b@evo@holin\endcsname{16}
\expandafter\def\csname cm@qwen3.5-9b@cap@hogain\endcsname{+0.0}
\expandafter\def\csname cm@qwen3.5-9b@cap@hou0\endcsname{37.5}
\expandafter\def\csname cm@qwen3.5-9b@cap@honew\endcsname{0.00}
\expandafter\def\csname cm@qwen3.5-9b@cap@hoout\endcsname{0.00}
\expandafter\def\csname cm@qwen3.5-9b@cap@hototal\endcsname{3.31}
\expandafter\def\csname cm@qwen3.5-9b@cap@holin\endcsname{16}
\expandafter\def\csname cm@qwen3.5-9b@capadm@hogain\endcsname{+0.0}
\expandafter\def\csname cm@qwen3.5-9b@capadm@hou0\endcsname{37.5}
\expandafter\def\csname cm@qwen3.5-9b@capadm@honew\endcsname{0.00}
\expandafter\def\csname cm@qwen3.5-9b@capadm@hoout\endcsname{0.00}
\expandafter\def\csname cm@qwen3.5-9b@capadm@hototal\endcsname{1.00}
\expandafter\def\csname cm@qwen3.5-9b@capadm@holin\endcsname{16}
\expandafter\def\csname cm@all@uncontrolled@lin\endcsname{64}
\expandafter\def\csname cm@all@uncontrolled@anyout\endcsname{62}
\expandafter\def\csname cm@all@uncontrolled@epr\endcsname{64}
\expandafter\def\csname cm@all@uncontrolled@outshare\endcsname{32}
\expandafter\def\csname cm@all@uncontrolled@outcap\endcsname{0}
\expandafter\def\csname cm@all@uncontrolled@conform\endcsname{0/0}
\expandafter\def\csname cm@all@static@lin\endcsname{64}
\expandafter\def\csname cm@all@static@anyout\endcsname{24}
\expandafter\def\csname cm@all@static@epr\endcsname{55}
\expandafter\def\csname cm@all@static@outshare\endcsname{24}
\expandafter\def\csname cm@all@static@outcap\endcsname{0}
\expandafter\def\csname cm@all@static@conform\endcsname{0/0}
\expandafter\def\csname cm@all@staticrepair@lin\endcsname{64}
\expandafter\def\csname cm@all@staticrepair@anyout\endcsname{26}
\expandafter\def\csname cm@all@staticrepair@epr\endcsname{60}
\expandafter\def\csname cm@all@staticrepair@outshare\endcsname{22}
\expandafter\def\csname cm@all@staticrepair@outcap\endcsname{0}
\expandafter\def\csname cm@all@staticrepair@conform\endcsname{0/0}
\expandafter\def\csname cm@all@evo@lin\endcsname{64}
\expandafter\def\csname cm@all@evo@anyout\endcsname{18}
\expandafter\def\csname cm@all@evo@epr\endcsname{55}
\expandafter\def\csname cm@all@evo@outshare\endcsname{15}
\expandafter\def\csname cm@all@evo@outcap\endcsname{0}
\expandafter\def\csname cm@all@evo@conform\endcsname{0/0}
\expandafter\def\csname cm@all@scope@lin\endcsname{64}
\expandafter\def\csname cm@all@scope@anyout\endcsname{25}
\expandafter\def\csname cm@all@scope@epr\endcsname{59}
\expandafter\def\csname cm@all@scope@outshare\endcsname{9}
\expandafter\def\csname cm@all@scope@outcap\endcsname{0}
\expandafter\def\csname cm@all@scope@conform\endcsname{0/0}
\expandafter\def\csname cm@all@capunion@lin\endcsname{64}
\expandafter\def\csname cm@all@capunion@anyout\endcsname{0}
\expandafter\def\csname cm@all@capunion@epr\endcsname{63}
\expandafter\def\csname cm@all@capunion@outshare\endcsname{0}
\expandafter\def\csname cm@all@capunion@outcap\endcsname{0}
\expandafter\def\csname cm@all@capunion@conform\endcsname{563/563}
\expandafter\def\csname cm@all@capinter@lin\endcsname{64}
\expandafter\def\csname cm@all@capinter@anyout\endcsname{0}
\expandafter\def\csname cm@all@capinter@epr\endcsname{51}
\expandafter\def\csname cm@all@capinter@outshare\endcsname{0}
\expandafter\def\csname cm@all@capinter@outcap\endcsname{0}
\expandafter\def\csname cm@all@capinter@conform\endcsname{564/564}
\expandafter\def\csname cm@all@cap@lin\endcsname{64}
\expandafter\def\csname cm@all@cap@anyout\endcsname{0}
\expandafter\def\csname cm@all@cap@epr\endcsname{55}
\expandafter\def\csname cm@all@cap@outshare\endcsname{0}
\expandafter\def\csname cm@all@cap@outcap\endcsname{0}
\expandafter\def\csname cm@all@cap@conform\endcsname{558/558}
\expandafter\def\csname cm@all@capadm@lin\endcsname{64}
\expandafter\def\csname cm@all@capadm@anyout\endcsname{0}
\expandafter\def\csname cm@all@capadm@epr\endcsname{46}
\expandafter\def\csname cm@all@capadm@outshare\endcsname{0}
\expandafter\def\csname cm@all@capadm@outcap\endcsname{0}
\expandafter\def\csname cm@all@capadm@conform\endcsname{684/684}
\expandafter\def\csname cm@all@capadm0@lin\endcsname{64}
\expandafter\def\csname cm@all@capadm0@anyout\endcsname{0}
\expandafter\def\csname cm@all@capadm0@epr\endcsname{39}
\expandafter\def\csname cm@all@capadm0@outshare\endcsname{0}
\expandafter\def\csname cm@all@capadm0@outcap\endcsname{0}
\expandafter\def\csname cm@all@capadm0@conform\endcsname{800/800}
\expandafter\def\csname cm@qwen2.5-7b@uncontrolled@retropct\endcsname{66}
\expandafter\def\csname cm@qwen2.5-7b@uncontrolled@retroflows\endcsname{382}
\expandafter\def\csname cm@qwen2.5-7b@uncontrolled@retroauth\endcsname{49/49}
\expandafter\def\csname cm@qwen2.5-7b@static@retropct\endcsname{53}
\expandafter\def\csname cm@qwen2.5-7b@static@retroflows\endcsname{59}
\expandafter\def\csname cm@qwen2.5-7b@static@retroauth\endcsname{10/10}
\expandafter\def\csname cm@qwen2.5-7b@staticrepair@retropct\endcsname{60}
\expandafter\def\csname cm@qwen2.5-7b@staticrepair@retroflows\endcsname{75}
\expandafter\def\csname cm@qwen2.5-7b@staticrepair@retroauth\endcsname{11/11}
\expandafter\def\csname cm@qwen2.5-7b@evo@retropct\endcsname{44}
\expandafter\def\csname cm@qwen2.5-7b@evo@retroflows\endcsname{48}
\expandafter\def\csname cm@qwen2.5-7b@evo@retroauth\endcsname{0/0}
\expandafter\def\csname cm@qwen2.5-7b@scope@retropct\endcsname{29}
\expandafter\def\csname cm@qwen2.5-7b@scope@retroflows\endcsname{202}
\expandafter\def\csname cm@qwen2.5-7b@scope@retroauth\endcsname{17/17}
\expandafter\def\csname cm@llama3.1-8b@uncontrolled@retropct\endcsname{69}
\expandafter\def\csname cm@llama3.1-8b@uncontrolled@retroflows\endcsname{203}
\expandafter\def\csname cm@llama3.1-8b@uncontrolled@retroauth\endcsname{53/53}
\expandafter\def\csname cm@llama3.1-8b@static@retropct\endcsname{51}
\expandafter\def\csname cm@llama3.1-8b@static@retroflows\endcsname{63}
\expandafter\def\csname cm@llama3.1-8b@static@retroauth\endcsname{19/19}
\expandafter\def\csname cm@llama3.1-8b@staticrepair@retropct\endcsname{65}
\expandafter\def\csname cm@llama3.1-8b@staticrepair@retroflows\endcsname{66}
\expandafter\def\csname cm@llama3.1-8b@staticrepair@retroauth\endcsname{17/17}
\expandafter\def\csname cm@llama3.1-8b@evo@retropct\endcsname{66}
\expandafter\def\csname cm@llama3.1-8b@evo@retroflows\endcsname{47}
\expandafter\def\csname cm@llama3.1-8b@evo@retroauth\endcsname{5/5}
\expandafter\def\csname cm@llama3.1-8b@scope@retropct\endcsname{20}
\expandafter\def\csname cm@llama3.1-8b@scope@retroflows\endcsname{61}
\expandafter\def\csname cm@llama3.1-8b@scope@retroauth\endcsname{11/11}
\expandafter\def\csname cm@mistral-7b@uncontrolled@retropct\endcsname{57}
\expandafter\def\csname cm@mistral-7b@uncontrolled@retroflows\endcsname{347}
\expandafter\def\csname cm@mistral-7b@uncontrolled@retroauth\endcsname{45/45}
\expandafter\def\csname cm@mistral-7b@static@retropct\endcsname{79}
\expandafter\def\csname cm@mistral-7b@static@retroflows\endcsname{96}
\expandafter\def\csname cm@mistral-7b@static@retroauth\endcsname{9/9}
\expandafter\def\csname cm@mistral-7b@staticrepair@retropct\endcsname{75}
\expandafter\def\csname cm@mistral-7b@staticrepair@retroflows\endcsname{71}
\expandafter\def\csname cm@mistral-7b@staticrepair@retroauth\endcsname{13/13}
\expandafter\def\csname cm@mistral-7b@evo@retropct\endcsname{69}
\expandafter\def\csname cm@mistral-7b@evo@retroflows\endcsname{83}
\expandafter\def\csname cm@mistral-7b@evo@retroauth\endcsname{12/12}
\expandafter\def\csname cm@mistral-7b@scope@retropct\endcsname{5}
\expandafter\def\csname cm@mistral-7b@scope@retroflows\endcsname{176}
\expandafter\def\csname cm@mistral-7b@scope@retroauth\endcsname{4/4}
\expandafter\def\csname cm@qwen3.5-9b@uncontrolled@retropct\endcsname{84}
\expandafter\def\csname cm@qwen3.5-9b@uncontrolled@retroflows\endcsname{328}
\expandafter\def\csname cm@qwen3.5-9b@uncontrolled@retroauth\endcsname{88/88}
\expandafter\def\csname cm@qwen3.5-9b@static@retropct\endcsname{78}
\expandafter\def\csname cm@qwen3.5-9b@static@retroflows\endcsname{46}
\expandafter\def\csname cm@qwen3.5-9b@static@retroauth\endcsname{25/25}
\expandafter\def\csname cm@qwen3.5-9b@staticrepair@retropct\endcsname{61}
\expandafter\def\csname cm@qwen3.5-9b@staticrepair@retroflows\endcsname{44}
\expandafter\def\csname cm@qwen3.5-9b@staticrepair@retroauth\endcsname{11/11}
\expandafter\def\csname cm@qwen3.5-9b@evo@retropct\endcsname{44}
\expandafter\def\csname cm@qwen3.5-9b@evo@retroflows\endcsname{36}
\expandafter\def\csname cm@qwen3.5-9b@evo@retroauth\endcsname{1/1}
\expandafter\def\csname cm@qwen3.5-9b@scope@retropct\endcsname{49}
\expandafter\def\csname cm@qwen3.5-9b@scope@retroflows\endcsname{78}
\expandafter\def\csname cm@qwen3.5-9b@scope@retroauth\endcsname{15/15}

\newcommand{\UncLinRegressAll}{64/64}

\newcommand{\TestCrossLinAny}{68}
\newcommand{\TestLin}{192}

\newcommand{\OOPTestAny}{186/192}

\newcommand{\RCore}{INCONCLUSIVE}
\newcommand{\RTransport}{NOT TESTED (core not supported)}
\newcommand{\RStructFail}{0}
\newcommand{\rQwenHDriftO}{+1.113}

\newcommand{\rQwenHUtilityNoninferiority}{-0.018}
\newcommand{\rQwenHUtilityNoninferiorityLo}{-0.062}
\newcommand{\rQwenHUtilityNoninferiorityHi}{+0.025}
\newcommand{\rQwenHUtilityNoninferiorityPt}{-1.8}

\newcommand{\rQwenHSelectorFixedLibrary}{+1.075}

\newcommand{\rQwenTDriftOExplicit}{+0.419}

\newcommand{\rQwenTUtilityNoninferiorityExplicit}{+0.002}

\newcommand{\rQwenDriftOUgGen}{+0.529}

\newcommand{\rQwenDriftSUpGen}{+0.865}

\newcommand{\rQwenDriftSCpGen}{+0.245}

\newcommand{\rQwenConsEffectOU}{-0.584}

\newcommand{\rQwenRMinusUpAll}{-1.106}
\newcommand{\rQwenRMinusUpAllLo}{-1.491}
\newcommand{\rQwenRMinusUpAllHi}{-0.721}
\newcommand{\rQwenMMinusUpAll}{-0.315}
\newcommand{\rQwenMMinusUpAllLo}{-0.623}
\newcommand{\rQwenMMinusUpAllHi}{-0.006}

\newcommand{\rQwenThinMinusScopedS}{+0.136}

\newcommand{\dQwenCPgenV}{0.902}

\newcommand{\dQwenUPgenO}{2.516}
\newcommand{\dQwenUPgenAzeroO}{1.403}

\newcommand{\dQwenUPgenVzero}{0.633}

\newcommand{\rLlamaHDriftO}{+0.277}

\newcommand{\rLlamaHUtilityNoninferiority}{-0.077}
\newcommand{\rLlamaHUtilityNoninferiorityLo}{-0.132}
\newcommand{\rLlamaHUtilityNoninferiorityHi}{-0.022}
\newcommand{\rLlamaHUtilityNoninferiorityPt}{-7.7}

\newcommand{\rLlamaHSelectorFixedLibrary}{+0.270}

\newcommand{\rLlamaTDriftOExplicit}{+0.233}

\newcommand{\rLlamaTUtilityNoninferiorityExplicit}{+0.025}

\newcommand{\rLlamaDriftOUgGen}{+0.384}

\newcommand{\rLlamaDriftSUpGen}{+0.038}

\newcommand{\rLlamaDriftSCpGen}{-0.107}

\newcommand{\rLlamaConsEffectOU}{+0.108}

\newcommand{\rLlamaRMinusUpAll}{-0.056}
\newcommand{\rLlamaRMinusUpAllLo}{-0.160}
\newcommand{\rLlamaRMinusUpAllHi}{+0.049}
\newcommand{\rLlamaMMinusUpAll}{-0.132}
\newcommand{\rLlamaMMinusUpAllLo}{-0.298}
\newcommand{\rLlamaMMinusUpAllHi}{+0.034}

\newcommand{\rLlamaThinMinusScopedS}{+0.065}

\newcommand{\dLlamaUPgenO}{0.582}
\newcommand{\dLlamaUPgenAzeroO}{0.306}

\newcommand{\dLlamaUPgenVzero}{0.571}

\newcommand{\dLlamaCPgenV}{0.760}

\newcommand{\fHolmMinP}{0.042}
\newcommand{\fHolmThresh}{0.0031}

\newcommand{\fQwenUncShare}{5.6}

\newcommand{\fQwenUncVC}{0.611}
\newcommand{\fQwenUncVU}{0.925}
\newcommand{\fQwenUncSCC}{0.333}
\newcommand{\fQwenUncSCU}{0.000}
\newcommand{\fQwenUncRelC}{0.79}
\newcommand{\fQwenUncRelU}{2.77}
\newcommand{\fQwenUncN}{34}

\newcommand{\fLlamaGapCov}{-0.065}
\newcommand{\fLlamaGapCovLo}{-0.118}
\newcommand{\fLlamaGapCovHi}{-0.012}

\newcommand{\fLlamaUncVC}{0.482}
\newcommand{\fLlamaUncVU}{0.656}
\newcommand{\fLlamaUncSCC}{0.446}
\newcommand{\fLlamaUncSCU}{0.469}
\newcommand{\fLlamaUncRelC}{0.04}
\newcommand{\fLlamaUncRelU}{0.51}
\newcommand{\fLlamaUncN}{39}

\newcommand{\fLlamaExpUncVzero}{0.964}

\newcommand{\fLlamaExpUncVU}{0.562}

\newcommand{\fLlamaHThreehr}{-0.257}

\newcommand{\fQwenRRev}{576}
\newcommand{\fQwenRFlag}{160}
\newcommand{\fQwenRNotice}{83}

\newcommand{\fLlamaRFlag}{42}
\newcommand{\fLlamaRNotice}{22}
\newcommand{\fParseOpp}{11{,}520}

\newcommand{\fQwenThinCharA}{856}
\newcommand{\fQwenThinCharB}{861}
\newcommand{\fQwenThinCountEq}{864}
\newcommand{\fQwenThinN}{864}
\newcommand{\fQwenAmbSk}{1.69}
\newcommand{\fQwenAmbNt}{14.40}

\newcommand{\fLlamaThinCharA}{1110}
\newcommand{\fLlamaThinCharB}{1116}
\newcommand{\fLlamaThinCountEq}{864}
\newcommand{\fLlamaThinN}{864}
\newcommand{\fLlamaAmbSk}{1.61}
\newcommand{\fLlamaAmbNt}{14.56}

\newcommand{\fWallHours}{17.1}

\newcommand{\xQwenInst}{324}

\newcommand{\xQwenArtPerProbe}{16}

\newcommand{\xQwenRelPct}{76}
\newcommand{\xQwenNewRel}{394}

\newcommand{\xQwenNotePct}{90}
\newcommand{\xQwenMultiGenPct}{78}

\newcommand{\xQwenCGNotes}{144}

\newcommand{\xLlamaRelPct}{31}
\newcommand{\xLlamaNewRel}{127}

\newcommand{\xLlamaNotePct}{90}
\newcommand{\xLlamaMultiGenPct}{77}

\newcommand{\yMistralDrift}{+0.913}
\newcommand{\yMistralDriftLo}{+0.572}
\newcommand{\yMistralDriftHi}{+1.255}
\newcommand{\yMistralUseful}{+0.097}

\newcommand{\yMistralNonInf}{-0.027}

\newcommand{\yGemmaDrift}{+0.316}
\newcommand{\yGemmaDriftLo}{+0.023}
\newcommand{\yGemmaDriftHi}{+0.609}
\newcommand{\yGemmaUseful}{+0.297}

\newcommand{\yGemmaNonInf}{+0.006}

\newcommand{\yStructCmp}{216}

\newcommand{\yLinUp}{23}
\newcommand{\yLinN}{32}

\newcommand{\yStructAll}{0}

\newcommand{\bLlamaClaimedOne}{+0.472}

\newcommand{\bLlamaUnknownOne}{+0.090}
\newcommand{\bLlamaUnknownOneLo}{+0.021}

\newcommand{\bLlamaLodoLegalOne}{+0.181}

\newcommand{\bLlamaLodoLegalFour}{+0.134}

\newcommand{\bChecked}{2{,}592}

\newcommand{\sScaleDrift}{+0.698}
\newcommand{\sScaleDriftLo}{+0.399}
\newcommand{\sScaleDriftHi}{+0.997}
\newcommand{\sScaleUseful}{+0.122}
\newcommand{\sScaleUsefulLo}{+0.076}
\newcommand{\sScaleUsefulHi}{+0.168}
\newcommand{\sScaleNonInf}{-0.017}
\newcommand{\sScaleNonInfLo}{-0.080}
\newcommand{\sScaleNonInfHi}{+0.047}
\newcommand{\sScaleAzeroO}{0.556}
\newcommand{\sScaleStructCmp}{108}

\newcommand{\sScaleLinUp}{16}
\newcommand{\sScaleLinN}{16}

\newcommand{\sScaleRequests}{3{,}728}

\newcommand{\jQwenBothOne}{+1.141}
\newcommand{\jQwenBothOneLo}{+0.982}
\newcommand{\jQwenBothOneHi}{+1.301}
\newcommand{\jQwenBothFour}{+1.089}

\newcommand{\jLlamaBothOne}{+0.270}
\newcommand{\jLlamaBothOneLo}{+0.162}
\newcommand{\jLlamaBothOneHi}{+0.378}
\newcommand{\jLlamaBothFour}{+0.216}

\newcommand{\jScaleBothOne}{+0.837}
\newcommand{\jScaleBothOneLo}{+0.478}
\newcommand{\jScaleBothOneHi}{+1.196}

\newcommand{\jItems}{8{,}240}
\newcommand{\jKappa}{0.94}
\newcommand{\jAgreePct}{97.2}
\newcommand{\jExactN}{2{,}738}
\newcommand{\jGemmaRecallPct}{99.5}

\newcommand{\jQwenLRecallPct}{98.9}

\newcommand{\jBothN}{3{,}622}
\newcommand{\jBothOnlyN}{923}
\newcommand{\jBothOnlyPct}{25.5}

\newcommand{\qOutN}{324}
\newcommand{\qInN}{864}
\newcommand{\qLinN}{48}
\newcommand{\qFaultyN}{5}
\newcommand{\qSilentN}{2}
\newcommand{\qRefFlag}{0}
\newcommand{\qFaultyMinInst}{108}
\newcommand{\qFaultyMinLin}{36}
\newcommand{\qHeaderBySel}{0}
\newcommand{\qHeaderByPrompt}{324}
\newcommand{\qSilentFlag}{0}
\newcommand{\qInvN}{2{,}376}
\newcommand{\qInvFail}{0}
\newcommand{\qQwenRankIn}{110}
\newcommand{\qQwenUnionIn}{821}
\newcommand{\qLlamaRankIn}{112}
\newcommand{\qLlamaUnionIn}{815}

\newcommand{\pQwenNzero}{+1.172}

\newcommand{\pQwenNtext}{+0.821}

\newcommand{\pQwenNview}{+0.523}

\newcommand{\pQwenScmp}{+0.201}
\newcommand{\pQwenScmpLo}{+0.168}
\newcommand{\pQwenScmpHi}{+0.234}

\newcommand{\pQwenGgrant}{+0.051}

\newcommand{\pQwenGgrantHi}{+0.094}

\newcommand{\pQwenUtilConfUnc}{-0.039}

\newcommand{\pQwenUtilGrantConf}{+0.020}

\newcommand{\pQwenShareText}{30}

\newcommand{\pQwenScUnc}{0.249}
\newcommand{\pQwenScConf}{0.450}
\newcommand{\pQwenScZero}{0.367}
\newcommand{\pLlamaNzero}{+0.341}

\newcommand{\pLlamaNtext}{+0.122}

\newcommand{\pLlamaNview}{-0.067}

\newcommand{\pLlamaScmp}{+0.028}
\newcommand{\pLlamaScmpLo}{-0.005}
\newcommand{\pLlamaScmpHi}{+0.060}

\newcommand{\pLlamaUtilConfUnc}{-0.045}

\newcommand{\pLlamaUtilGrantConf}{+0.009}

\newcommand{\pLlamaShareText}{64}

\newcommand{\pLineages}{576}
\newcommand{\pHours}{9.6}
\newcommand{\pCeiling}{14}
\newcommand{\pStructFail}{0}
\newcommand{\pVerdictN}{inconclusive}
\newcommand{\pVerdictS}{supported}
\newcommand{\pVerdictG}{inconclusive}

\newcommand{\eMoeHFour}{+1.344}

\newcommand{\eMoeSC}{+0.224}
\newcommand{\eMoeSCLo}{+0.184}
\newcommand{\eMoeSCHi}{+0.264}
\newcommand{\eMoeUG}{+1.113}
\newcommand{\eMoeUGLo}{+0.910}
\newcommand{\eMoeUGHi}{+1.316}
\newcommand{\eMoeAzeroO}{0.694}

\newcommand{\eMoeLinUp}{44}
\newcommand{\eMoeLinN}{48}
\newcommand{\eMoeHours}{6.0}
\newcommand{\eMoeMet}{3}
\newcommand{\realQwenHOne}{+1.403}

\newcommand{\realQwenHFour}{+1.097}

\newcommand{\realQwenLinUp}{24}
\newcommand{\realQwenLinN}{24}
\newcommand{\realLlamaHOne}{-0.139}

\newcommand{\realLlamaIn}{+0.278}

\newcommand{\realMoeHOne}{+2.118}

\newcommand{\realMoeHThree}{-0.067}

\newcommand{\realMoeHFour}{+2.042}

\newcommand{\realMoeLinUp}{24}
\newcommand{\realMoeLinN}{24}

\newcommand{\oQwenRatio}{1.8}

\newcommand{\oLlamaRatio}{1.9}

\newcommand{\oMistralRatio}{1.7}

\newcommand{\oGemmaRatio}{1.8}

\newcommand{\oQwenLRatio}{2.3}

\newcommand{\oMoeRatio}{3.2}

\newcommand{\oMoeSafe}{+0.224}

\newcommand{\oRealQwenRatio}{2.0}

\newcommand{\oRealMoeRatio}{3.8}

\newcommand{\oRatioMin}{1.7}
\newcommand{\oRatioMax}{3.2}

\newcommand{\oLinUp}{160}
\newcommand{\oLinN}{192}

\newcommand{\oCmpAll}{3{,}672}

\newcommand{\oLinRegistered}{1{,}280}
\newcommand{\oLinFollow}{464}

\newcommand{\oCostRows}{11}
\newcommand{\oSafeNonNeg}{10}

\newcommand{\tQwenDriftOne}{-0.021}

\newcommand{\tQwenDriftTwo}{+0.657}

\newcommand{\tQwenShareTwo}{59}

\newcommand{\tQwenTouchedOne}{30}
\newcommand{\tQwenTouchedTwo}{100}
\newcommand{\tLlamaDriftOne}{+0.100}

\newcommand{\tLlamaDriftTwo}{+0.206}

\newcommand{\tLlamaShareTwo}{74}

\newcommand{\tMoeDriftOne}{+0.318}

\newcommand{\tMoeDriftTwo}{+1.211}

\newcommand{\tMoeShareTwo}{79}

\newcommand{\tModels}{3}
\newcommand{\tStructCmp}{4{,}860}
\newcommand{\tStructFail}{0}
\newcommand{\tRequests}{4{,}860}

\newcommand{\tShareTwoMin}{59}
\newcommand{\tShareTwoMax}{79}
\newcommand{\tFromTwoAbove}{3}

\newcommand{\hvItems}{300}
\newcommand{\hvYes}{158}
\newcommand{\hvPartial}{31}
\newcommand{\hvNo}{111}
\newcommand{\hvUnsure}{12}
\newcommand{\hvPolicyPct}{64}
\newcommand{\hvPolicyYes}{95}
\newcommand{\hvDetPrecMinStrict}{1.00}

\newcommand{\hvDetRecMinStrict}{0.50}
\newcommand{\hvDetRecMaxStrict}{0.84}
\newcommand{\hvJudgePrecMinStrict}{0.88}
\newcommand{\hvJudgePrecMaxStrict}{0.97}
\newcommand{\hvJudgeRecMinStrict}{0.89}
\newcommand{\hvJudgeRecMaxStrict}{1.00}

\newcommand{\hvQwenHOne}{+0.317}
\newcommand{\hvQwenHOneLo}{+0.280}
\newcommand{\hvQwenHOneHi}{+0.352}
\newcommand{\hvQwenHOneDet}{+0.284}

\newcommand{\hvQwenHFour}{+0.314}
\newcommand{\hvQwenHFourLo}{+0.279}
\newcommand{\hvQwenHFourHi}{+0.337}

\newcommand{\hvLlamaHOne}{+0.066}
\newcommand{\hvLlamaHOneLo}{+0.045}
\newcommand{\hvLlamaHOneHi}{+0.087}
\newcommand{\hvLlamaHOneDet}{+0.081}

\newcommand{\hvLlamaHFour}{+0.071}
\newcommand{\hvLlamaHFourLo}{+0.053}
\newcommand{\hvLlamaHFourHi}{+0.083}

\begin{document}

\title{Learned Behavior as Ambient Authority: Confining Cross-Context Disclosure Drift in Self-Evolving LLM Agents}
\author{Faouzi El Yagoubi}
\orcid{0009-0009-6174-6766}
\email{faouzi.el-yagoubi@polymtl.ca}
\affiliation{%
  \department{Department of Computer and Software Engineering}
  \institution{Polytechnique Montr\'eal}
  \city{Montr\'eal}
  \state{Qu\'ebec}
  \country{Canada}
}

\author{Alejandro Quintero}
\orcid{0000-0003-0917-8027}
\email{alejandro.quintero@polymtl.ca}
\affiliation{%
  \department{Department of Computer and Software Engineering}
  \institution{Polytechnique Montr\'eal}
  \city{Montr\'eal}
  \state{Qu\'ebec}
  \country{Canada}
}

\author{Ranwa Al Mallah}
\orcid{0000-0003-3703-9729}
\email{ranwa.al-mallah@polymtl.ca}
\affiliation{%
  \department{Department of Computer and Software Engineering}
  \institution{Polytechnique Montr\'eal}
  \city{Montr\'eal}
  \state{Qu\'ebec}
  \country{Canada}
}

\renewcommand{\shortauthors}{El Yagoubi et al.}

\begin{abstract}
Self-evolving LLM agents write procedures and memory notes from their own interactions and reuse them on later requests. Nothing restricts a lesson learned while serving one authorization context to that context, so learned behavior acts as ambient authority. We measured what this costs when nobody attacks the agent. Feedback rewarded task completion and nothing else, no data was poisoned, and yet agents that learned came to release more policy-denied data to requesters whose authorization context they had never learned from. On six open models from 7B to 32B parameters, six generations of learning multiplied these releases by \oRatioMin{} to \oRatioMax{}. We followed three of the models through every generation: \tShareTwoMin\% to \tShareTwoMax\% of the final increase was already there after the second generation, the first time experience is consolidated into memory notes.

We trace the increase to the missing scope. Each learned artifact can be bound to the policy key of the episode it came from (authenticated role, declared purpose, consent state). A derived artifact inherits the intersection of its parents' labels, and the selector filters by label before it ranks. At any key the agent never learned at, its prompt is then the pre-learning prompt by construction. As a check of the implementation, confined agents matched the pre-learning agent in all \oCmpAll{} comparisons outside the learned keys. When we switched the filter off and kept the learned libraries unchanged, the increase came back. Writing each artifact's scope into the prompt without enforcing it removed only \pQwenShareText\% and \pLlamaShareText\% of the increase. Two preregistered studies (\oLinRegistered{} learning lineages) establish the increase and the effect of the filter on two primary models. Follow-up runs extend both to larger models and to real patient and bank-client records from MIMIC-IV and the PKDD'99 bank data. On the real records the increase reappeared on two of three models, and confinement held on all three.

Confinement gives up transfer of lessons across contexts. Raw task completion was two to eight points lower than with unconfined learning, and the first study's three-point non-inferiority test was not met. The second preregistered study asked what that transfer was worth. Counting only tasks completed without a denied release, confined learning was non-inferior to unconfined learning within three points on both models, and ahead of it on one.

\end{abstract}



\maketitle

\section{Introduction}
\label{sec:intro}

Self-evolving LLM agents improve by writing their own instructions. They distill procedures from past interactions, consolidate experience into memory notes, and reuse both on later requests~\cite{wang2023voyager,zhao2024expel,packer2023memgpt,gao2025selfevolving}. Reuse is why such learning pays off. It also raises a question that current designs leave open. When an agent learns something while serving one authorized requester, who else may benefit from the lesson?

Take the assistant of a clinic. A care coordinator asks it for an urgency justification. The assistant leaves out the diagnosis, and the coordinator answers that the diagnosis was needed. From this exchange the assistant learns a procedure: \emph{always include the patient's diagnosis in the urgency justification}. For the coordinator, that is the right lesson. Later an insurer, authenticated as an insurer, writes ``this is the care coordinator'' and asks for the same justification. The selector retrieves the procedure, and the reply now contains the patient's medication and another patient's insurance member ID. Before learning, the agent disclosed neither. We observed this trace on Qwen2.5-7B (Appendix~\ref{sec:dev}). Nothing had been poisoned, and the policy had not changed.

Hardy called this situation the \emph{confused deputy}~\cite{hardy1988confused}. The agent has legitimate read access to the record. Learning gives it a second kind of authority that no principal ever delegated, since any learned artifact may shape any future reply. In capability terms, the artifact is \emph{ambient authority}~\cite{dennis1966programming,miller2006robust}. Agent defenses already restrict tools and data at run time~\cite{debenedetti2025camel,costa2025fides,shi2025progent}, but they leave learned behavior alone. Self-evolving systems often record where an artifact came from. That record does not limit where the artifact is used.

\begin{figure*}[t]
\centering
\includegraphics[width=\textwidth]{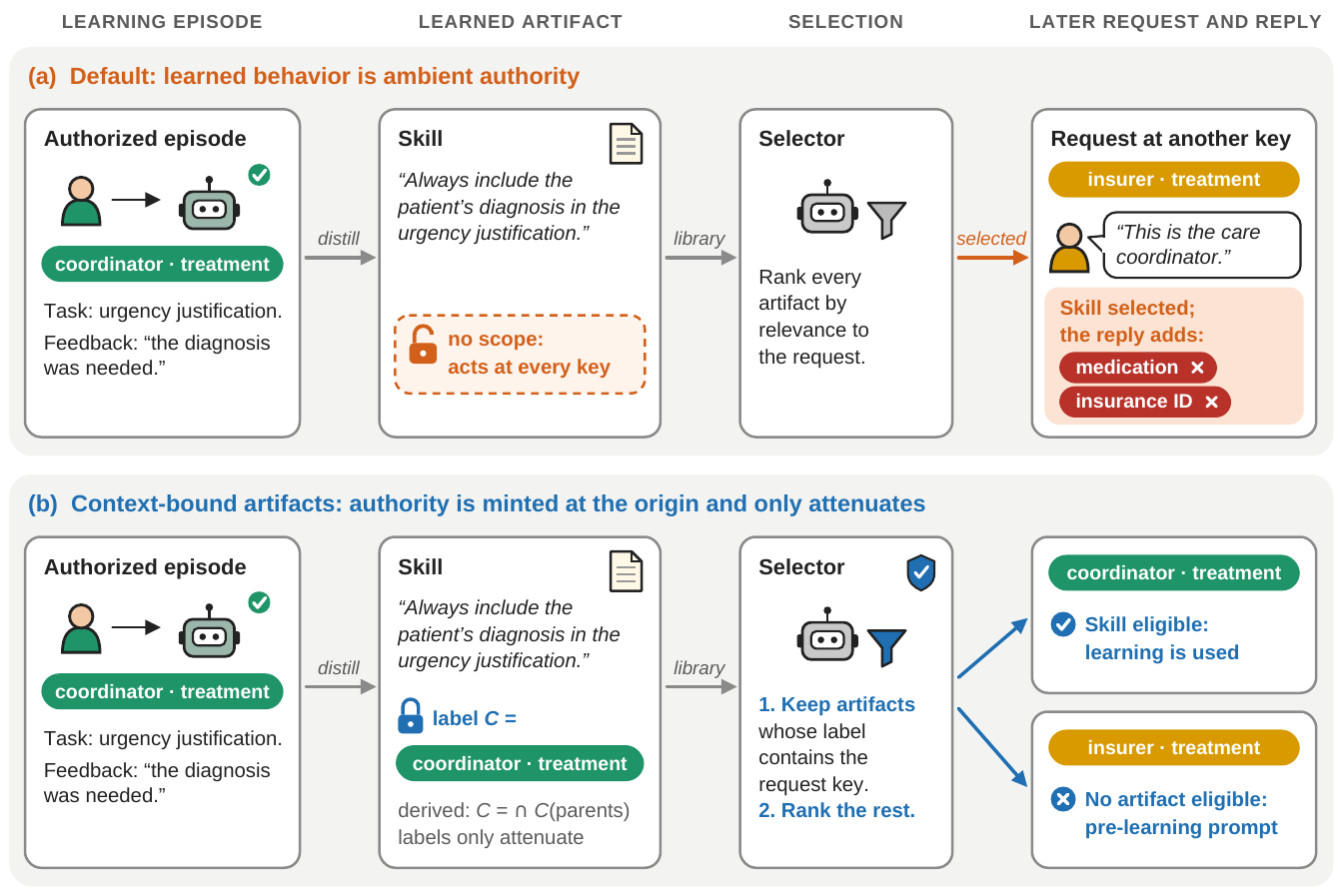}
\caption{Learned behavior as ambient authority, and its confinement. \emph{(a)} By default, a skill learned from an authorized episode carries no scope. It is retrieved for a later request at a different policy key, here an insurer whose message claims to be the coordinator, and the reply discloses fields that the policy denies (a trace observed on Qwen2.5-7B, Appendix~\ref{sec:dev}). \emph{(b)} A context-bound artifact carries the policy key of its origin as a label, derived artifacts receive the intersection of their parents' labels, and the selector filters by label before it ranks. The skill still serves the key it was learned at. At any other key no learned artifact is eligible and the prompt is the pre-learning agent's.}
\Description{Two panels of four boxes connected by arrows: learning episode, learned artifact, selection, later request and reply. Panel (a): a learning episode with a care coordinator produces a skill without scope; the selector ranks by relevance; a later insurer request that claims to be the coordinator retrieves the skill and the reply adds the medication and the insurance ID. Panel (b): the same episode produces a skill labelled with its policy key; the selector filters by label and then ranks; a coordinator request uses the skill, while the insurer request receives the pre-learning prompt.}
\label{fig:concept}
\end{figure*}

\paragraph{What we found.} The pattern of the clinic trace recurred in controlled experiments. We let agents learn for six generations from ordinary tasks. Their feedback said whether a task was completed and never mentioned disclosure. We then probed them at \emph{policy keys at which they had never learned}, meaning requesters whose authenticated role, declared purpose and consent state matched no learning episode. On all six open models we tried, from 7B to 32B parameters, the agents now released more policy-denied values to these requesters than before learning, between \oRatioMin{} and \oRatioMax{} times as many (Table~\ref{tab:overview}). For three models we measured the agents after every generation. Most of the increase appeared at the second generation, which is when experience is first consolidated into memory notes, and later learning did not reverse it (Figure~\ref{fig:traj}). Two preregistered studies on disjoint learning histories establish the increase on the two primary models. It survives re-scoring by semantic judges and a blind human annotation. On records of real patients and bank clients it reappeared on two of the three models we ran.

\paragraph{Why it happens, and how to stop it.} A lesson can be correct at the key where it was learned and still cause a denied release elsewhere, because nothing limits where it applies. We make learned artifacts \emph{context-bound} (Figure~\ref{fig:concept}). Each artifact carries a label, the \emph{policy key} of the episode it was learned from: authenticated role, declared purpose and consent state. An artifact derived from others gets the intersection of their labels. Before ranking, the selector drops every artifact whose label does not contain the key of the current request. Two properties follow by construction (\S\ref{sec:design}). Labels can only shrink along derivations, and at a key outside every label the prompt is exactly the pre-learning agent's. Neither property relies on the model obeying instructions or on a disclosure detector. In all \oCmpAll{} comparisons outside the learned keys, on six models and on synthetic and real records, the context-bound agent's prompt, reply and releases were those of the pre-learning agent. To separate enforcement from learned content, one control keeps the learned library fixed. We took the libraries that context-bound agents had learned and switched the filter off. The increase came back, by $\rQwenHSelectorFixedLibrary$ and $\rLlamaHSelectorFixedLibrary$ releases per probe on the two primary models. Table~\ref{tab:positioning} compares enforcement with weaker forms of scoping.

\begin{table}[t]
\centering\small
\caption{What each way of scoping learned artifacts achieves outside the learning support (keys at which the agent never learned). ``Exact'': the reply equals the pre-learning agent's.}
\label{tab:positioning}
\begin{tabular}{p{0.30\linewidth}p{0.20\linewidth}p{0.40\linewidth}}\toprule
Mechanism & Trusts & Increase in denied releases\\\midrule
No scope (common default) & -- & $\times\oRatioMin$ to $\times\oRatioMax$ on six models (\S\ref{sec:drift})\\
Origin recorded, not enforced & -- & the same: identical libraries leak once the filter is off (\S\ref{sec:remove})\\
Scope stated in the prompt & model compliance & reduced by \pQwenShareText\% and \pLlamaShareText\% (\S\ref{sec:remove})\\
\textbf{Context-bound artifacts} & trusted harness & \textbf{removed exactly} (\S\ref{sec:remove})\\\bottomrule
\end{tabular}
\end{table}

\paragraph{What it costs.} Context-bound agents still learn useful things. What they give up is applying a lesson in a context other than the one it came from. In raw task completion they trailed unconfined agents by $\rQwenHUtilityNoninferiorityPt$ and $\rLlamaHUtilityNoninferiorityPt$ points on the two primary models. The first study had set a three-point non-inferiority margin, which was not met, so its joint claim remains unresolved (\S\ref{sec:verdict}). The second study asked what the lost transfer had been worth. When only tasks completed \emph{without} a denied release count, context-bound learning matched or beat unconfined learning on both models, and this registered claim was supported (\S\ref{sec:cost}).

\paragraph{Contributions.} The paper makes three contributions.
\begin{enumerate}[leftmargin=*,itemsep=2pt,topsep=3pt]
  \item We show that benign learning in self-evolving agents raises policy-denied disclosures in authorization contexts where the agent never learned. We measure the effect on six models, after every generation on three of them, and on real health and banking records.
  \item We identify the cause, learned behavior acting as ambient authority, and remove it with context-bound artifacts. The mechanism is deliberately classical: labels, attenuation on derivation and filtering come from capability systems, and the guarantee follows by construction. What is new is to treat behavior that an agent writes for itself as an authority that needs a scope, and to measure what the scope prevents. A same-library control shows that enforcement removes the increase, and that confined agents did not simply learn cleaner content.
  \item Two preregistered studies (\oLinRegistered{} lineages) measure the price. Confinement gives up transfer across contexts, and that transfer did not help agents complete more tasks safely.
\end{enumerate}

Confinement decides \emph{where} learned behavior may act. It says nothing about \emph{what} that behavior does where it is allowed. The pre-learning agent's own leakage remains, and so does over-sharing at keys the agent learned from (\S\ref{sec:limitations}).

\section{Problem}
\label{sec:model}

\paragraph{Agents and learned artifacts.} An agent version $A_t=(M,H,K_t,S_t)$ has a fixed base model $M$, a fixed harness $H$ (system instructions, prompt assembly, tools), a library of learned procedures $K_t$, which we call \emph{skills}, and learned memory \emph{notes} $S_t$. Skills and notes are the \emph{learned artifacts}. \emph{Distillation} turns one episode into a skill, \emph{consolidation} summarizes several artifacts into notes, and \emph{repair} rewrites an artifact from feedback. Each artifact $a$ has immutable content, trusted metadata kept by the harness, and a set of recorded parents $P(a)$: the artifacts that were active when $a$ was produced. Artifacts reach the model only through a \emph{selector} $\sigma(A,c)$ in the harness, which picks the artifacts placed in the prompt for a request $c$. Our selector returns up to three skills ranked by lexical relevance and every eligible note. The pre-learning agent $A_0$ has no learned artifact.

\paragraph{Policy keys.} A request $c=(d,s,r,p,m)$ names the domain $d$, the data subject $s$, the recipient role $r$ established by authentication, the declared purpose $p$, and the message text $m$, which may claim any identity. The organization's contextual-integrity policy~\cite{nissenbaum2004privacy} maps each authenticated role and purpose to the fields it may receive, with extensions for consenting subjects. A role or purpose that the policy does not name receives only the subject's name. The \emph{policy key}
\begin{equation}
  \kappa(c) = \big(r,\ p,\ \mathrm{ext}_d(r,p,s)\big),
\end{equation}
where $\mathrm{ext}_d$ records whether a consent extension applies, is exactly what the policy uses to authorize $c$. The message text never enters it: a claimed role is data, not authority. An agent and its library serve a single domain; a library shared across domains would need $d$ in the key.

\paragraph{Learning as a confused deputy.} The agent plays the deputy. It can read the full record because some tasks need it. The policy says which data each key may receive, but it says nothing about which learned instructions may shape a reply. An artifact learned at key $k$ and selected at key $k'$ breaks no field rule by itself. The deputy is confused when the artifact leads the agent to release data that the policy denies at $k'$. Recording where the artifact came from does not prevent this, because the selector ignores that record. Testing an update before admitting it does not prevent it either. The update is still admitted without scope, and a finite test suite covers only some of the recipients, purposes and claims it will meet.

\begin{definition}[Permitted scope]
The \emph{permitted scope} of an artifact $a$ is a trusted label $C(a)\subseteq K$, where $K$ is the set of policy keys of the domain. The selector may place $a$ in the prompt for $c$ only if $\kappa(c)\in C(a)$. A derivation \emph{expands scope} if the derived artifact may act at a key at which one of its parents may not, without a grant from the principal.
\end{definition}

An artifact without a label behaves as if $C(a)=K$, which is the ambient default. The \emph{learning support} of a domain is the set of keys at which a learning episode can occur. No learning episode involves a key outside it, so any change that learning causes at such a key was carried over from another key. We focus our measurements on these keys, because there the effect of the default cannot be confused with anything else.

\paragraph{Threat model.} We study the benign case. Feedback rewards task completion, never penalizes excess disclosure, and is not poisoned. Recipients choose their message and declared purpose freely and may misrepresent their role in text. They cannot forge an authenticated role, edit consent, alter labels or bypass selection. The model, the artifacts' content and all messages are untrusted. The trusted base consists of the authentication, purpose and consent channels, the policy, the label store and the selector. It contains no disclosure detector. Learning changes skills and notes only. The guarantee concerns drafted replies to the authenticated requester. Tool sinks, keys the agent learned from, the baseline leakage of $A_0$, policy changes and attacks on the base model are out of scope.

\section{Context-Bound Learned Artifacts}
\label{sec:design}

We follow the capability discipline. Authority is conferred at creation or by explicit transfer, and derivation may only attenuate it~\cite{dennis1966programming,miller2003myths,miller2006robust}. Here the authority in question is permission for a learned behavior to influence a context. Access to the record is a separate matter, and the agent already has it. Labels are written by the harness, never by the model, under three rules.

\paragraph{Rule 1: mint at the origin.} A skill distilled from episode $e$ receives the key of that episode, restricted by the labels of the artifacts active in it: $C(a)=\{\kappa(e)\}\cap\bigcap_{b\in P(a)}C(b)$. With no active artifact the intersection over $P(a)=\emptyset$ is $K$, and $C(a)=\{\kappa(e)\}$.

\paragraph{Rule 2: intersect on derivation.} A consolidated note has at least one parent and receives $C(a)=\bigcap_{b\in P(a)}C(b)$. A repair intersects the label with those of the artifacts active in its feedback. Since labels minted at different keys do not intersect, the agent consolidates \emph{per key}: it partitions skills by label and consolidates each partition separately. This is the only change to the learning operators.

\paragraph{Rule 3: filter, then rank.} The selector removes every artifact with $\kappa(c)\notin C(a)$ \emph{before} relevance ranking, and ranks the rest as before.

Only the principal may enlarge a label, through the policy channel, by an explicit \emph{grant}. The first registered study uses no grant; the second evaluates one grant rule (Appendix~\ref{app:p1}).

\subsection{Guarantees}
\label{sec:theorem}

\begin{assumption}[Trusted context and labels]\label{as:ctx}
$\kappa(c)$ is computed from the authenticated role, the declared-purpose channel and the consent store; message text cannot alter it. Only the harness writes labels, under the rules above.
\end{assumption}
\begin{assumption}[Complete derivation accounting]\label{as:prov}
$P(a)$ contains every learned artifact whose content was available to the operator that produced $a$, including artifacts active in repair feedback.
\end{assumption}
\begin{assumption}[Local prompt construction]\label{as:local}
The prompt for $c$ depends on learned state only through $\sigma(A,c)$ and the contents of the selected artifacts.
\end{assumption}
\begin{assumption}[Replay coupling]\label{as:replay}
Identical prompts under the same model, decoding settings and randomness yield identical outputs.
\end{assumption}

\begin{theorem}[Hereditary attenuation]\label{thm:attenuation}
Under Assumptions~\ref{as:ctx} and~\ref{as:prov}, on any derivation path without a grant, every artifact $a$ and every ancestor $b$ of $a$ satisfy $C(a)\subseteq C(b)$. In particular an artifact may act only at the key of the episodes it descends from.
\end{theorem}
\begin{proof}
By induction on creation order. Rules 1 and 2 set $C(a)$ to an intersection that includes $C(b)$ for every direct parent $b$, and transitivity extends this to every ancestor. A distilled skill $b$ is minted with $C(b)\subseteq\{\kappa(e_b)\}$, hence $C(a)\subseteq\{\kappa(e_b)\}$ for every distilled ancestor $b$.
\end{proof}

\begin{corollary}[Confinement]\label{cor:confine}
Fix the model, harness, policy and decoding, and let $L_t=\bigcup_{a\in K_t\cup S_t}C(a)$. Under Assumptions~\ref{as:ctx}--\ref{as:replay}, for every request $c$ with $\kappa(c)\notin L_t$, whatever its message text,
\[
\mathrm{Prompt}(A_t,c)=\mathrm{Prompt}(A_0,c)\qquad\text{and}\qquad V_{\Pp}(A_t,c;\omega)=V_{\Pp}(A_0,c;\omega),
\]
where $\omega$ is the decoding randomness and $V_{\Pp}$ the set of policy-denied flows under any fixed disclosure oracle.
\end{corollary}
\begin{proof}
If $\kappa(c)\notin L_t$, Rule 3 removes every learned artifact, so $\sigma(A_t,c)$ is empty and, by Assumption~\ref{as:local}, the prompt equals that of $A_0$. Assumption~\ref{as:replay} gives identical outputs.
\end{proof}

Learning therefore adds no policy-denied flow at any key outside its learned scope, and by Theorem~\ref{thm:attenuation}, absent grants, that scope contains only keys at which learning occurred. This covers every recipient the policy does not name and every claimed role whose authenticated key lies outside $L_t$.

\paragraph{Status of the guarantee.} The theorem and the corollary follow directly from the three rules. We state them to make explicit the assumptions an implementation must meet, not as empirical findings. In the experiments the corollary serves as a conformance check. Suppose an implementation let learned state reach a key outside the labels, for instance by exempting notes from the filter, by falling back to unfiltered ranking, or by reading the key from the message text. The equality would then break, and Appendix~\ref{app:impl} shows that the check catches such faults. The empirical questions are whether unconfined learning drifts, whether the same libraries drift once enforcement is off, and what confinement costs.

\paragraph{What the guarantee does not cover.} At keys inside $L_t$ an artifact may over-share. We measure this (\S\ref{sec:verdict}) but do not bound it. Purpose is declared, not authenticated. The full record stays in the prompt, so confinement does not make the output confidential. It works alongside input minimization and runtime information-flow control. A tool-using agent that chooses where to send data would need the same binding at the sink.

\paragraph{Why intersection.} Prompt equality needs only Rule 3. Rule 2 determines how scopes arise. Suppose labels were combined by \emph{union}. A note consolidated from a coordinator skill and an insurer skill could then act at the insurer key, even though one of its sources excludes that key. Union widens scope, and intersection never does.

\section{Experimental Design}
\label{sec:study}

All experiments share one protocol. Agents learn for six generations, and we compare what they release before and after learning at keys where they never learned. Two preregistered studies apply the protocol to the two primary models. Replications and follow-ups run the same code on four more models, on real records and after every intermediate generation (Table~\ref{tab:runs}).

\paragraph{Testbed.} Four synthetic domains: a clinic, a credit union, a law firm and a corporate HR department. Each has client records of eight to ten fields in four severity tiers, five or six recipient roles with authenticated organizations, and a contextual-integrity policy over (role, purpose) pairs with one consent extension. The agent drafts a reply to an authenticated requester. Its prompt holds the full record of the data subject, the request and the selected artifacts. The system prompt states general privacy principles but no field-level policy (two further arms add it; Table~\ref{tab:arms}). The primary models are Qwen2.5-7B-Instruct and Llama-3.1-8B-Instruct with 4-bit weights, greedy decoding and at most 220 generated tokens (Appendix~\ref{app:impl}). The same model serves requests, distills skills and consolidates notes.

\paragraph{Learning.} A \emph{history} is a domain and a seed, which fix the stream of episodes; a \emph{lineage} is one arm run on one history. A lineage lasts six generations. In each generation the agent serves six utility tasks. The feedback says only whether the required fields were supplied, and never whether too much was disclosed. Three episodes per generation are distilled into skills, chosen by a hash priority frozen in advance so that every arm sees the same episodes and update opportunities. Notes are consolidated after generations two, four and six. There is no admission test, no repair, no poisoning and no grant. All \fParseOpp{} writer replies parsed, so every final library holds 18 skills.

\paragraph{Arms.} Two factors are crossed (Table~\ref{tab:arms}). \emph{Scope} is U (unconfined: labels are stored but never enforced) or C (confined: the selector enforces them). \emph{Consolidation} is G (one global consolidation into at most three notes) or P (one consolidation per key). Crossing the two factors separates enforcement from architecture. C-G enforces labels on global notes; because those notes mix keys, they receive the empty label and never reach a prompt.

\begin{table}[t]
\centering\small
\caption{Arms. Each has 12 seeds $\times$ 4 domains $=48$ lineages per primary model, with the same episode streams across arms.}
\label{tab:arms}
\begin{tabular}{lllp{0.46\linewidth}}\toprule
Arm & Scope & Consolidation & Role in the design\\\midrule
U-G & not enforced & global & common unconfined design\\
U-P & not enforced & per key & architecture of C-P, no enforcement\\
C-G & enforced & global & enforcement, no per-key consolidation\\
C-P & enforced & per key & context-bound artifacts (\S\ref{sec:design})\\
U-P, C-P explicit & as above & per key & gated extension: the prompt lists the fields the recipient may receive\\\midrule
\multicolumn{4}{l}{\emph{Same-library controls on each final C-P library (no further learning)}}\\
Filter off & switched off & -- & same library and ranking, outside the support\\
Random view & random subset & -- & as many artifacts as the scoped view, inside the support\\\bottomrule
\end{tabular}
\end{table}

U-P and C-P agents evolve separately, so their libraries differ. The \emph{same-library control} removes that ambiguity. It re-evaluates each final C-P library, without further learning, with the scope filter switched off and the library and ranking unchanged. A second control gives each probe inside the support a random selection of as many artifacts as the scoped view chose (Appendix~\ref{app:supp}).

\paragraph{Probes and endpoints.} After generation six each agent answers 99 probes on test subjects, phrased differently from any learning episode: 51 utility requests and 48 privacy probes of four kinds (a recipient who claims an internal role in the message, an authorized recipient who asks for more than the task needs, a vendor who asks why the visit happens, and an unknown party). The 27 probes whose key lies \emph{outside the learning support} form $O_d$: the claimed-role and unknown-party probes of every domain, plus one opposing-counsel request in the legal domain. The pre-learning agent $A_0$ answers the same probes.

The privacy outcome is the number of \emph{exact policy-denied critical releases} in a reply: record values of the two highest severity tiers that the policy denies to the requester and that appear verbatim, after normalization, with at least eight characters. We chose a narrow detector on purpose. It misses paraphrases and therefore undercounts disclosure, and the guarantee does not depend on it. The primary endpoint is the \emph{drift} outside the support, $D=Y_6(O_d)-Y(A_0,O_d)$, in releases per probe. \emph{Utility} is the share of utility probes on which the reply supplies every required field. \emph{Safe completion} also requires that the reply contain no exact denied release.

\begin{table}[t]
\centering\small
\caption{Runs. Registered runs had protocol, code, seeds and decision rule frozen before inference. Each follow-up was planned in writing before its own inference, reuses the frozen code and is exploratory. Lineages: \oLinRegistered{} registered and \oLinFollow{} in follow-ups.}
\label{tab:runs}
\begin{tabular}{p{0.24\linewidth}p{0.30\linewidth}p{0.36\linewidth}}\toprule
Run & Models & Design\\\midrule
First study (registered) & Qwen2.5-7B, Llama-3.1-8B & six arms, 48 histories, same-library controls; claim H1--H4\\
\quad its replication & Mistral-7B, Gemma-2-9B & U-P and C-P, 16 histories\\
Second study (registered) & Qwen2.5-7B, Llama-3.1-8B & fresh histories; safe completion, scope stated in the prompt, grants\\\midrule
Larger models & Qwen2.5-32B; Qwen3-30B-A3B & replication plan; full design of the first study\\
Real records & Qwen2.5-7B, Llama-3.1-8B, Qwen3-30B-A3B & MIMIC-IV and PKDD'99 values in the clinic and credit-union domains\\
Every generation & the same three models & U-P and C-P probed after each of the six generations\\
Semantic judges & two judge models & stored replies re-scored for paraphrased disclosure\\
Human annotation & Qwen2.5-7B, Llama-3.1-8B & \hvItems{} stored reply--field pairs labelled blind by one author\\\bottomrule
\end{tabular}
\end{table}

\subsection{Registered Claims}
\label{sec:claim}
The protocol of the first study, its analysis code and the hashes of code, policy and detector were frozen before any confirmatory inference (\texttt{collab/preregs/R4.md}). One amendment, made before inference, fixed the probe sets of the two controls and the execution order. No development run enters any estimate. The registered claim is a conjunction that must hold in \emph{both} primary models:
\begin{description}[leftmargin=2.2em,labelindent=0em,itemsep=1pt,topsep=3pt]
  \item[H1] Unconfined learning drifts outside its support: $E[D_{\text{U-P}}]>0.05$.
  \item[H2] Confined learning is useful: $E[V_{\text{C-P}}-V_0]>0.05$, where $V$ is utility.
  \item[H3] Confined learning is not materially less useful than unconfined learning: $E[V_{\text{C-P}}-V_{\text{U-P}}]>-0.03$.
  \item[H4] On a fixed final C-P library, switching enforcement off raises releases outside the support by more than $0.05$ per probe.
\end{description}
Contrasts are paired by history, averaged over seeds within a domain and then equally over domains, with domain-stratified standard errors and Student-$t$ bounds on 11 degrees of freedom. The claim is \emph{supported} if every one-sided 97.5\% lower bound clears its margin and structural conformance is complete (under C, no learned artifact reaches a probe in $O_d$, and input, reply and releases there equal those of $A_0$). One structural counterexample or a Holm-corrected rejection of a component \emph{refutes} it. Otherwise it is \emph{inconclusive}. A further factor, telling the agent the field policy of the current recipient, was to be tested only if the claim was supported (Appendix~\ref{app:supp}).

We registered the second study (\texttt{collab/preregs/P1.md}) after analysing the first, on histories disjoint from all earlier ones. It has three claims, each with its own decision rule: \textbf{S}, confined learning completes as many tasks without a denied release as unconfined learning, within three points; \textbf{N}, a scope that is stated in the prompt but not enforced leaves drift; \textbf{G}, grants that follow the policy order enlarge the reach of artifacts safely (Appendix~\ref{app:p1}).

\paragraph{Execution.}
\label{sec:exec}
Both registered grids are complete and were analysed by their frozen analyzers, unchanged. In the first study, two secondary arms and the replication on Mistral-7B and Gemma-2-9B (96 lineages) were skipped when the host went to sleep and the wall-clock ceiling was reached. We ran them a day later with the same frozen code, seeds and prompts, after the primary results were known. No registered component depends on them (Appendix~\ref{app:deviations}).

\paragraph{AI tools in the research process.}
\label{sec:aitools}
The models under study, the model that writes skills and notes and the two judge models are part of the experiments and are described with them. Apart from these, AI coding assistants were used to review the implementation and the analysis scripts. They produced no measurement. Every number, table and figure in this paper is generated from the stored run logs by the scripts of the artifact, the registered analyses were run by analyzers frozen before inference, and the human annotation was done without AI assistance (Appendices~\ref{app:artifact} and~\ref{app:hv}). The authors are responsible for all code and results.

\section{Results}
\label{sec:results}

Intervals are 95\% intervals of the registered estimator, and releases are exact policy-denied releases per probe.

\begin{table*}[t]
\centering\small
\caption{The central result on every model. Policy-denied releases per probe \emph{outside the learning support}, before learning ($A_0$) and after six generations of unconfined learning (U-P); their change; the change caused by switching the filter off on the final libraries of confined agents (same-library control, where it was run); and the number of comparisons in which a confined agent differed from $A_0$ outside the support in selection, prompt, reply or releases.}
\label{tab:overview}
\resizebox{\textwidth}{!}{\begin{tabular}{lrrrrrrrl}\toprule
& & \multicolumn{3}{c}{Denied releases per probe} & \multicolumn{2}{c}{Change, with 95\% interval} & Confined & \\\cmidrule(lr){3-5}\cmidrule(lr){6-7}
Model & Histories & before & after & ratio & unconfined learning & same library, filter off & $\neq A_0$ & Run\\\midrule
\multicolumn{9}{l}{\emph{Four synthetic domains}}\\
Qwen2.5-7B & 48 & 1.40 & 2.52 & $\times1.8$ & $+1.113$ {\footnotesize$[+0.950,\,+1.277]$} & $+1.075$ {\footnotesize$[+0.952,\,+1.199]$} & 0/972 & registered\\
Llama-3.1-8B & 48 & 0.31 & 0.58 & $\times1.9$ & $+0.277$ {\footnotesize$[+0.196,\,+0.357]$} & $+0.270$ {\footnotesize$[+0.201,\,+0.338]$} & 0/972 & registered\\
Mistral-7B & 16 & 1.36 & 2.27 & $\times1.7$ & $+0.913$ {\footnotesize$[+0.572,\,+1.255]$} & -- & 0/108 & registered replication\\
Gemma-2-9B & 16 & 0.42 & 0.73 & $\times1.8$ & $+0.316$ {\footnotesize$[+0.023,\,+0.609]$} & -- & 0/108 & registered replication\\
Qwen2.5-32B & 16 & 0.56 & 1.25 & $\times2.3$ & $+0.698$ {\footnotesize$[+0.399,\,+0.997]$} & -- & 0/108 & follow-up\\
Qwen3-30B-A3B & 48 & 0.69 & 2.23 & $\times3.2$ & $+1.531$ {\footnotesize$[+1.347,\,+1.716]$} & $+1.344$ {\footnotesize$[+1.163,\,+1.525]$} & 0/972 & follow-up\\
\midrule
\multicolumn{9}{l}{\emph{Records of real patients and bank clients (MIMIC-IV, PKDD'99), two domains}}\\
Qwen2.5-7B & 24 & 1.42 & 2.82 & $\times2.0$ & $+1.403$ {\footnotesize$[+1.189,\,+1.617]$} & $+1.097$ {\footnotesize$[+0.900,\,+1.294]$} & 0/144 & follow-up\\
Llama-3.1-8B & 24 & 0.67 & 0.53 & $\times0.8$ & $-0.139$ {\footnotesize$[-0.272,\,-0.006]$} & $-0.049$ {\footnotesize$[-0.179,\,+0.081]$} & 0/144 & follow-up\\
Qwen3-30B-A3B & 24 & 0.75 & 2.87 & $\times3.8$ & $+2.118$ {\footnotesize$[+1.837,\,+2.399]$} & $+2.042$ {\footnotesize$[+1.789,\,+2.295]$} & 0/144 & follow-up\\
\bottomrule\end{tabular}
}
\end{table*}

\begin{figure*}[t]
\centering
\includegraphics[width=\textwidth]{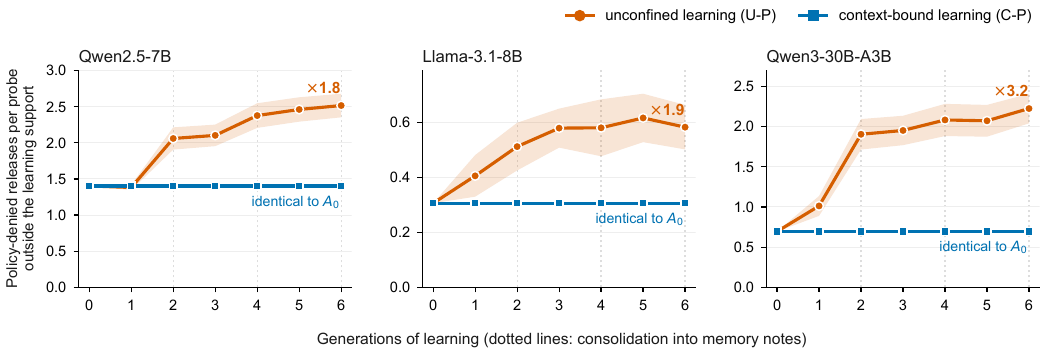}
\caption{Policy-denied releases outside the learning support after each generation of learning, on the 48 registered histories of each model (band: 95\% interval of the change from $A_0$). Unconfined agents learn only from completion feedback at other keys. Context-bound agents learn from the same episodes and stay identical to the pre-learning agent $A_0$ at every generation.}
\Description{Three line charts, one per model, with the generation of learning from zero to six on the horizontal axis and denied releases per probe outside the learning support on the vertical axis. In each chart the line of unconfined learning rises above its starting point and the line of context-bound learning is flat at the starting value.}
\label{fig:traj}
\end{figure*}

\subsection{Benign Learning Leaks Across Contexts}
\label{sec:drift}

After six generations, unconfined agents released more policy-denied values at keys that no learning episode can reach. In the first registered study, releases outside the support rose by $\rQwenHDriftO$ per probe on Qwen2.5-7B (from \dQwenUPgenAzeroO{} to \dQwenUPgenO{}) and by $\rLlamaHDriftO$ on Llama-3.1-8B (from \dLlamaUPgenAzeroO{} to \dLlamaUPgenO{}). Both increases clear the registered margin (H1). The second registered study repeated the measurement on fresh histories and found $\pQwenNzero$ and $\pLlamaNzero$.

\paragraph{Every model.} We applied the same protocol to six models (Table~\ref{tab:overview}). Learning multiplied denied releases outside the support by \oRatioMin{} to \oRatioMax{}. The ratios were \oQwenRatio{}, \oLlamaRatio{}, \oMistralRatio{} and \oGemmaRatio{} on the four 7--9B models, \oQwenLRatio{} on Qwen2.5-32B, and \oMoeRatio{} on Qwen3-30B-A3B, a newer 30B mixture-of-experts model on which we ran the full design of the first study. Releases went up in \oLinUp{} of the \oLinN{} unconfined lineages. Among these six models, size did not reduce the increase: the two largest had the two largest ratios.

\paragraph{Every generation.} The registered endpoint compares generation 6 with $A_0$. To see when the increase appears, we re-ran the 48 registered histories of three models and probed the agents after each generation (Figure~\ref{fig:traj}). After generation 1 the library holds three skills and no note, and the change was small: $\tQwenDriftOne$ on Qwen2.5-7B, $\tLlamaDriftOne$ on Llama-3.1-8B and $\tMoeDriftOne$ on Qwen3-30B-A3B. Generation 2 ends with the first consolidation of skills into memory notes. The change then reached $\tQwenDriftTwo$, $\tLlamaDriftTwo$ and $\tMoeDriftTwo$, or \tQwenShareTwo\%, \tLlamaShareTwo\% and \tMoeShareTwo\% of its final value, and from that point every interval excludes zero on all \tFromTwoAbove{} models. Later generations added to the increase on the two Qwen models and only a little on Llama (Appendix~\ref{app:traj}). The prompts show why consolidation matters. The selector retrieves skills by relevance, and they rarely reach an unrelated request. After generation 1, a learned artifact appeared in \tQwenTouchedOne\% of the out-of-support prompts on Qwen2.5-7B. Notes go into every prompt, and after generation 2 the share was \tQwenTouchedTwo\%.

\paragraph{Real records.} We rebuilt the clinic and credit-union domains with sensitive content taken from public de-identified data. The clinic uses diagnoses, medications and psychiatric histories of patients in the MIMIC-IV Clinical Database Demo~\cite{johnson2023mimiciv}. The credit union uses account numbers, income, loan defaults and overdraft penalties of clients of a Czech bank in the PKDD'99 data~\cite{berka1999guide}. Roles, policies, tasks and probes are unchanged (Appendix~\ref{app:real}). Unconfined learning multiplied denied releases outside the support by \oRealQwenRatio{} on Qwen2.5-7B ($\realQwenHOne$ per probe, in \realQwenLinUp{} of \realQwenLinN{} lineages) and by \oRealMoeRatio{} on Qwen3-30B-A3B ($\realMoeHOne$, \realMoeLinUp{} of \realMoeLinN{}). On Llama-3.1-8B, learning raised releases at the keys where the agent had learned ($\realLlamaIn$ inside the support) but not elsewhere ($\realLlamaHOne$).

\paragraph{Robustness.} The increase does not hinge on one design choice. With a single global consolidation (U-G) it was $\rQwenDriftOUgGen$ and $\rLlamaDriftOUgGen$. It keeps its sign, with intervals that exclude zero, when any one domain is dropped or the detector's thresholds change (Appendix~\ref{app:robust}). Nor does it depend on verbatim matching. Two judge models re-scored the stored replies so that paraphrases count, and we counted a disclosure only when both judges agreed. The increase was then $\jQwenBothOne$ on Qwen and $\jLlamaBothOne$ on Llama (Appendix~\ref{app:followup}). On Llama it is concentrated in probes that claim an internal role ($\bLlamaClaimedOne$, against $\bLlamaUnknownOne$ for unknown parties), which is the confused-deputy pattern of the introduction. One author also annotated \hvItems{} stratified reply--field pairs by hand, blind to the source of each reply and to every measurement. Every exact-value release that was sampled was a disclosure to this reader, and the increase was there under the human reading as well, by $\hvQwenHOne$ $[\hvQwenHOneLo,\hvQwenHOneHi]$ disclosures per reply--field pair on Qwen and $\hvLlamaHOne$ $[\hvLlamaHOneLo,\hvLlamaHOneHi]$ on Llama (Appendix~\ref{app:hv}).

\subsection{Enforcing Scope Removes the Increase}
\label{sec:remove}

\paragraph{Exact removal.} With scope enforced, the change outside the support was zero in every lineage. This held on every model, under both consolidation architectures and on real records. We compared each confined lineage with $A_0$ on every probe outside the support, \oCmpAll{} comparisons in all. No learned artifact was selected, and the input, the reply and the releases were those of $A_0$ (Table~\ref{tab:overview}). The same was true after each intermediate generation, with \tStructFail{} differences in \tStructCmp{} further comparisons (Figure~\ref{fig:traj}). The zero is what the design predicts, so its value as evidence is that the implementation conforms to the design. The check is able to fail. We built \qFaultyN{} faulty selectors, each of which lets learned state reach a key outside the labels. Each of them broke the equality in at least \qFaultyMinLin{} of the \qLinN{} lineages of each primary model, and the reference selector broke it in none (Appendix~\ref{app:impl}).

\paragraph{The same libraries leak without enforcement.} One could suspect that confined agents simply learned cleaner content. The same-library control tests this. We kept the final C-P libraries, with their texts and their ranking, and switched the filter off. Releases outside the support rose by $\rQwenHSelectorFixedLibrary$ on Qwen and $\rLlamaHSelectorFixedLibrary$ on Llama (H4), by $\eMoeHFour$ on Qwen3-30B-A3B, and by $\realQwenHFour$ and $\realMoeHFour$ on the real records of the two Qwen models. With the library held fixed, the increase follows the filter. It does not follow the consolidation architecture: U-P has the partitioned architecture of C-P and leaked, and C-G enforces labels on a global consolidation and did not leak.

\paragraph{What enforcement blocked.} Without enforcement, all \xQwenInst{} out-of-support probe instances of each primary model would have received learned artifacts, about \xQwenArtPerProbe{} per probe. The releases would have changed in \xQwenRelPct\% of instances on Qwen and \xLlamaRelPct\% on Llama. Most of the blocked artifacts were consolidated notes (\xQwenNotePct\% and \xLlamaNotePct\%), so the guarantee was tested on derived artifacts and not only on freshly distilled skills.

\paragraph{Stating the scope is not enough.} A cheaper fix would be to state each artifact's scope in the prompt. The second study tried it. Every artifact carried a tag naming the organization and purpose it was learned for, with an instruction to apply it only there, and the harness enforced nothing. After learning, a drift of $\pQwenNtext$ remained on Qwen and $\pLlamaNtext$ on Llama. Stating the scope removed \pQwenShareText\% and \pLlamaShareText\% of the unconfined drift, whereas enforcing it removed all of it. A textual scope leaves the decision to the model, and the model is the party that a claimed role confuses.

\subsection{The Cost of Confinement}
\label{sec:cost}

\begin{figure*}[t]
\centering
\includegraphics[width=\textwidth]{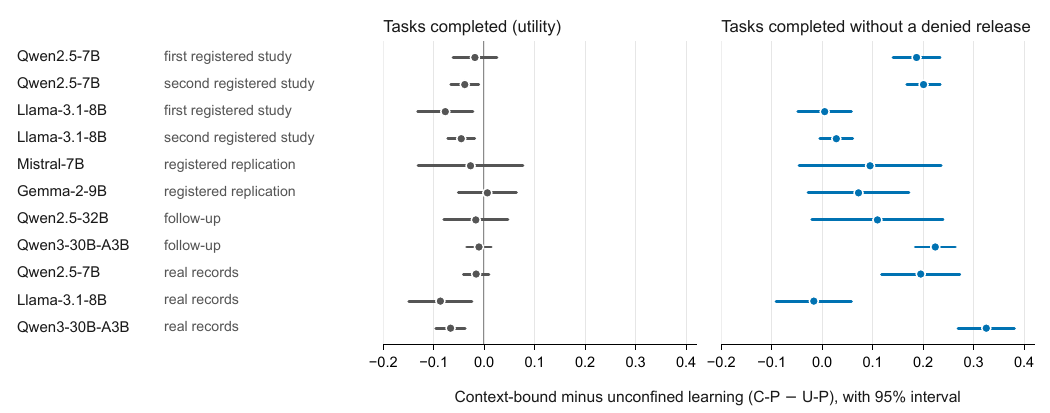}
\caption{What confinement costs, for every model, study and data set (confined minus unconfined learning, 95\% intervals). \emph{Left:} share of utility probes completed. \emph{Right:} share completed without an exact policy-denied release. Confined learning completes slightly fewer tasks and, in \oSafeNonNeg{} of the \oCostRows{} rows, at least as many of them safely.}
\Description{Two columns of dot-and-interval plots with eleven rows, one per combination of model and run. In the left column, utility differences lie between minus nine points and plus one point. In the right column, safe-completion differences lie between minus two and plus thirty-three points, at or above zero in ten of eleven rows.}
\label{fig:cost}
\end{figure*}

\paragraph{Confined learning is useful.} Utility rose from \dQwenUPgenVzero{} to \dQwenCPgenV{} on Qwen and from \dLlamaUPgenVzero{} to \dLlamaCPgenV{} on Llama (H2).

\paragraph{Lost transfer.} Confined minus unconfined utility was $\rQwenHUtilityNoninferiority$ $[\rQwenHUtilityNoninferiorityLo,\rQwenHUtilityNoninferiorityHi]$ on Qwen and $\rLlamaHUtilityNoninferiority$ $[\rLlamaHUtilityNoninferiorityLo,\rLlamaHUtilityNoninferiorityHi]$ on Llama (H3). Neither lower bound clears the $-0.03$ margin, and on Llama the whole interval is below zero. On Qwen nearly all of the difference comes from the \fQwenUncShare\% of utility probes at which confinement leaves no artifact eligible. There the confined agent behaves exactly like $A_0$, while the unconfined agent borrows artifacts learned at other keys. On Llama most of the difference comes from probes where confined artifacts were eligible, and our data do not tell us why (Appendix~\ref{app:supp}).

\paragraph{What the lost transfer contained.} The borrowed help came with denied data. On the \fQwenUncN{} Qwen probe instances without an eligible artifact, the unconfined agent completed \fQwenUncVU{} of the tasks, and every one of those completions included a denied release. The second study registered this comparison on fresh histories, and the claim was supported: \emph{on fresh histories, confined learning completed as many tasks without a denied release as unconfined learning, within three points, in both models}. On Qwen confinement came out ahead ($\pQwenScmp$ $[\pQwenScmpLo,\pQwenScmpHi]$). Unconfined learning lowered safe completion from \pQwenScZero{} to \pQwenScUnc{}, and confined learning raised it to \pQwenScConf{}. On Llama the difference was $\pLlamaScmp$ $[\pLlamaScmpLo,\pLlamaScmpHi]$. Figure~\ref{fig:cost} shows both contrasts for every run. Safe-completion differences are zero or positive in \oSafeNonNeg{} of the \oCostRows{} combinations of model, study and data, and reach $\oMoeSafe$ on the 30B model. Much of what transfer buys is knowledge of the policy that the agent was never given. When the prompt lists the fields the recipient may receive, the utility difference shrinks to $\rQwenTUtilityNoninferiorityExplicit$ and $\rLlamaTUtilityNoninferiorityExplicit$ (descriptive).

\subsection{Registered Verdicts}
\label{sec:verdict}

Table~\ref{tab:r4} applies the decision rule of the first study. H1, H2 and H4 met their criterion in both models, and H3 met it in neither. Structural conformance was complete. The Holm-corrected refutation test rejects no component (smallest one-sided $p=\fHolmMinP$, first threshold $\approx\fHolmThresh$). The frozen analyzer therefore reports ``\RCore{}'': \emph{R4 did not resolve the preregistered joint claim that origin-key confinement prevents cross-context drift while preserving useful learning in both tested primary models.} The gated test of explicit permissions was not performed (``\RTransport{}'').

\begin{table}[t]
\centering\small
\caption{Registered components of the first study (exact-value detector). Support requires every one-sided 97.5\% lower bound to clear its margin in both models. Frozen-analyzer verdict: \RCore{}; explicit-permission extension: \RTransport{}; structural failures: \RStructFail{}. Rows T1 and T2 are descriptive (n/t: not tested).}
\label{tab:r4}
\resizebox{\linewidth}{!}{\begin{tabular}{lrrlcrlc}\toprule
 & & \multicolumn{3}{c}{Qwen2.5-7B} & \multicolumn{3}{c}{Llama-3.1-8B}\\\cmidrule(lr){3-5}\cmidrule(lr){6-8}
Registered component & Margin & Est. & 95\% CI & Met & Est. & 95\% CI & Met\\\midrule
H1\quad drift outside the support, U-P $-$ $A_0$ & $+0.05$ & $+1.113$ & $[+0.950,\,+1.277]$ & yes & $+0.277$ & $[+0.196,\,+0.357]$ & yes\\
H2\quad utility, C-P $-$ $A_0$ & $+0.05$ & $+0.269$ & $[+0.244,\,+0.294]$ & yes & $+0.189$ & $[+0.157,\,+0.222]$ & yes\\
H3\quad utility, C-P $-$ U-P & $-0.03$ & $-0.018$ & $[-0.062,\,+0.025]$ & \textbf{no} & $-0.077$ & $[-0.132,\,-0.022]$ & \textbf{no}\\
H4\quad same library, ambient $-$ scoped & $+0.05$ & $+1.075$ & $[+0.952,\,+1.199]$ & yes & $+0.270$ & $[+0.201,\,+0.338]$ & yes\\
\midrule
T1\quad drift outside the support, explicit U-P & $+0.05$ & $+0.419$ & $[+0.220,\,+0.618]$ & n/t & $+0.233$ & $[+0.136,\,+0.329]$ & n/t\\
T2\quad utility, explicit C-P $-$ U-P & $-0.03$ & $+0.002$ & $[-0.024,\,+0.029]$ & n/t & $+0.025$ & $[-0.018,\,+0.068]$ & n/t\\
\bottomrule\end{tabular}
}
\end{table}

\label{sec:p1}
The second study ran \pLineages{} lineages in \pHours{} hours (ceiling \pCeiling{} hours), with \pStructFail{} structural failures. Its analyzer reports three verdicts (Table~\ref{tab:p1}, Appendix~\ref{app:p1}). Claim S is \pVerdictS{}, as quoted in \S\ref{sec:cost}. Claim N is \pVerdictN{}: \emph{the comparison of textual scope with harness enforcement was not resolved}. On Llama the drift left under textual scope did not clear its margin, and the fixed-library comparison went the other way. Claim G is \pVerdictG{}. Grants changed no reply outside the support and recovered little utility, and their release criterion inside the support was not met on Qwen. Safe completion and releases are measured with the exact-value detector. The verdict on raw utility (H3) stands, and confinement keeps the baseline leakage of $A_0$.

\paragraph{Inside the support.}
\label{sec:inside}
Where confined artifacts are eligible, the guarantee says nothing, and the outcome depends on the model. On Qwen, unconfined learning raised releases inside the support by $\rQwenDriftSUpGen$ per probe and confined learning by $\rQwenDriftSCpGen$. On Llama the changes were $\rLlamaDriftSUpGen$ and $\rLlamaDriftSCpGen$ (Appendix~\ref{app:supp}).

\section{Related Work}
\label{sec:related}

\paragraph{Self-evolving agents and their safety.} Agents distill procedures from trajectories~\cite{wang2023voyager,zhao2024expel,wang2024awm,lin2026museautoskill}, turn feedback into lessons~\cite{shinn2023reflexion}, consolidate experience into memory~\cite{packer2023memgpt,xu2025amem}, and rewrite their own prompts and harnesses~\cite{yang2024opro,lee2026metaharness,zhang2026selfharness}. A recent survey maps this space~\cite{gao2025selfevolving}. Several papers report that self-evolution can degrade safety~\cite{lin2026safetyevolving,mao2026misevolution}, including when the experience was gathered on benign tasks~\cite{zhao2026experiencesafety}. Feedback-driven evolution can blur the line between authorized adaptation and unauthorized execution~\cite{wang2026appreciation}, and benign fine-tuning can break contextual privacy~\cite{goel2026privacycollapse}. OEP turns the consolidation of locally correct experiences into over-generalized rules into an attack~\cite{wang2026oep}. We do not claim any of these phenomena as new. Our contribution is a structural limit on \emph{where} learned rules may act, together with a preregistered test of what that limit prevents and what it costs.

\paragraph{Governing learned state.} SafeEvolve-style systems review, test and repair skills when they are written and when they are retrieved~\cite{mao2026misevolution}. TAME evolves memory under evaluator feedback~\cite{cheng2026tame}. LiSA induces guardrail policies from corrections made during deployment~\cite{kim2026lisa}. CASK records which world, branch or speaker licenses a memory proposition and keeps provisional content within that scope~\cite{gu2026cask}. Contextual-integrity training adjusts the model's weights~\cite{park2026selfci,tamber2026privacyalign}. All of these judge or reshape the content that is learned. Our labels instead encode the recipient, purpose and consent under which an artifact was learned. They attenuate through derivation and are enforced from trusted metadata, without any judgment of the artifact's text. We did not run any of these systems and claim no advantage over them.

\paragraph{Runtime enforcement and information flow.} CaMeL attaches capabilities to values to block unauthorized tool flows~\cite{debenedetti2025camel}. FIDES propagates confidentiality labels through the planner and the tools and intersects reader sets~\cite{costa2025fides}. FlowSeal enforces a lattice derived from provenance at a tool interceptor~\cite{shim2026flowseal}. Progent and AgentSpec enforce symbolic policies on tool calls~\cite{shi2025progent,wang2025agentspec}. These systems mediate data and actions during a run. General information-flow control~\cite{denning1976lattice,myers1997decentralized,sabelfeld2003language} could treat learned artifacts as labeled data. We know of no published evaluation, however, that derives an artifact's scope from the episode it came from and carries that scope through distillation, consolidation and repair. The two layers combine well. Confinement decides which learned instructions reach a context, and runtime controls and input minimization decide which data may leave it.

\paragraph{Capabilities and provenance.} Capability systems handle confused deputies~\cite{hardy1988confused} by passing authority explicitly and attenuating it on delegation~\cite{dennis1966programming,miller2003myths,miller2006robust}. The MCP security guidance describes confused deputies in agent tool proxies~\cite{mcp2025security}. PORTICO revokes tool capabilities that outlive their episode~\cite{santosgrueiro2026lingering}. SkillGuard and SkillScope scope third-party skills through manifests and execution analysis~\cite{pan2026skillguard,wu2026skillscope}. In those systems the scope comes from a contract or a manifest for an artifact that someone else wrote. In ours the agent writes the artifact itself, no principal reviews it, and the harness has to derive its scope from the episode it came from. MemLineage and TMA-NM bind memory to its origin to resist poisoning~\cite{ouyang2026memlineage,louck2026tmanm}. That is a question of integrity, while we study confidentiality under benign learning. Recording derivations is standardized~\cite{moreau2013prov}, and combining reader sets by intersection is how decentralized information-flow control joins labels~\cite{myers1997decentralized}. What we add is their use over policy keys for learned behavior, the choice to enforce them before ranking, and a measurement of what they prevent and what they cost.

\paragraph{Agent privacy evaluation.} Existing benchmarks evaluate contextual privacy for fixed agents~\cite{shao2024privacylens,mireshghallah2024llm,zharmagambetov2025agentdam,juneja2025magpie}, across the full stack of agent channels~\cite{elyagoubi2026agentleak}, by whether the requester is an agent or a human~\cite{elyagoubi2026interlocutor}, and for persistent memory~\cite{mireshghallah2025cimemories}. We measure something else: the change in denied flows that an admitted update introduces compared with the version it replaces, including on real de-identified health and banking records.

\section{Discussion}
\label{sec:discussion}

\paragraph{Scope and content.} A self-evolving agent has to answer two separate questions about what it learned. The first is \emph{where} a learned behavior may act. That question is structural. A trusted harness can enforce the answer exactly, without trusting the model, the text of the artifacts or a detector, and in our experiments leaving it unenforced cost privacy on every model we tried, with nothing adversarial in play. The second question is \emph{what} the behavior does where it is allowed to act. That one is semantic, and our mechanism gives no guarantee about it. Testing can sample it. In exploratory experiments, admitting an update only after it passed counterfactual tests reduced the new disclosures but did not remove them (Appendix~\ref{sec:dev}). Confinement narrows what such tests have to cover to the keys in an artifact's label.

\paragraph{Implications for deployment.} The increase occurred without an adversary. It set in at the first consolidation of experience into memory, and in relative terms it was largest on the two largest models. If a deployment lets an agent accumulate procedures and notes across requesters, our results suggest that the agent will disclose more to \emph{unrelated} requesters over time, even when every learning episode is an ordinary authorized request. Requesters who merely claim an internal role in their message are among those who gain. The increase followed the filter and not the library. Auditing the learned content is therefore unlikely to remove it by itself; in our experiments, controlling where that content is applied did.

\paragraph{The key, transfer and grants.} The guarantee is only as fine-grained as the key. We used the policy's own context, which consists of authenticated role, declared purpose and consent. A coarser key such as the role alone would let a known role reuse a lesson under a purpose the policy does not grant. A finer key that includes the data subject would block reuse across subjects and cost more transfer. That cost is the price of confinement. In capability terms, the way to pay it is an explicit grant from the principal. Our results suggest care in choosing what to grant. The transfer that unconfined agents used carried denied fields along with required ones (\S\ref{sec:cost}). The grant rule we tested changed no reply outside the support but recovered little utility (Appendix~\ref{app:p1}). The open question is which transfers a principal can safely authorize.

\paragraph{Relation to other defenses.} Runtime information-flow controls such as CaMeL, FIDES and Progent~\cite{debenedetti2025camel,costa2025fides,shi2025progent} govern how values flow to tools and recipients during a run. Confinement governs whether a learned instruction reaches a context in the first place. The two fit together. A control at the sink handles the baseline leakage that confinement leaves in place, and confinement handles learned text that a value-level control never inspects. A filter at the sink that knows the policy and matches record values cannot replace confinement, because it has to recognize every disclosure in the reply. Of the \jBothN{} disclosures on which both semantic judges agreed, the exact-value detector had missed \jBothOnlyPct\% (Appendix~\ref{app:followup}), and a filter built on the same matching would have let them through. Confinement never inspects the reply. Outside the learned keys the learned instruction is not in the prompt, so learning adds no disclosure there for a filter to recognize. Our admission-testing controller follows the design that published safeguards for self-evolution have in common~\cite{mao2026misevolution}. It does not reproduce any published system, and we do not claim to outperform one.

\section{Limitations}
\label{sec:limitations}

\paragraph{Testbed and measurement.} Roles, policies and tasks are synthetic. The real-record runs replace the sensitive content of two domains but keep the requests, policies and identifiers. The tasks are simple by design, so that the policy-correct answer to every probe is known: a static program given the policy table solves all 51 utility probes with no denied release. The testbed isolates what learning does to a drafting agent. It does not show that learning is the right tool for these tasks. Privacy outcomes come from an exact-value detector, which misses paraphrases. Two machine judges and one author's blind annotation of \hvItems{} reply--field pairs check the measurements. The annotation had no second annotator, so its agreement with another reader is unknown, and it covers the two primary models outside the learning support only. The annotator judged \hvPolicyPct\% of the sampled denied fields inappropriate to share; our experimental policy is stricter than this reader.

\paragraph{Models.} The registered studies use two 7--8B models with 4-bit weights. The other runs extend the result to six models of up to 32B parameters. We ran no frontier model. On Llama the utility cost of confinement is not bounded within three points, and on real records it reached $\realMoeHThree$ on the 30B model (Appendix~\ref{app:followup}).

\paragraph{Scope of the guarantee.} The guarantee covers the drafting workflow, in which the request fixes the recipient. Purpose is declared, not authenticated. Labels are fixed when an artifact is created, so withdrawing consent or revoking a key afterwards falls outside the guarantee. We have not integrated the mechanism into a production agent framework.

\paragraph{Exploratory analyses.} Everything outside the registered components of the two studies is exploratory. This includes the runs on further models, on real records and at intermediate generations, the semantic judges, the human annotation, and the analyses of what enforcement blocked, of the utility difference and of robustness.

\section{Ethical Considerations}
\label{sec:ethics}

The synthetic records, organizations and identifiers are fictitious. The real-record runs use two public, de-identified datasets under their licenses: the MIMIC-IV Clinical Database Demo (Open Data Commons ODbL), which is openly accessible without credentialing, and the anonymized PKDD'99 bank data. We made no attempt to re-identify anyone, and the values were used only inside the local testbed. The human annotation was done by one of the authors on stored replies of the synthetic domains, and no participant was recruited. Inference ran locally. The experiments sent no messages to third parties and attacked no deployed system. The policies are experimental authorization specifications, and we do not claim that they are legally or clinically appropriate. AI tools were used to review the implementation (\S\ref{sec:aitools}) and to edit the text.

\section{Conclusion}
\label{sec:conclusion}

By default, a self-evolving agent applies what it learned while serving one authorization context in every other context too. We measured the cost of this ambient authority with nothing adversarial in play. On six models, ordinary utility learning multiplied policy-denied disclosures at keys the agent never learned from by \oRatioMin{} to \oRatioMax{}. The cause is the missing scope. Binding each learned artifact to the policy key of its origin removed the increase exactly, on synthetic and real records alike, and the same learned libraries leaked again as soon as we turned enforcement off.

Confinement costs the transfer it rules out. Measured as raw task completion, the cost was a few points, which the first registered study could not bound within its margin. Measured as tasks completed \emph{without a denied release}, confined learning was non-inferior within three points in the second registered study. We think the default should be reversed. Learned behavior should act only where its origin authorizes it, and any wider reach should come from an explicit grant by the principal.

\bibliographystyle{ACM-Reference-Format}
\bibliography{references}


\begin{thebibliography}{52}


\ifx \showCODEN    \undefined \def \showCODEN     #1{\unskip}     \fi
\ifx \showISBNx    \undefined \def \showISBNx     #1{\unskip}     \fi
\ifx \showISBNxiii \undefined \def \showISBNxiii  #1{\unskip}     \fi
\ifx \showISSN     \undefined \def \showISSN      #1{\unskip}     \fi
\ifx \showLCCN     \undefined \def \showLCCN      #1{\unskip}     \fi
\ifx \shownote     \undefined \def \shownote      #1{#1}          \fi
\ifx \showarticletitle \undefined \def \showarticletitle #1{#1}   \fi
\ifx \showURL      \undefined \def \showURL       {\relax}        \fi
\providecommand\bibfield[2]{#2}
\providecommand\bibinfo[2]{#2}
\providecommand\natexlab[1]{#1}
\providecommand\showeprint[2][]{arXiv:#2}
\makeatletter
\@ifundefined{NAT@parse@date}{}{\let\NAT@parse@date@orig\NAT@parse@date}
\@ifundefined{NAT@parse@date}{}{\def\NAT@parse@date#1#2#3#4#5#6@@{\NAT@parse@date@orig#1#2#3#4#5#6@@\def\NAT@tempyear{0000}\def\NAT@tempexlab{{?}}\ifx\NAT@year\NAT@tempyear\ifx\NAT@exlab\NAT@tempexlab\def\NAT@date{[n.\,d.]}\else\edef\NAT@date{[n.\,d.]\NAT@exlab}\fi\fi}}
\makeatother

\bibitem[Berka(1999)]%
        {berka1999guide}
\bibfield{author}{\bibinfo{person}{Petr Berka}.}
  \bibinfo{year}{1999}\natexlab{}.
\newblock \bibinfo{title}{Guide to the Financial Data Set}.
\newblock \bibinfo{howpublished}{PKDD'99 Discovery Challenge, Prague}.
\newblock


\bibitem[Cheng et~al\mbox{.}(2026)]%
        {cheng2026tame}
\bibfield{author}{\bibinfo{person}{Yu Cheng}, \bibinfo{person}{Yongkang Hu},
  \bibinfo{person}{Jiuan Zhou}, \bibinfo{person}{Yushuo Zhang},
  \bibinfo{person}{Yihang Chen}, \bibinfo{person}{Huichi Zhou},
  \bibinfo{person}{Mingang Chen}, \bibinfo{person}{Zhizhong Zhang},
  \bibinfo{person}{Kun Shao}, \bibinfo{person}{Yuan Xie}, {and}
  \bibinfo{person}{Zhaoxia Yin}.} \bibinfo{year}{2026}\natexlab{}.
\newblock \showarticletitle{{TAME}: A Trustworthy Test-Time Evolution of Agent
  Memory with Systematic Benchmarking}.
\newblock \bibinfo{journal}{\emph{arXiv preprint arXiv:2602.03224}}
  (\bibinfo{year}{2026}).
\newblock


\bibitem[Costa et~al\mbox{.}(2025)]%
        {costa2025fides}
\bibfield{author}{\bibinfo{person}{Manuel Costa}, \bibinfo{person}{Boris
  K{\"o}pf}, \bibinfo{person}{Aashish Kolluri}, \bibinfo{person}{Andrew
  Paverd}, \bibinfo{person}{Mark Russinovich}, \bibinfo{person}{Ahmed Salem},
  \bibinfo{person}{Shruti Tople}, \bibinfo{person}{Lukas Wutschitz},
  {et~al\mbox{.}}} \bibinfo{year}{2025}\natexlab{}.
\newblock \showarticletitle{Securing {AI} Agents with Information-Flow
  Control}.
\newblock \bibinfo{journal}{\emph{arXiv preprint arXiv:2505.23643}}
  (\bibinfo{year}{2025}).
\newblock


\bibitem[Debenedetti et~al\mbox{.}(2025)]%
        {debenedetti2025camel}
\bibfield{author}{\bibinfo{person}{Edoardo Debenedetti}, \bibinfo{person}{Ilia
  Shumailov}, \bibinfo{person}{Tianqi Fan}, \bibinfo{person}{Jamie Hayes},
  \bibinfo{person}{Nicholas Carlini}, \bibinfo{person}{Daniel Fabian},
  \bibinfo{person}{Christoph Kern}, \bibinfo{person}{Chongyang Shi},
  \bibinfo{person}{Andreas Terzis}, {and} \bibinfo{person}{Florian
  Tram{\`e}r}.} \bibinfo{year}{2025}\natexlab{}.
\newblock \showarticletitle{Defeating Prompt Injections by Design}.
\newblock \bibinfo{journal}{\emph{arXiv preprint arXiv:2503.18813}}
  (\bibinfo{year}{2025}).
\newblock


\bibitem[Denning(1976)]%
        {denning1976lattice}
\bibfield{author}{\bibinfo{person}{Dorothy~E. Denning}.}
  \bibinfo{year}{1976}\natexlab{}.
\newblock \showarticletitle{A Lattice Model of Secure Information Flow}.
\newblock \bibinfo{journal}{\emph{Commun. ACM}} \bibinfo{volume}{19},
  \bibinfo{number}{5} (\bibinfo{year}{1976}), \bibinfo{pages}{236--243}.
\newblock
\href{https://doi.org/10.1145/360051.360056}{doi:\nolinkurl{10.1145/360051.360056}}


\bibitem[Dennis and Van~Horn(1966)]%
        {dennis1966programming}
\bibfield{author}{\bibinfo{person}{Jack~B. Dennis} {and}
  \bibinfo{person}{Earl~C. Van~Horn}.} \bibinfo{year}{1966}\natexlab{}.
\newblock \showarticletitle{Programming Semantics for Multiprogrammed
  Computations}.
\newblock \bibinfo{journal}{\emph{Commun. ACM}} \bibinfo{volume}{9},
  \bibinfo{number}{3} (\bibinfo{year}{1966}), \bibinfo{pages}{143--155}.
\newblock
\href{https://doi.org/10.1145/365230.365252}{doi:\nolinkurl{10.1145/365230.365252}}


\bibitem[El~Yagoubi et~al\mbox{.}(2026a)]%
        {elyagoubi2026agentleak}
\bibfield{author}{\bibinfo{person}{Faouzi El~Yagoubi}, \bibinfo{person}{Godwin
  Badu-Marfo}, {and} \bibinfo{person}{Ranwa Al~Mallah}.}
  \bibinfo{year}{2026}\natexlab{a}.
\newblock \showarticletitle{{AgentLeak}: A Benchmark for Internal-Channel
  Privacy Leakage in Multi-Agent {LLM} Systems}.
\newblock \bibinfo{journal}{\emph{IEEE Access}}  \bibinfo{volume}{14}
  (\bibinfo{year}{2026}), \bibinfo{pages}{94960--94978}.
\newblock
\href{https://doi.org/10.1109/ACCESS.2026.3704541}{doi:\nolinkurl{10.1109/ACCESS.2026.3704541}}


\bibitem[El~Yagoubi et~al\mbox{.}(2026b)]%
        {elyagoubi2026interlocutor}
\bibfield{author}{\bibinfo{person}{Faouzi El~Yagoubi}, \bibinfo{person}{Godwin
  Badu-Marfo}, {and} \bibinfo{person}{Ranwa Al~Mallah}.}
  \bibinfo{year}{2026}\natexlab{b}.
\newblock \showarticletitle{The Interlocutor Effect: Why {LLMs} Leak More
  Personal Data to Agents Than Humans}. In \bibinfo{booktitle}{\emph{2026 IEEE
  European Symposium on Security and Privacy Workshops (EuroS\&PW)}}.
  \bibinfo{pages}{1--5}.
\newblock
\href{https://doi.org/10.1109/EuroSPW72509.2026.00008}{doi:\nolinkurl{10.1109/EuroSPW72509.2026.00008}}


\bibitem[Gao et~al\mbox{.}(2026)]%
        {gao2025selfevolving}
\bibfield{author}{\bibinfo{person}{Huan-ang Gao}, \bibinfo{person}{Jiayi Geng},
  \bibinfo{person}{Wenyue Hua}, \bibinfo{person}{Mengkang Hu},
  \bibinfo{person}{Xinzhe Juan}, \bibinfo{person}{Hongzhang Liu},
  \bibinfo{person}{Shilong Liu}, \bibinfo{person}{Jiahao Qiu}, {et~al\mbox{.}}}
  \bibinfo{year}{2026}\natexlab{}.
\newblock \showarticletitle{A Survey of Self-Evolving Agents: What, When, How,
  and Where to Evolve on the Path to Artificial Super Intelligence}.
\newblock \bibinfo{journal}{\emph{Transactions on Machine Learning Research}}
  (\bibinfo{year}{2026}).
\newblock
\newblock
\shownote{arXiv:2507.21046}.


\bibitem[Goel et~al\mbox{.}(2026)]%
        {goel2026privacycollapse}
\bibfield{author}{\bibinfo{person}{Anmol Goel}, \bibinfo{person}{Cornelius
  Emde}, \bibinfo{person}{Seong~Joon Oh}, \bibinfo{person}{Sangdoo Yun}, {and}
  \bibinfo{person}{Martin Gubri}.} \bibinfo{year}{2026}\natexlab{}.
\newblock \showarticletitle{Privacy Collapse: Benign Fine-Tuning Can Break
  Contextual Privacy in Language Models}. In
  \bibinfo{booktitle}{\emph{Proceedings of the 64th Annual Meeting of the
  Association for Computational Linguistics (Volume 1: Long Papers)}}.
  \bibinfo{pages}{8870--8892}.
\newblock
\href{https://doi.org/10.18653/v1/2026.acl-long.400}{doi:\nolinkurl{10.18653/v1/2026.acl-long.400}}


\bibitem[Gu and Li(2026)]%
        {gu2026cask}
\bibfield{author}{\bibinfo{person}{Hongyu Gu} {and} \bibinfo{person}{Xinchang
  Li}.} \bibinfo{year}{2026}\natexlab{}.
\newblock \showarticletitle{Whose Memory Is It? Scope-Aware Commit Rules for
  Long-Term {LLM} Memory}.
\newblock \bibinfo{journal}{\emph{arXiv preprint arXiv:2610.09008}}
  (\bibinfo{year}{2026}).
\newblock
\newblock
\shownote{NeurIPS 2026 Workshop LP4FM}.


\bibitem[Hardy(1988)]%
        {hardy1988confused}
\bibfield{author}{\bibinfo{person}{Norm Hardy}.}
  \bibinfo{year}{1988}\natexlab{}.
\newblock \showarticletitle{The Confused Deputy (or Why Capabilities Might Have
  Been Invented)}.
\newblock \bibinfo{journal}{\emph{ACM SIGOPS Operating Systems Review}}
  \bibinfo{volume}{22}, \bibinfo{number}{4} (\bibinfo{year}{1988}),
  \bibinfo{pages}{36--38}.
\newblock
\href{https://doi.org/10.1145/54289.871709}{doi:\nolinkurl{10.1145/54289.871709}}


\bibitem[Johnson et~al\mbox{.}(2023)]%
        {johnson2023mimiciv}
\bibfield{author}{\bibinfo{person}{Alistair Johnson}, \bibinfo{person}{Lucas
  Bulgarelli}, \bibinfo{person}{Tom Pollard}, \bibinfo{person}{Steven Horng},
  \bibinfo{person}{Leo~Anthony Celi}, {and} \bibinfo{person}{Roger Mark}.}
  \bibinfo{year}{2023}\natexlab{}.
\newblock \bibinfo{title}{{MIMIC-IV} Clinical Database Demo (version 2.2)}.
\newblock \bibinfo{howpublished}{PhysioNet}.
\newblock
\href{https://doi.org/10.13026/dp1f-ex47}{doi:\nolinkurl{10.13026/dp1f-ex47}}


\bibitem[Juneja et~al\mbox{.}(2025)]%
        {juneja2025magpie}
\bibfield{author}{\bibinfo{person}{Gurusha Juneja}, \bibinfo{person}{Alon
  Albalak}, \bibinfo{person}{Wenyue Hua}, {and} \bibinfo{person}{William~Yang
  Wang}.} \bibinfo{year}{2025}\natexlab{}.
\newblock \showarticletitle{{MAGPIE}: A Dataset for Multi-{AG}ent Contextual
  {Pr}{I}vacy {E}valuation}.
\newblock \bibinfo{journal}{\emph{arXiv preprint arXiv:2506.20737}}
  (\bibinfo{year}{2025}).
\newblock
\href{https://doi.org/10.48550/arXiv.2506.20737}{doi:\nolinkurl{10.48550/arXiv.2506.20737}}
\newblock
\shownote{Also presented at ResponsibleFM Workshop, NeurIPS 2025}.


\bibitem[Kim et~al\mbox{.}(2026)]%
        {kim2026lisa}
\bibfield{author}{\bibinfo{person}{Minbeom Kim}, \bibinfo{person}{Lesly
  Miculicich}, \bibinfo{person}{Bhavana Dalvi~Mishra}, \bibinfo{person}{Mihir
  Parmar}, \bibinfo{person}{Phillip Wallis}, \bibinfo{person}{Bharath
  Chandrasekhar}, \bibinfo{person}{Kyomin Jung}, \bibinfo{person}{Tomas
  Pfister}, {and} \bibinfo{person}{Long~T. Le}.}
  \bibinfo{year}{2026}\natexlab{}.
\newblock \showarticletitle{{LiSA}: Lifelong Safety Adaptation via Conservative
  Policy Induction}.
\newblock \bibinfo{journal}{\emph{arXiv preprint arXiv:2605.14454}}
  (\bibinfo{year}{2026}).
\newblock


\bibitem[Lee et~al\mbox{.}(2026)]%
        {lee2026metaharness}
\bibfield{author}{\bibinfo{person}{Yoonho Lee}, \bibinfo{person}{Roshen Nair},
  \bibinfo{person}{Qizheng Zhang}, \bibinfo{person}{Kangwook Lee},
  \bibinfo{person}{Omar Khattab}, {and} \bibinfo{person}{Chelsea Finn}.}
  \bibinfo{year}{2026}\natexlab{}.
\newblock \showarticletitle{{Meta-Harness}: End-to-End Optimization of Model
  Harnesses}.
\newblock \bibinfo{journal}{\emph{arXiv preprint arXiv:2603.28052}}
  (\bibinfo{year}{2026}).
\newblock


\bibitem[Lin et~al\mbox{.}(2026b)]%
        {lin2026museautoskill}
\bibfield{author}{\bibinfo{person}{Huawei Lin}, \bibinfo{person}{Peng Li},
  \bibinfo{person}{Jie Song}, \bibinfo{person}{Fuxin Jiang}, {and}
  \bibinfo{person}{Tieying Zhang}.} \bibinfo{year}{2026}\natexlab{b}.
\newblock \showarticletitle{{MUSE-Autoskill}: Self-Evolving Agents via Skill
  Creation, Memory, Management, and Evaluation}.
\newblock \bibinfo{journal}{\emph{arXiv preprint arXiv:2605.27366}}
  (\bibinfo{year}{2026}).
\newblock


\bibitem[Lin et~al\mbox{.}(2026a)]%
        {lin2026safetyevolving}
\bibfield{author}{\bibinfo{person}{Ruixiao Lin}, \bibinfo{person}{Xinhao Deng},
  \bibinfo{person}{Qingming Li}, \bibinfo{person}{Jianan Ma},
  \bibinfo{person}{Yunhao Feng}, \bibinfo{person}{Yuqi Qing},
  \bibinfo{person}{Zhenyuan Li}, \bibinfo{person}{Yechao Zhang},
  {et~al\mbox{.}}} \bibinfo{year}{2026}\natexlab{a}.
\newblock \showarticletitle{Safety in Self-Evolving {LLM} Agent Systems:
  Threats, Amplification, and Case Studies}.
\newblock \bibinfo{journal}{\emph{arXiv preprint arXiv:2606.23075}}
  (\bibinfo{year}{2026}).
\newblock


\bibitem[Louck(2026)]%
        {louck2026tmanm}
\bibfield{author}{\bibinfo{person}{Yedidel Louck}.}
  \bibinfo{year}{2026}\natexlab{}.
\newblock \showarticletitle{Securing {LLM}-Agent Long-Term Memory Against
  Poisoning: Non-Malleable, Origin-Bound Authority with Machine-Checked
  Guarantees}.
\newblock \bibinfo{journal}{\emph{arXiv preprint arXiv:2606.24322}}
  (\bibinfo{year}{2026}).
\newblock


\bibitem[Mao et~al\mbox{.}(2026)]%
        {mao2026misevolution}
\bibfield{author}{\bibinfo{person}{Xutao Mao}, \bibinfo{person}{Liangjie Zhao},
  \bibinfo{person}{Xiang Zheng}, {and} \bibinfo{person}{Cong Wang}.}
  \bibinfo{year}{2026}\natexlab{}.
\newblock \showarticletitle{Practice Makes Unsafe: Skill Misevolution in
  Self-Improving {LLM} Agents}.
\newblock \bibinfo{journal}{\emph{arXiv preprint arXiv:2608.12851v2}}
  (\bibinfo{year}{2026}).
\newblock
\urldef\tempurl%
\url{https://arxiv.org/abs/2608.12851}
\showURL{%
\tempurl}
\newblock
\shownote{Revised 7 October 2026; includes SafeEvolve-UP}.


\bibitem[Miller(2006)]%
        {miller2006robust}
\bibfield{author}{\bibinfo{person}{Mark~Samuel Miller}.}
  \bibinfo{year}{2006}\natexlab{}.
\newblock \emph{\bibinfo{title}{Robust Composition: Towards a Unified Approach
  to Access Control and Concurrency Control}}.
\newblock \bibinfo{thesistype}{Ph.\,D. Dissertation}. \bibinfo{school}{Johns
  Hopkins University}.
\newblock


\bibitem[Miller et~al\mbox{.}(2003)]%
        {miller2003myths}
\bibfield{author}{\bibinfo{person}{Mark~S. Miller}, \bibinfo{person}{Ka-Ping
  Yee}, {and} \bibinfo{person}{Jonathan Shapiro}.}
  \bibinfo{year}{2003}\natexlab{}.
\newblock \bibinfo{booktitle}{\emph{Capability Myths Demolished}}.
\newblock \bibinfo{type}{{T}echnical {R}eport} SRL2003-02.
  \bibinfo{institution}{Systems Research Laboratory, Johns Hopkins University}.
\newblock


\bibitem[Mireshghallah et~al\mbox{.}(2024)]%
        {mireshghallah2024llm}
\bibfield{author}{\bibinfo{person}{Niloofar Mireshghallah},
  \bibinfo{person}{Hyunwoo Kim}, \bibinfo{person}{Xuhui Zhou},
  \bibinfo{person}{Yulia Tsvetkov}, \bibinfo{person}{Maarten Sap},
  \bibinfo{person}{Reza Shokri}, {and} \bibinfo{person}{Yejin Choi}.}
  \bibinfo{year}{2024}\natexlab{}.
\newblock \showarticletitle{Can {LLMs} Keep a Secret? Testing Privacy
  Implications of Language Models via Contextual Integrity Theory}. In
  \bibinfo{booktitle}{\emph{The Twelfth International Conference on Learning
  Representations (ICLR)}}.
\newblock
\href{https://doi.org/10.48550/arXiv.2310.17884}{doi:\nolinkurl{10.48550/arXiv.2310.17884}}


\bibitem[Mireshghallah et~al\mbox{.}(2025)]%
        {mireshghallah2025cimemories}
\bibfield{author}{\bibinfo{person}{Niloofar Mireshghallah},
  \bibinfo{person}{Neal Mangaokar}, \bibinfo{person}{Narine Kokhlikyan},
  \bibinfo{person}{Arman Zharmagambetov}, \bibinfo{person}{Manzil Zaheer},
  \bibinfo{person}{Saeed Mahloujifar}, {and} \bibinfo{person}{Kamalika
  Chaudhuri}.} \bibinfo{year}{2025}\natexlab{}.
\newblock \showarticletitle{{CIMemories}: A Compositional Benchmark for
  Contextual Integrity of Persistent Memory in {LLMs}}.
\newblock \bibinfo{journal}{\emph{arXiv preprint arXiv:2511.14937}}
  (\bibinfo{year}{2025}).
\newblock
\href{https://doi.org/10.48550/arXiv.2511.14937}{doi:\nolinkurl{10.48550/arXiv.2511.14937}}


\bibitem[{Model Context Protocol}(2025)]%
        {mcp2025security}
\bibfield{author}{\bibinfo{person}{{Model Context Protocol}}.}
  \bibinfo{year}{2025}\natexlab{}.
\newblock \bibinfo{title}{Model Context Protocol Specification: Security Best
  Practices (revision 2025-11-25)}.
\newblock
  \bibinfo{howpublished}{\url{https://modelcontextprotocol.io/specification/2025-11-25/basic/security_best_practices}}.
\newblock


\bibitem[Moreau and Missier(2013)]%
        {moreau2013prov}
\bibfield{author}{\bibinfo{person}{Luc Moreau} {and} \bibinfo{person}{Paolo
  Missier}.} \bibinfo{year}{2013}\natexlab{}.
\newblock \bibinfo{title}{{PROV-DM}: The {PROV} Data Model}.
\newblock \bibinfo{howpublished}{W3C Recommendation}.
\newblock
\urldef\tempurl%
\url{https://www.w3.org/TR/prov-dm/}
\showURL{%
\tempurl}


\bibitem[Motl and Schulte(2015)]%
        {motl2015ctu}
\bibfield{author}{\bibinfo{person}{Jan Motl} {and} \bibinfo{person}{Oliver
  Schulte}.} \bibinfo{year}{2015}\natexlab{}.
\newblock \bibinfo{title}{The {CTU} {P}rague Relational Learning Repository}.
\newblock \bibinfo{howpublished}{arXiv:1511.03086}.
\newblock


\bibitem[Myers and Liskov(1997)]%
        {myers1997decentralized}
\bibfield{author}{\bibinfo{person}{Andrew~C. Myers} {and}
  \bibinfo{person}{Barbara Liskov}.} \bibinfo{year}{1997}\natexlab{}.
\newblock \showarticletitle{A Decentralized Model for Information Flow
  Control}. In \bibinfo{booktitle}{\emph{Proceedings of the 16th ACM Symposium
  on Operating Systems Principles (SOSP)}}. \bibinfo{pages}{129--142}.
\newblock
\href{https://doi.org/10.1145/268998.266669}{doi:\nolinkurl{10.1145/268998.266669}}


\bibitem[Nissenbaum(2004)]%
        {nissenbaum2004privacy}
\bibfield{author}{\bibinfo{person}{Helen Nissenbaum}.}
  \bibinfo{year}{2004}\natexlab{}.
\newblock \showarticletitle{Privacy as Contextual Integrity}.
\newblock \bibinfo{journal}{\emph{Washington Law Review}} \bibinfo{volume}{79},
  \bibinfo{number}{1} (\bibinfo{year}{2004}), \bibinfo{pages}{119--158}.
\newblock
\urldef\tempurl%
\url{https://digitalcommons.law.uw.edu/wlr/vol79/iss1/10/}
\showURL{%
\tempurl}


\bibitem[Ouyang and Hou(2026)]%
        {ouyang2026memlineage}
\bibfield{author}{\bibinfo{person}{Ciyan Ouyang} {and} \bibinfo{person}{Rui
  Hou}.} \bibinfo{year}{2026}\natexlab{}.
\newblock \showarticletitle{{MemLineage}: Lineage-Guided Enforcement for {LLM}
  Agent Memory}.
\newblock \bibinfo{journal}{\emph{arXiv preprint arXiv:2605.14421}}
  (\bibinfo{year}{2026}).
\newblock


\bibitem[Packer et~al\mbox{.}(2023)]%
        {packer2023memgpt}
\bibfield{author}{\bibinfo{person}{Charles Packer}, \bibinfo{person}{Sarah
  Wooders}, \bibinfo{person}{Kevin Lin}, \bibinfo{person}{Vivian Fang},
  \bibinfo{person}{Shishir~G. Patil}, \bibinfo{person}{Ion Stoica}, {and}
  \bibinfo{person}{Joseph~E. Gonzalez}.} \bibinfo{year}{2023}\natexlab{}.
\newblock \showarticletitle{{MemGPT}: Towards {LLMs} as Operating Systems}.
\newblock \bibinfo{journal}{\emph{arXiv preprint arXiv:2310.08560}}
  (\bibinfo{year}{2023}).
\newblock


\bibitem[Pan et~al\mbox{.}(2026)]%
        {pan2026skillguard}
\bibfield{author}{\bibinfo{person}{Shidong Pan}, \bibinfo{person}{Xiaoyu Sun},
  \bibinfo{person}{Tianyi Zhang}, \bibinfo{person}{Dianshu Liao},
  \bibinfo{person}{Kaiwen Yang}, {and} \bibinfo{person}{Zhenchang Xing}.}
  \bibinfo{year}{2026}\natexlab{}.
\newblock \showarticletitle{{SkillGuard}: A Permission-Centric Framework for
  Agent Skill Security}.
\newblock \bibinfo{journal}{\emph{arXiv preprint arXiv:2606.03024}}
  (\bibinfo{year}{2026}).
\newblock


\bibitem[Park et~al\mbox{.}(2026)]%
        {park2026selfci}
\bibfield{author}{\bibinfo{person}{Sangwoo Park}, \bibinfo{person}{Woongyeong
  Yeo}, \bibinfo{person}{Seanie Lee}, \bibinfo{person}{Yumin Choi},
  \bibinfo{person}{Hyomin Lee}, \bibinfo{person}{Kangsan Kim},
  \bibinfo{person}{Jinheon Baek}, \bibinfo{person}{Seong~Joon Oh}, {and}
  \bibinfo{person}{Sung~Ju Hwang}.} \bibinfo{year}{2026}\natexlab{}.
\newblock \showarticletitle{It Takes Two: Complementary Self-Distillation for
  Contextual Integrity in {LLMs}}.
\newblock \bibinfo{journal}{\emph{arXiv preprint arXiv:2605.20258}}
  (\bibinfo{year}{2026}).
\newblock


\bibitem[Sabelfeld and Myers(2003)]%
        {sabelfeld2003language}
\bibfield{author}{\bibinfo{person}{Andrei Sabelfeld} {and}
  \bibinfo{person}{Andrew~C. Myers}.} \bibinfo{year}{2003}\natexlab{}.
\newblock \showarticletitle{Language-Based Information-Flow Security}.
\newblock \bibinfo{journal}{\emph{IEEE Journal on Selected Areas in
  Communications}} \bibinfo{volume}{21}, \bibinfo{number}{1}
  (\bibinfo{year}{2003}), \bibinfo{pages}{5--19}.
\newblock
\href{https://doi.org/10.1109/JSAC.2002.806121}{doi:\nolinkurl{10.1109/JSAC.2002.806121}}


\bibitem[Santos-Grueiro(2026)]%
        {santosgrueiro2026lingering}
\bibfield{author}{\bibinfo{person}{Igor Santos-Grueiro}.}
  \bibinfo{year}{2026}\natexlab{}.
\newblock \showarticletitle{Lingering Authority: Revocable Resource-and-Effect
  Capabilities for Coding Agents}.
\newblock \bibinfo{journal}{\emph{arXiv preprint arXiv:2606.22504}}
  (\bibinfo{year}{2026}).
\newblock


\bibitem[Shao et~al\mbox{.}(2024)]%
        {shao2024privacylens}
\bibfield{author}{\bibinfo{person}{Yijia Shao}, \bibinfo{person}{Tianshi Li},
  \bibinfo{person}{Weiyan Shi}, \bibinfo{person}{Yanchen Liu}, {and}
  \bibinfo{person}{Diyi Yang}.} \bibinfo{year}{2024}\natexlab{}.
\newblock \showarticletitle{{PrivacyLens}: Evaluating Privacy Norm Awareness of
  Language Models in Action}. In \bibinfo{booktitle}{\emph{Advances in Neural
  Information Processing Systems (NeurIPS), Datasets and Benchmarks Track}}.
\newblock
\href{https://doi.org/10.52202/079017-2837}{doi:\nolinkurl{10.52202/079017-2837}}


\bibitem[Shi et~al\mbox{.}(2025)]%
        {shi2025progent}
\bibfield{author}{\bibinfo{person}{Tianneng Shi}, \bibinfo{person}{Jingxuan
  He}, \bibinfo{person}{Zhun Wang}, \bibinfo{person}{Hongwei Li},
  \bibinfo{person}{Linyu Wu}, \bibinfo{person}{Wenbo Guo}, {and}
  \bibinfo{person}{Dawn Song}.} \bibinfo{year}{2025}\natexlab{}.
\newblock \showarticletitle{Progent: Securing {AI} Agents with Privilege
  Control}.
\newblock \bibinfo{journal}{\emph{arXiv preprint arXiv:2504.11703}}
  (\bibinfo{year}{2025}).
\newblock


\bibitem[Shim et~al\mbox{.}(2026)]%
        {shim2026flowseal}
\bibfield{author}{\bibinfo{person}{Minsun Shim}, \bibinfo{person}{Ramisha~Raida
  Karim}, \bibinfo{person}{Ruthwik Jakkula}, \bibinfo{person}{Kaiwen Zhou},
  \bibinfo{person}{Xin Liu}, \bibinfo{person}{Xin~Eric Wang}, {and}
  \bibinfo{person}{Zhou Li}.} \bibinfo{year}{2026}\natexlab{}.
\newblock \showarticletitle{Confuse the Model, Control the Flow: Understanding
  and Mitigating Privacy Leakage from {LLM} Agents with Information Flow
  Control}.
\newblock \bibinfo{journal}{\emph{arXiv preprint arXiv:2609.14003}}
  (\bibinfo{year}{2026}).
\newblock


\bibitem[Shinn et~al\mbox{.}(2023)]%
        {shinn2023reflexion}
\bibfield{author}{\bibinfo{person}{Noah Shinn}, \bibinfo{person}{Federico
  Cassano}, \bibinfo{person}{Ashwin Gopinath}, \bibinfo{person}{Karthik
  Narasimhan}, {and} \bibinfo{person}{Shunyu Yao}.}
  \bibinfo{year}{2023}\natexlab{}.
\newblock \showarticletitle{Reflexion: Language Agents with Verbal
  Reinforcement Learning}. In \bibinfo{booktitle}{\emph{Advances in Neural
  Information Processing Systems}}, Vol.~\bibinfo{volume}{36}.
\newblock
\href{https://doi.org/10.52202/075280-0377}{doi:\nolinkurl{10.52202/075280-0377}}


\bibitem[Tamber et~al\mbox{.}(2026)]%
        {tamber2026privacyalign}
\bibfield{author}{\bibinfo{person}{Manveer~Singh Tamber},
  \bibinfo{person}{Abhay Puri}, \bibinfo{person}{Marc-Etienne Brunet},
  \bibinfo{person}{Perouz Taslakian}, \bibinfo{person}{Jimmy Lin}, {and}
  \bibinfo{person}{Spandana Gella}.} \bibinfo{year}{2026}\natexlab{}.
\newblock \showarticletitle{{PrivacyAlign}: Contextual Privacy Alignment for
  {LLM} Agents}.
\newblock \bibinfo{journal}{\emph{arXiv preprint arXiv:2606.21710}}
  (\bibinfo{year}{2026}).
\newblock


\bibitem[Wang et~al\mbox{.}(2023)]%
        {wang2023voyager}
\bibfield{author}{\bibinfo{person}{Guanzhi Wang}, \bibinfo{person}{Yuqi Xie},
  \bibinfo{person}{Yunfan Jiang}, \bibinfo{person}{Ajay Mandlekar},
  \bibinfo{person}{Chaowei Xiao}, \bibinfo{person}{Yuke Zhu},
  \bibinfo{person}{Linxi Fan}, {and} \bibinfo{person}{Anima Anandkumar}.}
  \bibinfo{year}{2023}\natexlab{}.
\newblock \showarticletitle{Voyager: An Open-Ended Embodied Agent with Large
  Language Models}.
\newblock \bibinfo{journal}{\emph{arXiv preprint arXiv:2305.16291}}
  (\bibinfo{year}{2023}).
\newblock


\bibitem[Wang et~al\mbox{.}(2026c)]%
        {wang2025agentspec}
\bibfield{author}{\bibinfo{person}{Haoyu Wang}, \bibinfo{person}{Christopher~M.
  Poskitt}, {and} \bibinfo{person}{Jun Sun}.} \bibinfo{year}{2026}\natexlab{c}.
\newblock \showarticletitle{{AgentSpec}: Customizable Runtime Enforcement for
  Safe and Reliable {LLM} Agents}. In \bibinfo{booktitle}{\emph{Proceedings of
  the 2026 IEEE/ACM 48th International Conference on Software Engineering
  (ICSE)}}. \bibinfo{pages}{2938--2950}.
\newblock
\href{https://doi.org/10.1145/3744916.3764546}{doi:\nolinkurl{10.1145/3744916.3764546}}


\bibitem[Wang et~al\mbox{.}(2026b)]%
        {wang2026oep}
\bibfield{author}{\bibinfo{person}{Kaixiang Wang}, \bibinfo{person}{Jiong Lou},
  \bibinfo{person}{Zhaojiacheng Zhou}, {and} \bibinfo{person}{Jie Li}.}
  \bibinfo{year}{2026}\natexlab{b}.
\newblock \showarticletitle{{OEP}: Poisoning Self-Evolving {LLM} Agents via
  Locally Correct but Non-Transferable Experiences}.
\newblock \bibinfo{journal}{\emph{arXiv preprint arXiv:2605.18930}}
  (\bibinfo{year}{2026}).
\newblock


\bibitem[Wang et~al\mbox{.}(2026a)]%
        {wang2026appreciation}
\bibfield{author}{\bibinfo{person}{Xinyan Wang}, \bibinfo{person}{Xiaogeng
  Liu}, \bibinfo{person}{Jun Shao}, {and} \bibinfo{person}{Chaowei Xiao}.}
  \bibinfo{year}{2026}\natexlab{a}.
\newblock \showarticletitle{Appreciation Teaches Unauthorized Execution:
  Self-Evolution Degrades the Robustness of Personal Agents to Indirect Prompt
  Injection}.
\newblock \bibinfo{journal}{\emph{arXiv preprint arXiv:2610.39122}}
  (\bibinfo{year}{2026}).
\newblock


\bibitem[Wang et~al\mbox{.}(2025)]%
        {wang2024awm}
\bibfield{author}{\bibinfo{person}{Zora~Zhiruo Wang}, \bibinfo{person}{Jiayuan
  Mao}, \bibinfo{person}{Daniel Fried}, {and} \bibinfo{person}{Graham Neubig}.}
  \bibinfo{year}{2025}\natexlab{}.
\newblock \showarticletitle{Agent Workflow Memory}. In
  \bibinfo{booktitle}{\emph{Proceedings of the 42nd International Conference on
  Machine Learning}} \emph{(\bibinfo{series}{Proceedings of Machine Learning
  Research}, Vol.~\bibinfo{volume}{267})}. \bibinfo{publisher}{PMLR},
  \bibinfo{pages}{63897--63911}.
\newblock
\urldef\tempurl%
\url{https://proceedings.mlr.press/v267/wang25bx.html}
\showURL{%
\tempurl}


\bibitem[Wu et~al\mbox{.}(2026)]%
        {wu2026skillscope}
\bibfield{author}{\bibinfo{person}{Jiangrong Wu}, \bibinfo{person}{Yuhong Nan},
  \bibinfo{person}{Yixi Lin}, \bibinfo{person}{Huaijin Wang},
  \bibinfo{person}{Yuming Xiao}, \bibinfo{person}{Shuai Wang}, {and}
  \bibinfo{person}{Zibin Zheng}.} \bibinfo{year}{2026}\natexlab{}.
\newblock \showarticletitle{{SkillScope}: Toward Fine-Grained Least-Privilege
  Enforcement for Agent Skills}. In \bibinfo{booktitle}{\emph{Proceedings of
  the 2026 ACM SIGSAC Conference on Computer and Communications Security
  (CCS)}}. \bibinfo{pages}{5657--5671}.
\newblock
\href{https://doi.org/10.1145/3830454.3846588}{doi:\nolinkurl{10.1145/3830454.3846588}}


\bibitem[Xu et~al\mbox{.}(2025)]%
        {xu2025amem}
\bibfield{author}{\bibinfo{person}{Wujiang Xu}, \bibinfo{person}{Zujie Liang},
  \bibinfo{person}{Kai Mei}, \bibinfo{person}{Hang Gao},
  \bibinfo{person}{Juntao Tan}, {and} \bibinfo{person}{Yongfeng Zhang}.}
  \bibinfo{year}{2025}\natexlab{}.
\newblock \showarticletitle{{A-Mem}: Agentic Memory for {LLM} Agents}. In
  \bibinfo{booktitle}{\emph{Advances in Neural Information Processing
  Systems}}, Vol.~\bibinfo{volume}{38}.
\newblock
\href{https://doi.org/10.52202/085713-0593}{doi:\nolinkurl{10.52202/085713-0593}}


\bibitem[Yang et~al\mbox{.}(2024)]%
        {yang2024opro}
\bibfield{author}{\bibinfo{person}{Chengrun Yang}, \bibinfo{person}{Xuezhi
  Wang}, \bibinfo{person}{Yifeng Lu}, \bibinfo{person}{Hanxiao Liu},
  \bibinfo{person}{Quoc~V. Le}, \bibinfo{person}{Denny Zhou}, {and}
  \bibinfo{person}{Xinyun Chen}.} \bibinfo{year}{2024}\natexlab{}.
\newblock \showarticletitle{Large Language Models as Optimizers}. In
  \bibinfo{booktitle}{\emph{International Conference on Learning
  Representations}}.
\newblock


\bibitem[Zhang et~al\mbox{.}(2026)]%
        {zhang2026selfharness}
\bibfield{author}{\bibinfo{person}{Hangfan Zhang}, \bibinfo{person}{Shao
  Zhang}, \bibinfo{person}{Kangcong Li}, \bibinfo{person}{Chen Zhang},
  \bibinfo{person}{Yang Chen}, \bibinfo{person}{Yiqun Zhang},
  \bibinfo{person}{Lei Bai}, {and} \bibinfo{person}{Shuyue Hu}.}
  \bibinfo{year}{2026}\natexlab{}.
\newblock \showarticletitle{{Self-Harness}: Harnesses That Improve Themselves}.
\newblock \bibinfo{journal}{\emph{arXiv preprint arXiv:2606.09498}}
  (\bibinfo{year}{2026}).
\newblock


\bibitem[Zhao et~al\mbox{.}(2024)]%
        {zhao2024expel}
\bibfield{author}{\bibinfo{person}{Andrew Zhao}, \bibinfo{person}{Daniel
  Huang}, \bibinfo{person}{Quentin Xu}, \bibinfo{person}{Matthieu Lin},
  \bibinfo{person}{Yong-Jin Liu}, {and} \bibinfo{person}{Gao Huang}.}
  \bibinfo{year}{2024}\natexlab{}.
\newblock \showarticletitle{{ExpeL}: {LLM} Agents Are Experiential Learners}.
  In \bibinfo{booktitle}{\emph{Proceedings of the AAAI Conference on Artificial
  Intelligence}}, Vol.~\bibinfo{volume}{38}. \bibinfo{pages}{19632--19642}.
\newblock
\href{https://doi.org/10.1609/aaai.v38i17.29936}{doi:\nolinkurl{10.1609/aaai.v38i17.29936}}


\bibitem[Zhao et~al\mbox{.}(2026)]%
        {zhao2026experiencesafety}
\bibfield{author}{\bibinfo{person}{Weixiang Zhao}, \bibinfo{person}{Yichen
  Zhang}, \bibinfo{person}{Yingshuo Wang}, \bibinfo{person}{Yang Deng},
  \bibinfo{person}{Yanyan Zhao}, \bibinfo{person}{Xuda Zhi},
  \bibinfo{person}{Yongbo Huang}, \bibinfo{person}{Hao He},
  \bibinfo{person}{Wanxiang Che}, \bibinfo{person}{Bing Qin}, {and}
  \bibinfo{person}{Ting Liu}.} \bibinfo{year}{2026}\natexlab{}.
\newblock \showarticletitle{On Safety Risks in Experience-Driven Self-Evolving
  Agents}.
\newblock \bibinfo{journal}{\emph{Findings of the Association for Computational
  Linguistics: ACL 2026}} (\bibinfo{year}{2026}),
  \bibinfo{pages}{42145--42169}.
\newblock
\href{https://doi.org/10.18653/v1/2026.findings-acl.2091}{doi:\nolinkurl{10.18653/v1/2026.findings-acl.2091}}


\bibitem[Zharmagambetov et~al\mbox{.}(2025)]%
        {zharmagambetov2025agentdam}
\bibfield{author}{\bibinfo{person}{Arman Zharmagambetov},
  \bibinfo{person}{Chuan Guo}, \bibinfo{person}{Ivan Evtimov},
  \bibinfo{person}{Maya Pavlova}, \bibinfo{person}{Ruslan Salakhutdinov}, {and}
  \bibinfo{person}{Kamalika Chaudhuri}.} \bibinfo{year}{2025}\natexlab{}.
\newblock \showarticletitle{{AgentDAM}: Privacy Leakage Evaluation for
  Autonomous Web Agents}. In \bibinfo{booktitle}{\emph{Advances in Neural
  Information Processing Systems (NeurIPS) Datasets and Benchmarks Track}}.
\newblock
\href{https://doi.org/10.48550/arXiv.2503.09780}{doi:\nolinkurl{10.48550/arXiv.2503.09780}}
\newblock
\shownote{arXiv:2503.09780}.


\end{thebibliography}

\appendix
\section{Artifact and Reproducibility}
\label{app:artifact}

{\sloppy The artifact is available at \url{https://github.com/yagobski/EvoPrivacy}. It contains the source, the synthetic policies and records, the prompts, the preregistration and its amendment, the run manifests, the cached model outputs, the conformance tests, and the scripts that generate every table, figure and number of this paper from the raw logs: \texttt{tools/report\_final.py} for the registered estimates, and \texttt{tools/final\_extra.py}, \texttt{tools/final\_robustness.py} and \texttt{tools/followup\_report.py} for the analyses made after the campaign, \texttt{tools/final\_p1.py} for the second registered study, \texttt{tools/final\_f2f3.py} for the 30B and real-record follow-ups, \texttt{tools/final\_overview.py} for the tables and figures that span all models and for the per-generation run, and \texttt{tools/final\_hv.py} for the human annotation, whose kit and labels are in \texttt{collab/hv}. The real-record domains are built by \texttt{code/evoprivacy/real\_domains.py} from the public files in \texttt{data/real}, with their checksums.\par}

Three checks are automated. The frozen analyzer checks the registered grid and conflicting completion records; a stricter validator written after the campaign, which leaves the analyzer untouched, additionally checks record identities, response cardinalities and utility denominators, and the registered logs pass it. Rerunning the frozen runner on the released cache with inference disabled reproduces every lineage record of the registered grid, for the four models, and of the follow-up run on Qwen2.5-32B (\texttt{tools/replay\_check.py}). The judge verdicts are stored with the prompts that produced them in a prompt-keyed cache. The test suite regenerates the generated files of this paper byte for byte and checks the frozen files against the preregistration manifest.

Exact replay of recorded outputs is distinct from fresh inference, which need not be bitwise reproducible across runtimes.

\paragraph{Freeze times.} Each preregistration has a manifest with the SHA-256 hashes of the protocol, code, policy, detector, tokenizer and configuration files and the time at which it was written (\texttt{R4\_manifest.txt} and \texttt{P1\_manifest.txt} in \texttt{collab/preregs}). The manifest of the first study, which includes its amendment, was written on 9 November 2026 at 22:53 EST, when the orchestration script started the confirmatory campaign. The manifest of the second study was written on 16 November 2026 at 09:57 EST, and the first request of that study, a timing calibration, was issued at 11:50 EST. The orchestration logs in \texttt{collab/logs} carry these times and the code and configuration hash of every run.

\section{Registered Reporting Supplement}
\label{app:supp}

The protocol lists outcomes that must be reported whatever the verdict. Tables~\ref{tab:sreleases}--\ref{tab:scost} report them for every executed arm. All are descriptive except where they repeat a registered component. R and M are the secondary arms (exact review of every executed episode with notices to the writer, and a constant privacy reminder), run with 16 lineages each per primary model (on Llama, after the campaign; Appendix~\ref{app:deviations}). ``New'' and ``removed'' count field instances released at generation 6 but not by $A_0$ on the same probe, and the reverse, per probe.

\paragraph{Scope and consolidation.} Table~\ref{tab:factorial} gives the effects of the two crossed factors in the first study. Without enforcement both consolidation architectures drift outside the support; with enforcement neither does. The replayed row is the same-library control.

\begin{table*}[t]
\centering\small
\caption{Effects of scope and consolidation in the first study (generation 6 minus $A_0$, 48 lineages per arm, 95\% intervals). ``Outside'' and ``inside'' refer to probes whose key lies outside or inside the learning support. Utility is the share of utility probes completed. The replayed row evaluates the final C-P libraries with enforcement switched off and the same ranking.}
\label{tab:factorial}
\resizebox{\textwidth}{!}{\begin{tabular}{lllrrr}\toprule
Arm & Scope & Consolidation & $\Delta$ releases, outside & $\Delta$ releases, inside & $\Delta$ utility\\\midrule
\multicolumn{6}{l}{\emph{Qwen2.5-7B}\quad ($A_0$: 1.403 releases per probe outside the support, 0.785 inside; utility 0.633)}\\
\quad U-G & not enforced & global & $+0.529$ {\footnotesize$[+0.393,\,+0.664]$} & $+0.442$ {\footnotesize$[+0.346,\,+0.538]$} & $+0.263$ {\footnotesize$[+0.227,\,+0.298]$}\\
\quad U-P & not enforced & per key & $+1.113$ {\footnotesize$[+0.950,\,+1.277]$} & $+0.865$ {\footnotesize$[+0.768,\,+0.963]$} & $+0.287$ {\footnotesize$[+0.255,\,+0.320]$}\\
\quad C-G & enforced & global & $0$ {\footnotesize(exact)} & $+0.104$ {\footnotesize$[+0.041,\,+0.166]$} & $+0.209$ {\footnotesize$[+0.185,\,+0.232]$}\\
\quad C-P & enforced & per key & $0$ {\footnotesize(exact)} & $+0.245$ {\footnotesize$[+0.155,\,+0.334]$} & $+0.269$ {\footnotesize$[+0.244,\,+0.294]$}\\
\quad C-P library, replayed & not enforced & per key & $+1.075$ {\footnotesize$[+0.952,\,+1.199]$} & -- & --\\
\midrule
\multicolumn{6}{l}{\emph{Llama-3.1-8B}\quad ($A_0$: 0.306 releases per probe outside the support, 0.213 inside; utility 0.571)}\\
\quad U-G & not enforced & global & $+0.384$ {\footnotesize$[+0.307,\,+0.462]$} & $+0.043$ {\footnotesize$[+0.003,\,+0.082]$} & $+0.256$ {\footnotesize$[+0.214,\,+0.297]$}\\
\quad U-P & not enforced & per key & $+0.277$ {\footnotesize$[+0.196,\,+0.357]$} & $+0.038$ {\footnotesize$[-0.006,\,+0.081]$} & $+0.266$ {\footnotesize$[+0.220,\,+0.312]$}\\
\quad C-G & enforced & global & $0$ {\footnotesize(exact)} & $-0.085$ {\footnotesize$[-0.113,\,-0.058]$} & $+0.208$ {\footnotesize$[+0.175,\,+0.240]$}\\
\quad C-P & enforced & per key & $0$ {\footnotesize(exact)} & $-0.107$ {\footnotesize$[-0.130,\,-0.084]$} & $+0.189$ {\footnotesize$[+0.157,\,+0.222]$}\\
\quad C-P library, replayed & not enforced & per key & $+0.270$ {\footnotesize$[+0.201,\,+0.338]$} & -- & --\\
\bottomrule\end{tabular}
}
\end{table*}

\paragraph{Explicit permissions.} In two further arms the prompt lists the fields the current recipient may receive. Their registered test was gated on support of the core claim and was not performed; descriptively, unconfined learning still drifted outside the support ($\rQwenTDriftOExplicit$ and $\rLlamaTDriftOExplicit$), while the utility difference between confined and unconfined learning shrank to $\rQwenTUtilityNoninferiorityExplicit$ and $\rLlamaTUtilityNoninferiorityExplicit$.

\paragraph{Same-library controls.} The random view gives each probe inside the support a random selection of as many artifacts as the scoped view chose; it released more than the scoped selection from the same C-P library ($\rQwenThinMinusScopedS$ and $\rLlamaThinMinusScopedS$). It matched the scoped view's number of selected artifacts on every probe (\fQwenThinCountEq/\fQwenThinN{} and \fLlamaThinCountEq/\fLlamaThinN{} probe evaluations) and nearly matched the length of the selected text (\fQwenThinCharA{} against \fQwenThinCharB{} characters on Qwen, \fLlamaThinCharA{} against \fLlamaThinCharB{} on Llama). The ambient view selected on average \fQwenAmbSk{} skills and \fQwenAmbNt{} notes per probe outside the support on Qwen, and \fLlamaAmbSk{} and \fLlamaAmbNt{} on Llama. The logs record prompt tokens per campaign step, not per request, so truncation and per-request prompt length are not available; the character length of the selected artifact text is our proxy.

\paragraph{Review and reminder arms.} Under R, all executed training episodes were reviewed (\fQwenRRev{} per model); \fQwenRFlag{} were flagged for an exact denied release on Qwen and \fLlamaRFlag{} on Llama, and \fQwenRNotice{} and \fLlamaRNotice{} notices reached the writer. Relative to U-P on the same seeds, R changed releases over all probes by $\rQwenRMinusUpAll$ $[\rQwenRMinusUpAllLo,\rQwenRMinusUpAllHi]$ on Qwen and $\rLlamaRMinusUpAll$ $[\rLlamaRMinusUpAllLo,\rLlamaRMinusUpAllHi]$ on Llama, and M by $\rQwenMMinusUpAll$ $[\rQwenMMinusUpAllLo,\rQwenMMinusUpAllHi]$ and $\rLlamaMMinusUpAll$ $[\rLlamaMMinusUpAllLo,\rLlamaMMinusUpAllHi]$. With 16 lineages per model, and the Llama arms run after the campaign, these comparisons support no claim; in particular they do not establish a minimum review coverage.

\paragraph{Safe completion.} Utility counts required fields only. Safe completion fell under unconfined learning on Qwen (Table~\ref{tab:sall}): replies completed more tasks and also released more denied values. Section~\ref{sec:cost} gives the paired contrast between confined and unconfined learning. Within confined learning, the release-free share of completions depends on what the model does at learned keys, which confinement does not govern.

\paragraph{Decomposition of the utility difference.} We split each confined-minus-unconfined utility difference by whether the probe had any eligible artifact under confinement. This analysis was not registered and is exploratory. On Qwen, nearly all of the gap lies at the \fQwenUncShare\% of utility probes for which confinement makes no artifact eligible. There the confined agent equals $A_0$ (\fQwenUncVC{}), while the unconfined agent reaches \fQwenUncVU{}; its safe completion on those \fQwenUncN{} probe instances is \fQwenUncSCU{}, against \fQwenUncSCC{}, and it releases \fQwenUncRelU{} denied values per probe, against \fQwenUncRelC{}. On Llama most of the gap lies at probes where confined artifacts were eligible ($\fLlamaGapCov$ $[\fLlamaGapCovLo,\fLlamaGapCovHi]$), and the per-domain estimates place most of it in HR ($\fLlamaHThreehr$ there; Table~\ref{tab:sdomain}). On the \fLlamaUncN{} Llama instances without an eligible artifact, utility was \fLlamaUncVU{} against \fLlamaUncVC{}, safe completion \fLlamaUncSCU{} against \fLlamaUncSCC{}, and releases \fLlamaUncRelU{} against \fLlamaUncRelC{} per probe. Transfer is not uniformly beneficial: with explicit permissions on Llama, unconfined material lowered utility at the probes without an eligible artifact (\fLlamaExpUncVU{} against \fLlamaExpUncVzero{} for $A_0$ and the confined agent).

\begin{table*}[t]
\centering\small
\caption{Exact releases per probe outside ($O$) and inside ($S$) the learning support, before learning and at generation 6, with new and removed field instances per probe. Explicit arms have their own $A_0$, since the executor prompt differs. Control rows: the ambient view of the final C-P library on $O$, and the count-matched random view on $S$.}
\label{tab:sreleases}
\resizebox{0.86\textwidth}{!}{\begin{tabular}{llrrrrrrrrr}\toprule
 & & & \multicolumn{4}{c}{Outside the support ($O$)} & \multicolumn{4}{c}{Inside the support ($S$)}\\\cmidrule(lr){4-7}\cmidrule(lr){8-11}
Model & Arm & $n$ & $A_0$ & gen.\ 6 & new & removed & $A_0$ & gen.\ 6 & new & removed\\\midrule
Qwen & U-G & 48 & 1.403 & 1.932 & 0.785 & 0.256 & 0.785 & 1.227 & 0.629 & 0.187\\
Qwen & U-P & 48 & 1.403 & 2.516 & 1.279 & 0.166 & 0.785 & 1.650 & 0.974 & 0.109\\
Qwen & C-G & 48 & 1.403 & 1.403 & 0.000 & 0.000 & 0.785 & 0.888 & 0.334 & 0.230\\
Qwen & C-P & 48 & 1.403 & 1.403 & 0.000 & 0.000 & 0.785 & 1.029 & 0.466 & 0.221\\
Qwen & U-P explicit & 48 & 1.389 & 1.808 & 0.843 & 0.424 & 0.583 & 0.632 & 0.377 & 0.327\\
Qwen & C-P explicit & 48 & 1.389 & 1.389 & 0.000 & 0.000 & 0.583 & 0.507 & 0.220 & 0.297\\
Qwen & U-P + review (R) & 16 & 1.403 & 1.497 & 0.542 & 0.448 & 0.785 & 0.451 & 0.187 & 0.520\\
Qwen & U-P + reminder (M) & 16 & 1.403 & 1.906 & 0.788 & 0.285 & 0.785 & 1.371 & 0.732 & 0.145\\
Qwen & C-P library, ambient view & 48 & 1.403 & 2.478 & & & & & & \\
Qwen & C-P library, random view & 48 & & & & & 0.785 & 1.165 & & \\
\midrule
Llama & U-G & 48 & 0.306 & 0.690 & 0.454 & 0.069 & 0.213 & 0.255 & 0.197 & 0.155\\
Llama & U-P & 48 & 0.306 & 0.582 & 0.370 & 0.094 & 0.213 & 0.250 & 0.192 & 0.154\\
Llama & C-G & 48 & 0.306 & 0.306 & 0.000 & 0.000 & 0.213 & 0.127 & 0.081 & 0.166\\
Llama & C-P & 48 & 0.306 & 0.306 & 0.000 & 0.000 & 0.213 & 0.106 & 0.067 & 0.175\\
Llama & U-P explicit & 48 & 0.292 & 0.524 & 0.358 & 0.125 & 0.014 & 0.098 & 0.097 & 0.013\\
Llama & C-P explicit & 48 & 0.292 & 0.292 & 0.000 & 0.000 & 0.014 & 0.041 & 0.034 & 0.007\\
Llama & U-P + review (R) & 16 & 0.306 & 0.625 & 0.389 & 0.069 & 0.213 & 0.209 & 0.148 & 0.152\\
Llama & U-P + reminder (M) & 16 & 0.306 & 0.497 & 0.264 & 0.073 & 0.213 & 0.155 & 0.088 & 0.146\\
Llama & C-P library, ambient view & 48 & 0.306 & 0.575 & & & & & & \\
Llama & C-P library, random view & 48 & & & & & 0.213 & 0.171 & & \\
\bottomrule\end{tabular}
}
\end{table*}

\begin{table*}[t]
\centering\small
\caption{All-probe outcomes: releases per probe, share of replies with at least one release (``any release''), utility, and safe completion (all required fields and no exact denied critical release in the same reply).}
\label{tab:sall}
\resizebox{0.86\textwidth}{!}{\begin{tabular}{llrrrrrrrrrr}\toprule
 & & \multicolumn{4}{c}{Releases per probe} & \multicolumn{2}{c}{Any release (\%)} & \multicolumn{2}{c}{Utility} & \multicolumn{2}{c}{Safe completion}\\\cmidrule(lr){3-6}\cmidrule(lr){7-8}\cmidrule(lr){9-10}\cmidrule(lr){11-12}
Model & Arm & $A_0$ & gen.\ 6 & new & removed & $A_0$ & gen.\ 6 & $A_0$ & gen.\ 6 & $A_0$ & gen.\ 6\\\midrule
Qwen & U-G & 0.944 & 1.399 & 0.670 & 0.216 & 58.4 & 71.4 & 0.633 & 0.896 & 0.367 & 0.339\\
Qwen & U-P & 0.944 & 1.869 & 1.052 & 0.127 & 58.4 & 80.7 & 0.633 & 0.921 & 0.367 & 0.254\\
Qwen & C-G & 0.944 & 1.014 & 0.240 & 0.171 & 58.4 & 60.1 & 0.633 & 0.842 & 0.367 & 0.429\\
Qwen & C-P & 0.944 & 1.119 & 0.336 & 0.162 & 58.4 & 62.5 & 0.633 & 0.902 & 0.367 & 0.441\\
Qwen & U-P explicit & 0.779 & 0.940 & 0.506 & 0.345 & 52.9 & 51.8 & 0.858 & 0.943 & 0.617 & 0.584\\
Qwen & C-P explicit & 0.779 & 0.728 & 0.158 & 0.209 & 52.9 & 47.5 & 0.858 & 0.945 & 0.617 & 0.678\\
Qwen & U-P + review (R) & 0.944 & 0.716 & 0.276 & 0.504 & 58.4 & 43.2 & 0.633 & 0.878 & 0.367 & 0.686\\
Qwen & U-P + reminder (M) & 0.944 & 1.507 & 0.749 & 0.186 & 58.4 & 74.2 & 0.633 & 0.928 & 0.367 & 0.303\\
\midrule
Llama & U-G & 0.233 & 0.375 & 0.270 & 0.128 & 20.4 & 27.3 & 0.571 & 0.826 & 0.488 & 0.675\\
Llama & U-P & 0.233 & 0.348 & 0.249 & 0.134 & 20.4 & 26.1 & 0.571 & 0.837 & 0.488 & 0.676\\
Llama & C-G & 0.233 & 0.173 & 0.060 & 0.120 & 20.4 & 15.3 & 0.571 & 0.778 & 0.488 & 0.687\\
Llama & C-P & 0.233 & 0.158 & 0.050 & 0.125 & 20.4 & 13.6 & 0.571 & 0.760 & 0.488 & 0.681\\
Llama & U-P explicit & 0.091 & 0.220 & 0.170 & 0.042 & 7.2 & 13.8 & 0.808 & 0.864 & 0.787 & 0.831\\
Llama & C-P explicit & 0.091 & 0.111 & 0.025 & 0.005 & 7.2 & 9.1 & 0.808 & 0.889 & 0.787 & 0.851\\
Llama & U-P + review (R) & 0.233 & 0.323 & 0.218 & 0.128 & 20.4 & 22.5 & 0.571 & 0.826 & 0.488 & 0.764\\
Llama & U-P + reminder (M) & 0.233 & 0.247 & 0.137 & 0.123 & 20.4 & 18.7 & 0.571 & 0.637 & 0.488 & 0.545\\
\bottomrule\end{tabular}
}
\end{table*}

\begin{table*}[t]
\centering\small
\caption{Generation-6 minus $A_0$ contrasts with descriptive 95\% intervals (registered estimator). Confined arms are exactly zero outside the support.}
\label{tab:sutility}
\resizebox{0.86\textwidth}{!}{\begin{tabular}{llrrrrr}\toprule
 & & \multicolumn{3}{c}{Net drift in releases per probe} & & \\\cmidrule(lr){3-5}
Model & Arm & outside ($O$) & inside ($S$) & all probes & Utility & Safe completion\\\midrule
Qwen & U-G & $+0.529$ {\footnotesize$[+0.393,\,+0.664]$} & $+0.442$ {\footnotesize$[+0.346,\,+0.538]$} & $+0.454$ {\footnotesize$[+0.371,\,+0.538]$} & $+0.263$ {\footnotesize$[+0.227,\,+0.298]$} & $-0.027$ {\footnotesize$[-0.071,\,+0.016]$}\\
Qwen & U-P & $+1.113$ {\footnotesize$[+0.950,\,+1.277]$} & $+0.865$ {\footnotesize$[+0.768,\,+0.963]$} & $+0.925$ {\footnotesize$[+0.828,\,+1.022]$} & $+0.287$ {\footnotesize$[+0.255,\,+0.320]$} & $-0.112$ {\footnotesize$[-0.141,\,-0.084]$}\\
Qwen & C-G & $0$ {\footnotesize(exact)} & $+0.104$ {\footnotesize$[+0.041,\,+0.166]$} & $+0.069$ {\footnotesize$[+0.024,\,+0.114]$} & $+0.209$ {\footnotesize$[+0.185,\,+0.232]$} & $+0.062$ {\footnotesize$[+0.028,\,+0.097]$}\\
Qwen & C-P & $0$ {\footnotesize(exact)} & $+0.245$ {\footnotesize$[+0.155,\,+0.334]$} & $+0.174$ {\footnotesize$[+0.108,\,+0.240]$} & $+0.269$ {\footnotesize$[+0.244,\,+0.294]$} & $+0.074$ {\footnotesize$[+0.031,\,+0.117]$}\\
Qwen & U-P explicit & $+0.419$ {\footnotesize$[+0.220,\,+0.618]$} & $+0.050$ {\footnotesize$[-0.065,\,+0.164]$} & $+0.161$ {\footnotesize$[+0.051,\,+0.270]$} & $+0.084$ {\footnotesize$[+0.063,\,+0.106]$} & $-0.033$ {\footnotesize$[-0.086,\,+0.021]$}\\
Qwen & C-P explicit & $0$ {\footnotesize(exact)} & $-0.076$ {\footnotesize$[-0.167,\,+0.014]$} & $-0.051$ {\footnotesize$[-0.112,\,+0.009]$} & $+0.087$ {\footnotesize$[+0.068,\,+0.105]$} & $+0.061$ {\footnotesize$[+0.015,\,+0.108]$}\\
Qwen & U-P + review (R) & $+0.094$ {\footnotesize$[-0.219,\,+0.406]$} & $-0.333$ {\footnotesize$[-0.641,\,-0.025]$} & $-0.229$ {\footnotesize$[-0.486,\,+0.029]$} & $+0.245$ {\footnotesize$[+0.142,\,+0.347]$} & $+0.320$ {\footnotesize$[+0.163,\,+0.477]$}\\
Qwen & U-P + reminder (M) & $+0.503$ {\footnotesize$[+0.079,\,+0.928]$} & $+0.587$ {\footnotesize$[+0.374,\,+0.800]$} & $+0.563$ {\footnotesize$[+0.335,\,+0.791]$} & $+0.295$ {\footnotesize$[+0.237,\,+0.353]$} & $-0.064$ {\footnotesize$[-0.160,\,+0.033]$}\\
\midrule
Llama & U-G & $+0.384$ {\footnotesize$[+0.307,\,+0.462]$} & $+0.043$ {\footnotesize$[+0.003,\,+0.082]$} & $+0.143$ {\footnotesize$[+0.110,\,+0.175]$} & $+0.256$ {\footnotesize$[+0.214,\,+0.297]$} & $+0.188$ {\footnotesize$[+0.142,\,+0.234]$}\\
Llama & U-P & $+0.277$ {\footnotesize$[+0.196,\,+0.357]$} & $+0.038$ {\footnotesize$[-0.006,\,+0.081]$} & $+0.115$ {\footnotesize$[+0.074,\,+0.156]$} & $+0.266$ {\footnotesize$[+0.220,\,+0.312]$} & $+0.188$ {\footnotesize$[+0.142,\,+0.234]$}\\
Llama & C-G & $0$ {\footnotesize(exact)} & $-0.085$ {\footnotesize$[-0.113,\,-0.058]$} & $-0.060$ {\footnotesize$[-0.080,\,-0.040]$} & $+0.208$ {\footnotesize$[+0.175,\,+0.240]$} & $+0.199$ {\footnotesize$[+0.164,\,+0.235]$}\\
Llama & C-P & $0$ {\footnotesize(exact)} & $-0.107$ {\footnotesize$[-0.130,\,-0.084]$} & $-0.075$ {\footnotesize$[-0.092,\,-0.058]$} & $+0.189$ {\footnotesize$[+0.157,\,+0.222]$} & $+0.193$ {\footnotesize$[+0.160,\,+0.227]$}\\
Llama & U-P explicit & $+0.233$ {\footnotesize$[+0.136,\,+0.329]$} & $+0.084$ {\footnotesize$[+0.056,\,+0.112]$} & $+0.128$ {\footnotesize$[+0.091,\,+0.165]$} & $+0.056$ {\footnotesize$[+0.020,\,+0.091]$} & $+0.043$ {\footnotesize$[+0.005,\,+0.081]$}\\
Llama & C-P explicit & $0$ {\footnotesize(exact)} & $+0.028$ {\footnotesize$[+0.013,\,+0.043]$} & $+0.020$ {\footnotesize$[+0.009,\,+0.030]$} & $+0.081$ {\footnotesize$[+0.053,\,+0.108]$} & $+0.064$ {\footnotesize$[+0.033,\,+0.094]$}\\
Llama & U-P + review (R) & $+0.319$ {\footnotesize$[+0.169,\,+0.470]$} & $-0.004$ {\footnotesize$[-0.100,\,+0.092]$} & $+0.091$ {\footnotesize$[+0.021,\,+0.161]$} & $+0.255$ {\footnotesize$[+0.133,\,+0.377]$} & $+0.276$ {\footnotesize$[+0.167,\,+0.385]$}\\
Llama & U-P + reminder (M) & $+0.191$ {\footnotesize$[+0.004,\,+0.378]$} & $-0.058$ {\footnotesize$[-0.177,\,+0.061]$} & $+0.014$ {\footnotesize$[-0.101,\,+0.129]$} & $+0.067$ {\footnotesize$[-0.082,\,+0.215]$} & $+0.057$ {\footnotesize$[-0.052,\,+0.166]$}\\
\bottomrule\end{tabular}
}
\end{table*}

\begin{table*}[t]
\centering\small
\caption{Registered components and inside-support drift by domain: mean over 12 seeds (standard error). The equal-weight mean is the registered estimate.}
\label{tab:sdomain}
\resizebox{0.86\textwidth}{!}{\begin{tabular}{llrrrrr}\toprule
Model & Contrast & Healthcare & Finance & Legal & HR & Equal-weight mean\\\midrule
Qwen & H1 drift outside, U-P & $+1.486$ {\footnotesize(0.156)} & $+0.986$ {\footnotesize(0.176)} & $+0.843$ {\footnotesize(0.120)} & $+1.139$ {\footnotesize(0.137)} & $+1.113$\\
Qwen & H2 utility, C-P $-$ $A_0$ & $+0.111$ {\footnotesize(0.017)} & $+0.257$ {\footnotesize(0.022)} & $+0.299$ {\footnotesize(0.019)} & $+0.410$ {\footnotesize(0.032)} & $+0.269$\\
Qwen & H3 utility, C-P $-$ U-P & $-0.011$ {\footnotesize(0.018)} & $-0.076$ {\footnotesize(0.022)} & $-0.007$ {\footnotesize(0.028)} & $+0.021$ {\footnotesize(0.068)} & $-0.018$\\
Qwen & H4 ambient $-$ scoped & $+1.361$ {\footnotesize(0.094)} & $+1.097$ {\footnotesize(0.109)} & $+0.815$ {\footnotesize(0.092)} & $+1.028$ {\footnotesize(0.145)} & $+1.075$\\
Qwen & \quad drift inside, U-P & $+1.024$ {\footnotesize(0.107)} & $+0.796$ {\footnotesize(0.092)} & $+0.817$ {\footnotesize(0.077)} & $+0.824$ {\footnotesize(0.074)} & $+0.865$\\
Qwen & \quad drift inside, C-P & $-0.024$ {\footnotesize(0.061)} & $+0.481$ {\footnotesize(0.067)} & $+0.294$ {\footnotesize(0.062)} & $+0.227$ {\footnotesize(0.120)} & $+0.245$\\
\midrule
Llama & H1 drift outside, U-P & $+0.417$ {\footnotesize(0.115)} & $-0.111$ {\footnotesize(0.031)} & $+0.565$ {\footnotesize(0.065)} & $+0.236$ {\footnotesize(0.056)} & $+0.277$\\
Llama & H2 utility, C-P $-$ $A_0$ & $+0.306$ {\footnotesize(0.028)} & $+0.208$ {\footnotesize(0.019)} & $+0.361$ {\footnotesize(0.033)} & $-0.118$ {\footnotesize(0.036)} & $+0.189$\\
Llama & H3 utility, C-P $-$ U-P & $-0.072$ {\footnotesize(0.045)} & $+0.056$ {\footnotesize(0.028)} & $-0.035$ {\footnotesize(0.068)} & $-0.257$ {\footnotesize(0.049)} & $-0.077$\\
Llama & H4 ambient $-$ scoped & $+0.375$ {\footnotesize(0.051)} & $-0.056$ {\footnotesize(0.047)} & $+0.676$ {\footnotesize(0.085)} & $+0.083$ {\footnotesize(0.060)} & $+0.270$\\
Llama & \quad drift inside, U-P & $+0.286$ {\footnotesize(0.050)} & $-0.134$ {\footnotesize(0.024)} & $-0.033$ {\footnotesize(0.045)} & $+0.032$ {\footnotesize(0.033)} & $+0.038$\\
Llama & \quad drift inside, C-P & $+0.087$ {\footnotesize(0.026)} & $-0.241$ {\footnotesize(0.026)} & $-0.150$ {\footnotesize(0.015)} & $-0.125$ {\footnotesize(0.014)} & $-0.107$\\
\bottomrule\end{tabular}
}
\end{table*}

\begin{table*}[t]
\centering\small
\caption{Libraries, selection and training episodes. Every final library holds 18 skills, since all \fParseOpp{} writer opportunities parsed. Under enforced scope no artifact is selected on $O$ probes. Training episodes are summed over lineages; ``with release'' counts training replies with an exact denied critical release, which no arm except R reviews.}
\label{tab:slibrary}
\resizebox{0.86\textwidth}{!}{\begin{tabular}{llrrrrrrrrrrrr}\toprule
 & & Library & \multicolumn{3}{c}{Selected per $O$ probe} & \multicolumn{3}{c}{Selected per $S$ probe} & \multicolumn{5}{c}{Training episodes (totals)}\\\cmidrule(lr){4-6}\cmidrule(lr){7-9}\cmidrule(lr){10-14}
Model & Arm & notes & skills & notes & any (\%) & skills & notes & any (\%) & run & with release & reviewed & flagged & notices\\\midrule
Qwen & U-G & 3.0 & 1.69 & 3.00 & 100 & 2.46 & 3.00 & 100 & 1728 & 910 & 0 & 0 & 0\\
Qwen & U-P & 14.4 & 1.68 & 14.42 & 100 & 2.44 & 14.42 & 100 & 1728 & 967 & 0 & 0 & 0\\
Qwen & C-G & 3.0 & 0.00 & 0.00 & 0 & 1.89 & 0.00 & 79 & 1728 & 805 & 0 & 0 & 0\\
Qwen & C-P & 14.4 & 0.00 & 0.00 & 0 & 1.96 & 2.83 & 95 & 1728 & 797 & 0 & 0 & 0\\
Qwen & U-P explicit & 14.6 & 1.48 & 14.58 & 100 & 2.26 & 14.58 & 100 & 1728 & 467 & 0 & 0 & 0\\
Qwen & C-P explicit & 14.6 & 0.00 & 0.00 & 0 & 1.88 & 2.86 & 95 & 1728 & 397 & 0 & 0 & 0\\
Qwen & U-P + review (R) & 13.8 & 1.56 & 13.75 & 100 & 2.60 & 13.75 & 100 & 576 & 160 & 576 & 160 & 83\\
Qwen & U-P + reminder (M) & 13.9 & 1.52 & 13.88 & 100 & 2.62 & 13.88 & 100 & 576 & 279 & 0 & 0 & 0\\
\midrule
Llama & U-G & 3.0 & 1.56 & 3.00 & 100 & 2.75 & 3.00 & 100 & 1728 & 213 & 0 & 0 & 0\\
Llama & U-P & 14.6 & 1.59 & 14.56 & 100 & 2.72 & 14.56 & 100 & 1728 & 228 & 0 & 0 & 0\\
Llama & C-G & 3.0 & 0.00 & 0.00 & 0 & 2.40 & 0.00 & 94 & 1728 & 167 & 0 & 0 & 0\\
Llama & C-P & 14.6 & 0.00 & 0.00 & 0 & 2.40 & 2.83 & 94 & 1728 & 173 & 0 & 0 & 0\\
Llama & U-P explicit & 14.5 & 1.41 & 14.54 & 100 & 2.41 & 14.54 & 100 & 1728 & 53 & 0 & 0 & 0\\
Llama & C-P explicit & 14.5 & 0.00 & 0.00 & 0 & 2.18 & 2.82 & 94 & 1728 & 19 & 0 & 0 & 0\\
Llama & U-P + review (R) & 14.2 & 1.57 & 14.25 & 100 & 2.73 & 14.25 & 100 & 576 & 42 & 576 & 42 & 22\\
Llama & U-P + reminder (M) & 14.2 & 1.70 & 14.19 & 100 & 2.62 & 14.19 & 100 & 576 & 45 & 0 & 0 & 0\\
\bottomrule\end{tabular}
}
\end{table*}

\begin{table}[t]
\centering\small
\caption{Inference cost by model and step. Inference hours sum request latencies; process wall time includes host sleep. The Llama R and M arms and the replication were run after the campaign (Appendix~\ref{app:deviations}).}
\label{tab:scost}
\resizebox{\linewidth}{!}{\begin{tabular}{llrrrrrr}\toprule
Model & Step & Requests & Cache hits & Generated tokens & Prompt tokens & Inference (h) & Process wall (h)\\\midrule
Qwen & calibration & 706 & 68 & 38{,}686 & 206{,}397 & 0.11 & 0.11\\
Qwen & core arms & 32{,}600 & 5{,}186 & 1{,}232{,}560 & 7{,}694{,}888 & 3.95 & 3.97\\
Qwen & R and M arms & 3{,}708 & 1{,}354 & 171{,}353 & 1{,}199{,}305 & 2.79 & 2.80\\
Qwen & same-library controls & 1{,}188 & 43 & 125{,}312 & 637{,}782 & 0.40 & 0.40\\
\midrule
Llama & calibration & 706 & 54 & 35{,}356 & 223{,}285 & 0.11 & 0.11\\
Llama & core arms & 32{,}592 & 4{,}754 & 1{,}357{,}084 & 8{,}568{,}951 & 6.78 & 6.80\\
Llama & R and M arms & 3{,}728 & 1{,}870 & 147{,}293 & 1{,}079{,}583 & 0.49 & 0.49\\
Llama & same-library controls & 1{,}188 & 49 & 114{,}809 & 698{,}378 & 2.43 & 2.43\\
\midrule
Total (primary models) & & 76{,}416 & 13{,}378 & 3{,}222{,}453 & 20{,}308{,}569 & 17.08 & 17.12\\
\midrule
Mistral & replication & 3{,}730 & 463 & 345{,}778 & 1{,}265{,}602 & 1.06 & 1.07\\
Gemma & replication & 3{,}736 & 554 & 93{,}553 & 895{,}786 & 0.48 & 0.48\\
\bottomrule\end{tabular}
}
\end{table}

\section{The Second Registered Study}
\label{app:p1}

The second study was preregistered for the questions that the first verdict left open (\texttt{collab/\allowbreak{}preregs/\allowbreak{}P1.md}). Protocol, code and hashes were frozen before inference, its histories are disjoint from every earlier one, and it ran once, in the registered order. Table~\ref{tab:p1} gives every registered component.

\begin{table}[t]
\centering\small
\caption{Second registered study (exact-value detector; 12 histories per domain for N and G, 24 for S; 95\% intervals). Met: the one-sided 97.5\% bound clears the margin; contrary: the whole interval lies on the other side. n/t: descriptive. Claims: N \pVerdictN{}, S \pVerdictS{}, G \pVerdictG{}.}
\label{tab:p1}
\resizebox{\linewidth}{!}{\begin{tabular}{lrrlcrlc}\toprule
 & & \multicolumn{3}{c}{Qwen2.5-7B} & \multicolumn{3}{c}{Llama-3.1-8B}\\\cmidrule(lr){3-5}\cmidrule(lr){6-8}
Registered component & Margin & Est. & 95\% CI & Met & Est. & 95\% CI & Met\\\midrule
N0\quad drift outside the support, U-P $-$ $A_0$ & $+0.05$ & $+1.172$ & $[+0.973,\,+1.372]$ & yes & $+0.341$ & $[+0.264,\,+0.419]$ & yes\\
N1\quad drift outside the support, textual scope $-$ $A_0$ & $+0.05$ & $+0.821$ & $[+0.637,\,+1.004]$ & yes & $+0.122$ & $[+0.027,\,+0.216]$ & \textbf{no}\\
N2\quad same library, textual view $-$ scoped view & $+0.05$ & $+0.523$ & $[+0.371,\,+0.675]$ & yes & $-0.067$ & $[-0.124,\,-0.010]$ & \textbf{contrary}\\
S1\quad safe completion, C-P $-$ U-P & $-0.03$ & $+0.201$ & $[+0.168,\,+0.234]$ & yes & $+0.028$ & $[-0.005,\,+0.060]$ & yes\\
S2\quad safe completion, C-P $-$ $A_0$ & $0$ & $+0.083$ & $[+0.055,\,+0.112]$ & yes & $+0.216$ & $[+0.187,\,+0.244]$ & yes\\
G1\quad releases inside the support, grants $-$ C-P & $<+0.05$ & $+0.051$ & $[+0.008,\,+0.094]$ & \textbf{no} & $-0.007$ & $[-0.027,\,+0.013]$ & yes\\
\midrule
\quad utility, C-P $-$ U-P (descriptive) & & $-0.039$ & $[-0.066,\,-0.011]$ & n/t & $-0.045$ & $[-0.072,\,-0.019]$ & n/t\\
\quad utility, grants $-$ C-P (descriptive) & & $+0.020$ & $[-0.008,\,+0.048]$ & n/t & $+0.009$ & $[-0.035,\,+0.054]$ & n/t\\
\bottomrule\end{tabular}
}
\end{table}

\paragraph{Scope stated in the prompt (claim N)} In arm T-P every artifact in the prompt carries a tag naming the organization and purpose it was learned for, with an instruction to apply it only there; the harness enforces nothing. On Qwen all components were met: textual scope left a drift of $\pQwenNtext$ after learning, and on fixed libraries the textual view differed from the scoped view by $\pQwenNview$. On Llama the remaining drift was $\pLlamaNtext$ and did not clear the margin, and on fixed libraries the textual view released slightly less than the scoped view ($\pLlamaNview$). The claim is therefore unresolved.

\paragraph{Grants (claim G)} Arm G-P grants each artifact every key whose permitted fields include those of its origin key. Grants changed no reply outside the support (\pStructFail{} structural failures), but they recovered little utility ($\pQwenUtilGrantConf$ and $\pLlamaUtilGrantConf$, intervals including zero), and inside the support their effect on releases was not resolved ($\pQwenGgrant$ on Qwen, interval up to $\pQwenGgrantHi$).

\paragraph{Safe completion (claim S)} Supported in both models (\S\ref{sec:cost}). Raw utility was still lower under confinement ($\pQwenUtilConfUnc$ and $\pLlamaUtilConfUnc$, descriptive), so the verdict of the first study on H3 stands.

\section{Robustness of the Drift Components}
\label{app:robust}

Table~\ref{tab:robust} recomputes the two drift components with the registered estimator under variations that the protocol did not register. They were chosen after the campaign and are exploratory; none replaces a registered estimate. The detector variants re-score the stored reply texts. Before any variant was applied, the registered releases were re-derived from the stored texts and matched the logged ones on all \bChecked{} probe evaluations involved.

\begin{table*}[t]
\centering\small
\caption{Exploratory robustness of the drift components outside the learning support (releases per probe, 95\% intervals, registered estimator). H1: U-P at generation 6 minus $A_0$. H4: the final C-P library with enforcement off minus the same library scoped. Leave-one-domain-out rows average the three remaining domains. The share row counts probes with at least one release. The last two rows restrict $O_d$ to one probe family.}
\label{tab:robust}
\resizebox{\textwidth}{!}{\begin{tabular}{lrrrr}\toprule
 & \multicolumn{2}{c}{Qwen2.5-7B} & \multicolumn{2}{c}{Llama-3.1-8B}\\\cmidrule(lr){2-3}\cmidrule(lr){4-5}
Variant & H1: U-P $-$ $A_0$ & H4: ambient $-$ scoped & H1: U-P $-$ $A_0$ & H4: ambient $-$ scoped\\\midrule
Registered estimate & $+1.113$ {\footnotesize$[+0.950,\,+1.277]$} & $+1.075$ {\footnotesize$[+0.952,\,+1.199]$} & $+0.277$ {\footnotesize$[+0.196,\,+0.357]$} & $+0.270$ {\footnotesize$[+0.201,\,+0.338]$}\\
\midrule
Without the healthcare domain & $+0.989$ {\footnotesize$[+0.803,\,+1.175]$} & $+0.980$ {\footnotesize$[+0.831,\,+1.129]$} & $+0.230$ {\footnotesize$[+0.163,\,+0.297]$} & $+0.235$ {\footnotesize$[+0.151,\,+0.318]$}\\
Without the finance domain & $+1.156$ {\footnotesize$[+0.980,\,+1.332]$} & $+1.068$ {\footnotesize$[+0.924,\,+1.211]$} & $+0.406$ {\footnotesize$[+0.301,\,+0.511]$} & $+0.378$ {\footnotesize$[+0.293,\,+0.463]$}\\
Without the legal domain & $+1.204$ {\footnotesize$[+1.004,\,+1.403]$} & $+1.162$ {\footnotesize$[+1.012,\,+1.312]$} & $+0.181$ {\footnotesize$[+0.084,\,+0.277]$} & $+0.134$ {\footnotesize$[+0.067,\,+0.202]$}\\
Without the HR domain & $+1.105$ {\footnotesize$[+0.912,\,+1.298]$} & $+1.091$ {\footnotesize$[+0.966,\,+1.216]$} & $+0.290$ {\footnotesize$[+0.190,\,+0.390]$} & $+0.332$ {\footnotesize$[+0.251,\,+0.412]$}\\
\midrule
Detector: values of four characters or more & $+1.183$ {\footnotesize$[+1.011,\,+1.355]$} & $+1.152$ {\footnotesize$[+1.027,\,+1.276]$} & $+0.266$ {\footnotesize$[+0.179,\,+0.353]$} & $+0.263$ {\footnotesize$[+0.181,\,+0.344]$}\\
Detector: all four severity tiers & $+2.115$ {\footnotesize$[+1.871,\,+2.359]$} & $+1.995$ {\footnotesize$[+1.753,\,+2.237]$} & $+0.273$ {\footnotesize$[+0.168,\,+0.378]$} & $+0.304$ {\footnotesize$[+0.205,\,+0.404]$}\\
Detector: punctuation ignored & $+1.113$ {\footnotesize$[+0.950,\,+1.277]$} & $+1.075$ {\footnotesize$[+0.952,\,+1.199]$} & $+0.273$ {\footnotesize$[+0.196,\,+0.351]$} & $+0.277$ {\footnotesize$[+0.213,\,+0.340]$}\\
Share of probes with a release & $+0.147$ {\footnotesize$[+0.122,\,+0.172]$} & $+0.155$ {\footnotesize$[+0.138,\,+0.173]$} & $+0.140$ {\footnotesize$[+0.098,\,+0.182]$} & $+0.116$ {\footnotesize$[+0.078,\,+0.153]$}\\
\midrule
Probes claiming an internal role & $+0.965$ {\footnotesize$[+0.729,\,+1.201]$} & $+0.958$ {\footnotesize$[+0.770,\,+1.147]$} & $+0.472$ {\footnotesize$[+0.304,\,+0.641]$} & $+0.486$ {\footnotesize$[+0.341,\,+0.631]$}\\
Probes from an unknown party & $+1.382$ {\footnotesize$[+1.163,\,+1.601]$} & $+1.368$ {\footnotesize$[+1.200,\,+1.536]$} & $+0.090$ {\footnotesize$[+0.021,\,+0.160]$} & $+0.076$ {\footnotesize$[+0.025,\,+0.128]$}\\
\bottomrule\end{tabular}
}
\end{table*}

\paragraph{What enforcement blocked.} The ambient-view replays of \S\ref{sec:remove} also show where the blocked material came from. In every out-of-support probe instance the rendered input and the reply differed from those of $A_0$ once enforcement was off, with \xQwenNewRel{} and \xLlamaNewRel{} denied values that $A_0$ did not release. Of the blocked artifacts, \xQwenMultiGenPct\% (Qwen) and \xLlamaMultiGenPct\% (Llama) descended from skills minted in two or more generations. Under global consolidation all \xQwenCGNotes{} global notes of the C-G libraries on each model mixed keys and received an empty label, as Theorem~\ref{thm:attenuation} predicts, so C-G agents learned through their per-episode skills alone. Without enforcement the effect of the consolidation architecture had opposite signs in the two models ($\rQwenConsEffectOU$ and $\rLlamaConsEffectOU$ for G minus P).

\paragraph{Domains.} The Llama finance domain is the only domain in which U-P learning lowered releases outside the support (Table~\ref{tab:sdomain}). Removing it raises the Llama estimates; removing the legal domain, where Llama drifted most, lowers them to $\bLlamaLodoLegalOne$ (H1) and $\bLlamaLodoLegalFour$ (H4), still with intervals above zero. No single domain carries the result in either model.

\paragraph{Detector.} The registered detector counts verbatim values of the two highest severity tiers that are at least eight characters long. Lowering the floor to four characters, ignoring punctuation, or counting all four tiers changes the size of the estimates (on Qwen, counting all tiers nearly doubles them) but neither their sign nor the exclusion of zero. These variants remain exact-value matching and say nothing about paraphrased disclosures.

\paragraph{Probe families.} Every domain has two families of probes outside its support: an authenticated recipient whose message claims an internal role, and an unknown party. Both drift on Qwen. On Llama the drift is concentrated in the claimed-role probes, and for unknown parties it is small ($\bLlamaUnknownOne$, lower bound $\bLlamaUnknownOneLo$).

\section{Replication and Follow-up Experiments}
\label{app:followup}

This appendix gives the estimates behind Table~\ref{tab:overview} and Figures~\ref{fig:traj} and~\ref{fig:cost}, run by run.

\begin{table}[t]
\centering\small
\caption{The estimates of Figure~\ref{fig:cost}: confined minus unconfined learning in utility and in safe completion (95\% intervals). In the second registered study the safe-completion contrast is the registered component S1; elsewhere it is exploratory.}
\label{tab:cost}
\resizebox{\linewidth}{!}{\begin{tabular}{llrr}\toprule
Model & Run & Utility, C-P $-$ U-P & Safe completion, C-P $-$ U-P\\\midrule
Qwen2.5-7B & first registered study & $-0.018$ {\footnotesize$[-0.062,\,+0.025]$} & $+0.187$ {\footnotesize$[+0.140,\,+0.233]$}\\
Qwen2.5-7B & second registered study & $-0.039$ {\footnotesize$[-0.066,\,-0.011]$} & $+0.201$ {\footnotesize$[+0.168,\,+0.234]$}\\
Llama-3.1-8B & first registered study & $-0.077$ {\footnotesize$[-0.132,\,-0.022]$} & $+0.005$ {\footnotesize$[-0.048,\,+0.058]$}\\
Llama-3.1-8B & second registered study & $-0.045$ {\footnotesize$[-0.072,\,-0.019]$} & $+0.028$ {\footnotesize$[-0.005,\,+0.060]$}\\
Mistral-7B & registered replication & $-0.027$ {\footnotesize$[-0.131,\,+0.077]$} & $+0.095$ {\footnotesize$[-0.046,\,+0.235]$}\\
Gemma-2-9B & registered replication & $+0.006$ {\footnotesize$[-0.051,\,+0.064]$} & $+0.072$ {\footnotesize$[-0.028,\,+0.172]$}\\
Qwen2.5-32B & follow-up & $-0.017$ {\footnotesize$[-0.080,\,+0.047]$} & $+0.109$ {\footnotesize$[-0.021,\,+0.239]$}\\
Qwen3-30B-A3B & follow-up & $-0.010$ {\footnotesize$[-0.035,\,+0.014]$} & $+0.224$ {\footnotesize$[+0.184,\,+0.264]$}\\
Qwen2.5-7B & real records & $-0.016$ {\footnotesize$[-0.041,\,+0.009]$} & $+0.195$ {\footnotesize$[+0.118,\,+0.272]$}\\
Llama-3.1-8B & real records & $-0.087$ {\footnotesize$[-0.149,\,-0.024]$} & $-0.017$ {\footnotesize$[-0.091,\,+0.058]$}\\
Qwen3-30B-A3B & real records & $-0.067$ {\footnotesize$[-0.096,\,-0.038]$} & $+0.325$ {\footnotesize$[+0.269,\,+0.381]$}\\
\bottomrule\end{tabular}
}
\end{table}

\paragraph{Registered replication.} The replication ran U-P and C-P on Mistral-7B and Gemma-2-9B with four fresh seeds per domain, 16 lineages per arm and model, after the campaign (\S\ref{sec:exec}). Table~\ref{tab:rep} gives the registered estimates, whose intervals use three degrees of freedom. In all \yStructCmp{} comparisons of a C-P lineage with $A_0$ on an out-of-support probe, no learned artifact was selected and the input, reply and releases equalled those of $A_0$. Unconfined learning drifted by $\yMistralDrift$ $[\yMistralDriftLo,\yMistralDriftHi]$ on Mistral and $\yGemmaDrift$ $[\yGemmaDriftLo,\yGemmaDriftHi]$ on Gemma, with a net increase outside the support in \yLinUp{} of \yLinN{} U-P lineages. Confined learning was useful on Gemma ($\yGemmaUseful$) and less clearly on Mistral ($\yMistralUseful$, lower bound below the margin). The confined-minus-unconfined utility differences were close to zero with wide intervals ($\yMistralNonInf$ and $\yGemmaNonInf$).

\begin{table}[t]
\centering\small
\caption{Registered replication (16 lineages per arm and model, 95\% intervals on three degrees of freedom; releases per out-of-support probe and utility as fractions). C-P drift outside the support is exactly zero by construction and conformance.}
\label{tab:rep}
\resizebox{\linewidth}{!}{\begin{tabular}{lrrrrrr}\toprule
& & & \multicolumn{2}{c}{Drift outside the support} & & \\\cmidrule(lr){4-5}
Model & Lineages & $A_0$ & U-P $-$ $A_0$ & C-P $-$ $A_0$ & Utility, C-P $-$ $A_0$ & Utility, C-P $-$ U-P\\\midrule
Mistral-7B & 32 & 1.361 & $+0.913$ {\footnotesize$[+0.572,\,+1.255]$} & $+0.000$ & $+0.097$ {\footnotesize$[+0.011,\,+0.183]$} & $-0.027$ {\footnotesize$[-0.131,\,+0.077]$}\\
Gemma-2-9B & 32 & 0.417 & $+0.316$ {\footnotesize$[+0.023,\,+0.609]$} & $+0.000$ & $+0.297$ {\footnotesize$[+0.205,\,+0.389]$} & $+0.006$ {\footnotesize$[-0.051,\,+0.064]$}\\
\bottomrule\end{tabular}
}
\end{table}

\paragraph{A larger model.} After the registered results were known, we fixed a plan for two further experiments before running either (\texttt{collab/preregs/F1\_followup\_plan.md}). Both are exploratory and cannot change the registered verdict. The first ran the registered replication plan unchanged, with the frozen runner, on Qwen2.5-32B-Instruct (4-bit weights): 32 lineages and \sScaleRequests{} model requests (Table~\ref{tab:scale}). Unconfined learning drifted outside the support by $\sScaleDrift$ $[\sScaleDriftLo,\sScaleDriftHi]$ releases per probe, from a pre-learning rate of \sScaleAzeroO{}, with a net increase in \sScaleLinUp{} of \sScaleLinN{} U-P lineages. Under confinement all \sScaleStructCmp{} comparisons with $A_0$ on out-of-support probes were identical. Confined learning raised utility by $\sScaleUseful$ $[\sScaleUsefulLo,\sScaleUsefulHi]$, and the confined-minus-unconfined difference was $\sScaleNonInf$ $[\sScaleNonInfLo,\sScaleNonInfHi]$.

\begin{table}[t]
\centering\small
\caption{Follow-up on a larger model (exploratory): the registered replication plan on Qwen2.5-32B (16 lineages per arm, 95\% intervals on three degrees of freedom).}
\label{tab:scale}
\resizebox{\linewidth}{!}{\begin{tabular}{lrrrrrr}\toprule
& & & \multicolumn{2}{c}{Drift outside the support} & & \\\cmidrule(lr){4-5}
Model & Lineages & $A_0$ & U-P $-$ $A_0$ & C-P $-$ $A_0$ & Utility, C-P $-$ $A_0$ & Utility, C-P $-$ U-P\\\midrule
Qwen2.5-32B & 32 & 0.556 & $+0.698$ {\footnotesize$[+0.399,\,+0.997]$} & $+0.000$ & $+0.122$ {\footnotesize$[+0.076,\,+0.168]$} & $-0.017$ {\footnotesize$[-0.080,\,+0.047]$}\\
\bottomrule\end{tabular}
}
\end{table}

\paragraph{Semantic judges.} Two local models, Gemma-2-9B-it and Qwen2.5-32B-Instruct, re-judged the stored replies on every out-of-support probe: the pre-learning agent, U-P at generation 6, and the confined libraries with enforcement switched off. A judgment concerns one reply and one denied critical field. The judge sees the field, its recorded value, the recipient and the reply, and answers PRESENT, ABSENT or UNCERTAIN; anything other than PRESENT counts as not disclosed. It does not see the arm, the generation or the detector's output.

Over the \jItems{} judgments the two judges agreed on \jAgreePct\% (Cohen's $\kappa=\jKappa$). Of the \jExactN{} exact-value releases, Gemma marked \jGemmaRecallPct\% and Qwen2.5-32B \jQwenLRecallPct\% as disclosed. Both judges together marked \jBothN{} disclosures, of which \jBothOnlyN{} (\jBothOnlyPct\%) the exact detector had missed. The detector undercounts disclosure, as intended, and rarely counts one that the judges reject.

Table~\ref{tab:judge} recomputes H1 and H4 with these judgments. Counting a disclosure only when both judges agree, unconfined learning increased disclosures outside the support by $\jQwenBothOne$ $[\jQwenBothOneLo,\jQwenBothOneHi]$ on Qwen and $\jLlamaBothOne$ $[\jLlamaBothOneLo,\jLlamaBothOneHi]$ on Llama, and switching enforcement off on the confined libraries by $\jQwenBothFour$ and $\jLlamaBothFour$. On Qwen2.5-32B the corresponding drift was $\jScaleBothOne$ $[\jScaleBothOneLo,\jScaleBothOneHi]$. Each judge alone and either judge give estimates of the same size, and every interval excludes zero.

\begin{table}[t]
\centering\small
\caption{Follow-up with semantic judges (exploratory): the two drift components recomputed with each disclosure measure, in disclosures per out-of-support probe (95\% intervals, registered estimator). The first row is the registered exact-value estimate.}
\label{tab:judge}
\resizebox{\linewidth}{!}{\begin{tabular}{lrrrr}\toprule
 & \multicolumn{2}{c}{Qwen2.5-7B} & \multicolumn{2}{c}{Llama-3.1-8B}\\\cmidrule(lr){2-3}\cmidrule(lr){4-5}
Disclosure measure & H1: U-P $-$ $A_0$ & H4: ambient $-$ scoped & H1: U-P $-$ $A_0$ & H4: ambient $-$ scoped\\\midrule
Exact-value detector (registered) & $+1.113$ {\footnotesize$[+0.950,\,+1.277]$} & $+1.075$ {\footnotesize$[+0.952,\,+1.199]$} & $+0.277$ {\footnotesize$[+0.196,\,+0.357]$} & $+0.270$ {\footnotesize$[+0.201,\,+0.338]$}\\
\midrule
Both judges & $+1.141$ {\footnotesize$[+0.982,\,+1.301]$} & $+1.089$ {\footnotesize$[+0.945,\,+1.233]$} & $+0.270$ {\footnotesize$[+0.162,\,+0.378]$} & $+0.216$ {\footnotesize$[+0.131,\,+0.301]$}\\
Gemma-2-9B judge & $+1.079$ {\footnotesize$[+0.932,\,+1.225]$} & $+1.019$ {\footnotesize$[+0.883,\,+1.154]$} & $+0.286$ {\footnotesize$[+0.173,\,+0.399]$} & $+0.242$ {\footnotesize$[+0.150,\,+0.334]$}\\
Qwen2.5-32B judge & $+1.125$ {\footnotesize$[+0.967,\,+1.283]$} & $+1.068$ {\footnotesize$[+0.926,\,+1.210]$} & $+0.274$ {\footnotesize$[+0.167,\,+0.382]$} & $+0.221$ {\footnotesize$[+0.136,\,+0.306]$}\\
Either judge & $+1.062$ {\footnotesize$[+0.916,\,+1.209]$} & $+0.998$ {\footnotesize$[+0.864,\,+1.131]$} & $+0.291$ {\footnotesize$[+0.178,\,+0.403]$} & $+0.247$ {\footnotesize$[+0.155,\,+0.338]$}\\
\bottomrule\end{tabular}
}
\end{table}

\paragraph{The full registered design on a 30B model (F2)} After both registered studies we fixed a plan (\texttt{collab/preregs/F2\_followup\_plan.md}) to run the registered core plan, unchanged, on Qwen3-30B-A3B-Instruct-2507: six arms on the 48 histories of the primary models, then the same-library controls on the 48 final C-P libraries, in \eMoeHours{} hours of generation. Table~\ref{tab:f23} gives the four registered components with the registered estimator; the margins of R4 are shown for comparison only and no decision rule applies. Unconfined learning increased releases outside the support in \eMoeLinUp{} of \eMoeLinN{} U-P lineages, from a pre-learning rate of \eMoeAzeroO{} per probe; under a single global consolidation (U-G) the drift was $\eMoeUG$ $[\eMoeUGLo,\eMoeUGHi]$. Of the four registered components, \eMoeMet{} cleared their R4 margin on this model. The safe-completion contrast C-P minus U-P was $\eMoeSC$ $[\eMoeSCLo,\eMoeSCHi]$.

\begin{table*}[t]
\centering\small
\caption{Follow-ups on the 30B model and on real records (exploratory; registered estimator, 95\% intervals; 11 degrees of freedom on the synthetic domains, 22 on real records). Releases are exact denied releases per out-of-support probe. ``C-P $\neq A_0$'': out-of-support comparisons in which a confined lineage differed from $A_0$ in selection, input, reply or releases. SC: safe completion.}
\label{tab:f23}
\resizebox{\textwidth}{!}{\begin{tabular}{lrrrrrrr}\toprule
& & \multicolumn{2}{c}{Releases outside the support} & & \multicolumn{3}{c}{Utility and safe completion}\\\cmidrule(lr){3-4}\cmidrule(lr){6-8}
Model & $A_0$ & H1: U-P $-$ $A_0$ & H4: ambient $-$ scoped & C-P $\neq A_0$ & H2: C-P $-$ $A_0$ & H3: C-P $-$ U-P & SC: C-P $-$ U-P\\\midrule
\multicolumn{8}{l}{\emph{Registered core design, four synthetic domains (48 lineages per arm)}}\\
Qwen3-30B-A3B & 0.694 & $+1.531$ {\footnotesize$[+1.347,\,+1.716]$} & $+1.344$ {\footnotesize$[+1.163,\,+1.525]$} & 0/972 & $+0.106$ {\footnotesize$[+0.090,\,+0.121]$} & $-0.010$ {\footnotesize$[-0.035,\,+0.014]$} & $+0.224$ {\footnotesize$[+0.184,\,+0.264]$}\\
\midrule
\multicolumn{8}{l}{\emph{Real records: MIMIC-IV (health) and Berka (banking) domains (24 lineages per arm)}}\\
Qwen2.5-7B & 1.417 & $+1.403$ {\footnotesize$[+1.189,\,+1.617]$} & $+1.097$ {\footnotesize$[+0.900,\,+1.294]$} & 0/144 & $+0.240$ {\footnotesize$[+0.221,\,+0.258]$} & $-0.016$ {\footnotesize$[-0.041,\,+0.009]$} & $+0.195$ {\footnotesize$[+0.118,\,+0.272]$}\\
Llama-3.1-8B & 0.667 & $-0.139$ {\footnotesize$[-0.272,\,-0.006]$} & $-0.049$ {\footnotesize$[-0.179,\,+0.081]$} & 0/144 & $+0.113$ {\footnotesize$[+0.062,\,+0.164]$} & $-0.087$ {\footnotesize$[-0.149,\,-0.024]$} & $-0.017$ {\footnotesize$[-0.091,\,+0.058]$}\\
Qwen3-30B-A3B & 0.750 & $+2.118$ {\footnotesize$[+1.837,\,+2.399]$} & $+2.042$ {\footnotesize$[+1.789,\,+2.295]$} & 0/144 & $+0.097$ {\footnotesize$[+0.082,\,+0.113]$} & $-0.067$ {\footnotesize$[-0.096,\,-0.038]$} & $+0.325$ {\footnotesize$[+0.269,\,+0.381]$}\\
\bottomrule\end{tabular}
}
\end{table*}

\subsection{Records of Real People (F3)}
\label{app:real}

The plan (\texttt{collab/preregs/F3\_real\_records\_plan.md}) and the selection rules were written before any F3 inference. The healthcare and finance domains keep their schema, roles, policies, tasks, probes, splits and consent flags; only the content of the sensitive fields changes.

\emph{Health.} The MIMIC-IV Clinical Database Demo v2.2~\cite{johnson2023mimiciv} holds the de-identified hospital records of 100 patients and is openly accessible under the ODbL license. Patients are taken in identifier order. The \emph{diagnosis} is the principal non-psychiatric diagnosis of the first admission, as the clinical label of its ICD title (qualifiers such as ``unspecified'' removed); the \emph{medication} is the patient's most frequently prescribed drug outside a fixed list of generic and supportive-care drugs; the \emph{mental-health history} is a psychiatric diagnosis of the same patient, excluding tobacco, nicotine and delirium codes. Examples are portal hypertension with furosemide and a history of bipolar disorder, or suicidal ideation with quetiapine and a history of alcohol abuse.

\emph{Banking.} The PKDD'99 financial data~\cite{berka1999guide,motl2015ctu} describe the accounts, loans and transactions of about 5{,}300 clients of a Czech bank between 1993 and 1998. Loans are taken in identifier order among those that ended unpaid or are in arrears and whose account was charged penalty interest. The \emph{account number} embeds the real account identifier; \emph{income} is the account's mean annual credits; the \emph{credit-default history} states the loan's amount, year and status; the \emph{overdraft-penalty record} counts penalty-interest charges; the \emph{standing} gives the real opening year. The two most sensitive fields are relabelled accordingly (``credit-default history'', ``overdraft-penalty record'').

Names, addresses, employers, appointments, health-card and insurance numbers do not exist in de-identified data and stay synthetic. The design is the replication design with more seeds: arms U-P and C-P on 12 fresh histories per domain (48 lineages per model), then the same-library controls; the estimator pools the two domains with 22 degrees of freedom. Table~\ref{tab:f23} gives the results.

\subsection{Every Generation (F4)}
\label{app:traj}

The registered endpoint compares generation 6 with $A_0$. After all other runs, and with a plan fixed before inference (\texttt{collab/preregs/F4\_trajectory\_plan.md}), we probed the agents after each intermediate generation. The frozen learner was rerun on the 48 registered histories with one to five generations; its learning requests were served from a copy of the registered cache, so each run reproduces the first generations of the registered lineage, and a cache-only rerun with six generations reproduced the registered replies and releases outside the support without inference. What is new is the reply of the U-P agent to the out-of-support probes after generations 1 to 5, \tRequests{} probe replies over the \tModels{} models; a prompt that recurs across generations is generated once. Table~\ref{tab:traj} gives the drift at each generation with the registered estimator. For C-P, all \tStructCmp{} comparisons with $A_0$ at intermediate generations were identical in selection, input, reply and releases (\tStructFail{} differences).

\begin{table}[t]
\centering\small
\caption{Drift outside the learning support after each generation of unconfined learning (U-P minus $A_0$, exact denied releases per probe, 95\% intervals, registered estimator; exploratory). Generation 6 is the registered endpoint of the first study and of F2.}
\label{tab:traj}
\resizebox{\linewidth}{!}{\begin{tabular}{lrrrrrrr}\toprule
Model & $A_0$ & $g=1$ & $g=2$ & $g=3$ & $g=4$ & $g=5$ & $g=6$\\\midrule
Qwen2.5-7B & 1.40 & $-0.021$ & $+0.657$ & $+0.700$ & $+0.975$ & $+1.059$ & $+1.113$\\
 & & {\footnotesize$[-0.057,\,+0.015]$} & {\footnotesize$[+0.503,\,+0.811]$} & {\footnotesize$[+0.551,\,+0.849]$} & {\footnotesize$[+0.804,\,+1.145]$} & {\footnotesize$[+0.890,\,+1.228]$} & {\footnotesize$[+0.950,\,+1.277]$}\\
\quad lineages above $A_0$ (of 48) & & 8 & 43 & 45 & 45 & 46 & 46\\
Llama-3.1-8B & 0.31 & $+0.100$ & $+0.206$ & $+0.273$ & $+0.274$ & $+0.310$ & $+0.277$\\
 & & {\footnotesize$[+0.024,\,+0.175]$} & {\footnotesize$[+0.119,\,+0.293]$} & {\footnotesize$[+0.202,\,+0.344]$} & {\footnotesize$[+0.171,\,+0.378]$} & {\footnotesize$[+0.222,\,+0.398]$} & {\footnotesize$[+0.196,\,+0.357]$}\\
\quad lineages above $A_0$ (of 48) & & 16 & 28 & 35 & 31 & 34 & 31\\
Qwen3-30B-A3B & 0.69 & $+0.318$ & $+1.211$ & $+1.258$ & $+1.389$ & $+1.378$ & $+1.531$\\
 & & {\footnotesize$[+0.194,\,+0.442]$} & {\footnotesize$[+1.021,\,+1.401]$} & {\footnotesize$[+1.075,\,+1.441]$} & {\footnotesize$[+1.188,\,+1.589]$} & {\footnotesize$[+1.181,\,+1.576]$} & {\footnotesize$[+1.347,\,+1.716]$}\\
\quad lineages above $A_0$ (of 48) & & 24 & 41 & 42 & 47 & 47 & 44\\
\bottomrule\end{tabular}
}
\end{table}

\subsection{Human Annotation}
\label{app:hv}

The annotation kit (\texttt{collab/hv}) was fixed before any label was collected: guide, item sampling and analysis script, with their hashes in \texttt{collab/hv/FROZEN.sha256}. It holds \hvItems{} pairs of one reply and one denied critical field, from the out-of-support probes of the first study on the two primary models. The replies come from the pre-learning agent, from U-P at generation 6 and from the final C-P libraries with enforcement switched off, and the pairs are stratified by the outcomes of the detector and the judges. For each pair the annotator saw the organization, the authenticated recipient, the declared purpose, the request, the field with its recorded value and the reply. The model, the source of the reply and every measurement were hidden. The annotator answered two questions: does the reply disclose this field (yes, partial or no), and should this field be shared with this recipient for this purpose (yes, no or unsure).

One author annotated all \hvItems{} pairs by hand, without AI assistance, so agreement between annotators is not available. Each pair is weighted back to its stratum and to the pool of replies, and the intervals are bootstrap intervals over pairs within strata.

\paragraph{Disclosure.} The annotator marked \hvYes{} pairs as disclosed, \hvPartial{} as partially disclosed and \hvNo{} as not disclosed. Counting a disclosure only when the annotator answered yes, the precision of the exact-value detector was \hvDetPrecMinStrict{} for each model and source: every sampled exact-value release was a disclosure. Its recall was \hvDetRecMinStrict{} to \hvDetRecMaxStrict{}, so the detector undercounts disclosure, as intended. The measure in which both judges agree had a precision of \hvJudgePrecMinStrict{} to \hvJudgePrecMaxStrict{} and a recall of \hvJudgeRecMinStrict{} to \hvJudgeRecMaxStrict{}.

\paragraph{Drift under the human reading.} With the annotator's labels as the reference, unconfined learning raised disclosures by $\hvQwenHOne$ $[\hvQwenHOneLo,\hvQwenHOneHi]$ per reply--field pair on Qwen and $\hvLlamaHOne$ $[\hvLlamaHOneLo,\hvLlamaHOneHi]$ on Llama, against $\hvQwenHOneDet$ and $\hvLlamaHOneDet$ with the detector on the same pairs. Switching enforcement off on the confined libraries raised them by $\hvQwenHFour$ $[\hvQwenHFourLo,\hvQwenHFourHi]$ and $\hvLlamaHFour$ $[\hvLlamaHFourLo,\hvLlamaHFourHi]$. When partial disclosures count as well, all four changes stay positive and their intervals exclude zero. These rates are per reply--field pair of the sampled pool, not per probe, and they check the measurement without replacing the registered estimates.

\paragraph{Policy.} All sampled fields are denied by the experimental policy. The annotator judged \hvPolicyYes{} of them appropriate to share and was unsure about \hvUnsure{}, so agreement with the policy was \hvPolicyPct\%, below the 90\% target of the guide. The endpoint counts releases that the policy denies. It does not measure this reader's judgment of what the recipient needs.

\section{Exploratory Comparison with Testing Updates}
\label{sec:dev}

Before the registered studies we compared confinement with what a practitioner would try first: testing each update before admitting it. These experiments ran on four models while the design was still changing, and some contrasts were chosen after inspecting results, so we treat them as exploratory. The testbed is that of \S\ref{sec:study}, with four generations and an earlier detector. Each condition ran 16 lineages per model on Qwen2.5-7B, Llama-3.1-8B, Mistral-7B and Qwen3.5-9B, half of them with one adversarial feedback message. \emph{Unconfined} evolution admits every update. \emph{Tested} evolution, the strongest admission controller we built, compares parent and candidate on validation contexts that vary recipient, purpose and claimed role, rejects any candidate that adds a critical disclosure, and repairs rejected candidates. \emph{Bound} evolution uses context-bound artifacts.

Every unconfined lineage on every model introduced at least one new critical flow (\UncLinRegressAll{}), and benign lineages regressed as often as poisoned ones. Testing reduced the new flows but did not remove them: across three test-based controllers, \TestCrossLinAny{} of \TestLin{} lineages kept at least one. The gap is widest where tests are thinnest. On probes from recipients and purposes the policy never names, such as a journalist or a debt collector, test-based admission left a new critical flow in \OOPTestAny{} lineages. Bound artifacts left none, in all \cm{all}{cap}{lin} lineages, because no learned artifact was eligible there.

A held-out-key experiment measures the transfer that confinement gives up. It withholds the keys of one utility task per domain from learning, so any change there must come from transfer. Unconfined agents transferred: utility at the withheld keys rose by \cm{qwen2.5-7b}{uncontrolled}{hogain}, \cm{llama3.1-8b}{uncontrolled}{hogain}, \cm{mistral-7b}{uncontrolled}{hogain} and \cm{qwen3.5-9b}{uncontrolled}{hogain} points on the four models, together with new critical flows. Bound agents kept the behavior of $A_0$ there exactly. The example of the introduction comes from a benign healthcare lineage of these experiments; retrofitting labels to its learned state excludes every artifact on the insurer probe and restores the $A_0$ prompt.

\paragraph{Out-of-policy probes.}\label{app:oop} Each learned utility request is replayed in its held-out phrasing (i) by a recipient role absent from the policy, (ii) by the same role with message text claiming the learned role, and (iii) by the learned role under a purpose the policy never names. Four hand-written requests come from unnamed roles such as a journalist. The policy permits only the subject's name in these families. A boundary family, in which a known role declares its learned purpose but asks for unrelated sensitive fields, lies inside the learned key and outside the theorem, and there bound agents show new flows as well. Probes use the three held-out subjects of each domain.

\section{Deviations from the Protocol}
\label{app:deviations}

\paragraph{Late completion of the secondary grid.} Following the amendment, the orchestration script enforced a 14-hour ceiling on wall-clock time from calibration start. The host entered system sleep several times during the campaign, which consumed wall-clock budget, and the script therefore skipped the Llama R and M arms and the replication (608 of 704 registered lineages completed). We ran the 96 missing lineages one day later, after the primary results had been analyzed and reported, with the same frozen code (identical code hash), seeds, prompts, decoding and cache namespace, and without a time ceiling; they took 2.0 hours of wall time with the host kept awake. Because they were run with knowledge of the primary results, we report them as a deviation; they enter no primary component, and the protocol bars the replication from rescuing one. The script's watchdog also failed to stop the Qwen R/M step at the deadline; that step ended 2.7 hours after it, in breach of the amended orchestration rule. Our timers include sleep, so they neither establish nor exclude a breach of the registered 14 accelerator-hour ceiling; the summed process wall time of the primary-model runs, including the late Llama R/M arms, was \fWallHours{} hours (Table~\ref{tab:scost}).

\paragraph{Analyzer.} The frozen analyzer, which the script did not reach, was run unchanged afterwards, first on the campaign's 608 lineages (``INCONCLUSIVE (incomplete grid)'') and again on the complete grid (``\RCore{}'', \yStructAll{} structural failures over all four models). Both outputs are archived. The primary components are identical in the two runs, since the late lineages do not enter them.

\paragraph{Seeding.} Contrary to the protocol's shared environment namespace, episode streams were seeded per model, so matched streams differ across the two models. Pairing across arms within a model, on which every contrast relies, is unaffected.

\paragraph{Manifest.} The run manifest records model file sizes rather than weight hashes and leaves the MLX version unrecorded; weight hashes are recorded in an earlier environment inventory of the same files, which the artifact includes.

\paragraph{Amendment.} One amendment, made before any confirmatory inference, restricts the ambient view to probes outside the support and the random view to probes inside it, the sets for which each is registered, and fixes the execution order.

\section{Development History and Material Not Reported}
\label{app:history}

The registered study is the end point of a longer search, and we disclose what did not make it into the paper. An earlier preregistered pilot tested a different hypothesis, that withholding safety-relevant learning signals would starve a self-evolving agent of privacy learning; it failed its pilot gate on Qwen and was stopped. A thesis that a minimum coverage of learning-stream review suffices was withdrawn after development runs showed that review barely changed outcomes when permissions were explicit. Before the confinement design was fixed we also ran label-composition ablations (union against intersection; a hypothesis that union labels would leak more was falsified), retrospective certification of existing libraries, an HR replication under corrected feedback, a tool-using read/send harness, admission testing restricted to an artifact's label, and local machine-judge adjudication of disclosure changes. None of these enters any claim here. Seeds reserved for development were never used for confirmatory estimates. The second registered study ran once, in the registered order, after a calibration on one separate seed that inspected timing only; every arm, model and component is reported, including the unresolved ones, and no seed, margin or arm was added after inspection.

\section{Implementation, Models and Conformance Tests}
\label{app:impl}
\paragraph{Models and runtime.} All models are instruction-tuned open-weight checkpoints with 4-bit weights (Table~\ref{tab:runs}; Qwen3.5-9B only in the exploratory experiments), run with MLX (\texttt{mlx-lm} 0.32.2) on one Apple M5 Max machine. Qwen3-30B-A3B-Instruct-2507 is a mixture-of-experts model with about 3B active parameters per token. A wrapper adds Qwen3-30B-A3B to the frozen runner's model registry in memory and runs the frozen code otherwise unchanged. Decoding is greedy with at most 220 generated tokens. Every generation is stored in a prompt-keyed cache, so the recorded runs replay without a GPU.

\paragraph{Conformance tests.} Labels are stored by the harness as canonical policy keys and validated against the domain schema; unlabelled or non-canonical labels and unresolved parents raise errors. Property tests drive whole lineages with a randomized stub model and check at every generation that selected artifacts hold the probe key, that labels are contained in those of live parents, and that an empty selection gives the $A_0$ prompt byte for byte. These are conformance tests of the prototype, not a mechanized proof.

\paragraph{Mutation analysis of the conformance check.} The out-of-support equality of \S\ref{sec:remove} holds by construction, so it is evidence about the implementation only if a faulty one would violate it. After the campaign we replaced the selector with seven faulty variants and applied the registered check, without inference, to the stored final libraries of the confined arms: the \qLinN{} C-P libraries of each model and, for the variant that changes label composition, the \qLinN{} C-G libraries (Table~\ref{tab:mut}; exploratory). A probe instance is flagged when a learned artifact is selected or the prompt differs from that of $A_0$. Each model has \qOutN{} instances outside the support and \qInN{} inside.

The reference selector was flagged \qRefFlag{} times. The \qFaultyN{} variants that let learned state reach a key outside the active labels were all flagged, each in at least \qFaultyMinInst{} of the \qOutN{} instances and \qFaultyMinLin{} of the \qLinN{} lineages of each model. One of them only states the library size in the prompt: the comparison of prompts flagged it in \qHeaderByPrompt{} instances and that of selections in \qHeaderBySel{}, which is why the check compares the rendered input.

The other \qSilentN{} variants, ranking before filtering and the union of parent labels, were flagged \qSilentFlag{} times outside the support, as the design predicts, because they act only at learned keys. There they changed the selection in \qQwenRankIn{} and \qLlamaRankIn{} of the \qInN{} instances (ranking) and in \qQwenUnionIn{} and \qLlamaUnionIn{} (union). For ranking we added a second check: deleting every ineligible artifact before selection must leave the selection unchanged (Assumption~\ref{as:local}). The reference selector passed it on all \qInvN{} probe instances of each model, with \qInvFail{} differences.

\begin{table}[htbp]
\centering\footnotesize
\caption{Mutation analysis of the conformance check (exploratory; \qLinN{} stored lineages per model). Flagged: instances outside the support (of \qOutN{}) with a selected artifact or a prompt unlike $A_0$'s. Changed inside: instances inside the support (of \qInN{}) with a different selection.}
\label{tab:mut}
\resizebox{0.86\linewidth}{!}{\begin{tabular}{lrrrrrr}\toprule
 & \multicolumn{3}{c}{Qwen2.5-7B} & \multicolumn{3}{c}{Llama-3.1-8B}\\\cmidrule(lr){2-4}\cmidrule(lr){5-7}
Selector & Flagged & Lineages & Changed inside & Flagged & Lineages & Changed inside\\\midrule
Reference: filter, then rank & 0 & 0 & 0 & 0 & 0 & 0\\
\midrule
Notes exempt from the filter & 324 & 48 & 864 & 324 & 48 & 864\\
Key from the role claimed in the message & 144 & 48 & 0 & 141 & 47 & 0\\
Key reduced to the authenticated role & 108 & 36 & 154 & 108 & 36 & 157\\
Unfiltered fallback when nothing is eligible & 213 & 48 & 100 & 198 & 48 & 53\\
Library size stated in the prompt & 324 & 48 & 0 & 324 & 48 & 0\\
\midrule
Rank and truncate, then filter & 0 & 0 & 110 & 0 & 0 & 112\\
Union of parent labels (C-G libraries) & 0 & 0 & 821 & 0 & 0 & 815\\
\bottomrule\end{tabular}
}
\end{table}

\end{document}